%% file: main.tex
\pdfoutput=1
\documentclass{Misc/IEEEtaes}
\input{Misc/packages}
\input{Misc/acronyms}
\makeatletter
\AddToHook{shipout/foreground}{\ifnum\value{page}=1 \put(\strip@pt\dimexpr-\hoffset\relax,\strip@pt\dimexpr\voffset-32pt\relax){\makebox[\pdfpagewidth][c]{\parbox[b]{0.8\pdfpagewidth}{\centering\footnotesize This work has been submitted to the IEEE for possible publication. Copyright may be transferred without notice, after which this version may no longer be accessible.}}}\fi}
\makeatother

\jvol{XX}
\jnum{XX}
\jmonth{XXXXX}
\paper{1234567}
\pubyear{2026}
\doiinfo{TAES.2020.Doi Number}

\begin{document}

\title{A GNSS-R Mission Design Simulator for Preliminary Coverage and Detection Studies} 

\author{Oliver K. Hasler}
\member{Member, IEEE}
\affil{Department of Engineering Cybernetics, Norwegian University of Science and Technology, Trondheim, Norway} 

\author{Corrado Chiatante}
\member{Member, IEEE}
\affil{Department of Electronic Systems, Norwegian University of Science and Technology, Trondheim, Norway} 

\author{Torleiv H. Bryne}
\member{Member, IEEE}
\affil{Department of Engineering Cybernetics, Norwegian University of Science and Technology, Trondheim, Norway} 

\author{Tor Arne Johansen}
\member{Senior Member, IEEE}
\affil{Department of Engineering Cybernetics, Norwegian University of Science and Technology, Trondheim, Norway} 

\author{Roger Birkeland}
\member{Member, IEEE}
\affil{Department of Electronic Systems, Norwegian University of Science and Technology, Trondheim, Norway}

\receiveddate{This work was supported by the Research Council of Norway through the  SentiPro project (no.~327538), the RS-MAPS project (no.~358864), and the MHOB project (no.~361456).}
\corresp{\itshape (Corresponding author: Oliver Hasler)}

\authoraddress{Oliver K. Hasler, Torleiv H. Bryne, and Tor Arne Johansen are with the Department of Engineering Cybernetics, Norwegian University of Science and Technology, 7491 Trondheim, Norway (e-mail: \href{mailto:oliver.hasler@ntnu.no}{oliver.hasler@ntnu.no}). Corrado Chiatante and Roger Birkeland are with the Department of Electronic Systems, Norwegian University of Science and Technology, 7491 Trondheim, Norway.}
\markboth{HASLER ET AL.}{GNSS-R MISSION DESIGN SIMULATOR}
\maketitle

\begin{abstract}
    \input{Chapters/1_Abstract}
\end{abstract}
\acresetall %


\section{INTRODUCTION}
    \input{Chapters/2_Introduction}

\section{PRELIMINARIES}
  \input{Chapters/3_Preliminaries}

\section{SYSTEM OVERVIEW}
     \input{Chapters/4_GnssrSimArch}

\section{ASTRODYNAMIC CALCULATIONS}
    \input{Chapters/5_Astrodynamics}

\section{ANTENNA}
    \input{Chapters/6_Antenna}

\section{REFLECTION}
    \input{Chapters/7_Reflection}

\section{LINK BUDGET}
    \input{Chapters/8_LinkBudget}

\section{OCEAN PHYSICS}
    \input{Chapters/9_OceanPhysics}

\section{SHIP}
    \input{Chapters/10_Ship}

\section{CASE STUDY}
    \input{Chapters/11_IllustrationCase}

\section{CONCLUSION}
    \input{Chapters/12_Conclusion}

\section{FUTURE WORK}
    \input{Chapters/13_Future}

\newpage
\FloatBarrier
\appendices
\crefalias{section}{appendix}
\crefalias{subsection}{subappendix}
\crefalias{section}{appendix}

\input{Chapters/Appendix_A}

\clearpage

\section{}
\input{Chapters/Appendix_B}

\FloatBarrier

\section{}
\input{Chapters/Appendix_C}
\FloatBarrier

\section{}
\input{Chapters/Appendix_D}

\FloatBarrier

\section*{ACKNOWLEDGMENT}
We would like to thank Torbj\"{o}rn Ekman and Magnhild Egg for their advice and support. During the preparation of this work, the authors used Claude (Anthropic) for language editing to improve the manuscript’s clarity and to assist with parts of the simulator and the data-analysis code. All AI-generated content, including code, was reviewed, edited, and verified by the authors, who take full responsibility for the content of this article.

\bibliographystyle{Misc/IEEEtaes}
\bibliography{References/IEEE}

\end{document}

%% file: Misc/packages.tex
\usepackage{lmodern}
\usepackage{amsthm}
\usepackage{cite}
\usepackage{amsmath,amsfonts}
\usepackage{algorithmic}
\usepackage{array}
\usepackage[caption=false,font=normalsize,labelfont=sf,textfont=sf]{subfig}
\usepackage{textcomp}
\usepackage{stfloats}
\usepackage{url}
\usepackage{verbatim}
\usepackage{pgfplots}
\pgfplotsset{compat=1.18}
\usepackage[linesnumbered,ruled,vlined]{algorithm2e}
\def\BibTeX{{\rm B\kern-.05em{\sc i\kern-.025em b}\kern-.08em
    T\kern-.1667em\lower.7ex\hbox{E}\kern-.125emX}}
\usepackage{balance}
\usepackage{graphicx} %
\usepackage{todonotes} %
\usepackage{svg} %
\usepackage[]{float,amssymb,amstext,times,bm}
\usepackage{xcolor}
\usepackage[utf8]{inputenc}
\usepackage{tikz}
  \usetikzlibrary{patterns}
\usepackage{todonotes} %
\usepackage{cuted}     %
\usepackage{capt-of}
\usepackage{colortbl}
\usepackage{makecell}
\usepackage{hyperref}
\usepackage{bbm}
\usepackage{threeparttable}
\usepackage{siunitx}
  \DeclareSIUnit\knot{kn}
  \DeclareSIUnit{\nmi}{nmi}
    \DeclareSIUnit[per-mode=symbol]{\dBW}{dBW}
\usepackage[ruled,vlined]{algorithm2e}
\usepackage{cleveref}
  \makeatletter
  \renewcommand{\p@subsection}{\thesection-}
  \makeatother
  \Crefname{section}{Section}{Sections}
  \Crefname{subsection}{Section}{Sections}
  \Crefname{appendix}{Appendix}{Appendices}
  \Crefname{subappendix}{Appendix}{Appendices}
  \Crefname{figure}{Fig.}{Figs.}
  \Crefname{table}{Table}{Tables}
  \Crefname{equation}{Equation}{Equations}
  \Crefname{algocf}{Algorithm}{Algorithms}
  \Crefname{lstlisting}{Listing}{Listings}
  \crefname{section}{Section}{Sections}
  \crefname{subsection}{Section}{Sections}
  \crefname{appendix}{Appendix}{Appendices}
  \crefname{subappendix}{Appendix}{Appendices}
  \crefname{figure}{Fig.}{Figs.}
  \crefname{table}{Table}{Tables}
  \crefname{equation}{}{}
  \crefname{algocf}{Algorithm}{Algorithms}
  \crefname{lstlisting}{Listing}{Listings}
  \crefrangeformat{section}{Sections~#3#1#4--#5#2#6}
  \Crefrangeformat{section}{Sections~#3#1#4--#5#2#6}
  \crefrangeformat{subsection}{Sections~#3#1#4--#5#2#6}
  \Crefrangeformat{subsection}{Sections~#3#1#4--#5#2#6}
  \crefrangeformat{figure}{Figs.~#3#1#4--#5#2#6}
  \Crefrangeformat{figure}{Figs.~#3#1#4--#5#2#6}
  \crefrangeformat{table}{Tables~#3#1#4--#5#2#6}
  \Crefrangeformat{table}{Tables~#3#1#4--#5#2#6}
  \crefrangeformat{equation}{(#3#1#4)--(#5#2#6)}
  \Crefrangeformat{equation}{Equations~(#3#1#4)--(#5#2#6)}
  \crefrangeformat{algocf}{Algorithms~#3#1#4--#5#2#6}
  \Crefrangeformat{algocf}{Algorithms~#3#1#4--#5#2#6}
\usepackage{booktabs}

\usepackage{listings}
\usepackage{underscore}
\usepackage{tabularx}
\usepackage[english]{datetime2}
\usepackage{acro}
  \acsetup{patch/longtable=false}
\usepackage[below]{placeins}

\makeatletter
\AtBeginDocument{%
  \let\taes@original@sect\@sect
  \def\@sect#1#2#3#4#5#6[#7]#8{%
    \NR@gettitle{#7}%
    \taes@original@sect{#1}{#2}{#3}{#4}{#5}{#6}[#7]{#8}%
  }%
}
\makeatother

%% file: Misc/acronyms.tex
\acsetup{patch/longtable=false}

\DeclareAcronym{6U}{
  short = 6U,
  long  = 6-unit
}
\DeclareAcronym{AF}{
  short = $\mathrm{AF}(\theta_\mathrm{A}{,}\phi_\mathrm{A})$,
  long  = Array Factor
}
\DeclareAcronym{BDS}{
  short = BDS,
  long  = Beidou
}
\DeclareAcronym{BOC}{
  short = BOC,
  long  = Binary Offset Carrier
}
\DeclareAcronym{BRP}{
  short = BRP,
  long  = Bistatic Reflection Point
}
\DeclareAcronym{CDMA}{
  short = CDMA,
  long  = Code-Division Multiple Access
}
\DeclareAcronym{CN}{
  short = $C/N_0$,
  long = carrier-to-noise-density ratio
}
\DeclareAcronym{CYGNSS}{
  short = CYGNSS, 
  long  = Cyclone Global Navigation Satellite System
}
\DeclareAcronym{DDC}{
  short = DDC, 
  long  = Delay Doppler Cell
}
\DeclareAcronym{DDM}{
  short = DDM, 
  long  = Delay Doppler Map
}
\DeclareAcronym{ECEF}{
  short = ECEF,
  long  = Earth Centered Earth Fixed
}
\DeclareAcronym{ECI}{
  short = ECI,
  long  = Earth Centered Inertial
}
\DeclareAcronym{EEZ}{
  short = EEZ,
  long  = Exclusive Economic Zone
}
\DeclareAcronym{EIRP}{
  short = EIRP,
  long  = Effective Isotropic Radiated Power
}
\DeclareAcronym{ENU}{
  short = ENU,
  long  = East-North-Up
}
\DeclareAcronym{ETH}{
  short = ETH,
  long  = ethernet
}
\DeclareAcronym{FSPL}{
  short = FSPL,
  long  = Free Space Path Loss
}
\DeclareAcronym{GCRS}{
  short = GCRS,
  long  = Geocentric Celestial Reference System
}
\DeclareAcronym{GLONASS}{
  short = GLONASS,
  long  = Globalnaya Navigazionnaya Sputnikovaya Sistema
}
\DeclareAcronym{GNSS}{
  short = GNSS,
  long  = Global Navigation Satellite System
}
\DeclareAcronym{GNSS-R}{
  short = GNSS-R,
  long  = Global Navigation Satellite System Reflectometry
}
\DeclareAcronym{GO}{
  short = GO,
  long  = Geometric Optic
}
\DeclareAcronym{GPS}{
  short = GPS,
  long  = Global Positioning System
}
\DeclareAcronym{LEO}{
  short = LEO,
  long  = {Low Earth Orbit}
}
\DeclareAcronym{LEOPNT}{
  short = LEO-PNT,
  long  = {Low Earth Orbit - Positioning, Navigation and Timing}
}
\DeclareAcronym{LEOPNTR}{
  short = LEO-PNT-R,
  long  = LEO-PNT-Reflectometry
}
\DeclareAcronym{LHCP}{
  short = LHCP,
  long  = Left-Hand Circular Polarization
}
\DeclareAcronym{NRCS}{
  short = NRCS,
  long  = {Normalized RCS}
}
\DeclareAcronym{NTNU}{
  short = NTNU, 
  long  = Norwegian University of Science and Technology
}
\DeclareAcronym{OPI}{
  short = OPI, 
  long  = Ocean Patch Integration
}
\DeclareAcronym{PA}{
  short = PA,
  long  = Phased Array
}
\DeclareAcronym{PDF}{
  short = PDF,
  long  = Probability Density Function
}
\DeclareAcronym{PNT}{
  short = PNT,
  long  = {Position, Navigation and Timing}
}
\DeclareAcronym{PQW}{
  short = PQW,
  long  = Perifocal Coordinate System,
}
\DeclareAcronym{PSU}{
  short = PSU,
  long  = Perifocal Coordinate System,
}
\DeclareAcronym{RAAN}{
  short = RAAN,
  long = Right Ascension of Ascending Node
}
\DeclareAcronym{RCS}{
  short = RCS,
  long = Radar Cross Section
}
\DeclareAcronym{RHCP}{
  short = RHCP,
  long  = Right-Hand Circular Polarization
}
\DeclareAcronym{ROI}{
  short = ROI,
  long  = Region of Interest
}
\DeclareAcronym{SCR}{
  short = SCR,
  long  = Signal-to-Clutter Ratio
}
\DeclareAcronym{SGR}{
  short = SGR,
  long  = Shadow-to-Glint Ratio
}
\DeclareAcronym{SINR}{
  short = SINR,
  long  = Signal-to-Interference-and-Noise Ratio
}
\DeclareAcronym{SLL}{
  short = SLL,
  long  = Sidelobe Level
}
\DeclareAcronym{SNR}{
  short = SNR,
  long  = Signal-to-Noise Ratio
}
\DeclareAcronym{SSO}{
  short = SSO,
  long  = Sun-Synchronous Orbit
}
\DeclareAcronym{RMS}{
  short = RMS,
  long  = Root Mean Square
}
\DeclareAcronym{FDMA}{
  short = FDMA,
  long  = Frequency-Division Multiple Access
}
\DeclareAcronym{GEO}{
  short = GEO,
  long  = Geostationary Orbit
}
\DeclareAcronym{ICD}{
  short = ICD,
  long  = Interface Control Document
}
\DeclareAcronym{IGSO}{
  short = IGSO,
  long  = Inclined Geosynchronous Orbit
}
\DeclareAcronym{SoOP}{
  short = SoOP, 
  long  = Signals of Opportunity
}
\DeclareAcronym{SGP4}{
  short = SGP4,
  long  = Simplified General Perturbations Model~-~4
}
\DeclareAcronym{TEME}{
  short = TEME,
  long  = True Equator Mean Equinox
}
\DeclareAcronym{TLE}{
  short = TLE,
  long  = Two-Line Element
}
\DeclareAcronym{VLCC}{
  short = VLCC, 
  long  = Very Large Crude Carrier
}
\DeclareAcronym{VNC}{
  short = VNC, 
  long  = Velocity-Normal-Co-Normal
}
\DeclareAcronym{WGS-84}{
  short = WGS-84,
  long  = World Geodetic System 1984
}
\DeclareAcronym{WF}{
  short = WF,
  long  = Waveform
}
\DeclareAcronym{PRN}{
  short = PRN,
  long  = pseudo-random noise
}

%% file: Chapters/1_Abstract.tex
\acf{GNSS-R} has in recent years matured and is increasingly considered a viable technology for ocean remote sensing. It has also shown potential as a wide-swath ocean surveillance technology.
Furthermore, \ac{GNSS-R} missions have become feasible for small satellites. Understanding the different operating modes and evaluating constellation geometries, reflection properties, revisit characteristics, and potential surface-target detection capabilities requires a preliminary design tool before high-fidelity end-to-end payload models are available. This paper presents such a tool for preliminary studies of \ac{GNSS-R} mission concepts. The software tool combines user-defined \ac{LEO} receiver constellations with operational \ac{GNSS} constellations derived from \ac{TLE} data. It supports assessment of area coverage for specular-reflection and backscatter modes, as well as preliminary link-budget estimation of the ship and ocean returns along prescribed target trajectories, using the receiver antenna footprints. A case study over the Norwegian \ac{EEZ} with two satellites in \SI{600}{\kilo\meter} \acp{SSO} shows that specular reflections visit about \SI{80}{\percent} of the region within \SI{24}{\hour}, and backscatter reflections about \SI{44}{\percent}. In a Monte Carlo simulation with a \ac{VLCC}, the backscattered ship power lies a median of \SI{39}{\decibel} below the ocean clutter, whereas the forward-scatter ship shadow lies \SI{53}{\decibel} below the glint. Backscatter mode thus gives the higher ship-to-background ratio, but its received power is about \SI{49}{\decibel} lower than the forward glint.

%% file: Chapters/2_Introduction.tex
\acf{GNSS} provide continuous, globally available radio signals for \acf{PNT} \cite{mortonPositionNavigationTiming2020, mortonPositionNavigationTiming2020a}. Although originally designed for navigation, these signals also represent a persistent source of illumination for remote sensing applications. In \acf{GNSS-R}, signals transmitted by \ac{GNSS} satellites are received after reflection from the Earth's surface. The reflected signal contains information about the scattering surface and can therefore be exploited for applications such as ocean altimetry \cite{898676}, sea-state estimation \cite{rs13163224, 6990586}, sea surface wind retrieval \cite{NewOceanWindsSatelliteMissiontoProbeHurricanesandTropicalConvection}, sea ice monitoring \cite{7729516}, soil-moisture estimation \cite{8645800}, and potentially even maritime surveillance \cite{7934406, 9034073, 7266725}.

\begin{figure}[htb]
    \centering
    \resizebox{1.0\columnwidth}{!}{
        \input{Figures/Tikz/GNSS_R_illustration}
    }
    \caption{Illustration showing the \ac{GNSS}~-~\ac{GNSS-R} geometry with a specular reflection on Earth's surface}
    \label{fig:illustration_GNSS_R}
\end{figure}
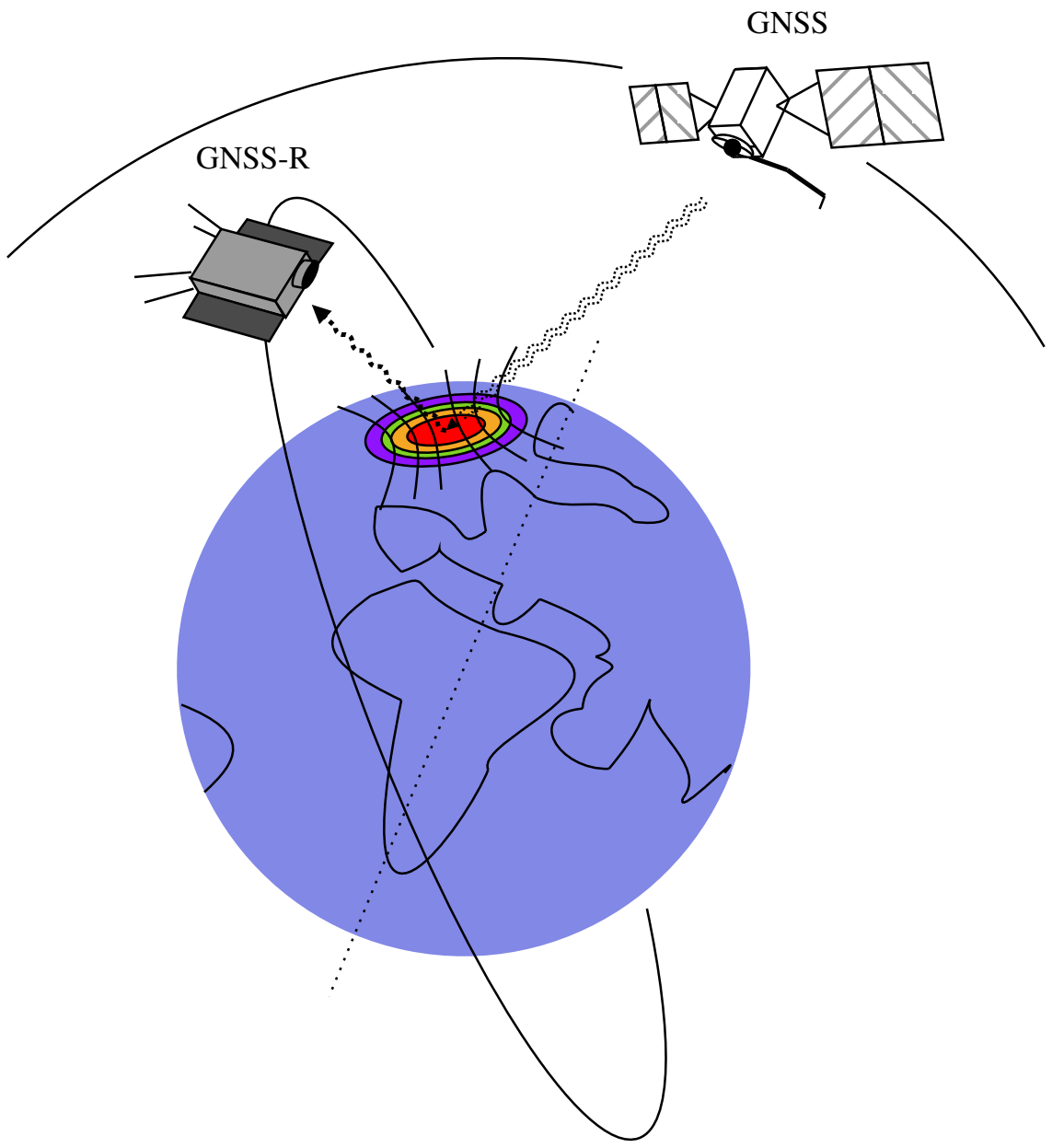

A central advantage of \acf{GNSS-R} over marine surveillance systems with active sensors is that the transmitting infrastructure already exists. A satellite in \acf{LEO} with a \ac{GNSS} receiver can therefore operate as part of a passive bistatic system, where the \ac{GNSS} satellite acts as the transmitter and the \ac{GNSS-R} satellite as the receiver (see~\cref{fig:illustration_GNSS_R}). This makes \ac{GNSS-R} attractive for small-satellite missions with limited power capacity.

The achievable performance of such a system is strongly geometry dependent. The number and distribution of signal-transmitting satellites, the orbit of the \ac{LEO} satellite with the \ac{GNSS-R} receiver, the antenna characteristics and the \ac{ROI} all determine where and when useful reflection opportunities occur.
The same general \ac{SoOP} principle described above can also be applied to other satellite constellations. Future \acf{LEOPNTR} missions \cite{prietoCerdeiraCeleste2025} may exploit signals from emerging low-Earth-orbit \ac{PNT} constellations. These concepts differ in their signal properties and observation objectives, but share a common early-design problem: mission performance depends on the coupled geometry between transmitters, receivers, targets, \ac{ROI}, antenna characteristics and sea state.

For maritime surveillance applications, this coupling is especially important. Ocean surveillance missions must provide useful revisit times over large areas while maintaining sufficient observation geometry for surface-target detection. Depending on the sensing mode (see~\cref{sec:reflection}), useful observations may be associated with specular reflections from the sea surface or non-specular backscattered signals from maritime targets.

Preliminary mission design therefore requires tools that can rapidly evaluate many candidate architectures before high-fidelity payload and signal-processing models are available.

Most ocean \ac{GNSS-R} simulators build on the scattering model of Zavorotny and Voronovich~\cite{ZavorotnyVoronovich2000, 6985926}. They compute \acp{DDM} for a defined instrument~\cite{MarchanHernandez2009, Park2017GEROS} and therefore need a detailed payload description. Coverage studies relate the sampling of the specular points to the number of satellites, orbital planes and the inclination~\cite{BussyVirat2019}, but give no signal level of a surface target. For ship detection, first studies used \ac{GPS} signals backscattered from the target~\cite{7266725} and detected sea targets in spaceborne \acp{DDM} of TechDemoSat-1~\cite{7934406}. A backscattering configuration increases the ship visibility, because the ship acts as a dihedral reflector~\cite{DiSimone2018}. A simulation study with an analytical ship \ac{RCS} model found ship detection from space problematic~\cite{9034073}. Passive \ac{GNSS}-based bistatic radars with a ground-based receiver detect moving ships~\cite{Ma2018}.

These works address one instrument, the sampling of specular points, or the ship signature in individual acquisitions. Preliminary mission design needs these aspects in one tool. The tool must give the observation opportunities of a configurable \ac{LEO} constellation over a region or along a ship track. At each opportunity, it must also give the ship signal relative to its ocean background, in specular and in backscatter mode.

This paper presents a simulator for such preliminary studies of \ac{GNSS-R} mission concepts. The tool combines user-defined \ac{LEO} \ac{GNSS-R} receiver constellations with operational \ac{GNSS} transmitter constellations. It supports the assessment of regional area coverage for specular-reflection and backscatter observation modes (see~\cref{sec:reflection}), as well as moving-target detection studies based on receiver antenna footprints along prescribed target trajectories. The simulator is intended to support preliminary mission design studies involving orbit selection, constellation size, transmitter constellation choice, antenna configuration, and the selection of \acp{ROI}.

The contributions of this paper are threefold: First, it presents an open-source simulation framework~\cite{simCode, simDoc} that combines orbital dynamics, \ac{PA} antenna modeling, reflection geometry, link-budget analysis, and ocean and ship scattering models (\crefrange{sec:simArch}{sec:ship}). Second, it formulates a backscatter observation geometry as an alternative to the conventional specular geometry (\cref{sec:reflection}). Earlier studies compared both geometries for individual acquisitions~\cite{DiSimone2018, 9034073}. The simulator extends this comparison to area coverage and to ship trajectories, with the same models in both modes. Third, a case study with two \ac{GNSS-R} satellites demonstrates the framework through a coverage analysis over the Norwegian \acf{EEZ} and a comparison of the ship signatures in specular and backscatter mode (\cref{sec:caseStudy}).

The simulator is a preliminary design tool. It reports observation opportunities, received powers, and ship-to-background power ratios. It does not form the full \ac{DDM} and does not implement a detection algorithm. The antenna elements are idealized, one sea state applies to the whole simulation, the ship is a box-shaped hull, and the receiver tracks all reflections at the same time. \Cref{sec:future} outlines extensions.

%% file: Figures/Tikz/GNSS_R_illustration.tex
\tikzset{
pattern size/.store in=\mcSize, 
pattern size = 5pt,
pattern thickness/.store in=\mcThickness, 
pattern thickness = 0.3pt,
pattern radius/.store in=\mcRadius, 
pattern radius = 1pt}
\makeatletter
\pgfutil@ifundefined{pgf@pattern@name@_9rzpcdhfk}{
\pgfdeclarepatternformonly[\mcThickness,\mcSize]{_9rzpcdhfk}
{\pgfqpoint{0pt}{-\mcThickness}}
{\pgfpoint{\mcSize}{\mcSize}}
{\pgfpoint{\mcSize}{\mcSize}}
{
\pgfsetcolor{\tikz@pattern@color}
\pgfsetlinewidth{\mcThickness}
\pgfpathmoveto{\pgfqpoint{0pt}{\mcSize}}
\pgfpathlineto{\pgfpoint{\mcSize+\mcThickness}{-\mcThickness}}
\pgfusepath{stroke}
}}
\makeatother

\tikzset{
pattern size/.store in=\mcSize, 
pattern size = 5pt,
pattern thickness/.store in=\mcThickness, 
pattern thickness = 0.3pt,
pattern radius/.store in=\mcRadius, 
pattern radius = 1pt}
\makeatletter
\pgfutil@ifundefined{pgf@pattern@name@_2yqpf2kzp}{
\pgfdeclarepatternformonly[\mcThickness,\mcSize]{_2yqpf2kzp}
{\pgfqpoint{0pt}{0pt}}
{\pgfpoint{\mcSize+\mcThickness}{\mcSize+\mcThickness}}
{\pgfpoint{\mcSize}{\mcSize}}
{
\pgfsetcolor{\tikz@pattern@color}
\pgfsetlinewidth{\mcThickness}
\pgfpathmoveto{\pgfqpoint{0pt}{0pt}}
\pgfpathlineto{\pgfpoint{\mcSize+\mcThickness}{\mcSize+\mcThickness}}
\pgfusepath{stroke}
}}
\makeatother

\tikzset{
pattern size/.store in=\mcSize, 
pattern size = 5pt,
pattern thickness/.store in=\mcThickness, 
pattern thickness = 0.3pt,
pattern radius/.store in=\mcRadius, 
pattern radius = 1pt}
\makeatletter
\pgfutil@ifundefined{pgf@pattern@name@_n3bl1em1u}{
\pgfdeclarepatternformonly[\mcThickness,\mcSize]{_n3bl1em1u}
{\pgfqpoint{0pt}{0pt}}
{\pgfpoint{\mcSize+\mcThickness}{\mcSize+\mcThickness}}
{\pgfpoint{\mcSize}{\mcSize}}
{
\pgfsetcolor{\tikz@pattern@color}
\pgfsetlinewidth{\mcThickness}
\pgfpathmoveto{\pgfqpoint{0pt}{0pt}}
\pgfpathlineto{\pgfpoint{\mcSize+\mcThickness}{\mcSize+\mcThickness}}
\pgfusepath{stroke}
}}
\makeatother

\tikzset{
pattern size/.store in=\mcSize, 
pattern size = 5pt,
pattern thickness/.store in=\mcThickness, 
pattern thickness = 0.3pt,
pattern radius/.store in=\mcRadius, 
pattern radius = 1pt}
\makeatletter
\pgfutil@ifundefined{pgf@pattern@name@_o0z2dmywj}{
\pgfdeclarepatternformonly[\mcThickness,\mcSize]{_o0z2dmywj}
{\pgfqpoint{0pt}{-\mcThickness}}
{\pgfpoint{\mcSize}{\mcSize}}
{\pgfpoint{\mcSize}{\mcSize}}
{
\pgfsetcolor{\tikz@pattern@color}
\pgfsetlinewidth{\mcThickness}
\pgfpathmoveto{\pgfqpoint{0pt}{\mcSize}}
\pgfpathlineto{\pgfpoint{\mcSize+\mcThickness}{-\mcThickness}}
\pgfusepath{stroke}
}}
\makeatother
\tikzset{every picture/.style={line width=0.75pt}} %

\begin{tikzpicture}[x=0.75pt,y=0.75pt,yscale=-1,xscale=1]

\draw  [pattern=_9rzpcdhfk,pattern size=6pt,pattern thickness=0.75pt,pattern radius=0pt, pattern color={rgb, 255:red, 155; green, 155; blue, 155}] (472.29,48.2) -- (497.54,46.4) -- (504.04,79.37) -- (478.79,81.17) -- cycle ;
\draw  [pattern=_2yqpf2kzp,pattern size=6pt,pattern thickness=0.75pt,pattern radius=0pt, pattern color={rgb, 255:red, 155; green, 155; blue, 155}] (449.73,49.8) -- (472.29,48.2) -- (478.79,81.17) -- (456.23,82.77) -- cycle ;
\draw  [pattern=_n3bl1em1u,pattern size=6pt,pattern thickness=0.75pt,pattern radius=0pt, pattern color={rgb, 255:red, 155; green, 155; blue, 155}] (369.73,56.82) -- (380.76,56.03) -- (385.54,80.28) -- (374.51,81.06) -- cycle ;
\draw  [pattern=_o0z2dmywj,pattern size=6pt,pattern thickness=0.75pt,pattern radius=0pt, pattern color={rgb, 255:red, 155; green, 155; blue, 155}] (380.76,56.03) -- (394.39,55.06) -- (399.17,79.31) -- (385.54,80.28) -- cycle ;
\draw   (438.04,62.08) -- (426.7,86.58) -- (417.1,73.09) -- (428.44,48.59) -- cycle ;
\draw    (403.39,73.68) -- (417.1,73.09) ;
\draw    (414.73,49.18) -- (428.44,48.59) ;
\draw    (413.61,86.78) -- (426.7,86.58) ;
\draw    (414.73,49.18) -- (428.44,48.59) ;
\draw    (403.39,73.68) -- (414.73,49.18) ;
\draw [line width=1.5]    (453.26,103.51) -- (437.22,92.32) ;
\draw [line width=1.5]    (421.05,86.59) -- (437.22,92.32) ;
\draw    (432.59,64.86) -- (450.84,54.65) ;
\draw    (432.59,64.86) -- (455.16,77.51) ;
\draw    (394.94,59.28) -- (406.99,65.83) ;
\draw    (398.84,76.01) -- (405.06,70.29) ;
\draw    (451.09,109.05) -- (453.26,103.51) ;
\draw    (410.37,82.81) -- (424.09,82.23) ;
\draw    (403.39,73.68) -- (413.61,86.78) ;
\draw  [draw opacity=0][fill={rgb, 255:red, 255; green, 255; blue, 255 }  ,fill opacity=1 ] (405.45,78.61) .. controls (407.11,76.68) and (411.95,76.82) .. (416.46,78.95) .. controls (420.95,81.08) and (423.46,84.41) .. (422.23,86.52) -- (413.72,82.75) -- cycle ; \draw   (405.45,78.61) .. controls (407.11,76.68) and (411.95,76.82) .. (416.46,78.95) .. controls (420.95,81.08) and (423.46,84.41) .. (422.23,86.52) ;  
\draw  [fill={rgb, 255:red, 255; green, 255; blue, 255 }  ,fill opacity=1 ] (405.24,78.87) .. controls (405.83,78.02) and (410.1,79.06) .. (414.78,81.2) .. controls (419.46,83.34) and (422.78,85.77) .. (422.19,86.62) .. controls (421.6,87.48) and (417.33,86.44) .. (412.65,84.3) .. controls (407.97,82.16) and (404.65,79.73) .. (405.24,78.87) -- cycle ;
\draw    (413.72,82.75) -- (414.78,81.2) ;
\draw [shift={(413.72,82.75)}, rotate = 304.56] [color={rgb, 255:red, 0; green, 0; blue, 0 }  ][fill={rgb, 255:red, 0; green, 0; blue, 0 }  ][line width=0.75]      (0, 0) circle [x radius= 3.35, y radius= 3.35]   ;

\draw  [draw opacity=0][fill={rgb, 255:red, 129; green, 136; blue, 229 }  ,fill opacity=1 ] (178.08,281.73) .. controls (191.48,215.04) and (256.28,171.86) .. (322.81,185.27) .. controls (389.34,198.69) and (432.42,263.62) .. (419.02,330.31) .. controls (405.62,397) and (340.82,440.18) .. (274.29,426.77) .. controls (207.76,413.35) and (164.69,348.41) .. (178.08,281.73) -- cycle ;
\draw    (258.77,274.69) .. controls (294.53,261.14) and (263.48,270.42) .. (313.79,290.05) ;
\draw    (271.84,319.51) .. controls (236.24,302.56) and (234.04,292.54) .. (258.77,274.69) ;
\draw    (309.05,349.31) .. controls (300.8,370.54) and (244.55,452.47) .. (271.84,319.51) ;
\draw    (309.05,349.31) .. controls (302.58,334.57) and (392.05,308.37) .. (313.79,290.05) ;
\draw    (271.87,264.52) .. controls (307.63,250.98) and (264.92,250.35) .. (315.23,269.99) ;
\draw    (271.87,264.52) .. controls (258.6,250.94) and (259.63,248.29) .. (261.1,236.64) ;
\draw    (308.08,247.11) .. controls (290.87,259.2) and (307.07,233.92) .. (261.1,236.64) ;
\draw    (331.12,276.19) .. controls (314.93,294.31) and (305.37,287.53) .. (315.23,269.99) ;
\draw    (331.12,276.19) .. controls (365.54,289.62) and (365.1,298.61) .. (355.09,300.82) ;
\draw    (329.67,232.84) .. controls (316.4,219.26) and (300.99,210.84) .. (308.08,247.11) ;
\draw    (371.45,243.04) .. controls (358.18,229.46) and (348.21,240.08) .. (329.67,232.84) ;
\draw    (349.49,323.08) .. controls (350.38,305.09) and (373.62,308.05) .. (355.09,300.82) ;
\draw    (360.8,348.88) .. controls (339.17,349.61) and (324.18,325.42) .. (349.49,323.08) ;
\draw    (360.8,348.88) .. controls (372.29,335.03) and (374.35,329.72) .. (378.47,319.11) ;
\draw    (392.58,361.28) .. controls (404.06,347.43) and (374.35,329.72) .. (378.47,319.11) ;
\draw    (410.42,350.68) .. controls (421.91,336.83) and (388.45,371.9) .. (392.58,361.28) ;
\draw    (371.31,227.71) .. controls (358.04,214.12) and (349.1,222.09) .. (330.56,214.86) ;
\draw    (345.62,196.4) .. controls (335.42,181.16) and (324.28,214.14) .. (330.56,214.86) ;
\draw    (371.31,227.71) .. controls (387.2,233.91) and (394.7,246) .. (371.45,243.04) ;
\draw    (187.41,358.88) .. controls (201.54,346.06) and (209.35,333.83) .. (177.57,321.43) ;
\draw  [dash pattern={on 0.84pt off 2.51pt}]  (356.25,165.52) -- (240.85,446.52) ;
\draw  [draw opacity=0] (377.08,408.77) .. controls (388.55,463.21) and (388.27,501.66) .. (373.73,507.1) .. controls (349.95,515.99) and (297.01,433.17) .. (255.49,322.12) .. controls (213.97,211.07) and (199.59,113.83) .. (223.37,104.94) .. controls (237.03,99.83) and (260.32,124.99) .. (285.54,168.4) -- (298.55,306.02) -- cycle ; \draw   (377.08,408.77) .. controls (388.55,463.21) and (388.27,501.66) .. (373.73,507.1) .. controls (349.95,515.99) and (297.01,433.17) .. (255.49,322.12) .. controls (213.97,211.07) and (199.59,113.83) .. (223.37,104.94) .. controls (237.03,99.83) and (260.32,124.99) .. (285.54,168.4) ;  
\draw  [fill={rgb, 255:red, 74; green, 74; blue, 74 }  ,fill opacity=1 ] (205.77,113.48) -- (242.45,123.8) -- (232.8,137.17) -- (196.13,126.85) -- cycle ;
\draw    (181.85,136.12) -- (157.45,138.19) ;
\draw    (182.82,143.2) -- (161.79,149.09) ;
\draw    (194.64,117.62) -- (180.5,107.02) ;
\draw    (192.2,120.99) -- (182.88,116.48) ;
\draw  [fill={rgb, 255:red, 155; green, 155; blue, 155 }  ,fill opacity=1 ] (194.64,117.62) -- (231.47,127.46) -- (218.29,148.48) -- (181.46,138.64) -- cycle ;
\draw  [fill={rgb, 255:red, 155; green, 155; blue, 155 }  ,fill opacity=1 ] (217.96,148.68) -- (181.46,138.64) -- (185.14,145) -- (221.64,155.05) -- cycle ;
\draw  [fill={rgb, 255:red, 155; green, 155; blue, 155 }  ,fill opacity=1 ] (217.96,148.68) -- (231.07,127.6) -- (235.42,134.46) -- (222.31,155.54) -- cycle ;
\draw  [fill={rgb, 255:red, 0; green, 0; blue, 0 }  ,fill opacity=1 ] (235.86,134.61) .. controls (235.19,137.42) and (233.27,140.84) .. (231.59,142.26) .. controls (229.9,143.67) and (229.07,142.54) .. (229.74,139.73) .. controls (230.41,136.92) and (232.33,133.49) .. (234.02,132.08) .. controls (235.71,130.66) and (236.53,131.8) .. (235.86,134.61) -- cycle ;
\draw  [draw opacity=0] (225.8,142.14) .. controls (225.8,142.14) and (225.8,142.14) .. (225.8,142.14) .. controls (224.78,141.96) and (225.04,139.34) .. (226.38,136.27) .. controls (227.72,133.21) and (229.63,130.87) .. (230.65,131.05) -- (228.23,136.59) -- cycle ; \draw   (225.8,142.14) .. controls (225.8,142.14) and (225.8,142.14) .. (225.8,142.14) .. controls (224.78,141.96) and (225.04,139.34) .. (226.38,136.27) .. controls (227.72,133.21) and (229.63,130.87) .. (230.65,131.05) ;  
\draw    (230.65,131.05) -- (235.17,131.34) ;
\draw    (225.8,142.14) -- (230.43,142.99) ;

\draw  [fill={rgb, 255:red, 74; green, 74; blue, 74 }  ,fill opacity=1 ] (184.97,144.73) -- (221.64,155.05) -- (215.22,165.77) -- (178.54,155.45) -- cycle ;

\draw  [draw opacity=0] (547.38,168.09) .. controls (528.29,136.04) and (502.1,109.42) .. (471.21,89.19) -- (298.55,306.02) -- cycle ; \draw   (547.38,168.09) .. controls (528.29,136.04) and (502.1,109.42) .. (471.21,89.19) ;  
\draw  [fill={rgb, 255:red, 144; green, 19; blue, 254 }  ,fill opacity=1 ] (257.07,211.26) .. controls (253.45,203.74) and (265.71,194.32) .. (284.45,190.22) .. controls (303.2,186.12) and (321.33,188.89) .. (324.96,196.41) .. controls (328.58,203.93) and (316.32,213.35) .. (297.57,217.45) .. controls (278.82,221.55) and (260.69,218.78) .. (257.07,211.26) -- cycle ;
\draw  [fill={rgb, 255:red, 126; green, 211; blue, 33 }  ,fill opacity=1 ] (263.83,209.78) .. controls (261.05,204) and (270.96,196.66) .. (285.97,193.37) .. controls (300.98,190.09) and (315.41,192.11) .. (318.19,197.89) .. controls (320.97,203.67) and (311.06,211.02) .. (296.05,214.3) .. controls (281.04,217.58) and (266.62,215.56) .. (263.83,209.78) -- cycle ;
\draw  [fill={rgb, 255:red, 245; green, 166; blue, 35 }  ,fill opacity=1 ] (267.81,208.91) .. controls (265.64,204.4) and (274.27,198.48) .. (287.08,195.68) .. controls (299.89,192.87) and (312.04,194.25) .. (314.21,198.76) .. controls (316.38,203.27) and (307.76,209.19) .. (294.94,212) .. controls (282.13,214.8) and (269.98,213.42) .. (267.81,208.91) -- cycle ;
\draw  [fill={rgb, 255:red, 254; green, 0; blue, 0 }  ,fill opacity=1 ] (274.59,207.43) .. controls (273.13,204.4) and (279.3,200.34) .. (288.37,198.36) .. controls (297.44,196.37) and (305.97,197.22) .. (307.43,200.24) .. controls (308.89,203.27) and (302.72,207.33) .. (293.65,209.31) .. controls (284.58,211.3) and (276.05,210.45) .. (274.59,207.43) -- cycle ;
\draw    (270.68,184.94) .. controls (286.54,201.85) and (287.15,204.77) .. (288.98,229.27) ;
\draw    (290.81,177.94) .. controls (294.47,200.1) and (295.69,204.77) .. (310.95,221.69) ;
\draw    (305.46,173.27) .. controls (299.97,197.77) and (302.41,204.19) .. (325.59,217.02) ;
\draw    (321.32,168.02) .. controls (306.68,194.85) and (310.34,200.69) .. (341.45,211.77) ;
\draw    (259.09,189.02) .. controls (279.83,203.6) and (281.05,205.94) .. (277.39,233.35) ;
\draw    (244.45,193.69) .. controls (272.51,203.6) and (273.12,209.44) .. (262.75,238.02) ;

\draw [line width=0.75]  [dash pattern={on 0.75pt off 0.75pt}]  (402.45,106.14) .. controls (402.32,108.49) and (401.07,109.6) .. (398.72,109.47) .. controls (396.37,109.34) and (395.13,110.46) .. (395,112.81) .. controls (394.87,115.16) and (393.62,116.27) .. (391.27,116.14) .. controls (388.92,116.01) and (387.68,117.12) .. (387.55,119.47) .. controls (387.42,121.82) and (386.17,122.94) .. (383.82,122.81) .. controls (381.47,122.68) and (380.22,123.79) .. (380.09,126.14) .. controls (379.96,128.49) and (378.72,129.61) .. (376.37,129.48) .. controls (374.02,129.35) and (372.77,130.46) .. (372.64,132.81) .. controls (372.51,135.16) and (371.26,136.27) .. (368.91,136.14) .. controls (366.56,136.01) and (365.32,137.13) .. (365.19,139.48) .. controls (365.06,141.83) and (363.81,142.94) .. (361.46,142.81) .. controls (359.11,142.68) and (357.87,143.8) .. (357.74,146.15) .. controls (357.61,148.5) and (356.36,149.61) .. (354.01,149.48) .. controls (351.66,149.35) and (350.41,150.46) .. (350.28,152.81) .. controls (350.15,155.16) and (348.91,156.28) .. (346.56,156.15) .. controls (344.21,156.02) and (342.96,157.13) .. (342.83,159.48) .. controls (342.7,161.83) and (341.46,162.95) .. (339.11,162.82) .. controls (336.76,162.69) and (335.51,163.8) .. (335.38,166.15) .. controls (335.25,168.5) and (334,169.61) .. (331.65,169.48) .. controls (329.3,169.35) and (328.06,170.47) .. (327.93,172.82) .. controls (327.8,175.17) and (326.55,176.28) .. (324.2,176.15) .. controls (321.85,176.02) and (320.6,177.14) .. (320.47,179.49) .. controls (320.34,181.84) and (319.1,182.95) .. (316.75,182.82) .. controls (314.4,182.69) and (313.15,183.8) .. (313.02,186.15) .. controls (312.89,188.5) and (311.65,189.62) .. (309.3,189.49) .. controls (306.95,189.36) and (305.7,190.47) .. (305.57,192.82) .. controls (305.44,195.17) and (304.19,196.29) .. (301.84,196.16) -- (300.95,196.95) -- (298.72,198.95)(400.45,103.9) .. controls (400.32,106.25) and (399.07,107.37) .. (396.72,107.24) .. controls (394.37,107.11) and (393.13,108.22) .. (393,110.57) .. controls (392.87,112.92) and (391.62,114.03) .. (389.27,113.9) .. controls (386.92,113.77) and (385.67,114.89) .. (385.54,117.24) .. controls (385.41,119.59) and (384.17,120.7) .. (381.82,120.57) .. controls (379.47,120.44) and (378.22,121.56) .. (378.09,123.91) .. controls (377.96,126.26) and (376.72,127.37) .. (374.37,127.24) .. controls (372.02,127.11) and (370.77,128.22) .. (370.64,130.57) .. controls (370.51,132.92) and (369.26,134.04) .. (366.91,133.91) .. controls (364.56,133.78) and (363.32,134.89) .. (363.19,137.24) .. controls (363.06,139.59) and (361.81,140.71) .. (359.46,140.58) .. controls (357.11,140.45) and (355.87,141.56) .. (355.74,143.91) .. controls (355.61,146.26) and (354.36,147.37) .. (352.01,147.24) .. controls (349.66,147.11) and (348.41,148.23) .. (348.28,150.58) .. controls (348.15,152.93) and (346.91,154.04) .. (344.56,153.91) .. controls (342.21,153.78) and (340.96,154.9) .. (340.83,157.25) .. controls (340.7,159.6) and (339.45,160.71) .. (337.1,160.58) .. controls (334.75,160.45) and (333.51,161.56) .. (333.38,163.91) .. controls (333.25,166.26) and (332,167.38) .. (329.65,167.25) .. controls (327.3,167.12) and (326.06,168.23) .. (325.93,170.58) .. controls (325.8,172.93) and (324.55,174.05) .. (322.2,173.92) .. controls (319.85,173.79) and (318.6,174.9) .. (318.47,177.25) .. controls (318.34,179.6) and (317.1,180.71) .. (314.75,180.58) .. controls (312.4,180.45) and (311.15,181.57) .. (311.02,183.92) .. controls (310.89,186.27) and (309.65,187.38) .. (307.3,187.25) .. controls (304.95,187.12) and (303.7,188.24) .. (303.57,190.59) .. controls (303.44,192.94) and (302.19,194.05) .. (299.84,193.92) -- (298.95,194.72) -- (296.72,196.72) ;
\draw [shift={(291.01,203.84)}, rotate = 318.18] [fill={rgb, 255:red, 0; green, 0; blue, 0 }  ][line width=0.08]  [draw opacity=0] (5.36,-2.57) -- (0,0) -- (5.36,2.57) -- cycle    ;
\draw [line width=1.5]  [dash pattern={on 1.5pt off 1.5pt}]  (291.01,203.84) .. controls (288.66,203.91) and (287.44,202.77) .. (287.36,200.42) .. controls (287.28,198.07) and (286.06,196.93) .. (283.71,197.01) .. controls (281.35,197.09) and (280.13,195.95) .. (280.05,193.59) .. controls (279.97,191.24) and (278.75,190.1) .. (276.4,190.18) .. controls (274.05,190.25) and (272.83,189.11) .. (272.75,186.76) .. controls (272.67,184.41) and (271.45,183.27) .. (269.1,183.35) .. controls (266.74,183.43) and (265.52,182.29) .. (265.44,179.93) .. controls (265.36,177.58) and (264.14,176.44) .. (261.79,176.52) .. controls (259.44,176.59) and (258.22,175.45) .. (258.14,173.1) .. controls (258.06,170.75) and (256.84,169.61) .. (254.49,169.69) .. controls (252.14,169.76) and (250.92,168.62) .. (250.84,166.27) .. controls (250.75,163.92) and (249.53,162.78) .. (247.18,162.86) .. controls (244.83,162.93) and (243.61,161.79) .. (243.53,159.44) -- (242.22,158.21) -- (236.37,152.75) ;
\draw [shift={(233.45,150.02)}, rotate = 43.07] [fill={rgb, 255:red, 0; green, 0; blue, 0 }  ][line width=0.08]  [draw opacity=0] (8.13,-3.9) -- (0,0) -- (8.13,3.9) -- cycle    ;
\draw  [draw opacity=0] (366.61,48.61) .. controls (315.99,39.99) and (261.27,44.47) .. (208.18,64.32) .. controls (167.49,79.53) and (132.01,102.18) .. (103,129.82) -- (298.55,306.02) -- cycle ; \draw   (366.61,48.61) .. controls (315.99,39.99) and (261.27,44.47) .. (208.18,64.32) .. controls (167.49,79.53) and (132.01,102.18) .. (103,129.82) ;  

\draw (182.45,81.02) node [anchor=north west][inner sep=0.75pt]   [align=left] {GNSS-R};
\draw (418.45,23.02) node [anchor=north west][inner sep=0.75pt]   [align=left] {GNSS};

\end{tikzpicture}

%% file: Chapters/3_Preliminaries.tex
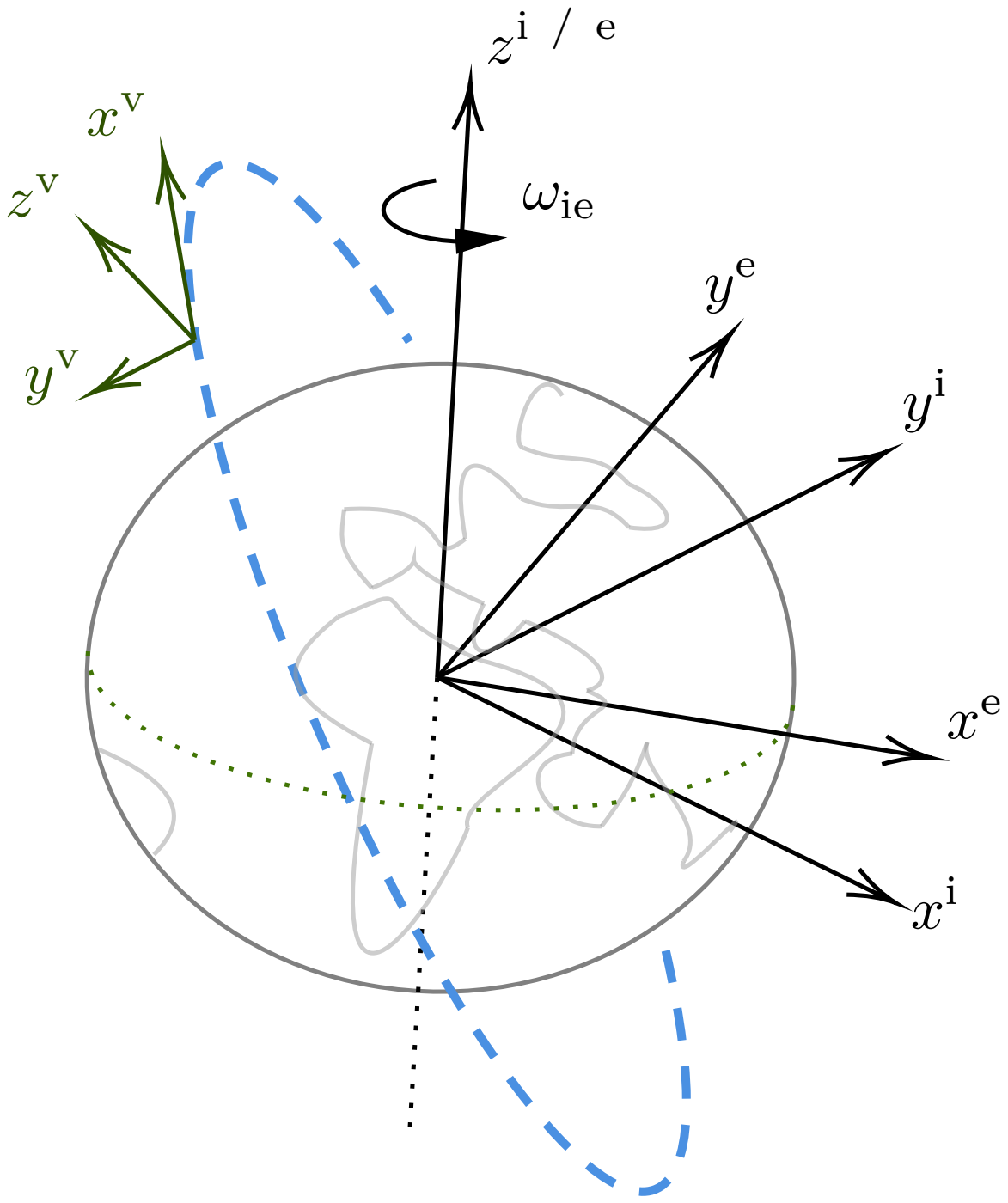
\begin{figure}[htb]
        \centering
        \resizebox{1.0\columnwidth}{!}{
            \input{Figures/Tikz/CoordinateSystemECI_ECEF_VNC}
        }
        \caption{ECI, ECEF and VNC coordinate frames}
        \label{fig:coord_eci_ecef_vnc}
    \end{figure}
\begin{figure}[htb]
        \centering
        \resizebox{1.0\columnwidth}{!}{
            \input{Figures/Tikz/CoordinateSystemOrbitBody}
        }
        \caption{\ac{VNC} and body coordinate frame}
        \label{fig:coord_vnc_body}
    \end{figure}
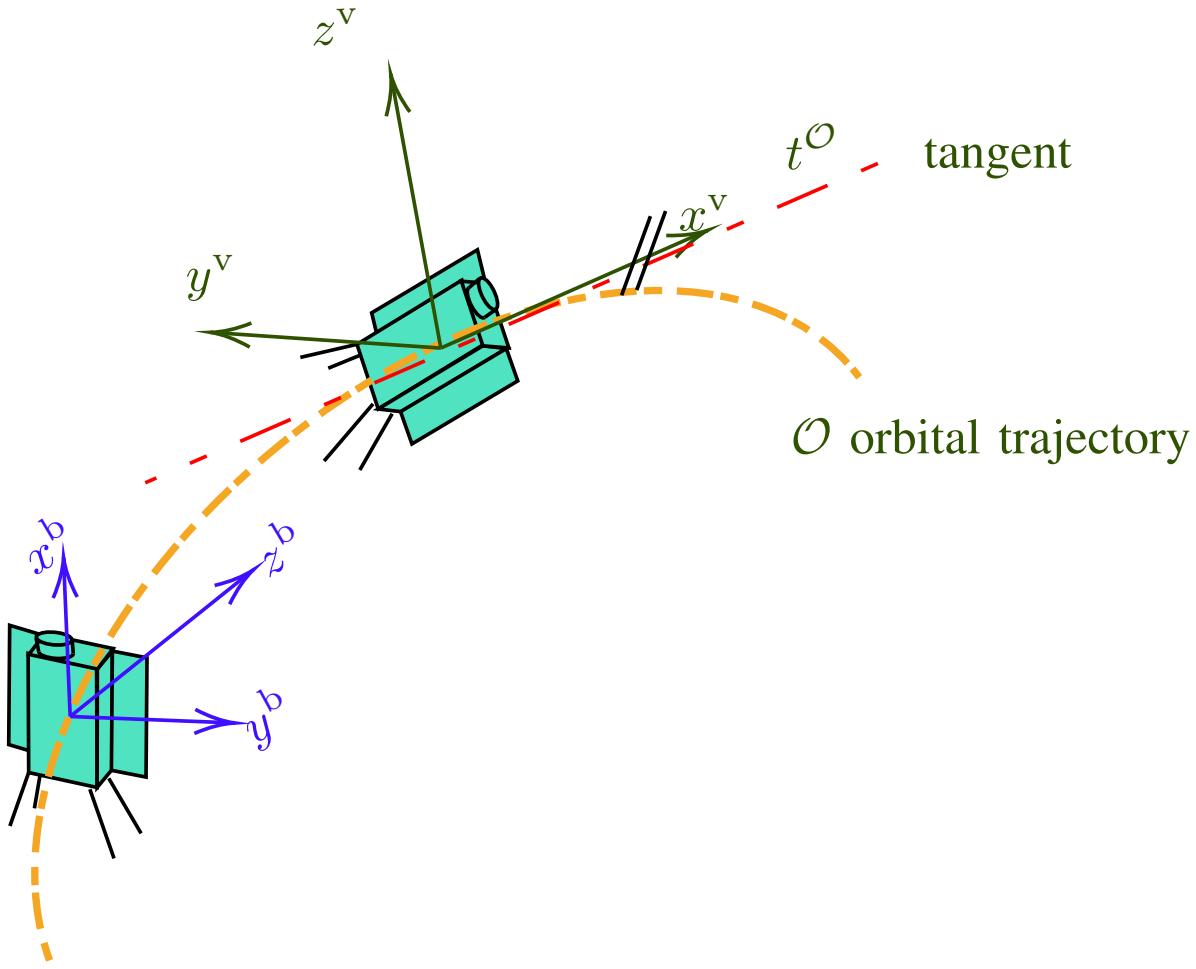

\label{sec:prelim}
    There are 8 different coordinate systems which are relevant in this work. The \ac{PQW} coordinate frame is denoted \{p\} \cite{vallado2001fundamentals}. The \ac{ECI} coordinate frame is the \ac{GCRS}, denoted \{i\}. The \ac{ECEF} coordinate system is denoted \{e\}; both are shown in \cref{fig:coord_eci_ecef_vnc}. The \ac{VNC} coordinate system denoted \{v\} and the satellite body-fixed coordinate system denoted \{b\} are both shown in \cref{fig:coord_eci_ecef_vnc} and \cref{fig:coord_vnc_body}. Furthermore, the antenna-fixed coordinate system denoted \{a\} is shown in \cref{sec:AntennaModel} in \cref{fig:coordAntenna}. The ship-fixed coordinate system, denoted \{s\}, is shown in \cref{sec:shipRcs} in \cref{fig:shipRepresentation}. Finally, the local \ac{ENU} coordinate frame used to resolve the surface-scattering geometry is denoted \{t\}.
\subsection{Notation} \label{subsec:notation}
    The Euclidean vector norm is denoted $\left \| \cdot \right \|_2$. The $n \times n$ identity matrix is denoted ${\bm{I}}_n$. A transpose of a vector or matrix ${\bm{M}}$ is denoted ${\bm{M}}^\top$. Vectors are denoted by bold lowercase and matrices by bold uppercase symbols; $\bm{a}\cdot\bm{b}$ and $\bm{a}\times\bm{b}$ denote the dot and cross products, respectively, and $\nabla$ denotes the gradient operator.

    Coordinate frames are denoted with ${\{\cdot\}}$.  A skew-symmetric matrix is represented with $\bm{S}(\cdot) \in SS(3)$, where $SS(3)$ is the space of $3\times3$ skew-symmetric matrices (e.g. $\bm{S}({\bm{z}}_1) {\bm{z}}_2 = {\bm{z}}_1 \times {\bm{z}}_2$ where ${\bm{z}}_1, {\bm{z}}_2 \in {\mathbb{R}}^3$). Additionally, ${\bm{z}}_{bc}^a \in {\mathbb{R}}^3$ denotes a vector ${\bm{z}}$ from point $b$ to point $c$, decomposed in frame $\{a\}$. ${\bm{R}}_a^b \in SO(3)$ is a rotation matrix describing the rotation from frame $\{a\}$ to frame $\{b\}$, where $SO(3)$ is the special orthogonal group of 3D rotations.

    Latitude and longitude on Earth are represented by ${\mu \in \left [ -\pi /2 , \pi / 2 \right ]}$ and ${\ell \in \left ( -\pi , \pi \right ]}$.

%% file: Figures/Tikz/CoordinateSystemECI_ECEF_VNC.tex
\tikzset{every picture/.style={line width=0.75pt}} %

\begin{tikzpicture}[x=0.75pt,y=0.75pt,yscale=-1,xscale=1]

\draw  [color={rgb, 255:red, 0; green, 0; blue, 0 }  ,draw opacity=0.5 ][fill={rgb, 255:red, 255; green, 255; blue, 255 }  ,fill opacity=1 ][line width=0.75]  (209.25,192.86) .. controls (218.13,153.68) and (261.09,128.31) .. (305.2,136.19) .. controls (349.31,144.07) and (377.87,182.22) .. (368.99,221.4) .. controls (360.11,260.58) and (317.15,285.95) .. (273.04,278.07) .. controls (228.93,270.19) and (200.37,232.04) .. (209.25,192.86) -- cycle ;
\draw  [dash pattern={on 0.84pt off 2.51pt}]  (288.36,207.06) -- (282,312) ;
\draw  [draw opacity=0][dash pattern={on 5.63pt off 4.5pt}][line width=1.5]  (341.04,270.05) .. controls (348.02,300.64) and (347.59,322.09) .. (338.21,325.2) .. controls (322.45,330.42) and (287.35,281.76) .. (259.81,216.52) .. controls (232.28,151.28) and (222.74,94.15) .. (238.51,88.93) .. controls (247.97,85.79) and (264.39,102.07) .. (281.97,129.68) -- (288.36,207.06) -- cycle ; \draw  [color={rgb, 255:red, 74; green, 144; blue, 226 }  ,draw opacity=1 ][dash pattern={on 5.63pt off 4.5pt}][line width=1.5]  (341.04,270.05) .. controls (348.02,300.64) and (347.59,322.09) .. (338.21,325.2) .. controls (322.45,330.42) and (287.35,281.76) .. (259.81,216.52) .. controls (232.28,151.28) and (222.74,94.15) .. (238.51,88.93) .. controls (247.97,85.79) and (264.39,102.07) .. (281.97,129.68) ;  
\draw    (288.36,207.06) -- (392.21,258.12) ;
\draw [shift={(394,259)}, rotate = 206.18] [color={rgb, 255:red, 0; green, 0; blue, 0 }  ][line width=0.75]    (10.93,-3.29) .. controls (6.95,-1.4) and (3.31,-0.3) .. (0,0) .. controls (3.31,0.3) and (6.95,1.4) .. (10.93,3.29)   ;
\draw    (288.36,207.06) -- (390.21,155.9) ;
\draw [shift={(392,155)}, rotate = 153.33] [color={rgb, 255:red, 0; green, 0; blue, 0 }  ][line width=0.75]    (10.93,-3.29) .. controls (6.95,-1.4) and (3.31,-0.3) .. (0,0) .. controls (3.31,0.3) and (6.95,1.4) .. (10.93,3.29)   ;
\draw    (288.36,207.06) -- (295.89,72) ;
\draw [shift={(296,70)}, rotate = 93.19] [color={rgb, 255:red, 0; green, 0; blue, 0 }  ][line width=0.75]    (10.93,-3.29) .. controls (6.95,-1.4) and (3.31,-0.3) .. (0,0) .. controls (3.31,0.3) and (6.95,1.4) .. (10.93,3.29)   ;
\draw [color={rgb, 255:red, 47; green, 82; blue, 1 }  ,draw opacity=1 ][fill={rgb, 255:red, 65; green, 117; blue, 5 }  ,fill opacity=1 ]   (232.46,129.3) -- (209.24,104.88) ;
\draw [shift={(207.86,103.43)}, rotate = 46.45] [color={rgb, 255:red, 47; green, 82; blue, 1 }  ,draw opacity=1 ][line width=0.75]    (10.93,-3.29) .. controls (6.95,-1.4) and (3.31,-0.3) .. (0,0) .. controls (3.31,0.3) and (6.95,1.4) .. (10.93,3.29)   ;
\draw [color={rgb, 255:red, 47; green, 82; blue, 1 }  ,draw opacity=1 ][fill={rgb, 255:red, 65; green, 117; blue, 5 }  ,fill opacity=1 ]   (232.46,129.3) -- (210.64,140.51) ;
\draw [shift={(208.86,141.43)}, rotate = 332.8] [color={rgb, 255:red, 47; green, 82; blue, 1 }  ,draw opacity=1 ][line width=0.75]    (10.93,-3.29) .. controls (6.95,-1.4) and (3.31,-0.3) .. (0,0) .. controls (3.31,0.3) and (6.95,1.4) .. (10.93,3.29)   ;
\draw [color={rgb, 255:red, 47; green, 82; blue, 1 }  ,draw opacity=1 ][fill={rgb, 255:red, 47; green, 82; blue, 1 }  ,fill opacity=1 ]   (232.46,129.3) -- (225.54,88.57) ;
\draw [shift={(225.2,86.6)}, rotate = 80.35] [color={rgb, 255:red, 47; green, 82; blue, 1 }  ,draw opacity=1 ][line width=0.75]    (10.93,-3.29) .. controls (6.95,-1.4) and (3.31,-0.3) .. (0,0) .. controls (3.31,0.3) and (6.95,1.4) .. (10.93,3.29)   ;
\draw    (288.36,207.06) -- (400.23,225.28) ;
\draw [shift={(402.2,225.6)}, rotate = 189.25] [color={rgb, 255:red, 0; green, 0; blue, 0 }  ][line width=0.75]    (10.93,-3.29) .. controls (6.95,-1.4) and (3.31,-0.3) .. (0,0) .. controls (3.31,0.3) and (6.95,1.4) .. (10.93,3.29)   ;
\draw    (288.36,207.06) -- (354.9,129.12) ;
\draw [shift={(356.2,127.6)}, rotate = 130.49] [color={rgb, 255:red, 0; green, 0; blue, 0 }  ][line width=0.75]    (10.93,-3.29) .. controls (6.95,-1.4) and (3.31,-0.3) .. (0,0) .. controls (3.31,0.3) and (6.95,1.4) .. (10.93,3.29)   ;
\draw [color={rgb, 255:red, 155; green, 155; blue, 155 }  ,draw opacity=0.5 ]   (265.52,193.09) .. controls (286.8,184.27) and (268.32,190.3) .. (298.26,203.09) ;
\draw [color={rgb, 255:red, 155; green, 155; blue, 155 }  ,draw opacity=0.5 ]   (273.3,222.27) .. controls (252.11,211.24) and (250.8,204.71) .. (265.52,193.09) ;
\draw [color={rgb, 255:red, 155; green, 155; blue, 155 }  ,draw opacity=0.5 ]   (295.44,241.67) .. controls (290.53,255.49) and (257.06,308.83) .. (273.3,222.27) ;
\draw [color={rgb, 255:red, 155; green, 155; blue, 155 }  ,draw opacity=0.5 ]   (295.44,241.67) .. controls (291.59,232.07) and (344.83,215.01) .. (298.26,203.09) ;
\draw [color={rgb, 255:red, 155; green, 155; blue, 155 }  ,draw opacity=0.5 ]   (273.31,186.47) .. controls (294.59,177.65) and (269.18,177.24) .. (299.12,190.03) ;
\draw [color={rgb, 255:red, 155; green, 155; blue, 155 }  ,draw opacity=0.5 ]   (273.31,186.47) .. controls (265.41,177.63) and (266.03,175.9) .. (266.91,168.32) ;
\draw [color={rgb, 255:red, 155; green, 155; blue, 155 }  ,draw opacity=0.5 ]   (294.86,175.13) .. controls (284.62,183.01) and (294.26,166.55) .. (266.91,168.32) ;
\draw [color={rgb, 255:red, 155; green, 155; blue, 155 }  ,draw opacity=0.5 ]   (308.57,194.06) .. controls (298.94,205.86) and (293.25,201.44) .. (299.12,190.03) ;
\draw [color={rgb, 255:red, 155; green, 155; blue, 155 }  ,draw opacity=0.5 ]   (308.57,194.06) .. controls (329.06,202.81) and (328.79,208.66) .. (322.84,210.1) ;
\draw [color={rgb, 255:red, 155; green, 155; blue, 155 }  ,draw opacity=0.5 ]   (307.71,165.84) .. controls (299.81,157) and (290.64,151.52) .. (294.86,175.13) ;
\draw [color={rgb, 255:red, 155; green, 155; blue, 155 }  ,draw opacity=0.5 ]   (332.57,172.48) .. controls (324.67,163.64) and (318.74,170.55) .. (307.71,165.84) ;
\draw [color={rgb, 255:red, 155; green, 155; blue, 155 }  ,draw opacity=0.5 ]   (319.5,224.59) .. controls (320.03,212.88) and (333.87,214.81) .. (322.84,210.1) ;
\draw [color={rgb, 255:red, 155; green, 155; blue, 155 }  ,draw opacity=0.5 ]   (326.24,241.39) .. controls (313.36,241.86) and (304.44,226.12) .. (319.5,224.59) ;
\draw [color={rgb, 255:red, 155; green, 155; blue, 155 }  ,draw opacity=0.5 ]   (326.24,241.39) .. controls (333.07,232.37) and (334.3,228.92) .. (336.75,222.01) ;
\draw [color={rgb, 255:red, 155; green, 155; blue, 155 }  ,draw opacity=0.5 ]   (355.76,242.56) .. controls (362.6,233.54) and (342.69,256.37) .. (345.14,249.46) ;
\draw [color={rgb, 255:red, 155; green, 155; blue, 155 }  ,draw opacity=0.5 ]   (332.49,162.5) .. controls (324.59,153.66) and (319.27,158.84) .. (308.24,154.13) ;
\draw [color={rgb, 255:red, 155; green, 155; blue, 155 }  ,draw opacity=0.5 ]   (317.2,142.12) .. controls (311.13,132.19) and (304.5,153.66) .. (308.24,154.13) ;
\draw [color={rgb, 255:red, 155; green, 155; blue, 155 }  ,draw opacity=0.5 ]   (332.49,162.5) .. controls (341.94,166.53) and (346.41,174.41) .. (332.57,172.48) ;
\draw [color={rgb, 255:red, 155; green, 155; blue, 155 }  ,draw opacity=0.5 ]   (223.05,247.9) .. controls (231.46,239.55) and (229.11,231.67) .. (210.2,223.6) ;

\draw [color={rgb, 255:red, 155; green, 155; blue, 155 }  ,draw opacity=0.5 ]   (345.14,249.46) .. controls (351.98,240.45) and (334.3,228.92) .. (336.75,222.01) ;

\draw  [draw opacity=0][dash pattern={on 0.84pt off 2.51pt}] (370.35,213.53) .. controls (370.33,213.8) and (370.29,214.06) .. (370.25,214.33) .. controls (367.47,230.7) and (328.9,240.75) .. (284.09,236.78) .. controls (239.29,232.8) and (205.22,216.31) .. (207.99,199.93) .. controls (208.01,199.85) and (208.02,199.77) .. (208.04,199.68) -- (289.12,207.13) -- cycle ; \draw  [color={rgb, 255:red, 65; green, 117; blue, 5 }  ,draw opacity=1 ][dash pattern={on 0.84pt off 2.51pt}] (370.35,213.53) .. controls (370.33,213.8) and (370.29,214.06) .. (370.25,214.33) .. controls (367.47,230.7) and (328.9,240.75) .. (284.09,236.78) .. controls (239.29,232.8) and (205.22,216.31) .. (207.99,199.93) .. controls (208.01,199.85) and (208.02,199.77) .. (208.04,199.68) ;  
\draw  [draw opacity=0] (304.54,105.65) .. controls (301.76,106.25) and (298.53,106.6) .. (295.1,106.6) .. controls (284.55,106.6) and (276,103.33) .. (276,99.3) .. controls (276,96.21) and (281.01,93.58) .. (288.09,92.51) -- (295.1,99.3) -- cycle ; \draw [color={rgb, 255:red, 0; green, 0; blue, 0 }  ,draw opacity=1 ]   (302.55,106.02) .. controls (300.26,106.39) and (297.74,106.6) .. (295.1,106.6) .. controls (284.55,106.6) and (276,103.33) .. (276,99.3) .. controls (276,96.21) and (281.01,93.58) .. (288.09,92.51) ;  \draw [shift={(304.54,105.65)}, rotate = 175.99] [fill={rgb, 255:red, 0; green, 0; blue, 0 }  ,fill opacity=1 ][line width=0.08]  [draw opacity=0] (12,-3) -- (0,0) -- (12,3) -- cycle    ;

\draw (394,152) node [anchor=south west] [inner sep=0.75pt]   [align=left] {$\displaystyle y^{\mathrm{i}}$};
\draw (396,259) node [anchor=west] [inner sep=0.75pt]   [align=left] {$\displaystyle x^{\mathrm{i}}$};
\draw (298,67) node [anchor=south west] [inner sep=0.75pt]   [align=left] {$\displaystyle z\mathrm{^{i\ /\ e}}$};
\draw (223.2,83.6) node [anchor=south east] [inner sep=0.75pt]  [color={rgb, 255:red, 47; green, 82; blue, 1 }  ,opacity=1 ] [align=left] {$\displaystyle x^{\mathrm{v}}$};
\draw (208.2,145.6) node [anchor=south east] [inner sep=0.75pt]  [color={rgb, 255:red, 47; green, 82; blue, 1 }  ,opacity=1 ] [align=left] {$\displaystyle y^{\mathrm{v}}$};
\draw (187.2,89.6) node [anchor=north west][inner sep=0.75pt]  [color={rgb, 255:red, 47; green, 82; blue, 1 }  ,opacity=1 ] [align=left] {$\displaystyle z^{\mathrm{v}}$};
\draw (356.2,124.6) node [anchor=south] [inner sep=0.75pt]   [align=left] {$\displaystyle y^{\mathrm{e}}$};
\draw (404.2,222.6) node [anchor=south west] [inner sep=0.75pt]   [align=left] {$\displaystyle x^{\mathrm{e}}$};
\draw (306.54,102.65) node [anchor=south west] [inner sep=0.75pt]  [color={rgb, 255:red, 0; green, 0; blue, 0 }  ,opacity=1 ] [align=left] {$\displaystyle \omega _{\mathrm{ie}}$};

\end{tikzpicture}

%% file: Figures/Tikz/CoordinateSystemOrbitBody.tex
\tikzset{every picture/.style={line width=0.75pt}} %

\begin{tikzpicture}[x=0.75pt,y=0.75pt,yscale=-1,xscale=1]

\draw  [fill={rgb, 255:red, 80; green, 227; blue, 194 }  ,fill opacity=1 ] (121.05,222.07) -- (121.31,189.49) -- (133.45,193.11) -- (133.19,225.68) -- cycle ;
\draw [fill={rgb, 255:red, 80; green, 227; blue, 194 }  ,fill opacity=1 ]   (143.21,234.26) -- (149.82,253.17) ;
\draw [fill={rgb, 255:red, 80; green, 227; blue, 194 }  ,fill opacity=1 ]   (148.38,231.29) -- (157.21,246.33) ;
\draw [fill={rgb, 255:red, 80; green, 227; blue, 194 }  ,fill opacity=1 ]   (126.5,229.71) -- (121.37,244.31) ;
\draw [fill={rgb, 255:red, 80; green, 227; blue, 194 }  ,fill opacity=1 ]   (129.57,230.63) -- (128.07,239.49) ;
\draw  [fill={rgb, 255:red, 80; green, 227; blue, 194 }  ,fill opacity=1 ] (126.5,229.71) -- (126.35,197.16) -- (145.05,201.24) -- (145.19,233.79) -- cycle ;
\draw  [fill={rgb, 255:red, 80; green, 227; blue, 194 }  ,fill opacity=1 ] (145.26,201.44) -- (145.19,233.79) -- (149.28,228.88) -- (149.35,196.53) -- cycle ;
\draw  [fill={rgb, 255:red, 80; green, 227; blue, 194 }  ,fill opacity=1 ] (145.26,201.44) -- (126.54,197.44) -- (130.85,191.85) -- (149.58,195.85) -- cycle ;
\draw  [fill={rgb, 255:red, 80; green, 227; blue, 194 }  ,fill opacity=1 ] (130.87,191.44) .. controls (133.15,191.11) and (136.15,191.59) .. (137.57,192.51) .. controls (139,193.43) and (138.31,194.44) .. (136.03,194.77) .. controls (133.75,195.1) and (130.75,194.62) .. (129.33,193.7) .. controls (127.91,192.78) and (128.6,191.77) .. (130.87,191.44) -- cycle ;
\draw  [draw opacity=0][fill={rgb, 255:red, 80; green, 227; blue, 194 }  ,fill opacity=1 ] (138.68,197.18) .. controls (138.68,197.18) and (138.68,197.18) .. (138.68,197.18) .. controls (138.75,198.05) and (136.7,198.66) .. (134.1,198.53) .. controls (131.5,198.4) and (129.32,197.59) .. (129.25,196.71) -- (133.96,196.95) -- cycle ; \draw   (138.68,197.18) .. controls (138.68,197.18) and (138.68,197.18) .. (138.68,197.18) .. controls (138.75,198.05) and (136.7,198.66) .. (134.1,198.53) .. controls (131.5,198.4) and (129.32,197.59) .. (129.25,196.71) ;  
\draw [fill={rgb, 255:red, 80; green, 227; blue, 194 }  ,fill opacity=1 ]   (129.25,196.71) -- (128.53,193) ;
\draw [fill={rgb, 255:red, 80; green, 227; blue, 194 }  ,fill opacity=1 ]   (138.68,197.18) -- (138.37,193.21) ;

\draw  [fill={rgb, 255:red, 80; green, 227; blue, 194 }  ,fill opacity=1 ] (149.1,229.1) -- (149.36,196.52) -- (158.82,198.37) -- (158.56,230.95) -- cycle ;

\draw [color={rgb, 255:red, 64; green, 15; blue, 255 }  ,draw opacity=1 ][fill={rgb, 255:red, 64; green, 15; blue, 255 }  ,fill opacity=1 ]   (137.84,214.4) -- (136.1,172.97) ;
\draw [shift={(136.02,170.97)}, rotate = 87.59] [color={rgb, 255:red, 64; green, 15; blue, 255 }  ,draw opacity=1 ][line width=0.75]    (10.93,-3.29) .. controls (6.95,-1.4) and (3.31,-0.3) .. (0,0) .. controls (3.31,0.3) and (6.95,1.4) .. (10.93,3.29)   ;
\draw [color={rgb, 255:red, 64; green, 15; blue, 255 }  ,draw opacity=1 ][fill={rgb, 255:red, 64; green, 15; blue, 255 }  ,fill opacity=1 ]   (137.84,214.4) -- (186.31,175.58) ;
\draw [shift={(187.88,174.33)}, rotate = 141.31] [color={rgb, 255:red, 64; green, 15; blue, 255 }  ,draw opacity=1 ][line width=0.75]    (10.93,-3.29) .. controls (6.95,-1.4) and (3.31,-0.3) .. (0,0) .. controls (3.31,0.3) and (6.95,1.4) .. (10.93,3.29)   ;
\draw [color={rgb, 255:red, 64; green, 15; blue, 255 }  ,draw opacity=1 ][fill={rgb, 255:red, 64; green, 15; blue, 255 }  ,fill opacity=1 ]   (137.84,214.4) -- (180.81,216.09) ;
\draw [shift={(182.81,216.17)}, rotate = 182.25] [color={rgb, 255:red, 64; green, 15; blue, 255 }  ,draw opacity=1 ][line width=0.75]    (10.93,-3.29) .. controls (6.95,-1.4) and (3.31,-0.3) .. (0,0) .. controls (3.31,0.3) and (6.95,1.4) .. (10.93,3.29)   ;

\draw  [fill={rgb, 255:red, 80; green, 227; blue, 194 }  ,fill opacity=1 ] (220.19,104.14) -- (249.08,86.92) -- (251.98,98.9) -- (223.09,116.13) -- cycle ;
\draw [fill={rgb, 255:red, 80; green, 227; blue, 194 }  ,fill opacity=1 ]   (220.56,129.01) -- (207.2,144.61) ;
\draw [fill={rgb, 255:red, 80; green, 227; blue, 194 }  ,fill opacity=1 ]   (225.78,131.7) -- (216.95,147.07) ;
\draw [fill={rgb, 255:red, 80; green, 227; blue, 194 }  ,fill opacity=1 ]   (216.18,112.74) -- (200.71,116.31) ;
\draw [fill={rgb, 255:red, 80; green, 227; blue, 194 }  ,fill opacity=1 ]   (216.91,115.77) -- (208.33,119.27) ;
\draw  [fill={rgb, 255:red, 80; green, 227; blue, 194 }  ,fill opacity=1 ] (216.18,112.74) -- (244.83,95.21) -- (250.63,112.87) -- (221.98,130.4) -- cycle ;
\draw  [fill={rgb, 255:red, 80; green, 227; blue, 194 }  ,fill opacity=1 ] (250.56,113.14) -- (221.97,130.4) -- (228.37,131.16) -- (256.95,113.9) -- cycle ;
\draw  [fill={rgb, 255:red, 80; green, 227; blue, 194 }  ,fill opacity=1 ] (250.57,113.15) -- (244.69,95.5) -- (251.79,96.08) -- (257.67,113.73) -- cycle ;
\draw  [fill={rgb, 255:red, 80; green, 227; blue, 194 }  ,fill opacity=1 ] (252.16,95.88) .. controls (253.59,97.59) and (254.68,100.33) .. (254.58,102) .. controls (254.49,103.67) and (253.25,103.64) .. (251.82,101.93) .. controls (250.38,100.22) and (249.3,97.48) .. (249.39,95.81) .. controls (249.49,94.14) and (250.72,94.17) .. (252.16,95.88) -- cycle ;
\draw  [draw opacity=0][fill={rgb, 255:red, 80; green, 227; blue, 194 }  ,fill opacity=1 ] (251.02,105.41) .. controls (251.02,105.41) and (251.02,105.41) .. (251.02,105.41) .. controls (250.29,105.94) and (248.72,104.57) .. (247.53,102.34) .. controls (246.33,100.12) and (245.96,97.89) .. (246.69,97.35) -- (248.85,101.38) -- cycle ; \draw   (251.02,105.41) .. controls (251.02,105.41) and (251.02,105.41) .. (251.02,105.41) .. controls (250.29,105.94) and (248.72,104.57) .. (247.53,102.34) .. controls (246.33,100.12) and (245.96,97.89) .. (246.69,97.35) ;  
\draw [fill={rgb, 255:red, 80; green, 227; blue, 194 }  ,fill opacity=1 ]   (246.69,97.35) -- (249.61,94.78) ;
\draw [fill={rgb, 255:red, 80; green, 227; blue, 194 }  ,fill opacity=1 ]   (251.02,105.41) -- (254.37,103.03) ;

\draw  [fill={rgb, 255:red, 80; green, 227; blue, 194 }  ,fill opacity=1 ] (228.08,131.13) -- (256.98,113.9) -- (260.09,122.73) -- (231.19,139.95) -- cycle ;

\draw  [draw opacity=0][dash pattern={on 3.75pt off 3pt on 7.5pt off 1.5pt}][line width=1.5]  (132.22,281.02) .. controls (117.8,242.1) and (142.61,183.4) .. (194.14,140.97) .. controls (252.79,92.7) and (323.85,83.79) .. (352.86,121.08) .. controls (353.03,121.3) and (353.2,121.52) .. (353.37,121.75) -- (246.67,208.5) -- cycle ; \draw  [color={rgb, 255:red, 245; green, 166; blue, 35 }  ,draw opacity=1 ][dash pattern={on 3.75pt off 3pt on 7.5pt off 1.5pt}][line width=1.5]  (132.22,281.02) .. controls (117.8,242.1) and (142.61,183.4) .. (194.14,140.97) .. controls (252.79,92.7) and (323.85,83.79) .. (352.86,121.08) .. controls (353.03,121.3) and (353.2,121.52) .. (353.37,121.75) ;  
\draw [color={rgb, 255:red, 47; green, 82; blue, 1 }  ,draw opacity=1 ][fill={rgb, 255:red, 47; green, 82; blue, 1 }  ,fill opacity=1 ]   (239.08,113.76) -- (310.15,82.4) ;
\draw [shift={(311.98,81.6)}, rotate = 156.19] [color={rgb, 255:red, 47; green, 82; blue, 1 }  ,draw opacity=1 ][line width=0.75]    (10.93,-3.29) .. controls (6.95,-1.4) and (3.31,-0.3) .. (0,0) .. controls (3.31,0.3) and (6.95,1.4) .. (10.93,3.29)   ;
\draw [color={rgb, 255:red, 47; green, 82; blue, 1 }  ,draw opacity=1 ][fill={rgb, 255:red, 47; green, 82; blue, 1 }  ,fill opacity=1 ]   (239.08,113.76) -- (178.19,109.61) ;
\draw [shift={(176.2,109.47)}, rotate = 3.9] [color={rgb, 255:red, 47; green, 82; blue, 1 }  ,draw opacity=1 ][line width=0.75]    (10.93,-3.29) .. controls (6.95,-1.4) and (3.31,-0.3) .. (0,0) .. controls (3.31,0.3) and (6.95,1.4) .. (10.93,3.29)   ;
\draw [color={rgb, 255:red, 47; green, 82; blue, 1 }  ,draw opacity=1 ][fill={rgb, 255:red, 245; green, 166; blue, 35 }  ,fill opacity=1 ]   (239.08,113.76) -- (225.79,41.07) ;
\draw [shift={(225.43,39.1)}, rotate = 79.64] [color={rgb, 255:red, 47; green, 82; blue, 1 }  ,draw opacity=1 ][line width=0.75]    (10.93,-3.29) .. controls (6.95,-1.4) and (3.31,-0.3) .. (0,0) .. controls (3.31,0.3) and (6.95,1.4) .. (10.93,3.29)   ;
\draw [color={rgb, 255:red, 255; green, 0; blue, 0 }  ,draw opacity=1 ] [dash pattern={on 3.75pt off 7.5pt on 11.25pt off 7.5pt}]  (358.47,63.33) -- (158.35,150.56) ;
\draw    (296.34,77.74) -- (288.47,99.33) ;
\draw    (300.47,76.33) -- (292.59,97.92) ;

\draw (218.67,32.08) node [anchor=south east] [inner sep=0.75pt]  [color={rgb, 255:red, 47; green, 82; blue, 1 }  ,opacity=1 ,rotate=-358.27] [align=left] {$\displaystyle z^{\mathrm{v}}$};
\draw (302.53,83.13) node [anchor=south west] [inner sep=0.75pt]  [color={rgb, 255:red, 47; green, 82; blue, 1 }  ,opacity=1 ] [align=left] {$\displaystyle x^{\mathrm{v}}$};
\draw (176.2,102.28) node [anchor=south] [inner sep=0.75pt]  [color={rgb, 255:red, 47; green, 82; blue, 1 }  ,opacity=1 ] [align=left] {$\displaystyle y\mathrm{^{v}}$};
\draw (187.32,206.72) node [anchor=north] [inner sep=0.75pt]  [color={rgb, 255:red, 64; green, 15; blue, 255 }  ,opacity=1 ,rotate=-331.31] [align=left] {$\displaystyle y\mathrm{^{b}}$};
\draw (135.22,173.55) node [anchor=south] [inner sep=0.75pt]  [color={rgb, 255:red, 64; green, 15; blue, 255 }  ,opacity=1 ,rotate=-329.29] [align=left] {$\displaystyle x^{\mathrm{b}}$};
\draw (183.48,165.53) node [anchor=north west][inner sep=0.75pt]  [color={rgb, 255:red, 64; green, 15; blue, 255 }  ,opacity=1 ,rotate=-329.29] [align=left] {$\displaystyle z^{\mathrm{b}}$};
\draw (391.2,61.98) node  [color={rgb, 255:red, 47; green, 82; blue, 1 }  ,opacity=1 ] [align=left] {tangent};
\draw (331.7,66.41) node [anchor=south west] [inner sep=0.75pt]  [color={rgb, 255:red, 47; green, 82; blue, 1 }  ,opacity=1 ] [align=left] {$\displaystyle t^{\mathcal{O}}$};
\draw (445.43,146.97) node [anchor=south east] [inner sep=0.75pt]  [color={rgb, 255:red, 47; green, 82; blue, 1 }  ,opacity=1 ] [align=left] {$\displaystyle \mathcal{O} \ \text{orbital trajectory}$};

\end{tikzpicture}

%% file: Chapters/4_GnssrSimArch.tex
\begin{figure}[htb]
    \centering
    \includegraphics[width=\linewidth]{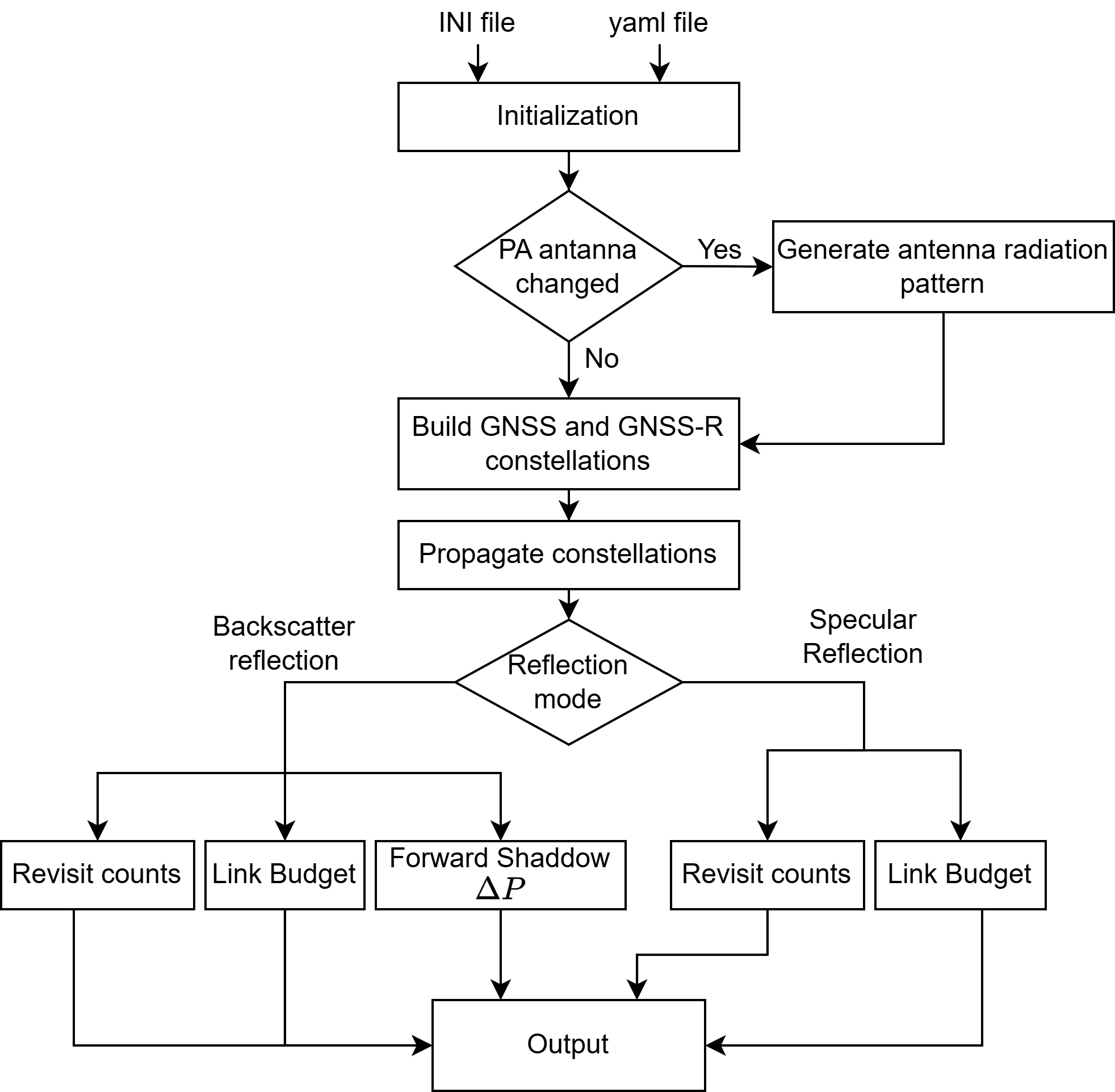}
    \caption{Flow diagram of the simulator processing chain.}
    \label{fig:flowDiagram}
\end{figure}

\label{sec:simArch}
The simulator is structured as a configurable processing chain, as shown in \cref{fig:flowDiagram}. User inputs define the simulation time span $T$, \ac{GNSS-R} satellite orbits, the selected \ac{GNSS} constellations and signals, \ac{GNSS-R} antenna parameters, reflection constraints, and the desired analysis mode. These inputs are used to initialize the \ac{GNSS-R} receiver constellation, load the transmitting \ac{GNSS} satellites from \ac{TLE} data, and generate or load the receiver antenna pattern (see~\cref{tab:userInputs}).

After orbit propagation, the simulator evaluates the bistatic observation geometry between each transmitter--receiver pair. Depending on the selected mode, the resulting reflection points are either accumulated over a gridded \ac{ROI} for coverage analysis, or compared with a prescribed moving maritime target trajectory. In the moving maritime target case, the reflection geometry is further combined with the antenna footprint, ocean model, ship model, and link-budget calculation to produce preliminary detection metrics.

The purpose of this modular structure is to separate the main physical and numerical components of the simulator: orbit propagation, antenna modeling, reflection geometry, target modeling, link-budget evaluation, and output generation. This allows individual model components to be refined without changing the overall simulation workflow.

In \crefrange{sec:astrodynamics}{sec:ship} the most important components of the simulator are elaborated on. Further information can be found in the online documentation \cite{simDoc} of the simulator framework.

%% file: Chapters/5_Astrodynamics.tex
\label{sec:astrodynamics}

The simulator framework loads \ac{GNSS} constellations from \acf{TLE} files. Each satellite in the \ac{TLE} file results in a \ac{GNSS} satellite with the true orbit and, depending on the band selection, a corresponding \ac{GNSS} transmitter (\cref{tab:GNSSTransmitters}).

\ac{GNSS-R} satellites are either initialized with a \ac{TLE} or directly through osculating orbit elements $\bm{x}_\mathrm{o} = \left( a_\mathrm{o}, e_\mathrm{o}, i_\mathrm{o}, \Omega_\mathrm{o}, \omega_\mathrm{o}, f_\mathrm{o} \right)$ (see~\cref{tab:orb_elem}).

\input{Tables/keplerOrbitElements}

If osculating orbit elements are chosen, these orbit elements are used to generate a virtual \ac{TLE} string (see~\cref{lst:TLE}), which results in an orbit equivalent to the orbit the osculating elements (\cref{tab:orb_elem}) describe. This \ac{TLE} is then used to initialize a \ac{GNSS-R} satellite orbit. The conversion from osculating orbit elements to \ac{TLE} is described in more detail in \cref{subsec:oscOEToTle}.

The propagation of the \ac{GNSS} and \ac{GNSS-R} constellations is handled by the Python library \texttt{skyfield} \cite{rhodes2019skyfield}, which relies on the \ac{SGP4}. The propagation for all satellites happens on a shared simulation timescale.

The \ac{GNSS-R} satellite is nadir-pointing: its body axis $z^\mathrm{b}$ is aligned with $-z^\mathrm{v}$, toward the Earth (\cref{fig:coord_vnc_body}).

%% file: Tables/keplerOrbitElements.tex
\begin{table}[htbp]
    \centering
    \caption{Osculating orbital elements}
    \label{tab:orb_elem}
    \begin{tabular}{lll}
        \textbf{Description} & \textbf{Parameter} & \textbf{Unit} \\ \hline
        \begin{tabular}[c]{@{}l@{}}Semi-major axis\end{tabular}
            & $a_\mathrm{o}$
            & $\left[ \si{\meter} \right]$ \\
        
        \begin{tabular}[c]{@{}l@{}}Orbit eccentricity\end{tabular}
            & $e_\mathrm{o}$
            & $\left[ - \right]$ \\

        \begin{tabular}[c]{@{}l@{}}Orbit plane inclination\end{tabular}
            & $i_\mathrm{o}$
            & $\left[ \si{\degree} \right]$ \\

        \begin{tabular}[c]{@{}l@{}}Right ascension of the ascending node\end{tabular}
            & $\Omega_\mathrm{o}$
            & $\left[ \si{\degree} \right]$ \\

        \begin{tabular}[c]{@{}l@{}}Argument of periapsis\end{tabular}
            & $\omega_\mathrm{o}$
            & $\left[ \si{\degree} \right]$ \\

        \begin{tabular}[c]{@{}l@{}}True anomaly\end{tabular}
            & $f_\mathrm{o}$
            & $\left[ \si{\degree} \right]$ \\

        \begin{tabular}[c]{@{}l@{}}Epoch time\end{tabular}
            & $t_{\mathrm{epoch}}$
            & $\left[ - \right]$ \\

        \bottomrule
    \end{tabular}
\end{table}

%% file: Chapters/6_Antenna.tex
\label{sec:AntennaModel} 
    The \ac{GNSS-R} antenna model consists of two parts: the generation of the radiation pattern, and its use by the antenna mounted on the spacecraft. The following subsections elaborate on both.

\subsection{\acl{PA} Antenna Radiation Pattern} \label{subsec:AntRadModGen}
\begin{figure*}[tb]
        \centering
        \resizebox{1.7\columnwidth}{!}{
            \input{Figures/Tikz/scanAngles}
        }
        \caption{Principal-plane scan angles $\alpha_\mathrm{x}$ and $\alpha_\mathrm{y}$ in the antenna coordinate frame.}\label{fig:elevAzimuth}
    \end{figure*}
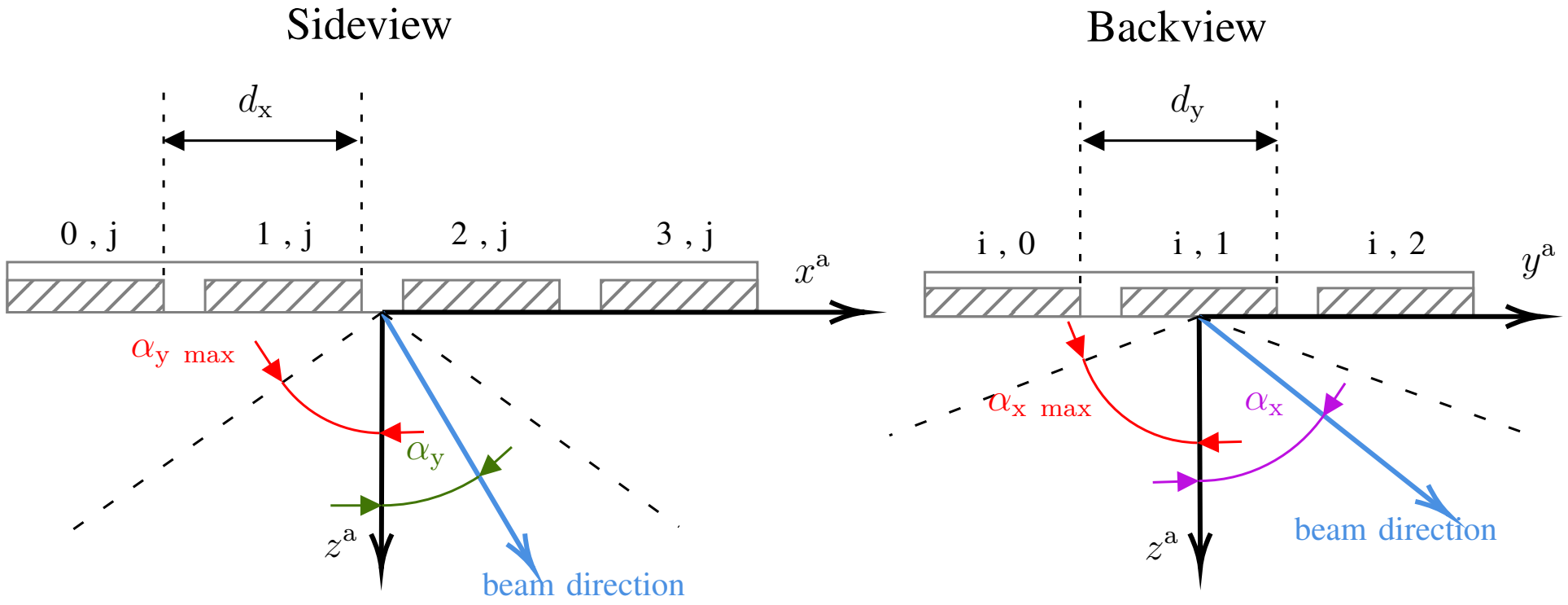

    For the generation of the \ac{PA} radiation pattern, a user specifies the number of antenna elements $n_\mathrm{x}$ and $n_\mathrm{y}$, the element spacings $d_\mathrm{x}$ and $d_\mathrm{y}$, and the maximum scan angles $\alpha_\mathrm{x\,max}$ and $\alpha_\mathrm{y\,max}$ (see~\cref{fig:elevAzimuth} and \cref{tab:userInputs}). The angular resolutions in the scan angles $(\Delta\alpha_\mathrm{x}, \Delta\alpha_\mathrm{y})$ and in the observation direction $(\Delta\theta_\mathrm{A}, \Delta\phi_\mathrm{A})$ are specified in \texttt{simulator_settings.yaml} (see~\cref{tab:yamlSettings}).

\begin{figure}[htb]
        \centering
        \resizebox{1.0\columnwidth}{!}{
            \input{Figures/Tikz/parsAntenna}
        }
        \caption{Schematic illustration of the phased-array antenna geometry with the observation angles $\theta_\mathrm{A}$ and $\phi_\mathrm{A}$.} \label{fig:parsShema}
    \end{figure}
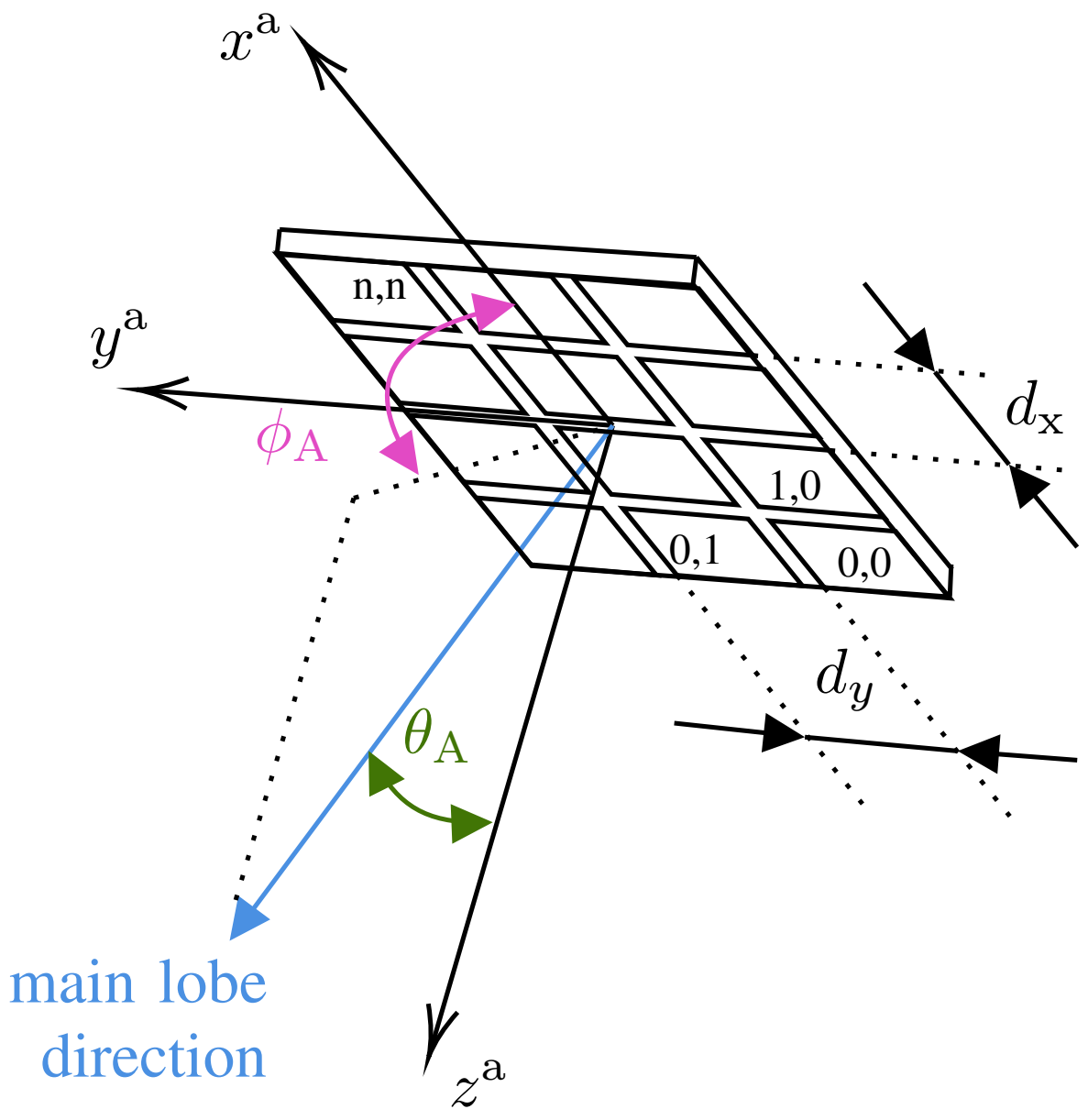

    The \ac{GNSS-R} antenna is modeled as a planar phased array antenna where the antenna elements are spaced $d_\mathrm{x}$ and $d_\mathrm{y}$ apart in the $x^\mathrm{a}$ and $y^\mathrm{a}$ direction respectively. This is schematically shown in \cref{fig:parsShema}. The indices $m \in \{0, \ldots, n_\mathrm{x}-1\}$ and $n \in \{ 0, \ldots, n_\mathrm{y}-1\}$ are used for the antenna elements along the $x^\mathrm{a}$ and $y^\mathrm{a}$ directions, respectively.

    The observation direction in the antenna frame is denoted by $(\theta_\mathrm{A}, \phi_\mathrm{A})$: $\theta_\mathrm{A}$ is the polar angle measured from the boresight $z^\mathrm{a}$, and $\phi_\mathrm{A}$ is the azimuth angle in the $x^\mathrm{a}y^\mathrm{a}$-plane, measured from $x^\mathrm{a}$ toward $y^\mathrm{a}$ (\cref{fig:parsShema}). The radiation pattern is evaluated over these angles, on a grid of commanded beams spanning $|\alpha_\mathrm{x}| \le \alpha_\mathrm{x\,max}$ and $|\alpha_\mathrm{y}| \le \alpha_\mathrm{y\,max}$.

    The individual antenna elements are idealized as isotropic radiators with uniform excitation (equal amplitude on all elements), so the forward radiation pattern is represented by the \ac{AF}. The array is assumed to be mounted over an ideal shielding ground plane on the Earth-facing spacecraft panel, with no radiation into the rear hemisphere, although the isotropic-element array factor is symmetric about the array plane. Its mirror back lobe is therefore excluded from the radiated-power integral. Directivity is evaluated over the forward hemisphere ($\theta_\mathrm{A} \in [0,\pi/2]$, $\phi_\mathrm{A} \in [0,2\pi)$). This idealization does not model finite-ground-plane effects, element-pattern variation, mutual coupling, or radiation efficiency. For a uniformly excited array, the first-order \ac{SLL} approaches $\mathrm{\acs{SLL}}_1 = \SI{-13.26}{\decibel}$ asymptotically as the array size grows; for any finite array the sidelobes are less suppressed and thus higher \cite[Ch.~6.3]{balanis2016antenna}.
    The phase shift per antenna element for a given beam direction is calculated as follows \cite{balanis2016antenna}:
    \begin{align}
        \psi_\mathrm{x} &= k\left(\lambda\right) \cdot d_\mathrm{x} \cdot \sin{(\theta_\mathrm{A})} \cos{(\phi_\mathrm{A})} + \beta_\mathrm{x} \\
        \psi_\mathrm{y} &= k\left(\lambda\right) \cdot d_\mathrm{y} \cdot \sin{(\theta_\mathrm{A})} \sin{(\phi_\mathrm{A})} + \beta_\mathrm{y}
    \end{align}
    Here $\beta_\mathrm{x}$ and $\beta_\mathrm{y}$ are the progressive phase shifts between adjacent antenna elements due to beam steering, defined in \cref{eq:beta} below. The wavenumber $k\left(\lambda\right)$ is calculated from the wavelength $\lambda$ as: 
    \begin{equation}
        k\left(\lambda\right) = \frac{2\pi}{\lambda}
    \end{equation}
    The \ac{AF} is the product of the two per-axis sums over the $n_\mathrm{x}$ and $n_\mathrm{y}$ array elements, as shown in \cref{eq:af} \cite[Ch.~6.10]{balanis2016antenna}:
    \begin{equation}
        \mathrm{AF}\left(\theta_\mathrm{A}, \phi_\mathrm{A}\right) = \left( \sum_{m=0}^{n_\mathrm{x} - 1} e^{im\psi_\mathrm{x}}\right)\left( \sum_{n=0}^{n_\mathrm{y} - 1} e^{in\psi_\mathrm{y}}\right)\label{eq:af}
    \end{equation}
    The \ac{AF} peaks at $n_\mathrm{x} \cdot n_\mathrm{y}$ when every element adds in phase. The steering angles $\alpha_\mathrm{x}, \alpha_\mathrm{y}$ fix the commanded beam direction and are held constant for a given beam. The \ac{AF} is thus a function of the observation direction $(\theta_\mathrm{A},\phi_\mathrm{A})$, parameterized by the commanded beam $(\alpha_\mathrm{x}, \alpha_\mathrm{y})$. The progressive phase shifts for commanded principal-plane scan angles $\alpha_\mathrm{x}$ and $\alpha_\mathrm{y}$ (\cref{fig:elevAzimuth}) are:
    \begin{align}
        \begin{split}
            \beta_\mathrm{x} &= - k\left(\lambda\right) \cdot d_\mathrm{x} \cdot \sin{(\alpha_\mathrm{x})} \\
            \beta_\mathrm{y} &= - k\left(\lambda\right) \cdot d_\mathrm{y} \cdot \sin{(\alpha_\mathrm{y})} \label{eq:beta}
        \end{split}
    \end{align}
    With the geometric constraint: $\sin^2{(\alpha_\mathrm{x})} + \sin^2{(\alpha_\mathrm{y})} \le 1$, the antenna beam direction $\bm{\hat{n}}_\mathrm{b}^\mathrm{a}$ can be calculated as 
    \begin{equation}
        \bm{\hat{n}}_\mathrm{b}^\mathrm{a} = \begin{pmatrix}
        \sin{(\alpha_\mathrm{x})} \\
        \sin{(\alpha_\mathrm{y})} \\
        \sqrt{1-\sin^2{(\alpha_\mathrm{x})} - \sin^2{(\alpha_\mathrm{y})}}\end{pmatrix}\label{eq:antennaBeam}
    \end{equation}
    The normalized \ac{AF}, $\mathrm{AF}_\mathrm{n}\left(\theta_\mathrm{A}, \phi_\mathrm{A}\right)$ is calculated as follows:
    \begin{equation}
        \mathrm{AF}_\mathrm{n}\left(\theta_\mathrm{A}, \phi_\mathrm{A}\right) = \frac{\mathrm{AF}\left(\theta_\mathrm{A}, \phi_\mathrm{A}\right)}{n_\mathrm{x} n_\mathrm{y}}
    \end{equation}
    Directivity is calculated as follows:
    \begin{equation}
        D\left(\alpha_\mathrm{x}, \alpha_\mathrm{y}\right) = \frac{4\pi}{
            \displaystyle \int_{0}^{2\pi}\!\int_{0}^{\pi/2} \left|\mathrm{AF}_\mathrm{n} (\theta_\mathrm{A}, \phi_\mathrm{A})\right|^2 \sin\theta_\mathrm{A}\, d\theta_\mathrm{A}\,d\phi_\mathrm{A}
        }
    \end{equation}
    The numerator remains $4\pi$ because directivity is referenced to an isotropic radiator, while the denominator integrates the power radiated into the forward hemisphere under the shielding assumption.
    The gain $G$ in [\si{\decibel i}] along the observation direction $(\theta_\mathrm{A}, \phi_\mathrm{A})$ is the directivity of the commanded beam plus the relative pattern level in that direction:
    \begin{equation*}
        \begin{split}
            G\left(\theta_\mathrm{A}, \phi_\mathrm{A}\right) \left[\si{\decibel i}\right] &= D\left( \alpha_\mathrm{x}, \alpha_\mathrm{y} \right) \left[\si{\decibel i}\right] \\
            &\quad + 20\,\log_{10}\left|\mathrm{AF}_\mathrm{n}\left(\theta_\mathrm{A}, \phi_\mathrm{A}\right)\right|
        \end{split}
    \end{equation*}
    The derived antenna radiation patterns are cached in \texttt{JSON} files with predefined resolution in $\alpha_\mathrm{x}$ and $\alpha_\mathrm{y}$, so that an unchanged antenna configuration does not have to be re-calculated for a new simulation.

\subsection{\acs{GNSS-R} Antenna}\label{subsec:AntUsage}
    \begin{figure}[htb]
        \centering
        \resizebox{1.0\columnwidth}{!}{
            \input{Figures/Tikz/CoordinateSystemAntenna}
        }
        \caption{Spacecraft body and antenna coordinate system}\label{fig:coordAntenna}
    \end{figure}
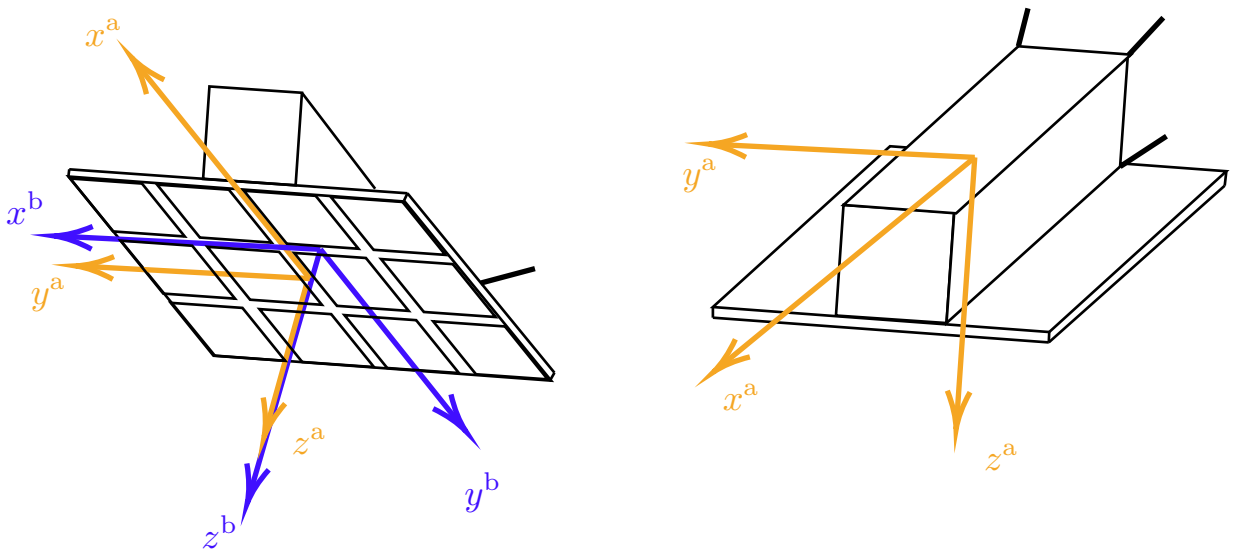
    The phased array described in \cref{subsec:AntRadModGen} is mounted on the spacecraft body. \Cref{fig:coordAntenna} shows the antenna-fixed coordinate frame $\left(x^\mathrm{a}, y^\mathrm{a}, z^\mathrm{a}\right)$ and its orientation relative to the spacecraft body frame $\left(x^\mathrm{b}, y^\mathrm{b}, z^\mathrm{b}\right)$. The array elements lie in the $x^\mathrm{a} y^\mathrm{a}$-plane, and the boresight direction coincides with the $z^\mathrm{a}$-axis. All scan angles and direction cosines in this section are expressed in the antenna frame.

    At start-up, the \ac{GNSS-R} simulator loads the \texttt{JSON} pattern files described in \cref{subsec:AntRadModGen}. Each file stores the normalized radiation pattern in [\si{\decibel}] for one steering angle pair $(\alpha_\mathrm{x}, \alpha_\mathrm{y})$ at one carrier frequency. Together, the files form a lookup table that the simulator searches by steering angle and carrier frequency. The maximum scan angles $\alpha_\mathrm{x\,max}$ and $\alpha_\mathrm{y\,max}$ are not configured separately. They are set to the largest steering angles in this table, so the simulator never steers the antenna to an angle that has no pattern.

    Based on which frequency bands are chosen (\cref{tab:userInputs}), the pattern generated at the carrier of each selected band is used, such that every simulated signal is received with a pattern matching its wavelength.

    During the simulation the antenna is interrogated with a look direction $\bm{\hat{n}}_\mathrm{RxS}^\mathrm{a}$, expressed in the antenna frame, from the receiver toward the reflection point $\bm{r}_\mathrm{S}$; its polar and azimuth angles are the observation direction $(\theta_\mathrm{A}, \phi_\mathrm{A})$ at which $G$ is evaluated.  The beam is steered toward this look direction if the required steering angles lie within both per-axis limits. Look directions requiring steering beyond either limit are rejected, and the corresponding reflection sample is excluded from the analysis. Since the look direction generally falls between the discrete beams of the steering grid, the gain is obtained by bilinear interpolation between the four stored beams bracketing the commanded steering angles. The interpolation is performed in linear power rather than in [\si{\decibel}], and each of the four beams contributes with its own directivity, such that the scan loss of the steered array is inherently contained in the lookup. Look directions behind the aperture plane return no gain, and the reflection sample is discarded.

    Each reflection is received with its own steered beam. The number of simultaneous beams and receiver channels is not limited, so all reflections within the steering limits are tracked at the same time. The coverage and the number of detection opportunities are therefore upper bounds.

    The receiver is an ideal \ac{LHCP} antenna: The \ac{GNSS} signal is transmitted \ac{RHCP} and arrives predominantly \ac{LHCP} after the ocean reflection. The radiation pattern itself is polarization-independent, as a consequence of the isotropic-element idealization of \cref{subsec:AntRadModGen}: the change of the circular sense is contained in the scattering models of \cref{sec:OceanModel,sec:ship}, and the residual polarization mismatch is one constant loss $L_\mathrm{pol}$ (\cref{sec:LinkBudget}) for all look and steering directions. A nadir-pointing array needs large steering angles in backscatter mode, where real elements lose gain and polarization purity. A polarimetric element pattern is left to future work (\cref{sec:future}).

%% file: Figures/Tikz/parsAntenna.tex
\tikzset{every picture/.style={line width=0.75pt}} %

\begin{tikzpicture}[x=0.75pt,y=0.75pt,yscale=-1,xscale=1]

\draw   (279.42,57.37) -- (369.43,64.06) -- (424.42,131.31) -- (334.4,124.62) -- cycle ;
\draw    (425,124.33) -- (424.7,131.24) ;
\draw    (280,52) -- (279.42,57.37) ;
\draw    (280,52) -- (370,58) ;
\draw    (370,58) -- (369.23,63.93) ;
\draw    (370,58) -- (425.19,125.38) ;
\draw    (351.92,94.34) -- (312.76,228.68) ;
\draw [shift={(312.2,230.6)}, rotate = 286.25] [color={rgb, 255:red, 0; green, 0; blue, 0 }  ][line width=0.75]    (10.93,-3.29) .. controls (6.95,-1.4) and (3.31,-0.3) .. (0,0) .. controls (3.31,0.3) and (6.95,1.4) .. (10.93,3.29)   ;
\draw    (351.92,94.34) -- (286.26,12.89) ;
\draw [shift={(285,11.33)}, rotate = 51.13] [color={rgb, 255:red, 0; green, 0; blue, 0 }  ][line width=0.75]    (10.93,-3.29) .. controls (6.95,-1.4) and (3.31,-0.3) .. (0,0) .. controls (3.31,0.3) and (6.95,1.4) .. (10.93,3.29)   ;
\draw    (351.92,94.34) -- (251.19,86.75) ;
\draw [shift={(249.2,86.6)}, rotate = 4.31] [color={rgb, 255:red, 0; green, 0; blue, 0 }  ][line width=0.75]    (10.93,-3.29) .. controls (6.95,-1.4) and (3.31,-0.3) .. (0,0) .. controls (3.31,0.3) and (6.95,1.4) .. (10.93,3.29)   ;
\draw [color={rgb, 255:red, 74; green, 144; blue, 226 }  ,draw opacity=1 ]   (351.92,94.34) -- (270.99,203.19) ;
\draw [shift={(269.2,205.6)}, rotate = 306.63] [fill={rgb, 255:red, 74; green, 144; blue, 226 }  ,fill opacity=1 ][line width=0.08]  [draw opacity=0] (8.93,-4.29) -- (0,0) -- (8.93,4.29) -- cycle    ;
\draw   (291.44,71.58) -- (279.73,57.16) -- (306.82,59.43) -- (318.52,73.85) -- cycle ;
\draw   (305.92,89.43) -- (294.21,75.01) -- (321.3,77.28) -- (333,91.7) -- cycle ;
\draw   (323.27,74.26) -- (311.56,59.83) -- (338.65,62.1) -- (350.35,76.53) -- cycle ;
\draw   (337.44,91.73) -- (325.74,77.3) -- (352.82,79.57) -- (364.52,94) -- cycle ;
\draw   (319.78,106.52) -- (308.08,92.1) -- (335.16,94.37) -- (346.87,108.79) -- cycle ;
\draw   (334.26,124.38) -- (322.56,109.95) -- (349.64,112.22) -- (361.35,126.65) -- cycle ;
\draw   (351.61,109.2) -- (339.91,94.77) -- (366.99,97.04) -- (378.7,111.47) -- cycle ;
\draw   (365.79,126.67) -- (354.08,112.24) -- (381.17,114.51) -- (392.87,128.94) -- cycle ;
\draw   (355.1,76.93) -- (343.39,62.5) -- (370.48,64.77) -- (382.18,79.2) -- cycle ;
\draw   (369.27,94.4) -- (357.57,79.97) -- (384.65,82.24) -- (396.35,96.67) -- cycle ;
\draw   (383.44,111.87) -- (371.74,97.44) -- (398.82,99.71) -- (410.53,114.14) -- cycle ;
\draw   (397.62,129.34) -- (385.91,114.91) -- (413,117.18) -- (424.7,131.61) -- cycle ;

\draw  [dash pattern={on 0.84pt off 2.51pt}]  (382.18,79.2) -- (434.2,83.6) ;
\draw  [dash pattern={on 0.84pt off 2.51pt}]  (398.82,99.71) -- (450.84,104.11) ;
\draw    (452.2,120.6) -- (439.39,105.08) ;
\draw [shift={(437.48,102.77)}, rotate = 50.45] [fill={rgb, 255:red, 0; green, 0; blue, 0 }  ][line width=0.08]  [draw opacity=0] (8.93,-4.29) -- (0,0) -- (8.93,4.29) -- cycle    ;
\draw    (437.48,102.77) -- (421.48,82.77) ;
\draw    (419.61,80.42) -- (406.2,63.6) ;
\draw [shift={(421.48,82.77)}, rotate = 231.45] [fill={rgb, 255:red, 0; green, 0; blue, 0 }  ][line width=0.08]  [draw opacity=0] (8.93,-4.29) -- (0,0) -- (8.93,4.29) -- cycle    ;
\draw  [dash pattern={on 0.84pt off 2.51pt}]  (365.79,126.67) -- (405.84,176.04) ;
\draw    (426.4,164.62) -- (393.4,161.62) ;
\draw    (390.42,161.3) -- (365.2,158.6) ;
\draw [shift={(393.4,161.62)}, rotate = 186.12] [fill={rgb, 255:red, 0; green, 0; blue, 0 }  ][line width=0.08]  [draw opacity=0] (8.93,-4.29) -- (0,0) -- (8.93,4.29) -- cycle    ;
\draw    (452.2,166.6) -- (429.39,164.85) ;
\draw [shift={(426.4,164.62)}, rotate = 4.38] [fill={rgb, 255:red, 0; green, 0; blue, 0 }  ][line width=0.08]  [draw opacity=0] (8.93,-4.29) -- (0,0) -- (8.93,4.29) -- cycle    ;
\draw  [dash pattern={on 0.84pt off 2.51pt}]  (397.62,129.34) -- (437.66,178.71) ;
\draw [color={rgb, 255:red, 65; green, 117; blue, 5 }  ,draw opacity=1 ]   (300.64,167.33) .. controls (305.8,176.47) and (311.46,180.01) .. (323.08,180.06) ;
\draw [shift={(326.02,180.01)}, rotate = 177.72] [fill={rgb, 255:red, 65; green, 117; blue, 5 }  ,fill opacity=1 ][line width=0.08]  [draw opacity=0] (8.93,-4.29) -- (0,0) -- (8.93,4.29) -- cycle    ;
\draw [shift={(299.2,164.6)}, rotate = 63.43] [fill={rgb, 255:red, 65; green, 117; blue, 5 }  ,fill opacity=1 ][line width=0.08]  [draw opacity=0] (8.93,-4.29) -- (0,0) -- (8.93,4.29) -- cycle    ;
\draw  [dash pattern={on 0.84pt off 2.51pt}]  (296,110) -- (269.62,199.81) ;
\draw  [dash pattern={on 0.84pt off 2.51pt}]  (296,110) -- (351.92,94.34) ;
\draw [color={rgb, 255:red, 226; green, 74; blue, 196 }  ,draw opacity=1 ]   (328,68.81) .. controls (302.86,74.58) and (297.88,85.61) .. (308.43,102.57) ;
\draw [shift={(310.02,105.01)}, rotate = 235.59] [fill={rgb, 255:red, 226; green, 74; blue, 196 }  ,fill opacity=1 ][line width=0.08]  [draw opacity=0] (8.93,-4.29) -- (0,0) -- (8.93,4.29) -- cycle    ;
\draw [shift={(330.96,68.18)}, rotate = 168.63] [fill={rgb, 255:red, 226; green, 74; blue, 196 }  ,fill opacity=1 ][line width=0.08]  [draw opacity=0] (8.93,-4.29) -- (0,0) -- (8.93,4.29) -- cycle    ;

\draw (265.39,3.95) node [anchor=north west][inner sep=0.75pt]   [align=left] {$\displaystyle x^{\mathrm{a}}$};
\draw (237.39,67.95) node [anchor=north west][inner sep=0.75pt]   [align=left] {$\displaystyle y^{\mathrm{a}}$};
\draw (315.02,230.01) node [anchor=north west][inner sep=0.75pt]   [align=left] {$\displaystyle z^{\mathrm{a}}$};
\draw (435,83) node [anchor=north west][inner sep=0.75pt]   [align=left] {$\displaystyle d_{\mathrm{x}}$};
\draw (394,141) node [anchor=north west][inner sep=0.75pt]   [align=left] {$\displaystyle d_{y}$};
\draw (305.02,154.01) node [anchor=north west][inner sep=0.75pt]  [color={rgb, 255:red, 65; green, 117; blue, 5 }  ,opacity=1 ] [align=left] {$\displaystyle \theta _{\mathrm{A}}$};
\draw (220.02,208.01) node [anchor=north west][inner sep=0.75pt]  [color={rgb, 255:red, 74; green, 144; blue, 226 }  ,opacity=1 ] [align=left] {\begin{minipage}[lt]{46.94pt}\setlength\topsep{0pt}
main lobe
\begin{center}
direction
\end{center}

\end{minipage}};
\draw (273.02,89.01) node [anchor=north west][inner sep=0.75pt]  [color={rgb, 255:red, 226; green, 74; blue, 196 }  ,opacity=1 ] [align=left] {$\displaystyle \phi \mathrm{_{A}}$};
\draw (398.98,119.01) node [anchor=north west][inner sep=0.75pt]  [font=\footnotesize,color={rgb, 255:red, 0; green, 0; blue, 0 }  ,opacity=1 ] [align=left] {{\scriptsize 0,0}};
\draw (362.62,116.38) node [anchor=north west][inner sep=0.75pt]  [font=\footnotesize,color={rgb, 255:red, 0; green, 0; blue, 0 }  ,opacity=1 ] [align=left] {{\scriptsize 0,1}};
\draw (383.81,102.53) node [anchor=north west][inner sep=0.75pt]  [font=\footnotesize,color={rgb, 255:red, 0; green, 0; blue, 0 }  ,opacity=1 ] [align=left] {{\scriptsize 1,0}};
\draw (294.28,61.29) node [anchor=north west][inner sep=0.75pt]  [font=\footnotesize,color={rgb, 255:red, 0; green, 0; blue, 0 }  ,opacity=1 ] [align=left] {{\scriptsize n,n}};

\end{tikzpicture}

%% file: Figures/Tikz/scanAngles.tex
\tikzset{
pattern size/.store in=\mcSize, 
pattern size = 5pt,
pattern thickness/.store in=\mcThickness, 
pattern thickness = 0.3pt,
pattern radius/.store in=\mcRadius, 
pattern radius = 1pt}
\makeatletter
\pgfutil@ifundefined{pgf@pattern@name@_0n8sk45io}{
\pgfdeclarepatternformonly[\mcThickness,\mcSize]{_0n8sk45io}
{\pgfqpoint{0pt}{0pt}}
{\pgfpoint{\mcSize+\mcThickness}{\mcSize+\mcThickness}}
{\pgfpoint{\mcSize}{\mcSize}}
{
\pgfsetcolor{\tikz@pattern@color}
\pgfsetlinewidth{\mcThickness}
\pgfpathmoveto{\pgfqpoint{0pt}{0pt}}
\pgfpathlineto{\pgfpoint{\mcSize+\mcThickness}{\mcSize+\mcThickness}}
\pgfusepath{stroke}
}}
\makeatother

\tikzset{
pattern size/.store in=\mcSize, 
pattern size = 5pt,
pattern thickness/.store in=\mcThickness, 
pattern thickness = 0.3pt,
pattern radius/.store in=\mcRadius, 
pattern radius = 1pt}
\makeatletter
\pgfutil@ifundefined{pgf@pattern@name@_4rzmk95vf}{
\pgfdeclarepatternformonly[\mcThickness,\mcSize]{_4rzmk95vf}
{\pgfqpoint{0pt}{0pt}}
{\pgfpoint{\mcSize+\mcThickness}{\mcSize+\mcThickness}}
{\pgfpoint{\mcSize}{\mcSize}}
{
\pgfsetcolor{\tikz@pattern@color}
\pgfsetlinewidth{\mcThickness}
\pgfpathmoveto{\pgfqpoint{0pt}{0pt}}
\pgfpathlineto{\pgfpoint{\mcSize+\mcThickness}{\mcSize+\mcThickness}}
\pgfusepath{stroke}
}}
\makeatother

\tikzset{
pattern size/.store in=\mcSize, 
pattern size = 5pt,
pattern thickness/.store in=\mcThickness, 
pattern thickness = 0.3pt,
pattern radius/.store in=\mcRadius, 
pattern radius = 1pt}
\makeatletter
\pgfutil@ifundefined{pgf@pattern@name@_abkfcgmag}{
\pgfdeclarepatternformonly[\mcThickness,\mcSize]{_abkfcgmag}
{\pgfqpoint{0pt}{0pt}}
{\pgfpoint{\mcSize+\mcThickness}{\mcSize+\mcThickness}}
{\pgfpoint{\mcSize}{\mcSize}}
{
\pgfsetcolor{\tikz@pattern@color}
\pgfsetlinewidth{\mcThickness}
\pgfpathmoveto{\pgfqpoint{0pt}{0pt}}
\pgfpathlineto{\pgfpoint{\mcSize+\mcThickness}{\mcSize+\mcThickness}}
\pgfusepath{stroke}
}}
\makeatother

\tikzset{
pattern size/.store in=\mcSize, 
pattern size = 5pt,
pattern thickness/.store in=\mcThickness, 
pattern thickness = 0.3pt,
pattern radius/.store in=\mcRadius, 
pattern radius = 1pt}
\makeatletter
\pgfutil@ifundefined{pgf@pattern@name@_2uico324n}{
\pgfdeclarepatternformonly[\mcThickness,\mcSize]{_2uico324n}
{\pgfqpoint{0pt}{0pt}}
{\pgfpoint{\mcSize+\mcThickness}{\mcSize+\mcThickness}}
{\pgfpoint{\mcSize}{\mcSize}}
{
\pgfsetcolor{\tikz@pattern@color}
\pgfsetlinewidth{\mcThickness}
\pgfpathmoveto{\pgfqpoint{0pt}{0pt}}
\pgfpathlineto{\pgfpoint{\mcSize+\mcThickness}{\mcSize+\mcThickness}}
\pgfusepath{stroke}
}}
\makeatother

\tikzset{
pattern size/.store in=\mcSize, 
pattern size = 5pt,
pattern thickness/.store in=\mcThickness, 
pattern thickness = 0.3pt,
pattern radius/.store in=\mcRadius, 
pattern radius = 1pt}
\makeatletter
\pgfutil@ifundefined{pgf@pattern@name@_u01p56f1g}{
\pgfdeclarepatternformonly[\mcThickness,\mcSize]{_u01p56f1g}
{\pgfqpoint{0pt}{0pt}}
{\pgfpoint{\mcSize+\mcThickness}{\mcSize+\mcThickness}}
{\pgfpoint{\mcSize}{\mcSize}}
{
\pgfsetcolor{\tikz@pattern@color}
\pgfsetlinewidth{\mcThickness}
\pgfpathmoveto{\pgfqpoint{0pt}{0pt}}
\pgfpathlineto{\pgfpoint{\mcSize+\mcThickness}{\mcSize+\mcThickness}}
\pgfusepath{stroke}
}}
\makeatother

\tikzset{
pattern size/.store in=\mcSize, 
pattern size = 5pt,
pattern thickness/.store in=\mcThickness, 
pattern thickness = 0.3pt,
pattern radius/.store in=\mcRadius, 
pattern radius = 1pt}
\makeatletter
\pgfutil@ifundefined{pgf@pattern@name@_3xvlem8a4}{
\pgfdeclarepatternformonly[\mcThickness,\mcSize]{_3xvlem8a4}
{\pgfqpoint{0pt}{0pt}}
{\pgfpoint{\mcSize+\mcThickness}{\mcSize+\mcThickness}}
{\pgfpoint{\mcSize}{\mcSize}}
{
\pgfsetcolor{\tikz@pattern@color}
\pgfsetlinewidth{\mcThickness}
\pgfpathmoveto{\pgfqpoint{0pt}{0pt}}
\pgfpathlineto{\pgfpoint{\mcSize+\mcThickness}{\mcSize+\mcThickness}}
\pgfusepath{stroke}
}}
\makeatother

\tikzset{
pattern size/.store in=\mcSize, 
pattern size = 5pt,
pattern thickness/.store in=\mcThickness, 
pattern thickness = 0.3pt,
pattern radius/.store in=\mcRadius, 
pattern radius = 1pt}
\makeatletter
\pgfutil@ifundefined{pgf@pattern@name@_r4u3bv14g}{
\pgfdeclarepatternformonly[\mcThickness,\mcSize]{_r4u3bv14g}
{\pgfqpoint{0pt}{0pt}}
{\pgfpoint{\mcSize+\mcThickness}{\mcSize+\mcThickness}}
{\pgfpoint{\mcSize}{\mcSize}}
{
\pgfsetcolor{\tikz@pattern@color}
\pgfsetlinewidth{\mcThickness}
\pgfpathmoveto{\pgfqpoint{0pt}{0pt}}
\pgfpathlineto{\pgfpoint{\mcSize+\mcThickness}{\mcSize+\mcThickness}}
\pgfusepath{stroke}
}}
\makeatother
\tikzset{every picture/.style={line width=0.75pt}} %

\begin{tikzpicture}[x=0.75pt,y=0.75pt,yscale=-1,xscale=1]

\draw  [color={rgb, 255:red, 128; green, 128; blue, 128 }  ,draw opacity=1 ] (15,107.89) -- (323.21,107.89) -- (323.21,128.48) -- (15,128.48) -- cycle ;
\draw  [color={rgb, 255:red, 128; green, 128; blue, 128 }  ,draw opacity=1 ][pattern=_0n8sk45io,pattern size=6pt,pattern thickness=0.75pt,pattern radius=0pt, pattern color={rgb, 255:red, 128; green, 128; blue, 128}] (15,115.3) -- (79.27,115.3) -- (79.27,128.48) -- (15,128.48) -- cycle ;
\draw  [color={rgb, 255:red, 128; green, 128; blue, 128 }  ,draw opacity=1 ][pattern=_4rzmk95vf,pattern size=6pt,pattern thickness=0.75pt,pattern radius=0pt, pattern color={rgb, 255:red, 128; green, 128; blue, 128}] (96.31,115.3) -- (160.58,115.3) -- (160.58,128.48) -- (96.31,128.48) -- cycle ;
\draw  [color={rgb, 255:red, 128; green, 128; blue, 128 }  ,draw opacity=1 ][pattern=_abkfcgmag,pattern size=6pt,pattern thickness=0.75pt,pattern radius=0pt, pattern color={rgb, 255:red, 128; green, 128; blue, 128}] (177.63,115.3) -- (241.89,115.3) -- (241.89,128.48) -- (177.63,128.48) -- cycle ;
\draw  [color={rgb, 255:red, 128; green, 128; blue, 128 }  ,draw opacity=1 ][pattern=_2uico324n,pattern size=6pt,pattern thickness=0.75pt,pattern radius=0pt, pattern color={rgb, 255:red, 128; green, 128; blue, 128}] (258.94,115.3) -- (323.21,115.3) -- (323.21,128.48) -- (258.94,128.48) -- cycle ;
\draw [line width=1.5]    (169.1,128.48) -- (168.72,230.77) ;
\draw [shift={(168.71,233.77)}, rotate = 270.21] [color={rgb, 255:red, 0; green, 0; blue, 0 }  ][line width=1.5]    (14.21,-4.28) .. controls (9.04,-1.82) and (4.3,-0.39) .. (0,0) .. controls (4.3,0.39) and (9.04,1.82) .. (14.21,4.28)   ;
\draw [line width=1.5]    (169.1,128.48) -- (364.26,128.48) ;
\draw [shift={(367.26,128.48)}, rotate = 180] [color={rgb, 255:red, 0; green, 0; blue, 0 }  ][line width=1.5]    (14.21,-4.28) .. controls (9.04,-1.82) and (4.3,-0.39) .. (0,0) .. controls (4.3,0.39) and (9.04,1.82) .. (14.21,4.28)   ;
\draw [color={rgb, 255:red, 74; green, 144; blue, 226 }  ,draw opacity=1 ][line width=1.5]    (169.1,128.48) -- (229.68,231.18) ;
\draw [shift={(231.21,233.77)}, rotate = 239.47] [color={rgb, 255:red, 74; green, 144; blue, 226 }  ,draw opacity=1 ][line width=1.5]    (14.21,-4.28) .. controls (9.04,-1.82) and (4.3,-0.39) .. (0,0) .. controls (4.3,0.39) and (9.04,1.82) .. (14.21,4.28)   ;
\draw  [draw opacity=0] (208.76,195.92) .. controls (197.4,203.31) and (184.02,207.64) .. (169.68,207.78) .. controls (169.46,207.78) and (169.24,207.78) .. (169.02,207.78) -- (169.1,128.48) -- cycle ; \draw  [color={rgb, 255:red, 65; green, 117; blue, 5 }  ,draw opacity=1 ] (208.76,195.92) .. controls (197.4,203.31) and (184.02,207.64) .. (169.68,207.78) .. controls (169.46,207.78) and (169.24,207.78) .. (169.02,207.78) ;  
\draw [color={rgb, 255:red, 65; green, 117; blue, 5 }  ,draw opacity=1 ]   (222.28,183.8) -- (211,193.92) ;
\draw [shift={(208.76,195.92)}, rotate = 318.11] [fill={rgb, 255:red, 65; green, 117; blue, 5 }  ,fill opacity=1 ][line width=0.08]  [draw opacity=0] (8.93,-4.29) -- (0,0) -- (8.93,4.29) -- cycle    ;
\draw [color={rgb, 255:red, 65; green, 117; blue, 5 }  ,draw opacity=1 ]   (147.85,207.81) -- (166.02,207.79) ;
\draw [shift={(169.02,207.78)}, rotate = 179.93] [fill={rgb, 255:red, 65; green, 117; blue, 5 }  ,fill opacity=1 ][line width=0.08]  [draw opacity=0] (8.93,-4.29) -- (0,0) -- (8.93,4.29) -- cycle    ;
\draw  [color={rgb, 255:red, 128; green, 128; blue, 128 }  ,draw opacity=1 ] (392,112.01) -- (617.35,112.01) -- (617.35,130.24) -- (392,130.24) -- cycle ;
\draw  [color={rgb, 255:red, 128; green, 128; blue, 128 }  ,draw opacity=1 ][pattern=_u01p56f1g,pattern size=6pt,pattern thickness=0.75pt,pattern radius=0pt, pattern color={rgb, 255:red, 128; green, 128; blue, 128}] (392,118.57) -- (455.83,118.57) -- (455.83,130.24) -- (392,130.24) -- cycle ;
\draw  [color={rgb, 255:red, 128; green, 128; blue, 128 }  ,draw opacity=1 ][pattern=_3xvlem8a4,pattern size=6pt,pattern thickness=0.75pt,pattern radius=0pt, pattern color={rgb, 255:red, 128; green, 128; blue, 128}] (472.76,118.57) -- (536.59,118.57) -- (536.59,130.24) -- (472.76,130.24) -- cycle ;
\draw  [color={rgb, 255:red, 128; green, 128; blue, 128 }  ,draw opacity=1 ][pattern=_r4u3bv14g,pattern size=6pt,pattern thickness=0.75pt,pattern radius=0pt, pattern color={rgb, 255:red, 128; green, 128; blue, 128}] (553.52,118.57) -- (617.35,118.57) -- (617.35,130.24) -- (553.52,130.24) -- cycle ;
\draw [line width=1.5]    (504.68,130.24) -- (505.15,230.5) ;
\draw [shift={(505.16,233.5)}, rotate = 269.73] [color={rgb, 255:red, 0; green, 0; blue, 0 }  ][line width=1.5]    (14.21,-4.28) .. controls (9.04,-1.82) and (4.3,-0.39) .. (0,0) .. controls (4.3,0.39) and (9.04,1.82) .. (14.21,4.28)   ;
\draw [line width=1.5]    (504.68,130.24) -- (642,130.24) ;
\draw [shift={(645,130.24)}, rotate = 180] [color={rgb, 255:red, 0; green, 0; blue, 0 }  ][line width=1.5]    (14.21,-4.28) .. controls (9.04,-1.82) and (4.3,-0.39) .. (0,0) .. controls (4.3,0.39) and (9.04,1.82) .. (14.21,4.28)   ;
\draw [color={rgb, 255:red, 74; green, 144; blue, 226 }  ,draw opacity=1 ][line width=1.5]    (504.68,130.24) -- (604.92,209.75) ;
\draw [shift={(607.27,211.62)}, rotate = 218.42] [color={rgb, 255:red, 74; green, 144; blue, 226 }  ,draw opacity=1 ][line width=1.5]    (14.21,-4.28) .. controls (9.04,-1.82) and (4.3,-0.39) .. (0,0) .. controls (4.3,0.39) and (9.04,1.82) .. (14.21,4.28)   ;
\draw  [draw opacity=0] (556.08,170.49) .. controls (544.85,186.79) and (526.28,197.52) .. (505.19,197.7) .. controls (505.01,197.7) and (504.83,197.71) .. (504.66,197.71) -- (504.67,134.13) -- cycle ; \draw  [color={rgb, 255:red, 189; green, 16; blue, 224 }  ,draw opacity=1 ] (556.08,170.49) .. controls (544.85,186.79) and (526.28,197.52) .. (505.19,197.7) .. controls (505.01,197.7) and (504.83,197.71) .. (504.66,197.71) ;  
\draw [color={rgb, 255:red, 189; green, 16; blue, 224 }  ,draw opacity=1 ]   (564.65,157.61) -- (557.17,168.82) ;
\draw [shift={(555.5,171.31)}, rotate = 303.74] [fill={rgb, 255:red, 189; green, 16; blue, 224 }  ,fill opacity=1 ][line width=0.08]  [draw opacity=0] (8.93,-4.29) -- (0,0) -- (8.93,4.29) -- cycle    ;
\draw [color={rgb, 255:red, 189; green, 16; blue, 224 }  ,draw opacity=1 ]   (485.63,198.31) -- (501.68,197.8) ;
\draw [shift={(504.68,197.7)}, rotate = 178.18] [fill={rgb, 255:red, 189; green, 16; blue, 224 }  ,fill opacity=1 ][line width=0.08]  [draw opacity=0] (8.93,-4.29) -- (0,0) -- (8.93,4.29) -- cycle    ;
\draw [line width=0.75]  [dash pattern={on 3.75pt off 7.5pt}]  (169.1,128.48) -- (35,222.6) ;
\draw [line width=0.75]  [dash pattern={on 3.75pt off 7.5pt}]  (169.1,128.48) -- (291,216.6) ;
\draw  [draw opacity=0] (167.81,178.08) .. controls (151.37,177.72) and (136.87,169.57) .. (127.98,157.2) -- (169.1,128.48) -- cycle ; \draw  [color={rgb, 255:red, 255; green, 0; blue, 3 }  ,draw opacity=1 ] (167.81,178.08) .. controls (151.37,177.72) and (136.87,169.57) .. (127.98,157.2) ;  
\draw [color={rgb, 255:red, 255; green, 0; blue, 0 }  ,draw opacity=1 ]   (116.86,140.29) -- (126.33,154.69) ;
\draw [shift={(127.98,157.2)}, rotate = 236.67] [fill={rgb, 255:red, 255; green, 0; blue, 0 }  ,fill opacity=1 ][line width=0.08]  [draw opacity=0] (8.93,-4.29) -- (0,0) -- (8.93,4.29) -- cycle    ;
\draw [color={rgb, 255:red, 255; green, 0; blue, 0 }  ,draw opacity=1 ]   (186.2,177.6) -- (170.81,178) ;
\draw [shift={(167.81,178.08)}, rotate = 358.51] [fill={rgb, 255:red, 255; green, 0; blue, 0 }  ,fill opacity=1 ][line width=0.08]  [draw opacity=0] (8.93,-4.29) -- (0,0) -- (8.93,4.29) -- cycle    ;
\draw [line width=0.75]  [dash pattern={on 3.75pt off 7.5pt}]  (504.68,130.24) -- (377.43,179.05) ;
\draw  [draw opacity=0] (503.81,182.08) .. controls (481.9,181.6) and (463.43,167.28) .. (457.11,147.58) -- (505.1,132.48) -- cycle ; \draw  [color={rgb, 255:red, 255; green, 0; blue, 3 }  ,draw opacity=1 ] (503.81,182.08) .. controls (481.9,181.6) and (463.43,167.28) .. (457.11,147.58) ;  
\draw [color={rgb, 255:red, 255; green, 0; blue, 0 }  ,draw opacity=1 ]   (450.86,132.29) -- (455.98,144.8) ;
\draw [shift={(457.11,147.58)}, rotate = 247.76] [fill={rgb, 255:red, 255; green, 0; blue, 0 }  ,fill opacity=1 ][line width=0.08]  [draw opacity=0] (8.93,-4.29) -- (0,0) -- (8.93,4.29) -- cycle    ;
\draw [color={rgb, 255:red, 255; green, 0; blue, 0 }  ,draw opacity=1 ]   (522.2,181.6) -- (506.81,182) ;
\draw [shift={(503.81,182.08)}, rotate = 358.51] [fill={rgb, 255:red, 255; green, 0; blue, 0 }  ,fill opacity=1 ][line width=0.08]  [draw opacity=0] (8.93,-4.29) -- (0,0) -- (8.93,4.29) -- cycle    ;
\draw [line width=0.75]  [dash pattern={on 3.75pt off 7.5pt}]  (504.68,130.24) -- (641.86,179.29) ;
\draw [line width=0.75]  [dash pattern={on 2.25pt off 4.5pt}]  (79.27,38.29) -- (79.27,115.3) ;
\draw [line width=0.75]  [dash pattern={on 2.25pt off 4.5pt}]  (160.58,38.29) -- (160.58,115.3) ;
\draw [line width=0.75]  [dash pattern={on 2.25pt off 4.5pt}]  (455.83,41.55) -- (455.83,118.57) ;
\draw [line width=0.75]  [dash pattern={on 2.25pt off 4.5pt}]  (536.59,41.55) -- (536.59,118.57) ;
\draw    (81.86,58) -- (156,58) ;
\draw [shift={(159,58)}, rotate = 180] [fill={rgb, 255:red, 0; green, 0; blue, 0 }  ][line width=0.08]  [draw opacity=0] (8.93,-4.29) -- (0,0) -- (8.93,4.29) -- cycle    ;
\draw [shift={(78.86,58)}, rotate = 0] [fill={rgb, 255:red, 0; green, 0; blue, 0 }  ][line width=0.08]  [draw opacity=0] (8.93,-4.29) -- (0,0) -- (8.93,4.29) -- cycle    ;
\draw    (459.86,58) -- (534,58) ;
\draw [shift={(537,58)}, rotate = 180] [fill={rgb, 255:red, 0; green, 0; blue, 0 }  ][line width=0.08]  [draw opacity=0] (8.93,-4.29) -- (0,0) -- (8.93,4.29) -- cycle    ;
\draw [shift={(456.86,58)}, rotate = 0] [fill={rgb, 255:red, 0; green, 0; blue, 0 }  ][line width=0.08]  [draw opacity=0] (8.93,-4.29) -- (0,0) -- (8.93,4.29) -- cycle    ;

\draw (143.43,216.12) node [anchor=north west][inner sep=0.75pt]  [font=\large] [align=left] {$\displaystyle z^{\mathrm{a}}$};
\draw (336.9,103.42) node [anchor=north west][inner sep=0.75pt]  [font=\large] [align=left] {$\displaystyle x^{\mathrm{a}}$};
\draw (177.32,180.31) node [anchor=north west][inner sep=0.75pt]  [font=\large,color={rgb, 255:red, 65; green, 117; blue, 5 }  ,opacity=1 ] [align=left] {$\displaystyle \alpha _{\mathrm{y}}$};
\draw (35.43,89.61) node [anchor=north west][inner sep=0.75pt]  [font=\normalsize,color={rgb, 255:red, 0; green, 0; blue, 0 }  ,opacity=1 ] [align=left] {0 , j};
\draw (115.39,89.79) node [anchor=north west][inner sep=0.75pt]  [font=\normalsize,color={rgb, 255:red, 0; green, 0; blue, 0 }  ,opacity=1 ] [align=left] {1 , j};
\draw (195.93,89.79) node [anchor=north west][inner sep=0.75pt]  [font=\normalsize,color={rgb, 255:red, 0; green, 0; blue, 0 }  ,opacity=1 ] [align=left] {2 , j};
\draw (280.16,89.79) node [anchor=north west][inner sep=0.75pt]  [font=\normalsize,color={rgb, 255:red, 0; green, 0; blue, 0 }  ,opacity=1 ] [align=left] {3 , j};
\draw (208.69,233.92) node [anchor=north west][inner sep=0.75pt]  [color={rgb, 255:red, 74; green, 144; blue, 226 }  ,opacity=1 ] [align=left] {beam direction};
\draw (480.83,217.24) node [anchor=north west][inner sep=0.75pt]  [font=\large] [align=left] {$\displaystyle z^{\mathrm{a}}$};
\draw (635.64,99.03) node [anchor=north west][inner sep=0.75pt]  [font=\large] [align=left] {$\displaystyle y^{\mathrm{a}}$};
\draw (521.81,160.11) node [anchor=north west][inner sep=0.75pt]  [font=\large,color={rgb, 255:red, 189; green, 16; blue, 224 }  ,opacity=1 ] [align=left] {$\displaystyle \alpha _{\mathrm{x}}$};
\draw (412.21,93.61) node [anchor=north west][inner sep=0.75pt]  [font=\normalsize,color={rgb, 255:red, 0; green, 0; blue, 0 }  ,opacity=1 ] [align=left] {i , 0};
\draw (492.62,93.88) node [anchor=north west][inner sep=0.75pt]  [font=\normalsize,color={rgb, 255:red, 0; green, 0; blue, 0 }  ,opacity=1 ] [align=left] {i , 1};
\draw (572.63,93.88) node [anchor=north west][inner sep=0.75pt]  [font=\normalsize,color={rgb, 255:red, 0; green, 0; blue, 0 }  ,opacity=1 ] [align=left] {i , 2};
\draw (542.35,211.09) node [anchor=north west][inner sep=0.75pt]  [color={rgb, 255:red, 74; green, 144; blue, 226 }  ,opacity=1 ] [align=left] {beam direction};
\draw (128,2) node [anchor=north west][inner sep=0.75pt]   [align=left] {{\Large Sideview}};
\draw (457,3) node [anchor=north west][inner sep=0.75pt]   [align=left] {{\Large Backview}};
\draw (64.32,138.31) node [anchor=north west][inner sep=0.75pt]  [font=\large,color={rgb, 255:red, 255; green, 0; blue, 0 }  ,opacity=1 ] [align=left] {$\displaystyle \alpha _{\mathrm{y\ max}}$};
\draw (416.32,160.31) node [anchor=north west][inner sep=0.75pt]  [font=\large,color={rgb, 255:red, 255; green, 0; blue, 0 }  ,opacity=1 ] [align=left] {$\displaystyle \alpha _{\mathrm{x\ max}}$};
\draw (108.32,33.31) node [anchor=north west][inner sep=0.75pt]  [font=\large,color={rgb, 255:red, 0; green, 0; blue, 0 }  ,opacity=1 ] [align=left] {$\displaystyle d_{\mathrm{x}}$};
\draw (491.32,33.31) node [anchor=north west][inner sep=0.75pt]  [font=\large,color={rgb, 255:red, 0; green, 0; blue, 0 }  ,opacity=1 ] [align=left] {$\displaystyle d_{\mathrm{y}}$};

\end{tikzpicture}

%% file: Figures/Tikz/CoordinateSystemAntenna.tex
\tikzset{every picture/.style={line width=0.75pt}} %

\begin{tikzpicture}[x=0.75pt,y=0.75pt,yscale=-1,xscale=1]

\draw [line width=1.5]    (544.81,54.01) -- (531.47,68.36) ;
\draw   (133.68,113.66) -- (259.97,123.05) -- (314.95,190.3) -- (188.66,180.91) -- cycle ;
\draw   (186.64,79.84) -- (221.37,82.21) -- (219,116.95) -- (184.26,114.57) -- cycle ;
\draw    (221.37,82.21) -- (248.86,118.24) ;
\draw    (316.19,187.33) -- (314.69,189.95) ;
\draw    (134,110.95) -- (133.68,113.66) ;
\draw    (134,110.95) -- (261,119.95) ;
\draw    (261,119.95) -- (259.71,122.7) ;
\draw    (261,119.95) -- (316.19,187.33) ;
\draw [color={rgb, 255:red, 64; green, 15; blue, 255 }  ,draw opacity=1 ][line width=1.5]    (228.31,140.98) -- (201.69,233.36) ;
\draw [shift={(200.86,236.24)}, rotate = 286.08] [color={rgb, 255:red, 64; green, 15; blue, 255 }  ,draw opacity=1 ][line width=1.5]    (14.21,-4.28) .. controls (9.04,-1.82) and (4.3,-0.39) .. (0,0) .. controls (4.3,0.39) and (9.04,1.82) .. (14.21,4.28)   ;
\draw [color={rgb, 255:red, 245; green, 166; blue, 35 }  ,draw opacity=1 ][line width=1.5]    (224.31,151.98) -- (159.28,71.31) ;
\draw [shift={(157.4,68.97)}, rotate = 51.13] [color={rgb, 255:red, 245; green, 166; blue, 35 }  ,draw opacity=1 ][line width=1.5]    (14.21,-4.28) .. controls (9.04,-1.82) and (4.3,-0.39) .. (0,0) .. controls (4.3,0.39) and (9.04,1.82) .. (14.21,4.28)   ;
\draw [color={rgb, 255:red, 64; green, 15; blue, 255 }  ,draw opacity=1 ][line width=1.5]    (228.31,140.98) -- (131.39,136.12) ;
\draw [shift={(128.4,135.97)}, rotate = 2.87] [color={rgb, 255:red, 64; green, 15; blue, 255 }  ,draw opacity=1 ][line width=1.5]    (14.21,-4.28) .. controls (9.04,-1.82) and (4.3,-0.39) .. (0,0) .. controls (4.3,0.39) and (9.04,1.82) .. (14.21,4.28)   ;
\draw [line width=1.5]    (288.6,153.64) -- (308.86,148.24) ;
\draw [color={rgb, 255:red, 64; green, 15; blue, 255 }  ,draw opacity=1 ][line width=1.5]    (228.31,140.98) -- (280.98,206.9) ;
\draw [shift={(282.86,209.24)}, rotate = 231.37] [color={rgb, 255:red, 64; green, 15; blue, 255 }  ,draw opacity=1 ][line width=1.5]    (14.21,-4.28) .. controls (9.04,-1.82) and (4.3,-0.39) .. (0,0) .. controls (4.3,0.39) and (9.04,1.82) .. (14.21,4.28)   ;
\draw    (375.68,166.66) -- (501.8,175.95) ;
\draw    (567.86,117.1) -- (501.8,175.95) ;
\draw    (375.68,162.66) -- (375.68,166.66) ;
\draw    (568.48,111.67) -- (567.86,117.1) ;
\draw    (501.97,172.05) -- (501.8,175.95) ;
\draw  [fill={rgb, 255:red, 255; green, 255; blue, 255 }  ,fill opacity=1 ] (424.73,124.33) -- (466.24,127.17) -- (463.4,168.68) -- (421.89,165.85) -- cycle ;
\draw [line width=1.5]    (494,50.53) -- (490.38,64.75) ;
\draw [line width=1.5]    (546,98.53) -- (528.58,109.93) ;
\draw [color={rgb, 255:red, 245; green, 166; blue, 35 }  ,draw opacity=1 ][line width=1.5]    (223.06,154.24) -- (207.95,208.59) ;
\draw [shift={(207.14,211.48)}, rotate = 285.54] [color={rgb, 255:red, 245; green, 166; blue, 35 }  ,draw opacity=1 ][line width=1.5]    (14.21,-4.28) .. controls (9.04,-1.82) and (4.3,-0.39) .. (0,0) .. controls (4.3,0.39) and (9.04,1.82) .. (14.21,4.28)   ;
\draw [color={rgb, 255:red, 245; green, 166; blue, 35 }  ,draw opacity=1 ][line width=1.5]    (224.31,151.98) -- (139.39,147.38) ;
\draw [shift={(136.4,147.22)}, rotate = 3.1] [color={rgb, 255:red, 245; green, 166; blue, 35 }  ,draw opacity=1 ][line width=1.5]    (14.21,-4.28) .. controls (9.04,-1.82) and (4.3,-0.39) .. (0,0) .. controls (4.3,0.39) and (9.04,1.82) .. (14.21,4.28)   ;
\draw   (215.1,182.86) -- (188.17,180.95) -- (172.11,161.09) -- (199.04,162.99) -- cycle ;
\draw   (248.43,185.21) -- (221.49,183.31) -- (205.43,163.44) -- (232.37,165.34) -- cycle ;
\draw   (196.24,159.51) -- (169.3,157.61) -- (153.24,137.74) -- (180.18,139.65) -- cycle ;
\draw   (228.85,161.82) -- (201.91,159.91) -- (185.85,140.05) -- (212.79,141.95) -- cycle ;
\draw   (280.33,187.46) -- (253.39,185.56) -- (237.33,165.69) -- (264.27,167.6) -- cycle ;
\draw   (313.65,189.82) -- (286.72,187.91) -- (270.66,168.05) -- (297.59,169.95) -- cycle ;
\draw   (261.46,164.12) -- (234.53,162.22) -- (218.47,142.35) -- (245.4,144.25) -- cycle ;
\draw   (294.08,166.42) -- (267.14,164.52) -- (251.08,144.65) -- (278.02,146.56) -- cycle ;
\draw   (177.37,136.17) -- (150.44,134.27) -- (134.38,114.4) -- (161.31,116.3) -- cycle ;
\draw   (209.99,138.47) -- (183.05,136.57) -- (166.99,116.7) -- (193.93,118.6) -- cycle ;
\draw   (242.6,140.78) -- (215.66,138.87) -- (199.6,119.01) -- (226.54,120.91) -- cycle ;
\draw   (275.21,143.08) -- (248.28,141.18) -- (232.22,121.31) -- (259.15,123.21) -- cycle ;

\draw   (375.68,162.66) -- (501.97,172.05) -- (568.48,111.67) -- (442.19,102.29) -- cycle ;
\draw  [fill={rgb, 255:red, 255; green, 255; blue, 255 }  ,fill opacity=1 ] (528.58,109.93) -- (531.47,68.36) -- (466.29,127.11) -- (463.4,168.68) -- cycle ;
\draw  [fill={rgb, 255:red, 255; green, 255; blue, 255 }  ,fill opacity=1 ] (424.73,124.33) -- (467.01,127.48) -- (532.66,67.89) -- (490.38,64.75) -- cycle ;
\draw [color={rgb, 255:red, 245; green, 166; blue, 35 }  ,draw opacity=1 ][line width=1.5]    (474.01,106.48) -- (377.09,101.62) ;
\draw [shift={(374.09,101.47)}, rotate = 2.87] [color={rgb, 255:red, 245; green, 166; blue, 35 }  ,draw opacity=1 ][line width=1.5]    (14.21,-4.28) .. controls (9.04,-1.82) and (4.3,-0.39) .. (0,0) .. controls (4.3,0.39) and (9.04,1.82) .. (14.21,4.28)   ;
\draw [color={rgb, 255:red, 245; green, 166; blue, 35 }  ,draw opacity=1 ][line width=1.5]    (474.01,106.48) -- (467.21,205.54) ;
\draw [shift={(467,208.53)}, rotate = 273.93] [color={rgb, 255:red, 245; green, 166; blue, 35 }  ,draw opacity=1 ][line width=1.5]    (14.21,-4.28) .. controls (9.04,-1.82) and (4.3,-0.39) .. (0,0) .. controls (4.3,0.39) and (9.04,1.82) .. (14.21,4.28)   ;
\draw [color={rgb, 255:red, 245; green, 166; blue, 35 }  ,draw opacity=1 ][line width=1.5]    (474.01,106.48) -- (378.18,185.19) ;
\draw [shift={(375.86,187.1)}, rotate = 320.6] [color={rgb, 255:red, 245; green, 166; blue, 35 }  ,draw opacity=1 ][line width=1.5]    (14.21,-4.28) .. controls (9.04,-1.82) and (4.3,-0.39) .. (0,0) .. controls (4.3,0.39) and (9.04,1.82) .. (14.21,4.28)   ;

\draw (155.4,65.97) node [anchor=south east] [inner sep=0.75pt]  [color={rgb, 255:red, 245; green, 166; blue, 35 }  ,opacity=1 ] [align=left] {$\displaystyle x^{\mathrm{a}}$};
\draw (134.4,150.22) node [anchor=north east] [inner sep=0.75pt]  [color={rgb, 255:red, 245; green, 166; blue, 35 }  ,opacity=1 ] [align=left] {$\displaystyle y^{\mathrm{a}}$};
\draw (126.4,132.97) node [anchor=south east] [inner sep=0.75pt]  [color={rgb, 255:red, 64; green, 15; blue, 255 }  ,opacity=1 ] [align=left] {$\displaystyle x^{\mathrm{b}}$};
\draw (280.86,223.24) node [anchor=north west][inner sep=0.75pt]  [color={rgb, 255:red, 64; green, 15; blue, 255 }  ,opacity=1 ] [align=left] {$\displaystyle y^{\mathrm{b}}$};
\draw (216.14,219.22) node [anchor=south west] [inner sep=0.75pt]  [color={rgb, 255:red, 245; green, 166; blue, 35 }  ,opacity=1 ] [align=left] {$\displaystyle z^{\mathrm{a}}$};
\draw (198.86,239.24) node [anchor=north east] [inner sep=0.75pt]  [color={rgb, 255:red, 64; green, 15; blue, 255 }  ,opacity=1 ] [align=left] {$\displaystyle z^{\mathrm{b}}$};
\draw (377.86,190.1) node [anchor=north west][inner sep=0.75pt]  [color={rgb, 255:red, 245; green, 166; blue, 35 }  ,opacity=1 ] [align=left] {$\displaystyle x^{\mathrm{a}}$};
\draw (379.09,105.47) node [anchor=north east] [inner sep=0.75pt]  [color={rgb, 255:red, 245; green, 166; blue, 35 }  ,opacity=1 ] [align=left] {$\displaystyle y^{\mathrm{a}}$};
\draw (476,212.53) node [anchor=north west][inner sep=0.75pt]  [color={rgb, 255:red, 245; green, 166; blue, 35 }  ,opacity=1 ] [align=left] {$\displaystyle z^{\mathrm{a}}$};

\end{tikzpicture}

%% file: Chapters/7_Reflection.tex
\label{sec:reflection}
\subsection{Specular Reflection}
\begin{figure}[htb]
        \centering
        \resizebox{1.0\columnwidth}{!}{
            \input{Figures/Tikz/specularReflection}
        }
        \caption{Schematic illustration of specular reflection}
        \label{fig:specularReflection}
    \end{figure}
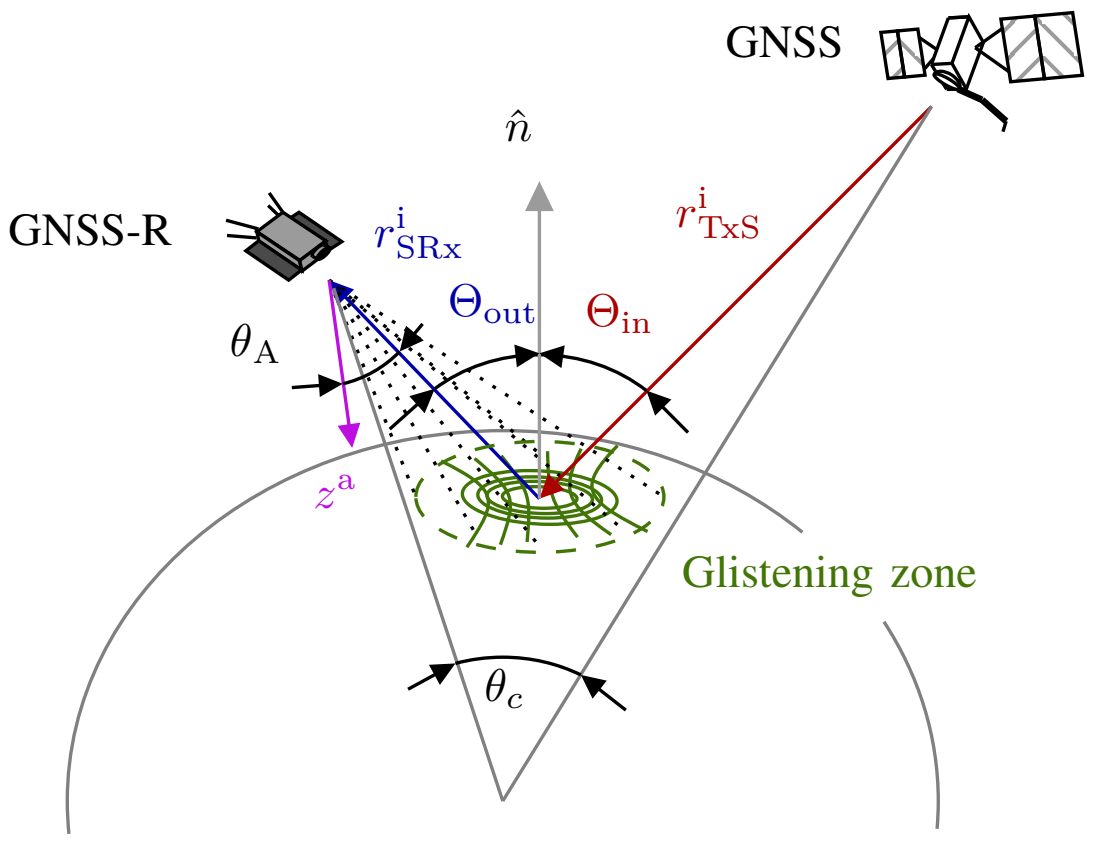

    The specular condition is that the angle of incidence equals the angle of reflection. \Cref{fig:specularReflection} illustrates this when $\Theta_\mathrm{in} = \Theta_\mathrm{out}$. The vector $\hat{\bm{n}}_\mathrm{S}$ denotes the unit normal vector of the tangent plane at the reflection point $\bm{r}_\mathrm{S}^\mathrm{i}$.

    The specular reflection direction is the direction toward which most of the energy of the \ac{GNSS} transmission is reflected. A \ac{GNSS-R} satellite receives therefore most of the energy from a specific \ac{GNSS} satellite from this point.

    Established \ac{GNSS-R} missions, such as \ac{CYGNSS} \cite{6351600}, Triton \cite{Yeh2026TritonWind} or HydroGNSS \cite{Unwin2021HydroGNSS} operate in this mode. These missions are designed to observe geophysical phenomena that extend over large spatial scales, such as ocean surface winds, soil moisture, and inundated areas. 
    Man-made surface targets such as ships are orders of magnitude smaller than the glistening zone contributing to the reflected signal (see~\cref{fig:specularReflection}). 
    Their contribution to the received power is therefore small compared to the surrounding ocean surface scatter. In this operating mode, the main data product is a \ac{DDM} or \ac{WF}, formed by cross-correlating the received reflected signal with a clean replica of the transmitted \ac{GNSS} code. The detection of man-made marine objects would then rely on identifying perturbations in the \ac{DDM} or the \ac{WF} of the specular reflected signal (see~\cref{sec:caseStudy}). However, this operating mode provides the strongest possible signal (see~\cref{sec:caseStudy}).

    Before any reflection point $\bm{r}_\mathrm{S}^\mathrm{e}$ is calculated in the simulator, the software checks whether the \ac{GNSS} and \ac{GNSS-R} satellites are in line of sight and if the geocentric angle $\theta_\mathrm{c} < \theta_\mathrm{max}$ (see~\cref{fig:specularReflection} and \cref{tab:userInputs}) is met. The equations \crefrange{eq:theta_max}{eq:lineofSight} for this pre-check can be found in \cref{app:appC}.

    Based on the user's choice, specular reflection points can be calculated either on a spherical Earth, or on the ellipsoidal Earth model \ac{WGS-84} \cite{NGA2014_WGS84}.

    Determining the specular reflection on a spherical Earth, known as Alhazen's problem, can be done in a closed-form \cite{DEALMEIDA2023105357}. For the ellipsoidal \acs{WGS-84} earth, an iterative solution is needed. \Cref{app:appC}, \nameref{subsec:calculationSpecular} elaborates the calculation method for both these cases.

    Once a specular reflection point $\bm{r}_\mathrm{S}^\mathrm{i}$ is calculated, the look direction $\bm{\hat{n}}_\mathrm{RxS}^\mathrm{a}$ (see~\cref{subsec:AntUsage}) and its off-boresight angle $\theta_\mathrm{A}$ are calculated with \cref{eq:incidenteAngleAntenna}. Due to the assumption that the \ac{GNSS-R} satellite is nadir pointing (see~\cref{sec:astrodynamics}), the boresight $z^\mathrm{a}$ is parallel to $\bm{r}_\mathrm{Rx}^\mathrm{i}$ but points in the opposite direction.

    \begin{align}
        \bm{r}_\mathrm{SRx}^\mathrm{i} &= \bm{r}_\mathrm{Rx}^\mathrm{i} - \bm{r}_\mathrm{S}^\mathrm{i} \notag\\
        \bm{\hat{n}}_\mathrm{RxS}^\mathrm{a} &= -\bm{R}_\mathrm{i}^\mathrm{a} \frac{\bm{r}_\mathrm{SRx}^\mathrm{i}}{\left\lVert\bm{r}_\mathrm{SRx}^\mathrm{i}\right\rVert_2} \notag\\
        \theta_\mathrm{A} &= \cos^{-1}{\left(\hat{n}_\mathrm{RxS,z}^\mathrm{a}\right)}
        \label{eq:incidenteAngleAntenna}
    \end{align}
    Reflections which require the \ac{PA} antenna to steer beyond $\alpha_\mathrm{x\,max}$ or $\alpha_\mathrm{y\,max}$ are ignored (see~\cref{subsec:AntUsage}).

\subsection{\ac{GNSS} Backscatter}\label{subsec:backscatter}
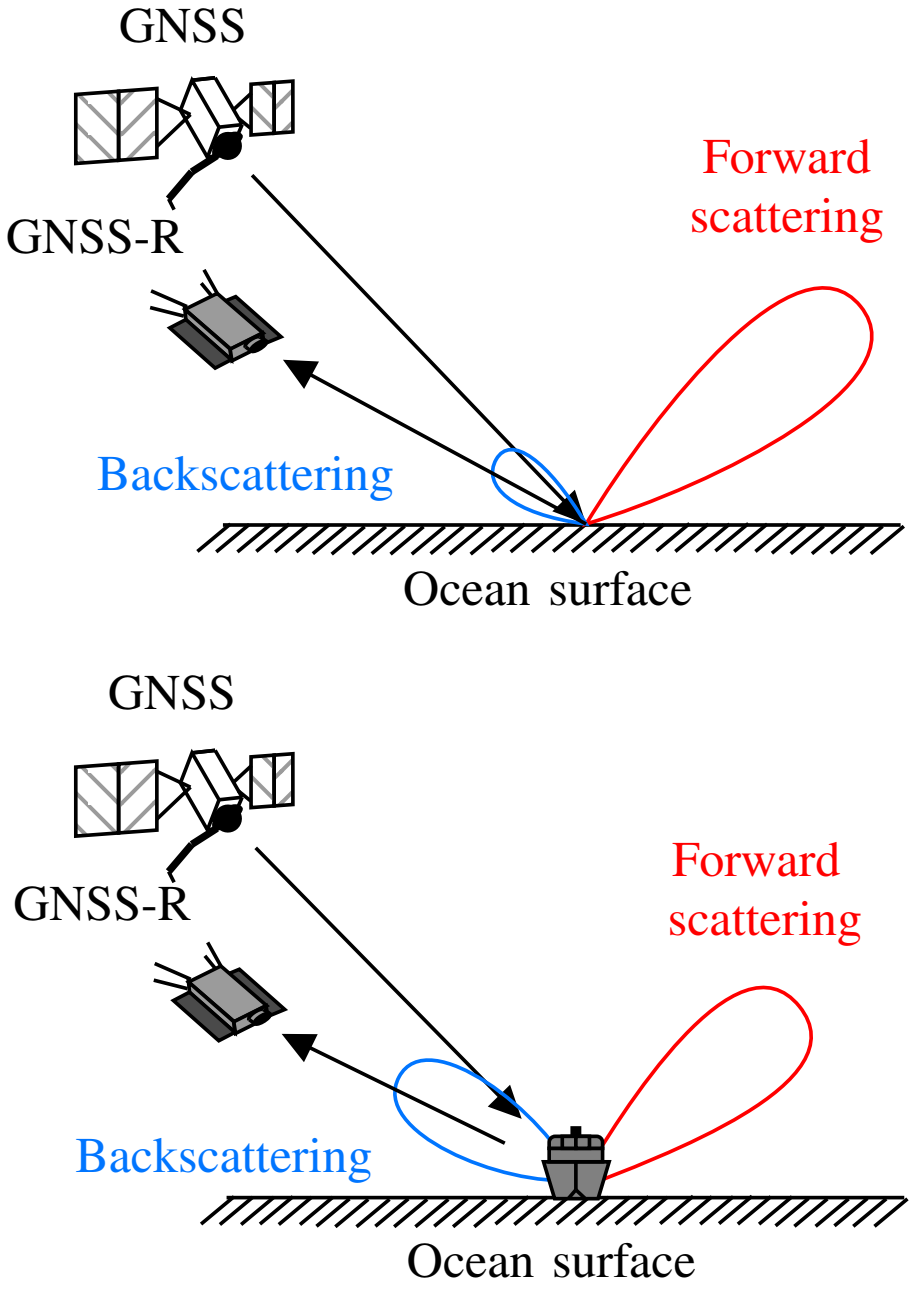
\begin{figure}[htb]
        \centering
        \resizebox{1.0\columnwidth}{!}{
            \input{Figures/Tikz/backscatterWithShip}
        }
        \caption{Illustration of \ac{GNSS} backscatter. Backscattered signal increases due to man-made object}
        \label{fig:backscatterWithShip}
    \end{figure}

    Another operating mode which shall be investigated with this simulation framework is the backscatter of \ac{GNSS} signals from man-made marine targets. This is illustrated in \cref{fig:backscatterWithShip}. Preliminary results show that this operating mode gives a higher object-to-background signal ratio, despite the weaker signal at the \ac{GNSS-R} satellite when compared to specular reflection mode (see also~\cref{sec:caseStudy}).

\begin{figure}[htb]
        \centering
        \resizebox{1.0\columnwidth}{!}{
            \input{Figures/Tikz/backscatterReflection}
        }
        \caption{Schematic illustration of \ac{GNSS-R} in backscatter geometry}
        \label{fig:backscatterReflection}
    \end{figure}
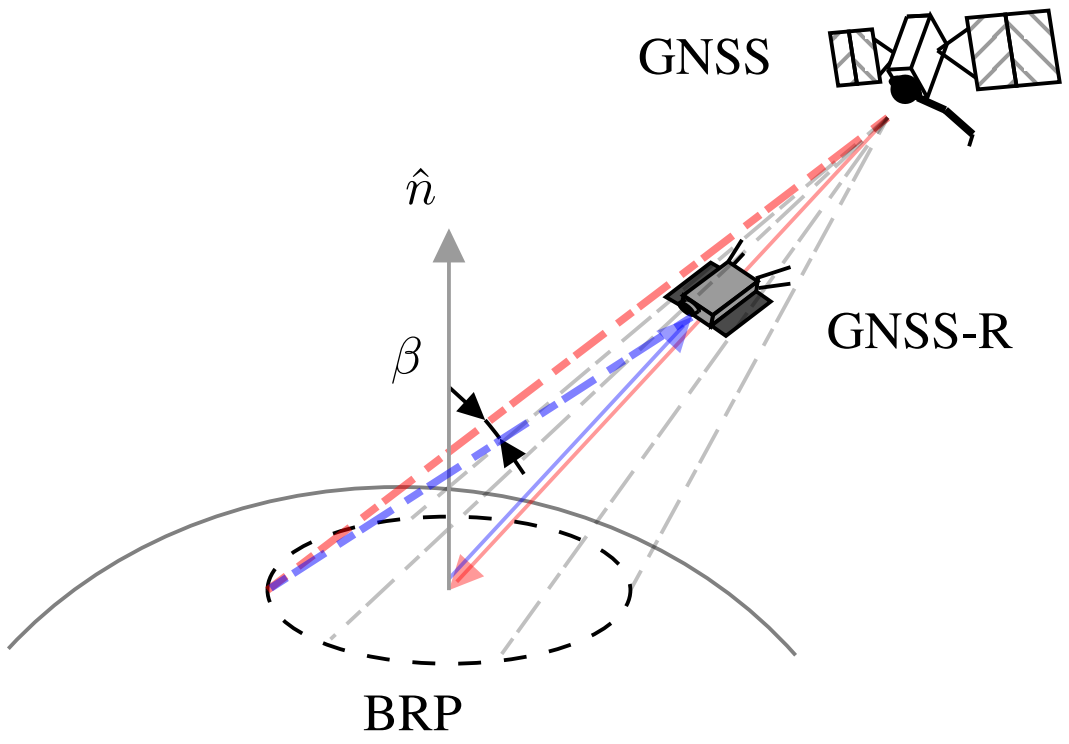

    The \ac{BRP} is the point on the Earth's surface where the line passing through the \ac{GNSS} transmitter and the \ac{GNSS-R} receiver intersects the surface beyond the receiver (see~\cref{fig:backscatterReflection}).

    The bistatic angle $\beta$ is the angle at the surface point between the directions to the transmitter and to the receiver. At the \ac{BRP}, $\beta = 0$. The ship \ac{RCS} is evaluated at the ship's own $\beta$, not at the \ac{BRP}. The search for the geometry with the strongest ship return is future work (\cref{sec:future}). For the area coverage, the simulator counts the grid cells that the \ac{BRP} track crosses, as for $\bm{r}_\mathrm{S}$ in the specular mode.

%% file: Figures/Tikz/specularReflection.tex
\tikzset{
pattern size/.store in=\mcSize, 
pattern size = 5pt,
pattern thickness/.store in=\mcThickness, 
pattern thickness = 0.3pt,
pattern radius/.store in=\mcRadius, 
pattern radius = 1pt}
\makeatletter
\pgfutil@ifundefined{pgf@pattern@name@_shiv6iyzt}{
\pgfdeclarepatternformonly[\mcThickness,\mcSize]{_shiv6iyzt}
{\pgfqpoint{0pt}{-\mcThickness}}
{\pgfpoint{\mcSize}{\mcSize}}
{\pgfpoint{\mcSize}{\mcSize}}
{
\pgfsetcolor{\tikz@pattern@color}
\pgfsetlinewidth{\mcThickness}
\pgfpathmoveto{\pgfqpoint{0pt}{\mcSize}}
\pgfpathlineto{\pgfpoint{\mcSize+\mcThickness}{-\mcThickness}}
\pgfusepath{stroke}
}}
\makeatother

\tikzset{
pattern size/.store in=\mcSize, 
pattern size = 5pt,
pattern thickness/.store in=\mcThickness, 
pattern thickness = 0.3pt,
pattern radius/.store in=\mcRadius, 
pattern radius = 1pt}
\makeatletter
\pgfutil@ifundefined{pgf@pattern@name@_v7jkjmfzo}{
\pgfdeclarepatternformonly[\mcThickness,\mcSize]{_v7jkjmfzo}
{\pgfqpoint{0pt}{0pt}}
{\pgfpoint{\mcSize+\mcThickness}{\mcSize+\mcThickness}}
{\pgfpoint{\mcSize}{\mcSize}}
{
\pgfsetcolor{\tikz@pattern@color}
\pgfsetlinewidth{\mcThickness}
\pgfpathmoveto{\pgfqpoint{0pt}{0pt}}
\pgfpathlineto{\pgfpoint{\mcSize+\mcThickness}{\mcSize+\mcThickness}}
\pgfusepath{stroke}
}}
\makeatother

\tikzset{
pattern size/.store in=\mcSize, 
pattern size = 5pt,
pattern thickness/.store in=\mcThickness, 
pattern thickness = 0.3pt,
pattern radius/.store in=\mcRadius, 
pattern radius = 1pt}
\makeatletter
\pgfutil@ifundefined{pgf@pattern@name@_3ufddp01b}{
\pgfdeclarepatternformonly[\mcThickness,\mcSize]{_3ufddp01b}
{\pgfqpoint{0pt}{0pt}}
{\pgfpoint{\mcSize+\mcThickness}{\mcSize+\mcThickness}}
{\pgfpoint{\mcSize}{\mcSize}}
{
\pgfsetcolor{\tikz@pattern@color}
\pgfsetlinewidth{\mcThickness}
\pgfpathmoveto{\pgfqpoint{0pt}{0pt}}
\pgfpathlineto{\pgfpoint{\mcSize+\mcThickness}{\mcSize+\mcThickness}}
\pgfusepath{stroke}
}}
\makeatother

\tikzset{
pattern size/.store in=\mcSize, 
pattern size = 5pt,
pattern thickness/.store in=\mcThickness, 
pattern thickness = 0.3pt,
pattern radius/.store in=\mcRadius, 
pattern radius = 1pt}
\makeatletter
\pgfutil@ifundefined{pgf@pattern@name@_c935h2xfe}{
\pgfdeclarepatternformonly[\mcThickness,\mcSize]{_c935h2xfe}
{\pgfqpoint{0pt}{-\mcThickness}}
{\pgfpoint{\mcSize}{\mcSize}}
{\pgfpoint{\mcSize}{\mcSize}}
{
\pgfsetcolor{\tikz@pattern@color}
\pgfsetlinewidth{\mcThickness}
\pgfpathmoveto{\pgfqpoint{0pt}{\mcSize}}
\pgfpathlineto{\pgfpoint{\mcSize+\mcThickness}{-\mcThickness}}
\pgfusepath{stroke}
}}
\makeatother
\tikzset{every picture/.style={line width=0.75pt}} %

\begin{tikzpicture}[x=0.75pt,y=0.75pt,yscale=-1,xscale=1]

\draw  [color={rgb, 255:red, 65; green, 117; blue, 5 }  ,draw opacity=1 ] (291.06,156.13) .. controls (289.42,151.7) and (298.33,148.13) .. (310.97,148.16) .. controls (323.6,148.19) and (335.18,151.8) .. (336.83,156.22) .. controls (338.47,160.65) and (329.56,164.21) .. (316.92,164.19) .. controls (304.29,164.16) and (292.71,160.55) .. (291.06,156.13) -- cycle ;
\draw  [color={rgb, 255:red, 65; green, 117; blue, 5 }  ,draw opacity=1 ] (295.62,156.14) .. controls (294.36,152.73) and (301.54,149.99) .. (311.66,150.02) .. controls (321.77,150.04) and (331,152.81) .. (332.27,156.21) .. controls (333.53,159.61) and (326.35,162.35) .. (316.23,162.33) .. controls (306.11,162.31) and (296.89,159.54) .. (295.62,156.14) -- cycle ;
\draw  [color={rgb, 255:red, 65; green, 117; blue, 5 }  ,draw opacity=1 ] (298.3,156.14) .. controls (297.32,153.49) and (303.52,151.35) .. (312.16,151.37) .. controls (320.8,151.39) and (328.6,153.55) .. (329.58,156.21) .. controls (330.57,158.86) and (324.37,160.99) .. (315.73,160.98) .. controls (307.09,160.96) and (299.29,158.79) .. (298.3,156.14) -- cycle ;
\draw  [color={rgb, 255:red, 65; green, 117; blue, 5 }  ,draw opacity=1 ] (302.88,156.15) .. controls (302.21,154.37) and (306.63,152.94) .. (312.75,152.95) .. controls (318.86,152.96) and (324.35,154.42) .. (325.01,156.2) .. controls (325.68,157.98) and (321.26,159.41) .. (315.14,159.4) .. controls (309.03,159.39) and (303.54,157.93) .. (302.88,156.15) -- cycle ;
\draw [color={rgb, 255:red, 65; green, 117; blue, 5 }  ,draw opacity=1 ]   (302.48,143.73) .. controls (311.22,154.59) and (311.33,156.22) .. (310.18,169.46) ;
\draw [color={rgb, 255:red, 65; green, 117; blue, 5 }  ,draw opacity=1 ]   (316.3,142.38) .. controls (316.56,154.6) and (316.91,157.22) .. (325.25,168.01) ;
\draw [color={rgb, 255:red, 65; green, 117; blue, 5 }  ,draw opacity=1 ]   (326.31,141.62) .. controls (320.37,154) and (321.35,157.7) .. (335.26,167.26) ;
\draw [color={rgb, 255:red, 65; green, 117; blue, 5 }  ,draw opacity=1 ]   (337.17,140.7) .. controls (325.04,153.24) and (326.87,156.77) .. (346.13,166.33) ;
\draw [color={rgb, 255:red, 65; green, 117; blue, 5 }  ,draw opacity=1 ]   (294.52,144.54) .. controls (306.67,154.73) and (307.24,156.12) .. (302.22,170.27) ;
\draw [color={rgb, 255:red, 65; green, 117; blue, 5 }  ,draw opacity=1 ]   (284.51,145.29) .. controls (301.88,153.87) and (301.72,157.05) .. (292.21,171.03) ;

\draw  [dash pattern={on 0.84pt off 2.51pt}]  (251.14,91.36) -- (338,165.06) ;
\draw  [draw opacity=0] (173.5,256.54) .. controls (173.17,253.31) and (173,250.04) .. (173,246.74) .. controls (173,185.71) and (231.17,136.24) .. (302.93,136.24) .. controls (337.57,136.24) and (369.05,147.77) .. (392.34,166.57) -- (302.93,246.74) -- cycle ; \draw  [color={rgb, 255:red, 128; green, 128; blue, 128 }  ,draw opacity=1 ] (173.5,256.54) .. controls (173.17,253.31) and (173,250.04) .. (173,246.74) .. controls (173,185.71) and (231.17,136.24) .. (302.93,136.24) .. controls (337.57,136.24) and (369.05,147.77) .. (392.34,166.57) ;  
\draw [color={rgb, 255:red, 170; green, 0; blue, 0 }  ,draw opacity=1 ]   (315.98,154.41) -- (430.86,39.53) ;
\draw [shift={(313.86,156.53)}, rotate = 315] [fill={rgb, 255:red, 170; green, 0; blue, 0 }  ,fill opacity=1 ][line width=0.08]  [draw opacity=0] (7.14,-3.43) -- (0,0) -- (7.14,3.43) -- cycle    ;
\draw  [pattern=_shiv6iyzt,pattern size=6pt,pattern thickness=0.75pt,pattern radius=0pt, pattern color={rgb, 255:red, 155; green, 155; blue, 155}] (461.64,12.55) -- (472.95,11.53) -- (475.86,30.22) -- (464.55,31.24) -- cycle ;
\draw  [pattern=_v7jkjmfzo,pattern size=6pt,pattern thickness=0.75pt,pattern radius=0pt, pattern color={rgb, 255:red, 155; green, 155; blue, 155}] (451.54,13.46) -- (461.64,12.55) -- (464.55,31.24) -- (454.45,32.15) -- cycle ;
\draw  [pattern=_3ufddp01b,pattern size=6pt,pattern thickness=0.75pt,pattern radius=0pt, pattern color={rgb, 255:red, 155; green, 155; blue, 155}] (415.73,17.43) -- (420.67,16.99) -- (422.81,30.74) -- (417.87,31.18) -- cycle ;
\draw  [pattern=_c935h2xfe,pattern size=6pt,pattern thickness=0.75pt,pattern radius=0pt, pattern color={rgb, 255:red, 155; green, 155; blue, 155}] (420.67,16.99) -- (426.77,16.44) -- (428.91,30.19) -- (422.81,30.74) -- cycle ;
\draw   (446.31,20.42) -- (441.23,34.31) -- (436.94,26.66) -- (442.01,12.77) -- cycle ;
\draw    (430.8,27) -- (436.94,26.66) ;
\draw    (435.87,13.11) -- (442.01,12.77) ;
\draw    (435.37,34.43) -- (441.23,34.31) ;
\draw    (435.87,13.11) -- (442.01,12.77) ;
\draw    (430.8,27) -- (435.87,13.11) ;
\draw [line width=1.5]    (453.12,43.91) -- (445.94,37.56) ;
\draw [line width=1.5]    (438.7,34.32) -- (445.94,37.56) ;
\draw    (443.87,22) -- (452.04,16.21) ;
\draw    (443.87,22) -- (453.97,29.17) ;
\draw    (427.02,18.83) -- (432.41,22.54) ;
\draw    (428.76,28.31) -- (431.55,25.07) ;
\draw    (452.15,47.05) -- (453.12,43.91) ;
\draw    (433.92,32.17) -- (440.06,31.84) ;
\draw    (430.8,27) -- (435.37,34.43) ;
\draw  [draw opacity=0][fill={rgb, 255:red, 255; green, 255; blue, 255 }  ,fill opacity=1 ] (431.72,29.8) .. controls (432.45,28.7) and (434.63,28.77) .. (436.65,29.98) .. controls (438.67,31.19) and (439.79,33.09) .. (439.23,34.29) -- (435.42,32.14) -- cycle ; \draw   (431.72,29.8) .. controls (432.45,28.7) and (434.63,28.77) .. (436.65,29.98) .. controls (438.67,31.19) and (439.79,33.09) .. (439.23,34.29) ;  
\draw  [fill={rgb, 255:red, 255; green, 255; blue, 255 }  ,fill opacity=1 ] (431.63,29.94) .. controls (431.89,29.45) and (433.8,30.04) .. (435.9,31.26) .. controls (437.99,32.47) and (439.48,33.85) .. (439.21,34.33) .. controls (438.95,34.82) and (437.04,34.23) .. (434.94,33.01) .. controls (432.85,31.8) and (431.36,30.42) .. (431.63,29.94) -- cycle ;

\draw  [fill={rgb, 255:red, 74; green, 74; blue, 74 }  ,fill opacity=1 ] (242.13,71.1) -- (254.91,79.85) -- (249.49,83.37) -- (236.7,74.63) -- cycle ;
\draw    (230.02,76.05) -- (220.37,73.47) ;
\draw    (229.49,78.74) -- (220.64,78.01) ;
\draw    (237.32,71.08) -- (233.24,65.32) ;
\draw    (235.95,71.97) -- (232.94,69.07) ;
\draw  [fill={rgb, 255:red, 155; green, 155; blue, 155 }  ,fill opacity=1 ] (237.32,71.08) -- (250.22,79.67) -- (242.45,85.49) -- (229.55,76.9) -- cycle ;
\draw  [fill={rgb, 255:red, 155; green, 155; blue, 155 }  ,fill opacity=1 ] (242.3,85.52) -- (229.55,76.9) -- (230.15,79.71) -- (242.9,88.33) -- cycle ;
\draw  [fill={rgb, 255:red, 155; green, 155; blue, 155 }  ,fill opacity=1 ] (242.3,85.52) -- (250.05,79.67) -- (250.84,82.75) -- (243.09,88.6) -- cycle ;
\draw  [fill={rgb, 255:red, 0; green, 0; blue, 0 }  ,fill opacity=1 ] (250.99,82.86) .. controls (250.37,83.79) and (249.2,84.77) .. (248.37,85.05) .. controls (247.53,85.33) and (247.36,84.81) .. (247.98,83.88) .. controls (248.6,82.96) and (249.78,81.98) .. (250.61,81.69) .. controls (251.44,81.41) and (251.61,81.93) .. (250.99,82.86) -- cycle ;
\draw  [draw opacity=0] (246.16,84.22) .. controls (245.79,84.01) and (246.22,83.1) .. (247.13,82.17) .. controls (248.04,81.25) and (249.08,80.66) .. (249.45,80.86) -- (247.8,82.54) -- cycle ; \draw   (246.16,84.22) .. controls (245.79,84.01) and (246.22,83.1) .. (247.13,82.17) .. controls (248.04,81.25) and (249.08,80.66) .. (249.45,80.86) ;  
\draw    (249.45,80.86) -- (251.15,81.58) ;
\draw    (246.16,84.22) -- (247.83,85.16) ;

\draw  [fill={rgb, 255:red, 74; green, 74; blue, 74 }  ,fill opacity=1 ] (230.12,79.59) -- (242.9,88.33) -- (239.05,91.34) -- (226.27,82.59) -- cycle ;

\draw [color={rgb, 255:red, 0; green, 0; blue, 170 }  ,draw opacity=1 ]   (313.86,156.53) -- (253.22,93.52) ;
\draw [shift={(251.14,91.36)}, rotate = 46.1] [fill={rgb, 255:red, 0; green, 0; blue, 170 }  ,fill opacity=1 ][line width=0.08]  [draw opacity=0] (7.14,-3.43) -- (0,0) -- (7.14,3.43) -- cycle    ;
\draw  [draw opacity=0] (282.65,123.74) .. controls (291.07,117.42) and (301.96,113.61) .. (313.86,113.61) .. controls (326.09,113.61) and (337.26,117.64) .. (345.78,124.29) -- (313.86,156.53) -- cycle ; \draw   (282.65,123.74) .. controls (291.07,117.42) and (301.96,113.61) .. (313.86,113.61) .. controls (326.09,113.61) and (337.26,117.64) .. (345.78,124.29) ;  
\draw [color={rgb, 255:red, 155; green, 155; blue, 155 }  ,draw opacity=1 ]   (313.86,64.81) -- (313.86,156.53) ;
\draw [shift={(313.86,61.81)}, rotate = 90] [fill={rgb, 255:red, 155; green, 155; blue, 155 }  ,fill opacity=1 ][line width=0.08]  [draw opacity=0] (8.93,-4.29) -- (0,0) -- (8.93,4.29) -- cycle    ;
\draw  [dash pattern={on 0.84pt off 2.51pt}]  (313,142.33) -- (251.14,91.36) ;
\draw  [color={rgb, 255:red, 65; green, 117; blue, 5 }  ,draw opacity=1 ][dash pattern={on 4.5pt off 4.5pt}] (277,156) .. controls (277,146.87) and (293.57,139.47) .. (314,139.47) .. controls (334.43,139.47) and (351,146.87) .. (351,156) .. controls (351,165.13) and (334.43,172.53) .. (314,172.53) .. controls (293.57,172.53) and (277,165.13) .. (277,156) -- cycle ;
\draw  [dash pattern={on 0.84pt off 2.51pt}]  (251.14,91.36) -- (277,156) ;
\draw  [dash pattern={on 0.84pt off 2.51pt}]  (251.14,91.36) -- (351,156) ;
\draw  [dash pattern={on 0.84pt off 2.51pt}]  (251.14,91.36) -- (295,167.33) ;
\draw  [dash pattern={on 0.84pt off 2.51pt}]  (251.14,91.36) -- (313,169.67) ;
\draw    (347.89,126.42) -- (358.2,136.79) ;
\draw [shift={(345.78,124.29)}, rotate = 45.19] [fill={rgb, 255:red, 0; green, 0; blue, 0 }  ][line width=0.08]  [draw opacity=0] (7.14,-3.43) -- (0,0) -- (7.14,3.43) -- cycle    ;
\draw    (280.41,125.75) -- (269.2,135.79) ;
\draw [shift={(282.65,123.74)}, rotate = 138.14] [fill={rgb, 255:red, 0; green, 0; blue, 0 }  ][line width=0.08]  [draw opacity=0] (7.14,-3.43) -- (0,0) -- (7.14,3.43) -- cycle    ;
\draw    (316.83,113.6) -- (318.2,113.79) ;
\draw [shift={(313.86,113.17)}, rotate = 8.18] [fill={rgb, 255:red, 0; green, 0; blue, 0 }  ][line width=0.08]  [draw opacity=0] (7.14,-3.43) -- (0,0) -- (7.14,3.43) -- cycle    ;
\draw    (310.88,113.5) -- (308.2,113.79) ;
\draw [shift={(313.86,113.17)}, rotate = 173.7] [fill={rgb, 255:red, 0; green, 0; blue, 0 }  ][line width=0.08]  [draw opacity=0] (7.14,-3.43) -- (0,0) -- (7.14,3.43) -- cycle    ;
\draw [color={rgb, 255:red, 128; green, 128; blue, 128 }  ,draw opacity=1 ]   (252.48,93.73) -- (302.93,246.74) ;
\draw [color={rgb, 255:red, 128; green, 128; blue, 128 }  ,draw opacity=1 ]   (430.86,39.53) -- (302.93,246.74) ;
\draw  [draw opacity=0] (288.8,205.69) .. controls (293.27,204.48) and (298.01,203.83) .. (302.93,203.83) .. controls (311.37,203.83) and (319.31,205.75) .. (326.22,209.12) -- (302.93,246.74) -- cycle ; \draw   (288.8,205.69) .. controls (293.27,204.48) and (298.01,203.83) .. (302.93,203.83) .. controls (311.37,203.83) and (319.31,205.75) .. (326.22,209.12) ;  
\draw    (328.58,210.97) -- (339.64,219.62) ;
\draw [shift={(326.22,209.12)}, rotate = 38.05] [fill={rgb, 255:red, 0; green, 0; blue, 0 }  ][line width=0.08]  [draw opacity=0] (7.14,-3.43) -- (0,0) -- (7.14,3.43) -- cycle    ;
\draw    (286.17,207.12) -- (274.67,213.39) ;
\draw [shift={(288.8,205.69)}, rotate = 151.41] [fill={rgb, 255:red, 0; green, 0; blue, 0 }  ][line width=0.08]  [draw opacity=0] (7.14,-3.43) -- (0,0) -- (7.14,3.43) -- cycle    ;
\draw  [draw opacity=0] (416.65,193.25) .. controls (426.98,209.1) and (432.86,227.34) .. (432.86,246.74) .. controls (432.86,249.53) and (432.74,252.29) .. (432.5,255.03) -- (302.93,246.74) -- cycle ; \draw  [color={rgb, 255:red, 128; green, 128; blue, 128 }  ,draw opacity=1 ] (416.65,193.25) .. controls (426.98,209.1) and (432.86,227.34) .. (432.86,246.74) .. controls (432.86,249.53) and (432.74,252.29) .. (432.5,255.03) ;  
\draw [color={rgb, 255:red, 189; green, 16; blue, 224 }  ,draw opacity=1 ]   (257.59,138.42) -- (251.14,91.36) ;
\draw [shift={(258,141.4)}, rotate = 262.2] [fill={rgb, 255:red, 189; green, 16; blue, 224 }  ,fill opacity=1 ][line width=0.08]  [draw opacity=0] (7.14,-3.43) -- (0,0) -- (7.14,3.43) -- cycle    ;
\draw  [draw opacity=0] (272.16,112.64) .. controls (267.62,117.3) and (261.77,120.7) .. (255.21,122.26) -- (247.05,88.33) -- cycle ; \draw   (272.16,112.64) .. controls (267.62,117.3) and (261.77,120.7) .. (255.21,122.26) ;  
\draw    (252.22,122.48) -- (240,123.39) ;
\draw [shift={(255.21,122.26)}, rotate = 175.75] [fill={rgb, 255:red, 0; green, 0; blue, 0 }  ][line width=0.08]  [draw opacity=0] (7.14,-3.43) -- (0,0) -- (7.14,3.43) -- cycle    ;
\draw    (274.08,110.33) -- (279,104.39) ;
\draw [shift={(272.16,112.64)}, rotate = 309.64] [fill={rgb, 255:red, 0; green, 0; blue, 0 }  ][line width=0.08]  [draw opacity=0] (7.14,-3.43) -- (0,0) -- (7.14,3.43) -- cycle    ;

\draw (326,94) node [anchor=north west][inner sep=0.75pt]  [color={rgb, 255:red, 170; green, 0; blue, 0 }  ,opacity=1 ] [align=left] {$\displaystyle \Theta _{\mathrm{in}}$};
\draw (285,91) node [anchor=north west][inner sep=0.75pt]  [color={rgb, 255:red, 0; green, 0; blue, 170 }  ,opacity=1 ] [align=left] {$\displaystyle \Theta _{\mathrm{out}}$};
\draw (302,39) node [anchor=north west][inner sep=0.75pt]   [align=left] {$\displaystyle \hat{n}$};
\draw (296,206) node [anchor=north west][inner sep=0.75pt]   [align=left] {$\displaystyle \theta _{c}$};
\draw (355,172) node [anchor=north west][inner sep=0.75pt]  [color={rgb, 255:red, 65; green, 117; blue, 5 }  ,opacity=1 ] [align=left] {Glistening zone};
\draw (368,14) node [anchor=north west][inner sep=0.75pt]  [color={rgb, 255:red, 0; green, 0; blue, 0 }  ,opacity=1 ] [align=left] {GNSS};
\draw (154,70) node [anchor=north west][inner sep=0.75pt]  [color={rgb, 255:red, 0; green, 0; blue, 0 }  ,opacity=1 ] [align=left] {GNSS-R};
\draw (220,103) node [anchor=north west][inner sep=0.75pt]  [color={rgb, 255:red, 0; green, 0; blue, 0 }  ,opacity=1 ] [align=left] {$\displaystyle \theta \mathrm{_{A}}$};
\draw (245,148) node [anchor=north west][inner sep=0.75pt]  [color={rgb, 255:red, 189; green, 16; blue, 224 }  ,opacity=1 ] [align=left] {$\displaystyle z\mathrm{^{a}}$};
\draw (263,68) node [anchor=north west][inner sep=0.75pt]  [color={rgb, 255:red, 0; green, 0; blue, 170 }  ,opacity=1 ] [align=left] {$\displaystyle r\mathrm{_{SRx}^{i}}$};
\draw (353,62) node [anchor=north west][inner sep=0.75pt]  [color={rgb, 255:red, 170; green, 0; blue, 0 }  ,opacity=1 ] [align=left] {$\displaystyle r\mathrm{_{TxS}^{i}}$};

\end{tikzpicture}

%% file: Figures/Tikz/backscatterWithShip.tex
\tikzset{
pattern size/.store in=\mcSize, 
pattern size = 5pt,
pattern thickness/.store in=\mcThickness, 
pattern thickness = 0.3pt,
pattern radius/.store in=\mcRadius, 
pattern radius = 1pt}
\makeatletter
\pgfutil@ifundefined{pgf@pattern@name@_1lk2om2rz}{
\pgfdeclarepatternformonly[\mcThickness,\mcSize]{_1lk2om2rz}
{\pgfqpoint{0pt}{-\mcThickness}}
{\pgfpoint{\mcSize}{\mcSize}}
{\pgfpoint{\mcSize}{\mcSize}}
{
\pgfsetcolor{\tikz@pattern@color}
\pgfsetlinewidth{\mcThickness}
\pgfpathmoveto{\pgfqpoint{0pt}{\mcSize}}
\pgfpathlineto{\pgfpoint{\mcSize+\mcThickness}{-\mcThickness}}
\pgfusepath{stroke}
}}
\makeatother

\tikzset{
pattern size/.store in=\mcSize, 
pattern size = 5pt,
pattern thickness/.store in=\mcThickness, 
pattern thickness = 0.3pt,
pattern radius/.store in=\mcRadius, 
pattern radius = 1pt}
\makeatletter
\pgfutil@ifundefined{pgf@pattern@name@_oenzs8rj5}{
\pgfdeclarepatternformonly[\mcThickness,\mcSize]{_oenzs8rj5}
{\pgfqpoint{0pt}{0pt}}
{\pgfpoint{\mcSize+\mcThickness}{\mcSize+\mcThickness}}
{\pgfpoint{\mcSize}{\mcSize}}
{
\pgfsetcolor{\tikz@pattern@color}
\pgfsetlinewidth{\mcThickness}
\pgfpathmoveto{\pgfqpoint{0pt}{0pt}}
\pgfpathlineto{\pgfpoint{\mcSize+\mcThickness}{\mcSize+\mcThickness}}
\pgfusepath{stroke}
}}
\makeatother

\tikzset{
pattern size/.store in=\mcSize, 
pattern size = 5pt,
pattern thickness/.store in=\mcThickness, 
pattern thickness = 0.3pt,
pattern radius/.store in=\mcRadius, 
pattern radius = 1pt}
\makeatletter
\pgfutil@ifundefined{pgf@pattern@name@_dtt5850h3}{
\pgfdeclarepatternformonly[\mcThickness,\mcSize]{_dtt5850h3}
{\pgfqpoint{0pt}{0pt}}
{\pgfpoint{\mcSize+\mcThickness}{\mcSize+\mcThickness}}
{\pgfpoint{\mcSize}{\mcSize}}
{
\pgfsetcolor{\tikz@pattern@color}
\pgfsetlinewidth{\mcThickness}
\pgfpathmoveto{\pgfqpoint{0pt}{0pt}}
\pgfpathlineto{\pgfpoint{\mcSize+\mcThickness}{\mcSize+\mcThickness}}
\pgfusepath{stroke}
}}
\makeatother

\tikzset{
pattern size/.store in=\mcSize, 
pattern size = 5pt,
pattern thickness/.store in=\mcThickness, 
pattern thickness = 0.3pt,
pattern radius/.store in=\mcRadius, 
pattern radius = 1pt}
\makeatletter
\pgfutil@ifundefined{pgf@pattern@name@_n7vejgby3}{
\pgfdeclarepatternformonly[\mcThickness,\mcSize]{_n7vejgby3}
{\pgfqpoint{0pt}{-\mcThickness}}
{\pgfpoint{\mcSize}{\mcSize}}
{\pgfpoint{\mcSize}{\mcSize}}
{
\pgfsetcolor{\tikz@pattern@color}
\pgfsetlinewidth{\mcThickness}
\pgfpathmoveto{\pgfqpoint{0pt}{\mcSize}}
\pgfpathlineto{\pgfpoint{\mcSize+\mcThickness}{-\mcThickness}}
\pgfusepath{stroke}
}}
\makeatother

\tikzset{
pattern size/.store in=\mcSize, 
pattern size = 5pt,
pattern thickness/.store in=\mcThickness, 
pattern thickness = 0.3pt,
pattern radius/.store in=\mcRadius, 
pattern radius = 1pt}
\makeatletter
\pgfutil@ifundefined{pgf@pattern@name@_ghm47n1cu}{
\pgfdeclarepatternformonly[\mcThickness,\mcSize]{_ghm47n1cu}
{\pgfqpoint{0pt}{-\mcThickness}}
{\pgfpoint{\mcSize}{\mcSize}}
{\pgfpoint{\mcSize}{\mcSize}}
{
\pgfsetcolor{\tikz@pattern@color}
\pgfsetlinewidth{\mcThickness}
\pgfpathmoveto{\pgfqpoint{0pt}{\mcSize}}
\pgfpathlineto{\pgfpoint{\mcSize+\mcThickness}{-\mcThickness}}
\pgfusepath{stroke}
}}
\makeatother

\tikzset{
pattern size/.store in=\mcSize, 
pattern size = 5pt,
pattern thickness/.store in=\mcThickness, 
pattern thickness = 0.3pt,
pattern radius/.store in=\mcRadius, 
pattern radius = 1pt}
\makeatletter
\pgfutil@ifundefined{pgf@pattern@name@_d4qf50z2p}{
\pgfdeclarepatternformonly[\mcThickness,\mcSize]{_d4qf50z2p}
{\pgfqpoint{0pt}{0pt}}
{\pgfpoint{\mcSize+\mcThickness}{\mcSize+\mcThickness}}
{\pgfpoint{\mcSize}{\mcSize}}
{
\pgfsetcolor{\tikz@pattern@color}
\pgfsetlinewidth{\mcThickness}
\pgfpathmoveto{\pgfqpoint{0pt}{0pt}}
\pgfpathlineto{\pgfpoint{\mcSize+\mcThickness}{\mcSize+\mcThickness}}
\pgfusepath{stroke}
}}
\makeatother

\tikzset{
pattern size/.store in=\mcSize, 
pattern size = 5pt,
pattern thickness/.store in=\mcThickness, 
pattern thickness = 0.3pt,
pattern radius/.store in=\mcRadius, 
pattern radius = 1pt}
\makeatletter
\pgfutil@ifundefined{pgf@pattern@name@_gdxcz90gx}{
\pgfdeclarepatternformonly[\mcThickness,\mcSize]{_gdxcz90gx}
{\pgfqpoint{0pt}{0pt}}
{\pgfpoint{\mcSize+\mcThickness}{\mcSize+\mcThickness}}
{\pgfpoint{\mcSize}{\mcSize}}
{
\pgfsetcolor{\tikz@pattern@color}
\pgfsetlinewidth{\mcThickness}
\pgfpathmoveto{\pgfqpoint{0pt}{0pt}}
\pgfpathlineto{\pgfpoint{\mcSize+\mcThickness}{\mcSize+\mcThickness}}
\pgfusepath{stroke}
}}
\makeatother

\tikzset{
pattern size/.store in=\mcSize, 
pattern size = 5pt,
pattern thickness/.store in=\mcThickness, 
pattern thickness = 0.3pt,
pattern radius/.store in=\mcRadius, 
pattern radius = 1pt}
\makeatletter
\pgfutil@ifundefined{pgf@pattern@name@_6nqqj6e8u}{
\pgfdeclarepatternformonly[\mcThickness,\mcSize]{_6nqqj6e8u}
{\pgfqpoint{0pt}{-\mcThickness}}
{\pgfpoint{\mcSize}{\mcSize}}
{\pgfpoint{\mcSize}{\mcSize}}
{
\pgfsetcolor{\tikz@pattern@color}
\pgfsetlinewidth{\mcThickness}
\pgfpathmoveto{\pgfqpoint{0pt}{\mcSize}}
\pgfpathlineto{\pgfpoint{\mcSize+\mcThickness}{-\mcThickness}}
\pgfusepath{stroke}
}}
\makeatother
\tikzset{every picture/.style={line width=0.75pt}} %

\begin{tikzpicture}[x=0.75pt,y=0.75pt,yscale=-1,xscale=1]

\draw  [pattern=_1lk2om2rz,pattern size=6pt,pattern thickness=0.75pt,pattern radius=0pt, pattern color={rgb, 255:red, 155; green, 155; blue, 155}] (38.36,31.36) -- (26.61,32.23) -- (26.62,51.17) -- (38.37,50.3) -- cycle ;
\draw  [pattern=_oenzs8rj5,pattern size=6pt,pattern thickness=0.75pt,pattern radius=0pt, pattern color={rgb, 255:red, 155; green, 155; blue, 155}] (48.86,30.59) -- (38.36,31.36) -- (38.37,50.3) -- (48.87,49.52) -- cycle ;
\draw  [pattern=_dtt5850h3,pattern size=6pt,pattern thickness=0.75pt,pattern radius=0pt, pattern color={rgb, 255:red, 155; green, 155; blue, 155}] (86.19,28.57) -- (81.06,28.95) -- (81.06,42.88) -- (86.2,42.5) -- cycle ;
\draw  [pattern=_n7vejgby3,pattern size=6pt,pattern thickness=0.75pt,pattern radius=0pt, pattern color={rgb, 255:red, 155; green, 155; blue, 155}] (81.06,28.95) -- (74.72,29.42) -- (74.72,43.35) -- (81.06,42.88) -- cycle ;
\draw   (55.33,36.59) -- (62.75,49.46) -- (65.94,41.2) -- (58.51,28.33) -- cycle ;
\draw    (72.28,40.51) -- (65.94,41.2) ;
\draw    (64.86,27.64) -- (58.51,28.33) ;
\draw    (68.77,48.61) -- (62.75,49.46) ;
\draw    (64.86,27.64) -- (58.51,28.33) ;
\draw    (72.28,40.51) -- (64.86,27.64) ;
\draw [line width=1.5]    (52.1,60.91) -- (58.45,53.46) ;
\draw [line width=1.5]    (65.34,49.05) -- (58.45,53.46) ;
\draw    (58.09,37.74) -- (48.79,33.38) ;
\draw    (58.09,37.74) -- (48.88,46.5) ;
\draw    (74.85,31.82) -- (69.92,36.38) ;
\draw    (74.57,41.48) -- (71.2,38.74) ;
\draw    (53.6,63.85) -- (52.1,60.91) ;
\draw    (69.9,46.14) -- (63.56,46.83) ;
\draw    (72.28,40.51) -- (68.77,48.61) ;
\draw  [draw opacity=0][fill={rgb, 255:red, 255; green, 255; blue, 255 }  ,fill opacity=1 ] (71.78,43.43) .. controls (70.85,42.47) and (68.64,42.9) .. (66.76,44.43) .. controls (64.89,45.96) and (64.04,48.02) .. (64.8,49.11) -- (68.36,46.35) -- cycle ; \draw   (71.78,43.43) .. controls (70.85,42.47) and (68.64,42.9) .. (66.76,44.43) .. controls (64.89,45.96) and (64.04,48.02) .. (64.8,49.11) ;  
\draw  [fill={rgb, 255:red, 255; green, 255; blue, 255 }  ,fill opacity=1 ] (71.9,43.56) .. controls (71.55,43.12) and (69.68,44.02) .. (67.73,45.57) .. controls (65.78,47.11) and (64.48,48.72) .. (64.83,49.15) .. controls (65.17,49.59) and (67.04,48.69) .. (68.99,47.14) .. controls (70.95,45.6) and (72.25,43.99) .. (71.9,43.56) -- cycle ;
\draw    (68.36,46.35) -- (67.73,45.57) ;
\draw [shift={(68.36,46.35)}, rotate = 231.36] [color={rgb, 255:red, 0; green, 0; blue, 0 }  ][fill={rgb, 255:red, 0; green, 0; blue, 0 }  ][line width=0.75]      (0, 0) circle [x radius= 3.35, y radius= 3.35]   ;

\draw    (67,150.39) -- (253,150.39) ;
\draw  [fill={rgb, 255:red, 74; green, 74; blue, 74 }  ,fill opacity=1 ] (70.51,87.72) -- (82.96,98.75) -- (76.82,101.28) -- (64.37,90.25) -- cycle ;
\draw    (57.15,90.45) -- (47.28,86.14) ;
\draw    (56.27,93.05) -- (47.02,90.71) ;
\draw    (65.43,86.83) -- (61.81,80.35) ;
\draw    (63.88,87.47) -- (61.05,84.03) ;
\draw  [fill={rgb, 255:red, 155; green, 155; blue, 155 }  ,fill opacity=1 ] (65.43,86.83) -- (78.03,97.73) -- (69.15,102.12) -- (56.55,91.22) -- cycle ;
\draw  [fill={rgb, 255:red, 155; green, 155; blue, 155 }  ,fill opacity=1 ] (68.99,102.12) -- (56.55,91.22) -- (56.85,94.13) -- (69.28,105.03) -- cycle ;
\draw  [fill={rgb, 255:red, 155; green, 155; blue, 155 }  ,fill opacity=1 ] (68.98,102.12) -- (77.84,97.69) -- (78.33,100.9) -- (69.47,105.33) -- cycle ;
\draw  [fill={rgb, 255:red, 0; green, 0; blue, 0 }  ,fill opacity=1 ] (78.47,101.04) .. controls (77.7,101.85) and (76.35,102.62) .. (75.44,102.75) .. controls (74.53,102.88) and (74.41,102.33) .. (75.17,101.51) .. controls (75.93,100.7) and (77.29,99.94) .. (78.2,99.81) .. controls (79.11,99.68) and (79.23,100.23) .. (78.47,101.04) -- cycle ;
\draw  [draw opacity=0] (73.21,101.52) .. controls (73.21,101.52) and (73.21,101.52) .. (73.21,101.52) .. controls (72.84,101.25) and (73.41,100.42) .. (74.48,99.66) .. controls (75.54,98.9) and (76.71,98.5) .. (77.07,98.77) -- (75.14,100.15) -- cycle ; \draw   (73.21,101.52) .. controls (73.21,101.52) and (73.21,101.52) .. (73.21,101.52) .. controls (72.84,101.25) and (73.41,100.42) .. (74.48,99.66) .. controls (75.54,98.9) and (76.71,98.5) .. (77.07,98.77) ;  
\draw    (77.07,98.77) -- (78.78,99.8) ;
\draw    (73.21,101.52) -- (74.86,102.76) ;

\draw  [fill={rgb, 255:red, 74; green, 74; blue, 74 }  ,fill opacity=1 ] (56.83,94) -- (69.28,105.03) -- (64.87,107.33) -- (52.42,96.3) -- cycle ;

\draw    (60,157.65) -- (69.05,150.12) ;
\draw    (65.17,157.78) -- (74.22,150.25) ;
\draw    (70.99,157.78) -- (80.04,150.25) ;
\draw    (76.16,157.65) -- (85.21,150.12) ;
\draw    (81.33,157.78) -- (90.38,150.25) ;
\draw    (87.15,157.78) -- (96.2,150.25) ;
\draw    (91.68,158.26) -- (100.73,150.73) ;
\draw    (96.85,158.39) -- (105.9,150.86) ;
\draw    (102.67,158.39) -- (111.72,150.86) ;
\draw    (107.84,158.26) -- (116.89,150.73) ;
\draw    (113.01,158.39) -- (122.06,150.86) ;
\draw    (118.83,158.39) -- (127.88,150.86) ;
\draw    (124,158.26) -- (133.05,150.73) ;
\draw    (129.17,158.39) -- (138.22,150.86) ;
\draw    (134.99,158.39) -- (144.04,150.86) ;
\draw    (140.81,157.65) -- (149.86,150.12) ;
\draw    (145.98,157.78) -- (155.03,150.25) ;
\draw    (151.8,157.78) -- (160.85,150.25) ;
\draw    (157.62,157.65) -- (166.67,150.12) ;
\draw    (162.79,157.78) -- (171.84,150.25) ;
\draw    (168.61,157.78) -- (177.66,150.25) ;
\draw    (173.78,157.65) -- (182.83,150.12) ;
\draw    (178.95,157.78) -- (188,150.25) ;
\draw    (186,157.53) -- (195.05,150) ;
\draw    (191.17,157.66) -- (200.22,150.13) ;
\draw    (196.99,157.66) -- (206.04,150.13) ;
\draw    (202.16,157.53) -- (211.21,150) ;
\draw    (207.33,157.66) -- (216.38,150.13) ;
\draw    (213.15,157.66) -- (222.2,150.13) ;
\draw    (217.68,158.14) -- (226.73,150.61) ;
\draw    (222.85,158.27) -- (231.9,150.74) ;
\draw    (228.67,158.27) -- (237.72,150.74) ;
\draw    (233.84,158.14) -- (242.89,150.61) ;
\draw    (239.01,158.27) -- (248.06,150.74) ;
\draw    (244.83,158.27) -- (253.88,150.74) ;
\draw    (164.59,147.95) -- (75,54.39) ;
\draw [shift={(166.67,150.12)}, rotate = 226.24] [fill={rgb, 255:red, 0; green, 0; blue, 0 }  ][line width=0.08]  [draw opacity=0] (8.93,-4.29) -- (0,0) -- (8.93,4.29) -- cycle    ;
\draw [color={rgb, 255:red, 255; green, 0; blue, 0 }  ,draw opacity=1 ]   (166.67,150.12) .. controls (202,139.39) and (259,111.39) .. (242,90.39) .. controls (225,69.39) and (186,118.39) .. (166.67,150.12) -- cycle ;
\draw [color={rgb, 255:red, 0; green, 117; blue, 255 }  ,draw opacity=1 ]   (166.67,150.12) .. controls (156,132.39) and (146,125.39) .. (142,132.39) .. controls (138,139.39) and (146,147.39) .. (166.67,150.12) -- cycle ;
\draw  [pattern=_ghm47n1cu,pattern size=6pt,pattern thickness=0.75pt,pattern radius=0pt, pattern color={rgb, 255:red, 155; green, 155; blue, 155}] (38.36,215.97) -- (26.61,216.84) -- (26.62,235.78) -- (38.37,234.91) -- cycle ;
\draw  [pattern=_d4qf50z2p,pattern size=6pt,pattern thickness=0.75pt,pattern radius=0pt, pattern color={rgb, 255:red, 155; green, 155; blue, 155}] (48.86,215.19) -- (38.36,215.97) -- (38.37,234.91) -- (48.87,234.13) -- cycle ;
\draw  [pattern=_gdxcz90gx,pattern size=6pt,pattern thickness=0.75pt,pattern radius=0pt, pattern color={rgb, 255:red, 155; green, 155; blue, 155}] (86.19,213.18) -- (81.06,213.56) -- (81.06,227.49) -- (86.2,227.11) -- cycle ;
\draw  [pattern=_6nqqj6e8u,pattern size=6pt,pattern thickness=0.75pt,pattern radius=0pt, pattern color={rgb, 255:red, 155; green, 155; blue, 155}] (81.06,213.56) -- (74.72,214.03) -- (74.72,227.96) -- (81.06,227.49) -- cycle ;
\draw   (55.33,221.2) -- (62.75,234.07) -- (65.94,225.81) -- (58.51,212.94) -- cycle ;
\draw    (72.28,225.12) -- (65.94,225.81) ;
\draw    (64.86,212.25) -- (58.51,212.94) ;
\draw    (68.77,233.22) -- (62.75,234.07) ;
\draw    (64.86,212.25) -- (58.51,212.94) ;
\draw    (72.28,225.12) -- (64.86,212.25) ;
\draw [line width=1.5]    (52.1,245.52) -- (58.45,238.06) ;
\draw [line width=1.5]    (65.34,233.66) -- (58.45,238.06) ;
\draw    (58.09,222.35) -- (48.79,217.99) ;
\draw    (58.09,222.35) -- (48.88,231.11) ;
\draw    (74.85,216.43) -- (69.92,220.99) ;
\draw    (74.57,226.09) -- (71.2,223.35) ;
\draw    (53.6,248.46) -- (52.1,245.52) ;
\draw    (69.9,230.75) -- (63.56,231.44) ;
\draw    (72.28,225.12) -- (68.77,233.22) ;
\draw  [draw opacity=0][fill={rgb, 255:red, 255; green, 255; blue, 255 }  ,fill opacity=1 ] (71.78,228.04) .. controls (70.85,227.08) and (68.64,227.51) .. (66.76,229.04) .. controls (64.89,230.57) and (64.04,232.63) .. (64.8,233.72) -- (68.36,230.96) -- cycle ; \draw   (71.78,228.04) .. controls (70.85,227.08) and (68.64,227.51) .. (66.76,229.04) .. controls (64.89,230.57) and (64.04,232.63) .. (64.8,233.72) ;  
\draw  [fill={rgb, 255:red, 255; green, 255; blue, 255 }  ,fill opacity=1 ] (71.9,228.16) .. controls (71.55,227.73) and (69.68,228.63) .. (67.73,230.17) .. controls (65.78,231.72) and (64.48,233.33) .. (64.83,233.76) .. controls (65.17,234.2) and (67.04,233.3) .. (68.99,231.75) .. controls (70.95,230.21) and (72.25,228.6) .. (71.9,228.16) -- cycle ;
\draw    (68.36,230.96) -- (67.73,230.17) ;
\draw [shift={(68.36,230.96)}, rotate = 231.36] [color={rgb, 255:red, 0; green, 0; blue, 0 }  ][fill={rgb, 255:red, 0; green, 0; blue, 0 }  ][line width=0.75]      (0, 0) circle [x radius= 3.35, y radius= 3.35]   ;

\draw    (68,335) -- (254,335) ;
\draw  [fill={rgb, 255:red, 74; green, 74; blue, 74 }  ,fill opacity=1 ] (71.51,272.33) -- (83.96,283.36) -- (77.82,285.89) -- (65.37,274.86) -- cycle ;
\draw    (58.15,275.06) -- (48.28,270.75) ;
\draw    (57.27,277.65) -- (48.02,275.32) ;
\draw    (66.43,271.44) -- (62.81,264.96) ;
\draw    (64.88,272.08) -- (62.05,268.64) ;
\draw  [fill={rgb, 255:red, 155; green, 155; blue, 155 }  ,fill opacity=1 ] (66.43,271.44) -- (79.03,282.34) -- (70.15,286.73) -- (57.55,275.83) -- cycle ;
\draw  [fill={rgb, 255:red, 155; green, 155; blue, 155 }  ,fill opacity=1 ] (69.99,286.73) -- (57.55,275.83) -- (57.85,278.74) -- (70.28,289.64) -- cycle ;
\draw  [fill={rgb, 255:red, 155; green, 155; blue, 155 }  ,fill opacity=1 ] (69.98,286.73) -- (78.84,282.3) -- (79.33,285.51) -- (70.47,289.94) -- cycle ;
\draw  [fill={rgb, 255:red, 0; green, 0; blue, 0 }  ,fill opacity=1 ] (79.47,285.65) .. controls (78.7,286.46) and (77.35,287.23) .. (76.44,287.36) .. controls (75.53,287.49) and (75.41,286.94) .. (76.17,286.12) .. controls (76.93,285.31) and (78.29,284.55) .. (79.2,284.42) .. controls (80.11,284.29) and (80.23,284.84) .. (79.47,285.65) -- cycle ;
\draw  [draw opacity=0] (74.21,286.13) .. controls (74.21,286.13) and (74.21,286.13) .. (74.21,286.13) .. controls (73.84,285.86) and (74.41,285.02) .. (75.48,284.27) .. controls (76.54,283.51) and (77.71,283.11) .. (78.07,283.38) -- (76.14,284.75) -- cycle ; \draw   (74.21,286.13) .. controls (74.21,286.13) and (74.21,286.13) .. (74.21,286.13) .. controls (73.84,285.86) and (74.41,285.02) .. (75.48,284.27) .. controls (76.54,283.51) and (77.71,283.11) .. (78.07,283.38) ;  
\draw    (78.07,283.38) -- (79.78,284.41) ;
\draw    (74.21,286.13) -- (75.86,287.37) ;

\draw  [fill={rgb, 255:red, 74; green, 74; blue, 74 }  ,fill opacity=1 ] (57.83,278.61) -- (70.28,289.64) -- (65.87,291.94) -- (53.42,280.91) -- cycle ;

\draw    (61,342.26) -- (70.05,334.73) ;
\draw    (66.17,342.39) -- (75.22,334.86) ;
\draw    (71.99,342.39) -- (81.04,334.86) ;
\draw    (77.16,342.26) -- (86.21,334.73) ;
\draw    (82.33,342.39) -- (91.38,334.86) ;
\draw    (88.15,342.39) -- (97.2,334.86) ;
\draw    (92.68,342.87) -- (101.73,335.34) ;
\draw    (97.85,343) -- (106.9,335.47) ;
\draw    (103.67,343) -- (112.72,335.47) ;
\draw    (108.84,342.87) -- (117.89,335.34) ;
\draw    (114.01,343) -- (123.06,335.47) ;
\draw    (119.83,343) -- (128.88,335.47) ;
\draw    (125,342.87) -- (134.05,335.34) ;
\draw    (130.17,343) -- (139.22,335.47) ;
\draw    (135.99,343) -- (145.04,335.47) ;
\draw    (141.81,342.26) -- (150.86,334.73) ;
\draw    (146.98,342.39) -- (156.03,334.86) ;
\draw    (152.8,342.39) -- (161.85,334.86) ;
\draw    (158.62,342.26) -- (167.67,334.73) ;
\draw    (163.79,342.39) -- (172.84,334.86) ;
\draw    (169.61,342.39) -- (178.66,334.86) ;
\draw    (174.78,342.26) -- (183.83,334.73) ;
\draw    (179.95,342.39) -- (189,334.86) ;
\draw    (187,342.14) -- (196.05,334.61) ;
\draw    (192.17,342.27) -- (201.22,334.74) ;
\draw    (197.99,342.27) -- (207.04,334.74) ;
\draw    (203.16,342.14) -- (212.21,334.61) ;
\draw    (208.33,342.27) -- (217.38,334.74) ;
\draw    (214.15,342.27) -- (223.2,334.74) ;
\draw    (218.68,342.75) -- (227.73,335.22) ;
\draw    (223.85,342.88) -- (232.9,335.35) ;
\draw    (229.67,342.88) -- (238.72,335.35) ;
\draw    (234.84,342.75) -- (243.89,335.22) ;
\draw    (240.01,342.88) -- (249.06,335.35) ;
\draw    (245.83,342.88) -- (254.88,335.35) ;
\draw    (146.9,311.25) -- (76,239) ;
\draw [shift={(149,313.39)}, rotate = 225.54] [fill={rgb, 255:red, 0; green, 0; blue, 0 }  ][line width=0.08]  [draw opacity=0] (8.93,-4.29) -- (0,0) -- (8.93,4.29) -- cycle    ;
\draw [color={rgb, 255:red, 255; green, 0; blue, 0 }  ,draw opacity=1 ]   (163.87,332.86) .. controls (188.2,323.52) and (242.2,303.52) .. (225.2,282.52) .. controls (208.2,261.52) and (177.2,309.52) .. (163.87,332.86) -- cycle ;
\draw [color={rgb, 255:red, 0; green, 117; blue, 255 }  ,draw opacity=1 ]   (164,330.23) .. controls (155.33,311.5) and (123.33,286.89) .. (115.33,301.89) .. controls (107.33,316.89) and (143.33,331.89) .. (164,330.23) -- cycle ;
\draw  [fill={rgb, 255:red, 128; green, 128; blue, 128 }  ,fill opacity=1 ] (173,325.17) -- (169.96,335.29) -- (158.04,335.29) -- (155,325.17) -- cycle ;
\draw  [fill={rgb, 255:red, 128; green, 128; blue, 128 }  ,fill opacity=1 ] (156.54,321.47) -- (171.2,321.47) -- (171.2,325.17) -- (156.54,325.17) -- cycle ;
\draw  [fill={rgb, 255:red, 128; green, 128; blue, 128 }  ,fill opacity=1 ] (156.54,319.82) .. controls (156.54,318.91) and (157.28,318.18) .. (158.19,318.18) -- (169.55,318.18) .. controls (170.46,318.18) and (171.2,318.91) .. (171.2,319.82) -- (171.2,321.47) .. controls (171.2,321.47) and (171.2,321.47) .. (171.2,321.47) -- (156.54,321.47) .. controls (156.54,321.47) and (156.54,321.47) .. (156.54,321.47) -- cycle ;
\draw  [fill={rgb, 255:red, 128; green, 128; blue, 128 }  ,fill opacity=1 ] (160.14,321.47) -- (163.87,321.47) -- (163.87,318.18) -- (160.14,318.18) -- cycle ;
\draw  [fill={rgb, 255:red, 128; green, 128; blue, 128 }  ,fill opacity=1 ] (163.87,321.47) -- (167.6,321.47) -- (167.6,318.18) -- (163.87,318.18) -- cycle ;
\draw [fill={rgb, 255:red, 128; green, 128; blue, 128 }  ,fill opacity=1 ][line width=2.25]    (163.87,318.18) -- (163.87,315.39) ;
\draw [fill={rgb, 255:red, 128; green, 128; blue, 128 }  ,fill opacity=1 ]   (163.87,325.17) -- (163.87,332.86) ;
\draw [fill={rgb, 255:red, 128; green, 128; blue, 128 }  ,fill opacity=1 ]   (163.87,332.86) -- (161.69,335.39) ;
\draw [fill={rgb, 255:red, 128; green, 128; blue, 128 }  ,fill opacity=1 ]   (163.87,332.86) -- (166.31,335.14) ;

\draw    (166.67,150.12) -- (86.1,106.47) ;
\draw [shift={(83.47,105.04)}, rotate = 28.45] [fill={rgb, 255:red, 0; green, 0; blue, 0 }  ][line width=0.08]  [draw opacity=0] (8.93,-4.29) -- (0,0) -- (8.93,4.29) -- cycle    ;
\draw    (144.36,320.07) -- (85.81,291.38) ;
\draw [shift={(83.11,290.06)}, rotate = 26.1] [fill={rgb, 255:red, 0; green, 0; blue, 0 }  ][line width=0.08]  [draw opacity=0] (8.93,-4.29) -- (0,0) -- (8.93,4.29) -- cycle    ;

\draw (115.01,161.39) node [anchor=north west][inner sep=0.75pt]   [align=left] {Ocean surface};
\draw (116.01,346) node [anchor=north west][inner sep=0.75pt]   [align=left] {Ocean surface};
\draw (189.01,43) node [anchor=north west][inner sep=0.75pt]  [color={rgb, 255:red, 255; green, 0; blue, 0 }  ,opacity=1 ] [align=left] {\begin{minipage}[lt]{46.95pt}\setlength\topsep{0pt}
\begin{center}
Forward \\scattering
\end{center}

\end{minipage}};
\draw (34.01,190) node [anchor=north west][inner sep=0.75pt]   [align=left] {GNSS};
\draw (37.01,7) node [anchor=north west][inner sep=0.75pt]   [align=left] {GNSS};
\draw (6.01,65) node [anchor=north west][inner sep=0.75pt]   [align=left] {GNSS-R};
\draw (8.01,248) node [anchor=north west][inner sep=0.75pt]   [align=left] {GNSS-R};
\draw (25.01,317) node [anchor=north west][inner sep=0.75pt]   [align=left] {\textcolor[rgb]{0,0.46,1}{Backscattering}};
\draw (31.01,130) node [anchor=north west][inner sep=0.75pt]  [color={rgb, 255:red, 0; green, 117; blue, 255 }  ,opacity=1 ] [align=left] {Backscattering};
\draw (183.01,236) node [anchor=north west][inner sep=0.75pt]   [align=left] {\begin{minipage}[lt]{46.95pt}\setlength\topsep{0pt}
\begin{center}
\textcolor[rgb]{1,0,0}{Forward }\\\textcolor[rgb]{1,0,0}{scattering}
\end{center}

\end{minipage}};

\end{tikzpicture}

%% file: Figures/Tikz/backscatterReflection.tex
\tikzset{
pattern size/.store in=\mcSize, 
pattern size = 5pt,
pattern thickness/.store in=\mcThickness, 
pattern thickness = 0.3pt,
pattern radius/.store in=\mcRadius, 
pattern radius = 1pt}
\makeatletter
\pgfutil@ifundefined{pgf@pattern@name@_sq7c5pepk}{
\pgfdeclarepatternformonly[\mcThickness,\mcSize]{_sq7c5pepk}
{\pgfqpoint{0pt}{-\mcThickness}}
{\pgfpoint{\mcSize}{\mcSize}}
{\pgfpoint{\mcSize}{\mcSize}}
{
\pgfsetcolor{\tikz@pattern@color}
\pgfsetlinewidth{\mcThickness}
\pgfpathmoveto{\pgfqpoint{0pt}{\mcSize}}
\pgfpathlineto{\pgfpoint{\mcSize+\mcThickness}{-\mcThickness}}
\pgfusepath{stroke}
}}
\makeatother

\tikzset{
pattern size/.store in=\mcSize, 
pattern size = 5pt,
pattern thickness/.store in=\mcThickness, 
pattern thickness = 0.3pt,
pattern radius/.store in=\mcRadius, 
pattern radius = 1pt}
\makeatletter
\pgfutil@ifundefined{pgf@pattern@name@_lcmj04asz}{
\pgfdeclarepatternformonly[\mcThickness,\mcSize]{_lcmj04asz}
{\pgfqpoint{0pt}{0pt}}
{\pgfpoint{\mcSize+\mcThickness}{\mcSize+\mcThickness}}
{\pgfpoint{\mcSize}{\mcSize}}
{
\pgfsetcolor{\tikz@pattern@color}
\pgfsetlinewidth{\mcThickness}
\pgfpathmoveto{\pgfqpoint{0pt}{0pt}}
\pgfpathlineto{\pgfpoint{\mcSize+\mcThickness}{\mcSize+\mcThickness}}
\pgfusepath{stroke}
}}
\makeatother

\tikzset{
pattern size/.store in=\mcSize, 
pattern size = 5pt,
pattern thickness/.store in=\mcThickness, 
pattern thickness = 0.3pt,
pattern radius/.store in=\mcRadius, 
pattern radius = 1pt}
\makeatletter
\pgfutil@ifundefined{pgf@pattern@name@_mjhmnkwgp}{
\pgfdeclarepatternformonly[\mcThickness,\mcSize]{_mjhmnkwgp}
{\pgfqpoint{0pt}{0pt}}
{\pgfpoint{\mcSize+\mcThickness}{\mcSize+\mcThickness}}
{\pgfpoint{\mcSize}{\mcSize}}
{
\pgfsetcolor{\tikz@pattern@color}
\pgfsetlinewidth{\mcThickness}
\pgfpathmoveto{\pgfqpoint{0pt}{0pt}}
\pgfpathlineto{\pgfpoint{\mcSize+\mcThickness}{\mcSize+\mcThickness}}
\pgfusepath{stroke}
}}
\makeatother

\tikzset{
pattern size/.store in=\mcSize, 
pattern size = 5pt,
pattern thickness/.store in=\mcThickness, 
pattern thickness = 0.3pt,
pattern radius/.store in=\mcRadius, 
pattern radius = 1pt}
\makeatletter
\pgfutil@ifundefined{pgf@pattern@name@_viszc8evb}{
\pgfdeclarepatternformonly[\mcThickness,\mcSize]{_viszc8evb}
{\pgfqpoint{0pt}{-\mcThickness}}
{\pgfpoint{\mcSize}{\mcSize}}
{\pgfpoint{\mcSize}{\mcSize}}
{
\pgfsetcolor{\tikz@pattern@color}
\pgfsetlinewidth{\mcThickness}
\pgfpathmoveto{\pgfqpoint{0pt}{\mcSize}}
\pgfpathlineto{\pgfpoint{\mcSize+\mcThickness}{-\mcThickness}}
\pgfusepath{stroke}
}}
\makeatother
\tikzset{every picture/.style={line width=0.75pt}} %

\begin{tikzpicture}[x=0.75pt,y=0.75pt,yscale=-1,xscale=1]

\draw  [draw opacity=0] (132.67,200.33) .. controls (156.45,174.56) and (193.42,158) .. (234.93,158) .. controls (277.35,158) and (315.02,175.29) .. (338.74,202.04) -- (234.93,268.5) -- cycle ; \draw  [color={rgb, 255:red, 128; green, 128; blue, 128 }  ,draw opacity=1 ] (132.67,200.33) .. controls (156.45,174.56) and (193.42,158) .. (234.93,158) .. controls (277.35,158) and (315.02,175.29) .. (338.74,202.04) ;  
\draw [color={rgb, 255:red, 255; green, 0; blue, 0 }  ,draw opacity=0.4 ]   (250.04,182.8) -- (362.86,61.29) ;
\draw [shift={(248,185)}, rotate = 312.87] [fill={rgb, 255:red, 255; green, 0; blue, 0 }  ,fill opacity=0.4 ][line width=0.08]  [draw opacity=0] (8.93,-4.29) -- (0,0) -- (8.93,4.29) -- cycle    ;
\draw  [pattern=_sq7c5pepk,pattern size=6pt,pattern thickness=0.75pt,pattern radius=0pt, pattern color={rgb, 255:red, 155; green, 155; blue, 155}] (393.64,34.3) -- (404.95,33.29) -- (407.86,51.98) -- (396.55,53) -- cycle ;
\draw  [pattern=_lcmj04asz,pattern size=6pt,pattern thickness=0.75pt,pattern radius=0pt, pattern color={rgb, 255:red, 155; green, 155; blue, 155}] (383.54,35.22) -- (393.64,34.3) -- (396.55,53) -- (386.45,53.91) -- cycle ;
\draw  [pattern=_mjhmnkwgp,pattern size=6pt,pattern thickness=0.75pt,pattern radius=0pt, pattern color={rgb, 255:red, 155; green, 155; blue, 155}] (347.73,39.19) -- (352.67,38.75) -- (354.81,52.5) -- (349.87,52.94) -- cycle ;
\draw  [pattern=_viszc8evb,pattern size=6pt,pattern thickness=0.75pt,pattern radius=0pt, pattern color={rgb, 255:red, 155; green, 155; blue, 155}] (352.67,38.75) -- (358.77,38.2) -- (360.91,51.95) -- (354.81,52.5) -- cycle ;
\draw   (378.31,42.18) -- (373.23,56.07) -- (368.94,48.42) -- (374.01,34.53) -- cycle ;
\draw    (362.8,48.76) -- (368.94,48.42) ;
\draw    (367.87,34.86) -- (374.01,34.53) ;
\draw    (367.37,56.18) -- (373.23,56.07) ;
\draw    (367.87,34.86) -- (374.01,34.53) ;
\draw    (362.8,48.76) -- (367.87,34.86) ;
\draw [line width=1.5]    (385.12,65.67) -- (377.94,59.32) ;
\draw [line width=1.5]    (370.7,56.07) -- (377.94,59.32) ;
\draw    (375.87,43.76) -- (384.04,37.96) ;
\draw    (375.87,43.76) -- (385.97,50.92) ;
\draw    (359.02,40.59) -- (364.41,44.3) ;
\draw    (360.76,50.07) -- (363.55,46.83) ;
\draw    (384.15,68.81) -- (385.12,65.67) ;
\draw    (365.92,53.93) -- (372.06,53.6) ;
\draw    (362.8,48.76) -- (367.37,56.18) ;
\draw  [draw opacity=0][fill={rgb, 255:red, 255; green, 255; blue, 255 }  ,fill opacity=1 ] (363.72,51.56) .. controls (364.45,50.46) and (366.63,50.53) .. (368.65,51.74) .. controls (370.67,52.95) and (371.79,54.85) .. (371.23,56.05) -- (367.42,53.9) -- cycle ; \draw   (363.72,51.56) .. controls (364.45,50.46) and (366.63,50.53) .. (368.65,51.74) .. controls (370.67,52.95) and (371.79,54.85) .. (371.23,56.05) ;  
\draw  [fill={rgb, 255:red, 255; green, 255; blue, 255 }  ,fill opacity=1 ] (363.63,51.7) .. controls (363.89,51.21) and (365.8,51.8) .. (367.9,53.02) .. controls (369.99,54.23) and (371.48,55.61) .. (371.21,56.09) .. controls (370.95,56.58) and (369.04,55.99) .. (366.94,54.77) .. controls (364.85,53.56) and (363.36,52.18) .. (363.63,51.7) -- cycle ;
\draw    (367.42,53.9) -- (367.9,53.02) ;
\draw [shift={(367.42,53.9)}, rotate = 298.54] [color={rgb, 255:red, 0; green, 0; blue, 0 }  ][fill={rgb, 255:red, 0; green, 0; blue, 0 }  ][line width=0.75]      (0, 0) circle [x radius= 3.35, y radius= 3.35]   ;

\draw  [fill={rgb, 255:red, 74; green, 74; blue, 74 }  ,fill opacity=1 ] (316.52,99.26) -- (304.77,108.27) -- (310.13,111.36) -- (321.88,102.36) -- cycle ;
\draw    (328.33,103.38) -- (337.41,100.43) ;
\draw    (328.98,105.93) -- (337.38,104.78) ;
\draw    (321.11,99.01) -- (324.7,93.29) ;
\draw    (322.46,99.79) -- (325.18,96.86) ;
\draw  [fill={rgb, 255:red, 155; green, 155; blue, 155 }  ,fill opacity=1 ] (321.11,99.01) -- (309.24,107.87) -- (316.96,113.04) -- (328.82,104.18) -- cycle ;
\draw  [fill={rgb, 255:red, 155; green, 155; blue, 155 }  ,fill opacity=1 ] (317.1,113.05) -- (328.82,104.18) -- (328.4,106.89) -- (316.68,115.77) -- cycle ;
\draw  [fill={rgb, 255:red, 155; green, 155; blue, 155 }  ,fill opacity=1 ] (317.1,113.06) -- (309.41,107.85) -- (308.8,110.83) -- (316.5,116.03) -- cycle ;
\draw  [fill={rgb, 255:red, 0; green, 0; blue, 0 }  ,fill opacity=1 ] (308.67,110.95) .. controls (309.31,111.81) and (310.48,112.68) .. (311.29,112.91) .. controls (312.1,113.14) and (312.23,112.63) .. (311.6,111.78) .. controls (310.96,110.92) and (309.78,110.04) .. (308.98,109.82) .. controls (308.17,109.59) and (308.03,110.1) .. (308.67,110.95) -- cycle ;
\draw  [draw opacity=0] (313.35,112) .. controls (313.7,111.79) and (313.23,110.94) .. (312.32,110.1) .. controls (311.4,109.26) and (310.38,108.75) .. (310.04,108.96) .. controls (310.04,108.96) and (310.04,108.96) .. (310.04,108.96) -- (311.7,110.48) -- cycle ; \draw   (313.35,112) .. controls (313.7,111.79) and (313.23,110.94) .. (312.32,110.1) .. controls (311.4,109.26) and (310.38,108.75) .. (310.04,108.96) .. controls (310.04,108.96) and (310.04,108.96) .. (310.04,108.96) ;  
\draw    (310.04,108.96) -- (308.46,109.74) ;
\draw    (313.36,112) -- (311.81,112.99) ;

\draw  [fill={rgb, 255:red, 74; green, 74; blue, 74 }  ,fill opacity=1 ] (328.42,106.77) -- (316.68,115.77) -- (320.5,118.45) -- (332.25,109.45) -- cycle ;

\draw [color={rgb, 255:red, 0; green, 0; blue, 0 }  ,draw opacity=0.25 ] [dash pattern={on 3.75pt off 3pt on 7.5pt off 1.5pt}]  (238.2,166.24) -- (362.86,61.29) ;
\draw  [dash pattern={on 4.5pt off 4.5pt}] (200.5,185) .. controls (200.5,174.37) and (221.77,165.75) .. (248,165.75) .. controls (274.23,165.75) and (295.5,174.37) .. (295.5,185) .. controls (295.5,195.63) and (274.23,204.25) .. (248,204.25) .. controls (221.77,204.25) and (200.5,195.63) .. (200.5,185) -- cycle ;
\draw [color={rgb, 255:red, 255; green, 0; blue, 0 }  ,draw opacity=0.5 ][line width=1.5]  [dash pattern={on 3.75pt off 3pt on 7.5pt off 1.5pt}]  (362.86,61.29) -- (200.5,185) ;
\draw [color={rgb, 255:red, 0; green, 0; blue, 0 }  ,draw opacity=0.25 ] [dash pattern={on 3.75pt off 3pt on 7.5pt off 1.5pt}]  (362.86,61.29) -- (295.5,185) ;
\draw [color={rgb, 255:red, 0; green, 0; blue, 0 }  ,draw opacity=0.25 ] [dash pattern={on 3.75pt off 3pt on 7.5pt off 1.5pt}]  (362.86,61.29) -- (217,197.84) ;
\draw [color={rgb, 255:red, 0; green, 0; blue, 0 }  ,draw opacity=0.25 ] [dash pattern={on 3.75pt off 3pt on 7.5pt off 1.5pt}]  (362.86,61.29) -- (261,202.84) ;
\draw [color={rgb, 255:red, 0; green, 0; blue, 255 }  ,draw opacity=0.4 ]   (248,182) -- (309.43,115.73) ;
\draw [shift={(311.47,113.52)}, rotate = 132.83] [fill={rgb, 255:red, 0; green, 0; blue, 255 }  ,fill opacity=0.4 ][line width=0.08]  [draw opacity=0] (8.93,-4.29) -- (0,0) -- (8.93,4.29) -- cycle    ;
\draw  [draw opacity=0] (261.3,145.29) .. controls (260.08,143.62) and (258.8,142.01) .. (257.48,140.47) -- (200.5,185) -- cycle ; \draw   (261.3,145.29) .. controls (260.08,143.62) and (258.8,142.01) .. (257.48,140.47) ;  
\draw    (262.99,147.77) -- (267.64,154.59) ;
\draw [shift={(261.3,145.29)}, rotate = 55.68] [fill={rgb, 255:red, 0; green, 0; blue, 0 }  ][line width=0.08]  [draw opacity=0] (7.14,-3.43) -- (0,0) -- (7.14,3.43) -- cycle    ;
\draw    (255.26,138.45) -- (248,131.83) ;
\draw [shift={(257.48,140.47)}, rotate = 222.34] [fill={rgb, 255:red, 0; green, 0; blue, 0 }  ][line width=0.08]  [draw opacity=0] (7.14,-3.43) -- (0,0) -- (7.14,3.43) -- cycle    ;
\draw [color={rgb, 255:red, 155; green, 155; blue, 155 }  ,draw opacity=1 ]   (248,93.29) -- (248,185) ;
\draw [shift={(248,90.29)}, rotate = 90] [fill={rgb, 255:red, 155; green, 155; blue, 155 }  ,fill opacity=1 ][line width=0.08]  [draw opacity=0] (8.93,-4.29) -- (0,0) -- (8.93,4.29) -- cycle    ;
\draw [color={rgb, 255:red, 0; green, 0; blue, 255 }  ,draw opacity=0.5 ][line width=1.5]  [dash pattern={on 3.75pt off 3pt on 7.5pt off 1.5pt}]  (311.47,113.52) -- (200.5,185) ;

\draw (231.23,117.26) node [anchor=north west][inner sep=0.75pt]   [align=left] {$\displaystyle \beta $};
\draw (235,73) node [anchor=north west][inner sep=0.75pt]   [align=left] {$\displaystyle \hat{n}$};
\draw (296,39) node [anchor=north west][inner sep=0.75pt]  [color={rgb, 255:red, 0; green, 0; blue, 0 }  ,opacity=1 ] [align=left] {GNSS};
\draw (345.38,110.78) node [anchor=north west][inner sep=0.75pt]  [color={rgb, 255:red, 0; green, 0; blue, 0 }  ,opacity=1 ] [align=left] {GNSS-R};
\draw (224,211) node [anchor=north west][inner sep=0.75pt]   [align=left] {BRP};

\end{tikzpicture}

%% file: Chapters/8_LinkBudget.tex
\label{sec:LinkBudget}
    The link-budget maps the bistatic reflection geometry of \cref{sec:reflection}, the receiver antenna gain of \cref{sec:AntennaModel}, and the target scattering models of \cref{sec:OceanModel,sec:ship} onto a received signal power and thus a detectability statement. The specular and the backscatter reflection case use the same formulation, the cases differ only in the evaluated reflection geometry. The \ac{RCS}, denoted $\sigma$, is supplied by a single target model whose coherent, quasi-specular, and Bragg contributions are governed by that geometry (\cref{sec:OceanModel}).

\subsection{Bistatic Radar Equation}
    The received power at the \ac{GNSS-R} receiver is computed with the bistatic radar equation:
    \begin{equation}
        P_\mathrm{Rx} = \frac{P_\mathrm{\acs{EIRP}}\, G_\mathrm{RxS}\, \lambda^2\, \sigma_\bullet}{\left(4\pi\right)^3 \left\lVert\bm{r}_\mathrm{TxS}\right\rVert_2^2\, \left\lVert\bm{r}_\mathrm{SRx}\right\rVert_2^2\, L_\mathrm{Rx}}
        \label{eq:bistaticRadar}
    \end{equation}
    where $P_\mathrm{\acs{EIRP}}$ is the transmitter \acf{EIRP} of the specific \ac{GNSS} constellation and frequency band (see~\cref{tab:GNSSTransmitters}), $G_\mathrm{RxS}$ is the receiver antenna gain evaluated along the look direction from the receiver to the reflection point $\bm{r}_\mathrm{S}$, expressed in the antenna frame as described in \cref{sec:AntennaModel}, $\lambda$ is the carrier wavelength, and $\sigma_\bullet$ is the bistatic \ac{RCS} of the target, either $\sigma_\mathrm{ocean}$ from \cref{eq:oceanRcs} or $\sigma_\mathrm{ship}$ from \cref{eq:shipRcs}. The transmitter-to-surface and surface-to-receiver ranges are denoted $\left\lVert\bm{r}_\mathrm{TxS}\right\rVert_2$ and $\left\lVert\bm{r}_\mathrm{SRx}\right\rVert_2$. $L_\mathrm{Rx}$ collects the receiver-side losses.

    In logarithmic form, \cref{eq:bistaticRadar} becomes the link-budget chain \cref{eq:linkBudgetChain}, where the losses are subtracted:
    \begin{align}
        P_\mathrm{Rx}\left[\si{\decibel}\right] =&  P_\mathrm{\acs{EIRP}}\left[\si{\decibel}\right] + G_\mathrm{RxS}\left[\si{\decibel}\right]
        - L_\mathrm{\acs{FSPL}}\left[\si{\decibel}\right] \label{eq:linkBudgetChain} \\
        &- L_\mathrm{ocean}\left[\si{\decibel}\right] - L_\mathrm{Rx}\left[\si{\decibel}\right] \notag
    \end{align}
     The signal travels two paths, from the transmitter to the surface and from the surface to the receiver. The \acf{FSPL} is the product of the one-way \acsp{FSPL} of both paths. It is calculated as follows:
    \begin{equation}
        L_\mathrm{\acs{FSPL}} =
        \frac{\left(4 \pi\right)^4 \left\lVert\bm{r}_\mathrm{TxS}\right\rVert_2^2 \cdot \left\lVert\bm{r}_\mathrm{SRx}\right\rVert_2^2}{\lambda^4}
        \label{eq:fspl}
    \end{equation}
    In [\si{\decibel}] the \ac{FSPL} is calculated as follows:
    \begin{equation}
        L_\mathrm{\acs{FSPL}}\left[\si{\decibel}\right] = 10 \, \log_{10}{\left(L_\mathrm{\acs{FSPL}}\right)}
        \label{eq:fsplDb}
    \end{equation}
    The product form of \cref{eq:fspl} reflects that the scattering surface re-radiates the intercepted power as a new source.

    The scattering at the ocean surface is expressed as the equivalent loss shown below:
    \begin{equation}
        L_\mathrm{ocean}\left[\si{\decibel}\right] = 10 \, \log_{10}\left(\frac{\lambda^2}{4\pi\,\sigma_\mathrm{ocean}}\right)
        \label{eq:oceanLoss}
    \end{equation}
    With this identification, \cref{eq:linkBudgetChain} is algebraically identical to \cref{eq:bistaticRadar}. For the ship, $\sigma_\mathrm{ship}$ replaces $\sigma_\mathrm{ocean}$ in \cref{eq:oceanLoss}. $L_\mathrm{\acs{FSPL}}$ treats the reflection point as a point source and therefore overstates the loss of an extended scatterer. $L_\mathrm{ocean}$ \cref{eq:oceanLoss} corrects this overstatement and becomes negative for $\sigma_\mathrm{ocean} > \lambda^2 / \left(4 \pi\right)$. This is the case for an area-extensive ocean return, whose \ac{RCS} grows with the illuminated area (see~\cref{sec:clutterArea}). Both terms, $L_\mathrm{\acs{FSPL}}$ and $L_\mathrm{ocean}$, are therefore only meaningful together. 
    The receiver-side loss term $L_\mathrm{Rx}$ is composed of the contributions $L_\mathrm{sys}$ and $L_\mathrm{pol}$:
    \begin{equation}
        \begin{split}
            L_\mathrm{Rx}
            &= L_\mathrm{sys}\,L_\mathrm{pol} \\
            L_\mathrm{Rx}\left[\si{\decibel}\right] &= 10\,\log_{10}\left(L_\mathrm{sys}\right) + 10\,\log_{10}\left(L_\mathrm{pol}\right)
        \end{split}\label{eq:losses}
    \end{equation}
    In \cref{eq:losses}, $L_\mathrm{sys}$ represents the geometry-independent implementation losses of the \ac{GNSS-R} receiver, such as feedline, connector, and filter losses. $L_\mathrm{pol}$ accounts for the residual polarization mismatch between the wave arriving along $\bm{r}_\mathrm{SRx}$ and the receiver antenna, whose polarization ellipse deviates from a perfect circle (finite axial ratio) \cite[Ch.~2.12]{balanis2016antenna}. Both losses are user inputs and constant during a simulation (see~\cref{tab:userInputs}).

    The reflection off the ocean reverses the handedness of the \ac{RHCP} \ac{GNSS} signal. This effect and its incidence-angle dependence are modeled by the Fresnel reflectivities of the scattering model (see~\cref{sec:OceanModel} and \cref{fig:permitivity}). $L_\mathrm{pol}$ therefore excludes this effect to avoid counting it twice.

\subsection{Distributed Clutter Area} \label{sec:clutterArea}
    The reflection of a potential ship is modeled as a point-like reflection with a finite \ac{RCS} (see~\cref{sec:ship}). The ocean reflection, in contrast, is area-extensive. Its \ac{RCS} is the product of a \ac{NRCS} and the illuminated surface area (see~\cref{sec:OceanModel}). Since the main lobe is steered toward the specular reflection point $\bm{r}_\mathrm{S}$ or the \ac{BRP} $\bm{r}_\mathrm{B}$, $G_\mathrm{RxS}$ is the peak gain of the steered beam, and projecting its beam solid angle $\Omega_\mathrm{b} \approx 4\pi / G_\mathrm{RxS}$ onto the surface gives the footprint area.
    \begin{equation}
        A_\mathrm{fp} = \frac{4\pi}{G_\mathrm{RxS}}\, \frac{\left\lVert\bm{r}_\mathrm{SRx}\right\rVert_2^2}{\cos{\left(\Theta_\mathrm{out}\right)}}
        \label{eq:footprintArea}
    \end{equation}
    Here, $\Theta_\mathrm{out}$ is the angle of reflection at $\bm{r}_\mathrm{S}$ or $\bm{r}_\mathrm{B}$ (see~\cref{fig:specularReflection}). By default, $A_\mathrm{fp}$ serves as the clutter area, with the antenna gain and reflection geometry held constant across it, and caps the extent of the glistening zone in the ocean model. In addition, the footprint contour where the steered gain stays within $D_\mathrm{fp}$ of its peak (a user input; see~\cref{tab:userInputs}) determines whether a ship lies within the footprint and bounds the patch grid of the optional refinement described below.

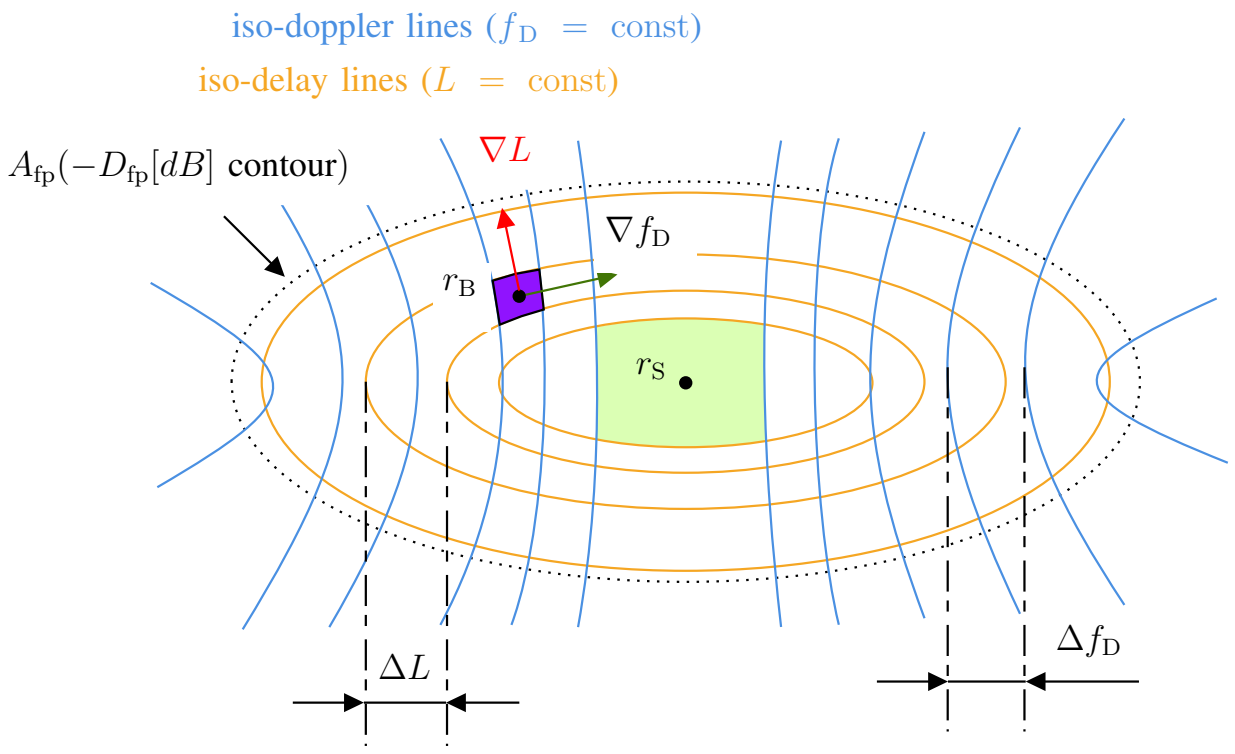
\begin{figure}[tb]
        \centering
        \resizebox{1.0\columnwidth}{!}{
            \input{Figures/Tikz/ResolutionCell}
        }
        \caption{Surface delay-Doppler tiling of the footprint area $A_\mathrm{fp}$, bounded by the $-D_\mathrm{fp}\left[\si{\decibel}\right]$ gain contour. The purple resolution cell at the backscatter point $\bm{r}_\mathrm{B}$ has its area set by the gradients $\nabla L$ and $\nabla f_\mathrm{D}$ \cref{eq:cellArea}. At the specular point $\bm{r}_\mathrm{S}$, $L$ is minimal, so the green cell is the innermost iso-delay ellipse cut by one Doppler bin. This figure is not to scale.}
        \label{fig:resCell}
    \end{figure}

    Two optional, mutually exclusive refinements of the clutter area are available (see~\cref{tab:userInputs}). The first refinement replaces the footprint area $A_\mathrm{fp}$ with the area of one \ac{DDC}. A \ac{GNSS-R} receiver correlates the received signal with a replica of the \ac{GNSS} code at different code delays and Doppler frequencies. Each surface point has its own path length and Doppler frequency. When the path lengths of two surface points differ by more than the length of one code chip, the receiver separates their signals. The same applies when their Doppler frequencies differ by more than one Doppler bin. This divides the footprint into cells (see~\cref{fig:resCell}). The clutter from all other cells falls into different delay or Doppler bins and does not compete with the signal in the cell of the reflection point. Only this cell is evaluated.
    A delay-Doppler cell is derived from two scalar fields on the ocean surface, the total path length $L$ and the Doppler frequency $f_\mathrm{D}$, which depends on the time derivative of the path length, $f_\mathrm{D} = -\dot{L} / \lambda$. Both are defined for every surface point $\bm{r}_\mathrm{X}$, with the surface velocity $\bm{v}_\mathrm{X}^\mathrm{i} = \bm{\omega}_\oplus^\mathrm{i} \times \bm{r}_\mathrm{X}^\mathrm{i}$ caused by Earth's rotation:

    \begin{align}
        L\left(\bm{r}_\mathrm{X}^\mathrm{i}\right) &= \left\lVert\bm{r}_\mathrm{TxX}^\mathrm{i}\right\rVert_2 + \left\lVert\bm{r}_\mathrm{XRx}^\mathrm{i}\right\rVert_2 \\
        \begin{split}
            f_\mathrm{D}\left(\bm{r}_\mathrm{X}^\mathrm{i}\right) &= \frac{1}{\lambda}\Big[\hat{\bm{n}}_\mathrm{TxX}^\mathrm{i} \cdot \left(\bm{v}_\mathrm{Tx}^\mathrm{i} - \bm{v}_\mathrm{X}^\mathrm{i}\right) \\
          &\qquad - \hat{\bm{n}}_\mathrm{XRx}^\mathrm{i} \cdot \left(\bm{v}_\mathrm{Rx}^\mathrm{i} - \bm{v}_\mathrm{X}^\mathrm{i}\right)\Big]
        \end{split}
    \end{align}
    $\bm{v}^{i}_\mathrm{Tx}$ and $\bm{v}^{i}_\mathrm{Rx}$ are the transmitter and receiver velocities.
    Points of constant $L$ form ellipses around the specular point. Points of constant $f_\mathrm{D}$ form approximate hyperbolas, which cross the ellipses (see~\cref{fig:resCell}). One code chip corresponds to the path length step $\Delta L = c / R_\mathrm{chip}$, with chipping rate $R_\mathrm{chip}$ and one Doppler bin corresponding to $\Delta f_\mathrm{D} = 1 / T_\mathrm{coh}$, with the coherent integration time $T_\mathrm{coh}$. Both fields are linearized around $\bm{r}_\mathrm{B}$, and both gradients lie in the local tangent plane. The \ac{DDC} area, $A_\mathrm{cell}$ is calculated as follows:
    \begin{equation}
        A_\mathrm{cell} = \frac{\Delta L \, \Delta f_\mathrm{D}}{\left\lVert \nabla L \times \nabla f_\mathrm{D} \right\rVert_2}
        \label{eq:cellArea}
      \end{equation}
    At the specular point, $\nabla L \to 0$ and \cref{eq:cellArea} diverges. $L$ is minimal there, so the cell around $\bm{r}_\mathrm{S}$ holds all points with $L \leq L(\bm{r}_\mathrm{S}^\mathrm{i}) + \Delta L/2$ and $|f_\mathrm{D} - f_\mathrm{D}(\bm{r}_\mathrm{S}^\mathrm{i})| \leq \Delta f_\mathrm{D}/2$. This is a filled ellipse, cut by one Doppler bin (green in \cref{fig:resCell}). The simulator samples this cell and sums \cref{eq:bistaticRadar} over the samples, each with its own \ac{NRCS}, area, ranges and antenna gain. The coherent term (\cref{sec:OceanModel}) is added once.

    \Cref{eq:cellArea} is a geometric approximation with two simplifications. First, it replaces the ambiguity function of the correlator by a rectangle of one chip by one bin in the delay--Doppler plane. Weighted with the real ambiguity function, the cell area is smaller by a factor of $2/3$ \cite{ZavorotnyVoronovich2000}. Second, each delay--Doppler bin maps to two surface patches \cite{MarchanHernandez2009}. Only the patch at the reflection point is evaluated, which can underestimate the clutter area by up to a factor of two. The two simplifications partly cancel, and the evaluated clutter area is accurate to within about \SI{2}{\decibel}.

    The second refinement (see~\ac{OPI}~in~\cref{tab:userInputs}) improves the default footprint estimate rather than replacing it. It evaluates the default footprint clutter at higher granularity, and applies to both the specular and the backscatter geometry. Unlike the resolution-cell approach, \ac{OPI} does not reduce the effective footprint area. Instead, it explicitly resolves the spatial variation within the footprint. The footprint is divided into a grid of $N_\mathrm{p}$ patches bounded by the $-D_\mathrm{fp}$ gain contour.
    Each patch $p$ has its own transmitter range $\left\lVert\bm{r}_{\mathrm{Tx}p}\right\rVert_2$ and receiver range $\left\lVert\bm{r}_{p\mathrm{Rx}}\right\rVert_2$, \ac{NRCS}, area, and antenna gain $G_p$. The diffuse \ac{RCS} $\sigma_p$ of a patch is the product of its \ac{NRCS} and its area. The received powers of all patches are added. This sum is expressed as an equivalent diffuse \ac{RCS} $\sigma_\mathrm{eq}$ at the reflection point, which is calculated as
    \begin{equation}
        \sigma_\mathrm{eq} = \sum_{p=1}^{N_\mathrm{p}} \sigma_p \,      \frac{G_p}{G_\mathrm{RxS}} \,      \frac{\left\lVert\bm{r}_\mathrm{TxS}\right\rVert_2^2 \left\lVert\bm{r}_\mathrm{SRx}\right\rVert_2^2} {\left\lVert\bm{r}_{\mathrm{Tx}p}\right\rVert_2^2 \left\lVert\bm{r}_{p\mathrm{Rx}}\right\rVert_2^2}
        \label{eq:opg}
    \end{equation}
    \Cref{eq:bistaticRadar} is then used unchanged, with $\sigma_\mathrm{eq}$ as the diffuse ocean \ac{RCS}. The coherent term of \cref{sec:OceanModel} is added at the reflection point. Patches away from the beam center are received with a lower gain, $G_p < G_\mathrm{RxS}$. The patch integration therefore generally gives a smaller clutter power than the default, which applies the peak gain to the whole footprint. The computational cost is $N_\mathrm{p}$ additional link-budget evaluations per reflection.

\subsection{Thermal Noise and Detectability} \label{sec:detectability}
    The power received at the \ac{GNSS-R} satellite is compared against an ideal thermal noise floor at the antenna reference plane. With the equivalent system noise temperature $T_\mathrm{sys}$ and the noise bandwidth $B$, the noise power spectral density $N_0$ and noise power $N$ are:
    \begin{equation}
        N_0 = k_\mathrm{B} T_\mathrm{sys}, \qquad N = k_\mathrm{B} T_\mathrm{sys} B
        \label{eq:noisePower}
    \end{equation}
    where $k_\mathrm{B}$ is the Boltzmann constant (see~\cref{tab:constants}). From these equations, the simulator reports the bandwidth-independent \ac{CN}, $C/N_0 = P_\mathrm{Rx} / N_0$ and the pre-correlation $\mathrm{SNR} = P_\mathrm{Rx}/N$, which excludes any despreading or integration gain. For the ocean, $P_\mathrm{Rx}/N$ is the pre-correlation \ac{SNR} only with the footprint area, which gives the total received ocean power.

    For ship detection, the ship return competes with the ocean clutter received through the same beam, and with the thermal noise. The detectability metric is the \ac{SINR}.
    \begin{equation}
        \mathrm{\acs{SINR}} = \frac{P_\mathrm{Rx,ship}\, G_\mathrm{proc}}{P_\mathrm{Rx,ocean}\, G_\mathrm{proc} + N} \label{eq:sinr}
    \end{equation}
    $P_\mathrm{Rx,ship}$ and $P_\mathrm{Rx,ocean}$ follow from \cref{eq:bistaticRadar} with the respective \ac{RCS} models, and the detection equivalent processing gain $G_\mathrm{proc}$:
    \begin{equation}
        G_\mathrm{proc} = B\, T_\mathrm{coh} \sqrt{M} \label{eq:processingGain}
    \end{equation}
  
    $G_\mathrm{proc}$ is composed of the coherent despreading gain $B\, T_\mathrm{coh}$ and the sensitivity improvement $\sqrt{M}$ from averaging $M$ incoherent looks \cite[Ch. 9]{Groves2013} \cite{6985926}. The $\sqrt{M}$ factor approximates the reduced estimator variance of incoherent averaging. It does not lower the mean noise power. After correlation, one bin holds the ocean power of one \ac{DDC} and the noise $N/G_\mathrm{proc}$. \Cref{eq:sinr} is therefore consistent with the \ac{DDC} area of \cref{sec:clutterArea}. With the footprint area, \cref{eq:sinr} overestimates the clutter. A ship is declared detectable at a given epoch if the \ac{SINR} exceeds the user-defined threshold $\mathrm{\acs{SINR}}_\mathrm{min}$ (\cref{tab:userInputs}).

    \Cref{eq:noisePower,eq:processingGain} assume an ideal, noise-free correlation reference (a clean replica of the transmitted code), so the coherent despreading gain $B\,T_\mathrm{coh}$ is bounded only by the thermal floor $N$.

%% file: Figures/Tikz/ResolutionCell.tex
\tikzset{every picture/.style={line width=0.75pt}} %

\begin{tikzpicture}[x=0.75pt,y=0.75pt,yscale=-1,xscale=1]

\draw  [color={rgb, 255:red, 0; green, 0; blue, 0 }  ,draw opacity=0 ][fill={rgb, 255:red, 219; green, 255; blue, 180 }  ,fill opacity=1 ] (402,167.91) -- (403,220) -- (385.14,222.57) -- (366.93,223) -- (346,221.91) -- (327,219.91) -- (327,168.91) -- (345.9,165.53) -- (366.93,165) -- (384.03,165.5) -- cycle ;
\draw  [color={rgb, 255:red, 245; green, 166; blue, 35 }  ,draw opacity=1 ][fill={rgb, 255:red, 245; green, 166; blue, 35 }  ,fill opacity=0 ] (176,193.5) .. controls (176,146.48) and (261.48,108.36) .. (366.93,108.36) .. controls (472.38,108.36) and (557.86,146.48) .. (557.86,193.5) .. controls (557.86,240.52) and (472.38,278.64) .. (366.93,278.64) .. controls (261.48,278.64) and (176,240.52) .. (176,193.5) -- cycle ;
\draw  [fill={rgb, 255:red, 255; green, 255; blue, 255 }  ,fill opacity=0 ][dash pattern={on 0.84pt off 2.51pt}] (162.43,193.5) .. controls (162.43,143.74) and (253.99,103.39) .. (366.93,103.39) .. controls (479.87,103.39) and (571.43,143.74) .. (571.43,193.5) .. controls (571.43,243.26) and (479.87,283.61) .. (366.93,283.61) .. controls (253.99,283.61) and (162.43,243.26) .. (162.43,193.5) -- cycle ;
\draw  [color={rgb, 255:red, 245; green, 166; blue, 35 }  ,draw opacity=1 ][fill={rgb, 255:red, 0; green, 0; blue, 0 }  ,fill opacity=0 ] (282.86,194) .. controls (282.86,177.98) and (320.5,165) .. (366.93,165) .. controls (413.36,165) and (451,177.98) .. (451,194) .. controls (451,210.02) and (413.36,223) .. (366.93,223) .. controls (320.5,223) and (282.86,210.02) .. (282.86,194) -- cycle ;
\draw  [color={rgb, 255:red, 245; green, 166; blue, 35 }  ,draw opacity=1 ] (222.88,193.5) .. controls (222.88,161.87) and (287.37,136.23) .. (366.93,136.23) .. controls (446.49,136.23) and (510.98,161.87) .. (510.98,193.5) .. controls (510.98,225.13) and (446.49,250.77) .. (366.93,250.77) .. controls (287.37,250.77) and (222.88,225.13) .. (222.88,193.5) -- cycle ;
\draw  [color={rgb, 255:red, 245; green, 166; blue, 35 }  ,draw opacity=1 ] (259.44,193.5) .. controls (259.44,170.86) and (307.56,152.51) .. (366.93,152.51) .. controls (426.29,152.51) and (474.42,170.86) .. (474.42,193.5) .. controls (474.42,216.14) and (426.29,234.49) .. (366.93,234.49) .. controls (307.56,234.49) and (259.44,216.14) .. (259.44,193.5) -- cycle ;
\draw [color={rgb, 255:red, 74; green, 144; blue, 226 }  ,draw opacity=1 ]   (435.86,302.93) .. controls (423.86,253.93) and (418.86,137.93) .. (435.86,83.93) ;
\draw [color={rgb, 255:red, 74; green, 144; blue, 226 }  ,draw opacity=1 ]   (474.44,300) .. controls (441.86,211.93) and (441.86,169.93) .. (474.44,81) ;
\draw [color={rgb, 255:red, 74; green, 144; blue, 226 }  ,draw opacity=1 ]   (564.44,294) .. controls (505.86,204.93) and (503.86,165.93) .. (564.44,75) ;
\draw [color={rgb, 255:red, 74; green, 144; blue, 226 }  ,draw opacity=1 ]   (288.44,303) .. controls (306.86,252.93) and (309.86,139.93) .. (288.44,84) ;
\draw [color={rgb, 255:red, 74; green, 144; blue, 226 }  ,draw opacity=1 ]   (256.44,303) .. controls (293.86,232.93) and (293.86,154.93) .. (256.44,84) ;
\draw [color={rgb, 255:red, 74; green, 144; blue, 226 }  ,draw opacity=1 ]   (167.44,305) .. controls (228.86,204.93) and (225.86,173.93) .. (167.44,86) ;
\draw [color={rgb, 255:red, 74; green, 144; blue, 226 }  ,draw opacity=1 ]   (517.44,298) .. controls (473.86,205.36) and (473.86,169.36) .. (517.44,79) ;
\draw [color={rgb, 255:red, 74; green, 144; blue, 226 }  ,draw opacity=1 ]   (409.86,303.93) .. controls (401.86,233.36) and (397.86,153.36) .. (409.86,84.93) ;
\draw [color={rgb, 255:red, 74; green, 144; blue, 226 }  ,draw opacity=1 ]   (318.44,304) .. controls (330.86,234.36) and (328.86,153.36) .. (318.44,85) ;
\draw [color={rgb, 255:red, 74; green, 144; blue, 226 }  ,draw opacity=1 ]   (206.44,304) .. controls (259,214) and (260,168) .. (206.44,85) ;
\draw  [fill={rgb, 255:red, 0; green, 0; blue, 0 }  ,fill opacity=1 ] (364.43,194) .. controls (364.43,192.62) and (365.55,191.5) .. (366.93,191.5) .. controls (368.31,191.5) and (369.43,192.62) .. (369.43,194) .. controls (369.43,195.38) and (368.31,196.5) .. (366.93,196.5) .. controls (365.55,196.5) and (364.43,195.38) .. (364.43,194) -- cycle ;
\draw  [dash pattern={on 10.5pt off 3pt on 3.75pt off 4.5pt}]  (222.88,193.5) -- (222.88,357.5) ;
\draw  [dash pattern={on 10.5pt off 3pt on 3.75pt off 4.5pt}]  (259.44,193.5) -- (259.44,357.5) ;
\draw [color={rgb, 255:red, 74; green, 144; blue, 226 }  ,draw opacity=1 ]   (129,241) .. controls (199,200) and (199,191) .. (126,149) ;
\draw [color={rgb, 255:red, 74; green, 144; blue, 226 }  ,draw opacity=1 ]   (611,230) .. controls (533.2,198.8) and (533.2,188.8) .. (606,156) ;
\draw    (222,338) -- (259,338) ;
\draw    (190,338) -- (219,338) ;
\draw [shift={(222,338)}, rotate = 180] [fill={rgb, 255:red, 0; green, 0; blue, 0 }  ][line width=0.08]  [draw opacity=0] (8.93,-4.29) -- (0,0) -- (8.93,4.29) -- cycle    ;
\draw    (292,338) -- (262,338) ;
\draw [shift={(259,338)}, rotate = 360] [fill={rgb, 255:red, 0; green, 0; blue, 0 }  ][line width=0.08]  [draw opacity=0] (8.93,-4.29) -- (0,0) -- (8.93,4.29) -- cycle    ;
\draw  [dash pattern={on 10.5pt off 3pt on 3.75pt off 4.5pt}]  (484.88,187) -- (484.88,351) ;
\draw  [dash pattern={on 10.5pt off 3pt on 3.75pt off 4.5pt}]  (519.44,187) -- (519.44,351) ;
\draw    (485,328.5) -- (520,328.5) ;
\draw    (571,328.5) -- (523,328.5) ;
\draw [shift={(520,328.5)}, rotate = 360] [fill={rgb, 255:red, 0; green, 0; blue, 0 }  ][line width=0.08]  [draw opacity=0] (8.93,-4.29) -- (0,0) -- (8.93,4.29) -- cycle    ;
\draw    (453,328.5) -- (482,328.5) ;
\draw [shift={(485,328.5)}, rotate = 180] [fill={rgb, 255:red, 0; green, 0; blue, 0 }  ][line width=0.08]  [draw opacity=0] (8.93,-4.29) -- (0,0) -- (8.93,4.29) -- cycle    ;
\draw    (184.3,144.17) -- (159,119) ;
\draw [shift={(186.43,146.29)}, rotate = 224.85] [fill={rgb, 255:red, 0; green, 0; blue, 0 }  ][line width=0.08]  [draw opacity=0] (8.93,-4.29) -- (0,0) -- (8.93,4.29) -- cycle    ;
\draw  [fill={rgb, 255:red, 144; green, 19; blue, 254 }  ,fill opacity=1 ] (301,143) -- (303,161) -- (293,164) -- (283.2,167.8) -- (280,148) -- (290,145) -- cycle ;
\draw [color={rgb, 255:red, 65; green, 117; blue, 5 }  ,draw opacity=1 ]   (291.93,155) -- (333.27,145.85) ;
\draw [shift={(336.2,145.2)}, rotate = 167.52] [fill={rgb, 255:red, 65; green, 117; blue, 5 }  ,fill opacity=1 ][line width=0.08]  [draw opacity=0] (8.93,-4.29) -- (0,0) -- (8.93,4.29) -- cycle    ;
\draw  [fill={rgb, 255:red, 0; green, 0; blue, 0 }  ,fill opacity=1 ] (289.43,155) .. controls (289.43,153.62) and (290.55,152.5) .. (291.93,152.5) .. controls (293.31,152.5) and (294.43,153.62) .. (294.43,155) .. controls (294.43,156.38) and (293.31,157.5) .. (291.93,157.5) .. controls (290.55,157.5) and (289.43,156.38) .. (289.43,155) -- cycle ;
\draw [color={rgb, 255:red, 255; green, 0; blue, 0 }  ,draw opacity=1 ]   (291.93,152.5) -- (284.81,118.14) ;
\draw [shift={(284.2,115.2)}, rotate = 78.29] [fill={rgb, 255:red, 255; green, 0; blue, 0 }  ,fill opacity=1 ][line width=0.08]  [draw opacity=0] (8.93,-4.29) -- (0,0) -- (8.93,4.29) -- cycle    ;

\draw (161,25.57) node [anchor=north west][inner sep=0.75pt]  [font=\large,color={rgb, 255:red, 74; green, 144; blue, 226 }  ,opacity=1 ] [align=left] {iso-doppler lines ($\displaystyle f\mathrm{_{D}} \ =\ \mathrm{const}$)};
\draw (146,50.07) node [anchor=north west][inner sep=0.75pt]  [font=\large,color={rgb, 255:red, 245; green, 166; blue, 35 }  ,opacity=1 ] [align=left] {iso-delay lines ($\displaystyle L\ =\ \mathrm{const}$)};
\draw (342.93,181.68) node [anchor=north west][inner sep=0.75pt]  [font=\large] [align=left] {$\displaystyle r_{\mathrm{S}}$};
\draw (227,314.57) node [anchor=north west][inner sep=0.75pt]  [font=\large] [align=left] {$\displaystyle \mathrm{\Delta } L$};
\draw (532,301.57) node [anchor=north west][inner sep=0.75pt]  [font=\large] [align=left] {$\displaystyle \mathrm{\Delta } f_{\mathrm{D}}$};
\draw  [color={rgb, 255:red, 255; green, 255; blue, 255 }  ,draw opacity=1 ][fill={rgb, 255:red, 255; green, 255; blue, 255 }  ,fill opacity=1 ]  (57,83.5) -- (253,83.5) -- (253,113.5) -- (57,113.5) -- cycle  ;
\draw (60,87.5) node [anchor=north west][inner sep=0.75pt]  [font=\large] [align=left] {$\displaystyle A_{\mathrm{fp}}( -D_{\mathrm{fp}}[ dB]$ contour$\displaystyle )$};
\draw  [color={rgb, 255:red, 126; green, 211; blue, 33 }  ,draw opacity=0 ][fill={rgb, 255:red, 255; green, 255; blue, 255 }  ,fill opacity=1 ]  (326,113.57) -- (372,113.57) -- (372,144.57) -- (326,144.57) -- cycle  ;
\draw (329,117.57) node [anchor=north west][inner sep=0.75pt]  [font=\large,color={rgb, 255:red, 0; green, 0; blue, 0 }  ,opacity=1 ] [align=left] {$\displaystyle \nabla f_{\mathrm{D}}$};
\draw  [color={rgb, 255:red, 255; green, 255; blue, 255 }  ,draw opacity=0 ][fill={rgb, 255:red, 255; green, 255; blue, 255 }  ,fill opacity=1 ]  (252.96,140) -- (278.96,140) -- (278.96,171) -- (252.96,171) -- cycle  ;
\draw (255.96,144) node [anchor=north west][inner sep=0.75pt]  [font=\large] [align=left] {$\displaystyle r_{\mathrm{B}}$};
\draw  [color={rgb, 255:red, 255; green, 255; blue, 255 }  ,draw opacity=1 ][fill={rgb, 255:red, 255; green, 255; blue, 255 }  ,fill opacity=1 ]  (269,77.57) -- (302,77.57) -- (302,106.57) -- (269,106.57) -- cycle  ;
\draw (272,81.57) node [anchor=north west][inner sep=0.75pt]  [font=\large,color={rgb, 255:red, 255; green, 0; blue, 0 }  ,opacity=1 ] [align=left] {$\displaystyle \nabla L$};

\end{tikzpicture}

%% file: Chapters/9_OceanPhysics.tex
\label{sec:OceanModel}
    The ocean is modeled as a single scattering target parameterized by the sea state, the significant wave height $H_\mathrm{s}$, the wind speed $U_{10}$ at \SI{10}{\meter} height, the wind direction $\theta_\mathrm{w}$, the sea surface temperature $T_\mathrm{sea}$, the salinity $S$, and the inverse wave age $\Omega_\mathrm{c}$ (see~\cref{tab:userInputs}). The model returns the bistatic ocean \ac{RCS}, $\sigma_\mathrm{ocean}$ for every input combination
    \begin{equation}
        \sigma_\mathrm{ocean} = \sigma_\mathrm{coh} + \sigma_\mathrm{GO} + \sigma_\mathrm{Bragg} \label{eq:oceanRcs}
    \end{equation}
    \begin{figure}[htb]
        \centering
        \resizebox{1.0\columnwidth}{!}{
            \input{Figures/Tikz/LinkBudget}
        }
        \caption{Dominant ocean \ac{RCS} terms of \cref{eq:oceanRcs} versus the reflection geometry. The coherent specular spike $\sigma_\mathrm{coh}$ and the diffuse glistening-zone term $\sigma_\mathrm{GO}$ dominate near forward-specular reflection. The Bragg term $\sigma_\mathrm{Bragg}$ dominates near backscatter ($\beta \to 0$). The simulator evaluates $\sigma_\mathrm{Bragg}$ for every geometry.}
        \label{fig:scatteringRegimes}
    \end{figure}
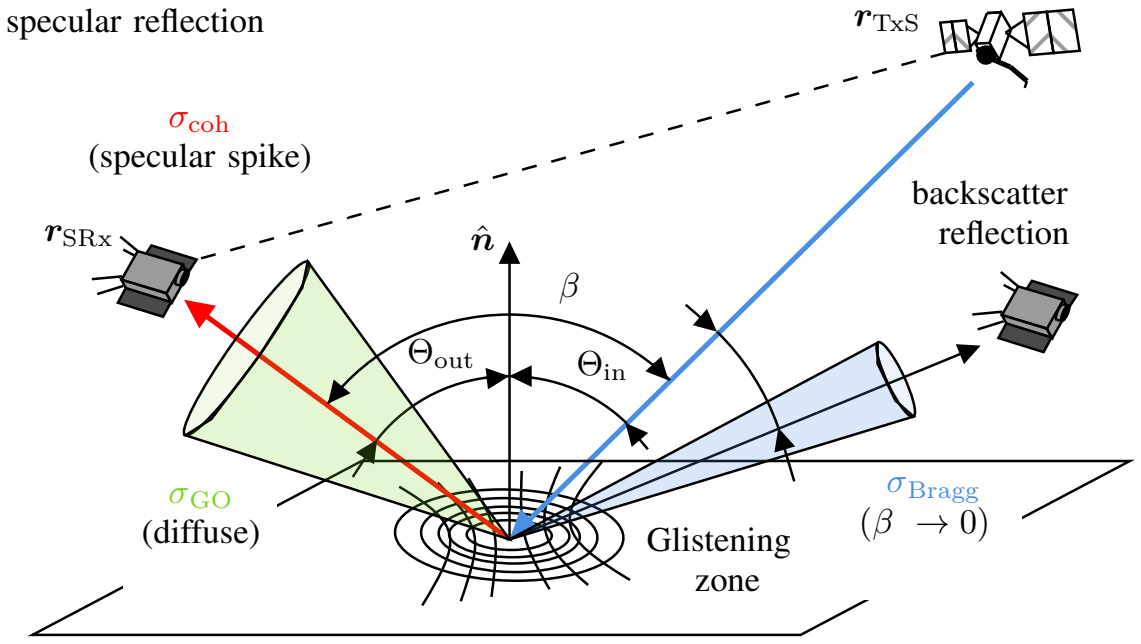
    that is composed of a coherent specular contribution $\sigma_\mathrm{coh}$, an incoherent quasi-specular contribution (\ac{GO} diffuse term) $\sigma_\mathrm{GO}$, and an incoherent Bragg backscatter contribution $\sigma_\mathrm{Bragg}$, as shown in \cref{eq:oceanRcs} and \cref{fig:scatteringRegimes}.
     The term $\sigma_\mathrm{coh}$ contains a range factor, so that \cref{eq:bistaticRadar} gives the coherent path loss over the total path $\left\lVert\bm{r}_\mathrm{TxS}\right\rVert_2 + \left\lVert\bm{r}_\mathrm{SRx}\right\rVert_2$ \cref{eq:twoRayPower} \cite{VoronovichZavorotny2018}. The reflection geometry sets which contribution dominates, so the same model covers the specular and the backscatter cases (\cref{sec:reflection}).

\subsection{Seawater Permittivity and Fresnel Reflectivities} \label{sec:permittivity}
    The complex relative permittivity of seawater, $\epsilon_\mathrm{r} \in \mathbb{C}$, describes how the sea surface responds to an incident electromagnetic field. Its real part represents the energy stored through polarization and largely determines the reflection strength. Its imaginary part represents the energy dissipated within the medium. This loss includes both dielectric relaxation and the ionic conductivity caused by dissolved salts~\cite{KleinSwift1977}.

    The dielectric response of seawater is frequency dependent. The permittivity must therefore be evaluated at the carrier frequency of each \ac{GNSS} band (see~\cref{tab:GNSSTransmitters}) rather than treated as a constant. In the presented simulator, it is computed using the Debye-type model introduced in \cite{KleinSwift1977}. The model is parameterized by the sea-surface temperature $T_\mathrm{sea}$ and salinity $S$ and is applied within its validity ranges of \SIrange{-2}{30}{\celsius} and \SIrange{0}{40}{PSU}.

    From $\epsilon_\mathrm{r}$, the Fresnel reflection coefficients $R_\mathrm{v}$ and $R_\mathrm{h}$ for vertical and horizontal linear polarization follow at the local incidence angle. Since the \ac{GNSS} signal is transmitted \ac{RHCP}, the relevant quantities are the cross-polarized (\acs{RHCP} $\rightarrow$ \acs{LHCP}) and co-polarized (\acs{RHCP} $\rightarrow$ \acs{RHCP}) circular reflection coefficients $R_\mathrm{RL}$ and $R_\mathrm{RR}$, respectively. This follows the sign convention $R_\mathrm{v}(\Theta_\mathrm{in}~=~0)~=~-R_\mathrm{h}(\Theta_\mathrm{in}~=~0)$ of \cite{UlabyMooreFung1982}.

\begin{figure}[htb]
        \centering
        \resizebox{1.0\columnwidth}{!}{
            \input{Figures/Tikz/permitivity}
        }
        \caption{Circular-polarization Fresnel reflectivities of seawater at \acs{GPS}-L1 (\SI{15}{\celsius}, \SI{35}{PSU}). $|R_\mathrm{RR}|^2$ dominates only near grazing incidence.} \label{fig:permitivity}
    \end{figure}
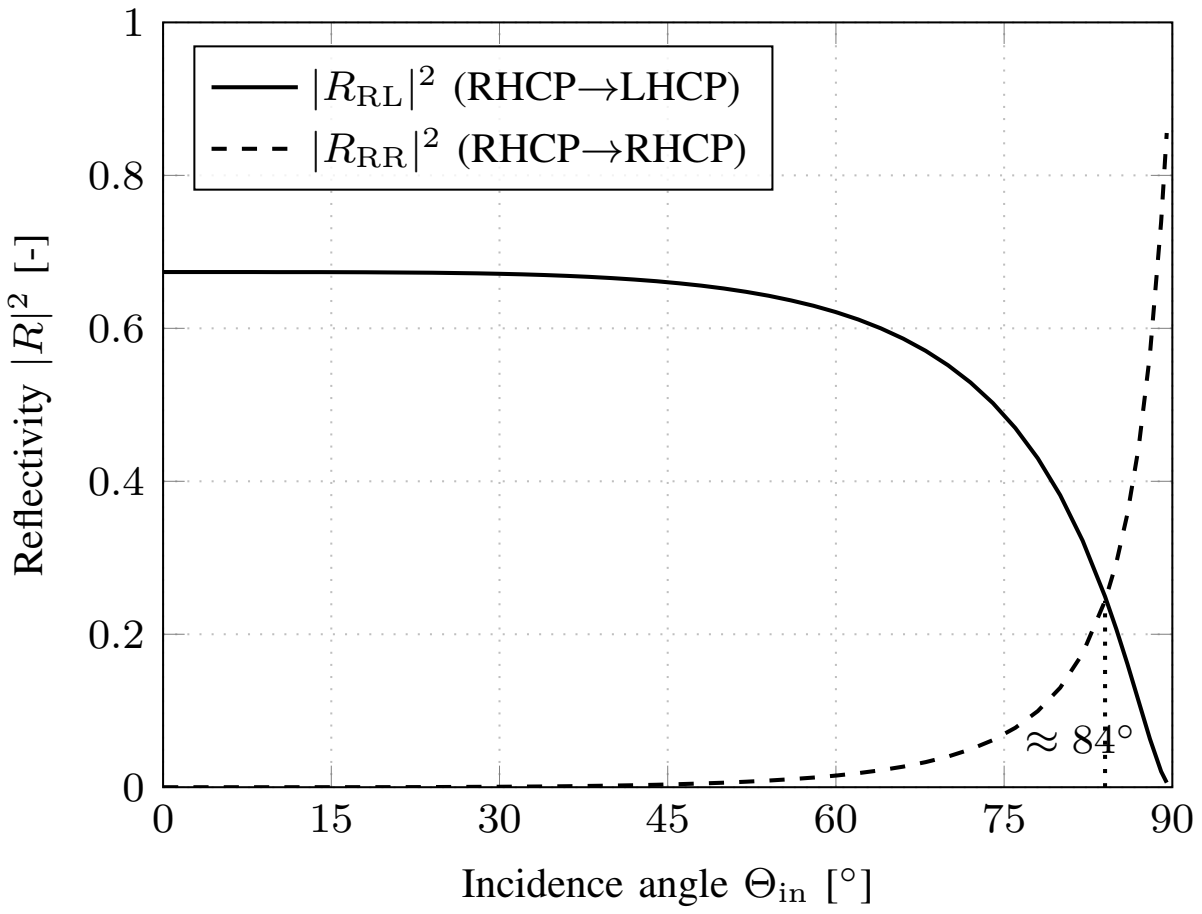

    At low incidence angles the cross-polarized reflectivity $\left|R_\mathrm{RL}\right|^2$ dominates (see~\cref{fig:permitivity}). This is the handedness reversal referred to in \cref{sec:LinkBudget}. At grazing angles $\left|R_\mathrm{RR}\right|^2$ grows as can be seen in \cref{fig:permitivity}. All scattering terms below use $\left|R_\mathrm{RL}\right|^2$, consistent with an \ac{LHCP} receive antenna~\cite{mortonPositionNavigationTiming2020a}.

    \begin{equation}
        R_\mathrm{RL} = \tfrac{1}{2}\left(R_\mathrm{h} - R_\mathrm{v}\right), \qquad
        R_\mathrm{RR} = \tfrac{1}{2}\left(R_\mathrm{h} + R_\mathrm{v}\right) \label{eq:circularFresnel}
    \end{equation}

\subsection{Coherent Specular Reflection \texorpdfstring{$\sigma_\mathrm{coh}$}{sigmaCoh}} \label{sec:coherentReflection}
  For a perfectly smooth surface, the reflection is a mirror reflection from the mean sea surface, at the local incidence angle $\Theta_\mathrm{in} = \beta/2$ set by the bistatic angle $\beta$ between the incoming and outgoing rays (see~\cref{fig:scatteringRegimes}). Expressed as an equivalent cross-section for the bistatic radar equation \cref{eq:bistaticRadar}, the coherent contribution is \cite{VoronovichZavorotny2018}:
  \begin{equation}
      \sigma_\mathrm{coh} = 4\pi \left|R_\mathrm{RL}\right|^2 \left(\frac{\left\lVert\bm{r}_\mathrm{TxS}\right\rVert_2 \left\lVert\bm{r}_\mathrm{SRx}\right\rVert_2}{\left\lVert\bm{r}_\mathrm{TxS}\right\rVert_2 + \left\lVert\bm{r}_\mathrm{SRx}\right\rVert_2}\right)^{\!2} D^2\, e^{-\kappa} \label{eq:coherentRcs}
  \end{equation}
   \Cref{eq:coherentRcs} follows from the image-source model \cite{balanis2016antenna}. A flat mirror creates an image of the transmitter below the surface. The receiver gets the reflected signal from this image over the total path length. For a flat and smooth mirror, the last two factors of \cref{eq:coherentRcs} are equal to one. \Cref{eq:bistaticRadar} then gives the received power in \cref{eq:twoRayPower}.
    \begin{equation}
        \begin{split}
            P_{\mathrm{Rx}}
            &= \frac{
                P_{\mathrm{EIRP}}\,G_{\mathrm{RxS}}\,
                |R_{\mathrm{RL}}|^2
            }{L_{\mathrm{Rx}}} \\
            &\quad \cdot \left(
                \frac{\lambda}{
                    4\pi\left(
                        \lVert\boldsymbol{r}_{\mathrm{TxS}}\rVert_2 + \lVert\boldsymbol{r}_{\mathrm{SRx}}\rVert_2
                    \right)
                }
            \right)^2
        \end{split} \label{eq:twoRayPower}
    \end{equation}
    For $\left|R_\mathrm{RL}\right|^2 = 1$, $L_\mathrm{\acs{FSPL}}$ \cref{eq:fsplDb} and $L_\mathrm{ocean}$ \cref{eq:oceanLoss} add up to the one-way \ac{FSPL} over the total path length.

    Following the Earth's curvature, the mean surface acts as a convex, diverging mirror that spreads the reflected specular bundle. The divergence factor $D^2 \le 1$ captures this loss in received power:
    \begin{align}
        D^2 &= \left[\left(1 + \frac{2 R_\mathrm{r}}{R_\mathrm{\oplus} \cos{\left(\Theta_\mathrm{in}\right)}}\right)\!\left(1 + \frac{2 R_\mathrm{r} \cos{\left(\Theta_\mathrm{in}\right)}}{R_\mathrm{\oplus}}\right)\right]^{-1} \label{eq:divergenceFactor} 
        \\
        R_\mathrm{r} &=\frac{\left\lVert\bm{r}_\mathrm{TxS}\right\rVert_2 \left\lVert\bm{r}_\mathrm{SRx}\right\rVert_2}{\left\lVert\bm{r}_\mathrm{TxS}\right\rVert_2+\left\lVert\bm{r}_\mathrm{SRx}\right\rVert_2} \notag
    \end{align}

    In \cref{eq:divergenceFactor}, $R_\mathrm{r}$ is the reduced range and $R_\mathrm{\oplus}$ is the Earth radius (see~\cref{tab:constants}). Each bracket gives the spread of the reflected beam in one direction. The first bracket applies in the plane of incidence. The second bracket applies perpendicular to it. At oblique incidence, the two brackets differ. This effect is called astigmatic defocusing. At normal incidence, the two brackets are equal. For a flat Earth ($R_\mathrm{\oplus} \to \infty$), both brackets are equal to one, and $D = 1$. Surface roughness reduces the coherent return further. \Cref{eq:rayleighRoughness} gives this reduction with the Rayleigh factor 
    \begin{equation}
        \kappa = \left(\frac{4\pi\, \sigma_\mathrm{h} \cos{\left(\Theta_\mathrm{in}\right)}}{\lambda}\right)^{\!2} \label{eq:rayleighRoughness}
    \end{equation}

    In \cref{eq:rayleighRoughness}, $\sigma_\mathrm{h}$ denotes the \ac{RMS} surface height, approximated for a Gaussian sea as $\sigma_\mathrm{h} \approx H_\mathrm{s}/4$ (see \cref{tab:userInputs}). The coherent contribution is present only at the specular point, where the facet slope required to reflect the incident signal toward the receiver is zero (\cref{sec:incoherentGO}). Its magnitude is then controlled by the surface-roughness parameter $\kappa$. For typical sea states, $\sigma_\mathrm{h} \gg \lambda$, resulting in a large $\kappa$ and strong suppression of the coherent return. Over very calm water or ice, the coherent contribution can remain dominant at the specular point.

\subsection{Incoherent Quasi-Specular Scattering \texorpdfstring{$\sigma_\mathrm{GO}$}{sigmaGO}}\label{sec:incoherentGO}
    Away from perfectly calm conditions the dominant forward-scattered power originates from the glistening zone, the region around the specular point where tilted wave facets mirror the transmitter into the receiver. With the scattering vector $\bm{q}^\mathrm{t} = \bm{\hat{n}}_\mathrm{SRx}^\mathrm{t} - \bm{\hat{n}}_\mathrm{TxS}^\mathrm{t}$ resolved into East, North and Up components $(q_\mathrm{e}, q_\mathrm{n}, q_\mathrm{z})$ at the specular reflection point $\bm{r}_\mathrm{S}^\mathrm{e}$, the facet slopes $(s_\mathrm{e}, s_\mathrm{n})$ along the East and North axes required for mirror reflection are given by \cref{eq:requiredSlope}:
    \begin{equation}
        s_\mathrm{e} = -\frac{q_\mathrm{e}}{q_\mathrm{z}}, \qquad s_\mathrm{n} = -\frac{q_\mathrm{n}}{q_\mathrm{z}} \label{eq:requiredSlope}
    \end{equation}

    These slopes are rotated into the upwind and crosswind axes $(s_\mathrm{u}, s_\mathrm{c})$. The rotation uses the wind direction $\theta_\mathrm{w}$ (see~\cref{tab:userInputs}). $\theta_\mathrm{w}$ is the direction from which the wind blows, measured clockwise from geographic north. At L-band only the large-scale waves longer than about three carrier wavelengths act as geometric-optics mirrors, while the shorter gravity waves scatter through the Bragg mechanism of \cref{sec:braggBackscatter} \cite{Brown1978}. The facet-slope statistics are therefore drawn from the large-scale part of the spectrum alone, below the two-scale division wavenumber $k_\mathrm{d} = 2\pi/\left(3\lambda\right)$ \cite{ZavorotnyVoronovich2000}. The total large-scale mean-square slope \cref{eq:largeScaleMss} follows from the omnidirectional Elfouhaily elevation spectrum $S(K)$ \cite{Elfouhaily1997} and is split into the upwind $\sigma_\mathrm{u}^2$ and crosswind $\sigma_\mathrm{c}^2$ variances by the Cox-Munk clean-sea anisotropy ratio \cref{eq:goSlopeVariances} \cite{CoxMunk1954}.
    \begin{equation}
        \sigma_\mathrm{u}^2 = s_\mathrm{L}^2\,\frac{a_\mathrm{u}}{a_\mathrm{u}+a_\mathrm{c}}, \qquad \sigma_\mathrm{c}^2 = s_\mathrm{L}^2\,\frac{a_\mathrm{c}}{a_\mathrm{u}+a_\mathrm{c}} \label{eq:goSlopeVariances}
    \end{equation}
    where
    \begin{equation}
        s_\mathrm{L}^2 = \int_0^{k_\mathrm{d}} K^2\, S(K)\, \mathrm{d}K \label{eq:largeScaleMss}
    \end{equation}
    In \cref{eq:goSlopeVariances}, $a_\mathrm{u}$ and $a_\mathrm{c}$ are the clean-sea mean-square slopes that Cox and Munk measured from photographs of sun glitter: $a_\mathrm{u} = 3.16\cdot10^{-3}\, U_{10}$ and $a_\mathrm{c} = 0.003 + 1.92\cdot10^{-3}\, U_{10}$, with $U_{10}$ in \si{\meter\per\second}. These optical values include all wave scales and are too large for L-band \cite{Katzberg2006}. \Cref{eq:goSlopeVariances} therefore uses only their ratio, which sets the upwind/crosswind anisotropy. The magnitude comes from \cref{eq:largeScaleMss}. The probability of encountering the required facet slope is then given by the anisotropic Gaussian slope \ac{PDF} $P(s_\mathrm{u}, s_\mathrm{c})$ with these variances. The quasi-specular \ac{NRCS} then follows the geometric-optics limit of the Kirchhoff approximation \cite{ZavorotnyVoronovich2000}, shown in \cref{eq:goNrcs} where the Fresnel reflectivity is evaluated at the local facet incidence angle $\Theta_\mathrm{in}$.
    \begin{equation}
        \sigma^0_\mathrm{GO} = \pi \left|R_\mathrm{RL}\!\left(\Theta_\mathrm{in}\right)\right|^2 \left(\frac{\left\lVert\bm{q}^\mathrm{t}\right\rVert_2}{q_\mathrm{z}}\right)^{\!4}
        P\!\left(s_\mathrm{u}, s_\mathrm{c}\right) \label{eq:goNrcs}
    \end{equation}
    The corresponding cross-section is $\sigma_\mathrm{GO} = \sigma^0_\mathrm{GO}\, A_\mathrm{gl}$, where the effective glistening-zone area $A_\mathrm{gl}$ follows from linearizing the required facet slope around the specular point, such that $\sigma^0_\mathrm{GO}\!\left(0\right) A_\mathrm{gl}$ reproduces the full surface integral of the geometric-optics return at the specular peak.
    \begin{equation}
        \begin{split}
            A_\mathrm{gl} &= \frac{4 D^2}{P(0,0)} \left(\frac{\left\lVert\bm{r}_\mathrm{TxS}\right\rVert_2 \left\lVert\bm{r}_\mathrm{SRx}\right\rVert_2}{\left\lVert\bm{r}_\mathrm{TxS}\right\rVert_2+\left\lVert\bm{r}_\mathrm{SRx}\right\rVert_2}\right)^{\!2} \\
            &= 8\pi \sigma_\mathrm{u} \sigma_\mathrm{c} D^2 \left(\frac{\left\lVert\bm{r}_\mathrm{TxS}\right\rVert_2 \left\lVert\bm{r}_\mathrm{SRx}\right\rVert_2}{\left\lVert\bm{r}_\mathrm{TxS}\right\rVert_2+\left\lVert\bm{r}_\mathrm{SRx}\right\rVert_2}\right)^{\!2} \label{eq:glisteningArea}
        \end{split}
    \end{equation}

    The glistening area is capped by the illuminated area supplied by the link budget (\cref{sec:clutterArea}), such that a narrow antenna beam does not collect power from beyond its footprint.

\subsection{Bragg Scattering \texorpdfstring{$\sigma_\mathrm{Bragg}$}{sigmaBragg}}\label{sec:braggBackscatter}
    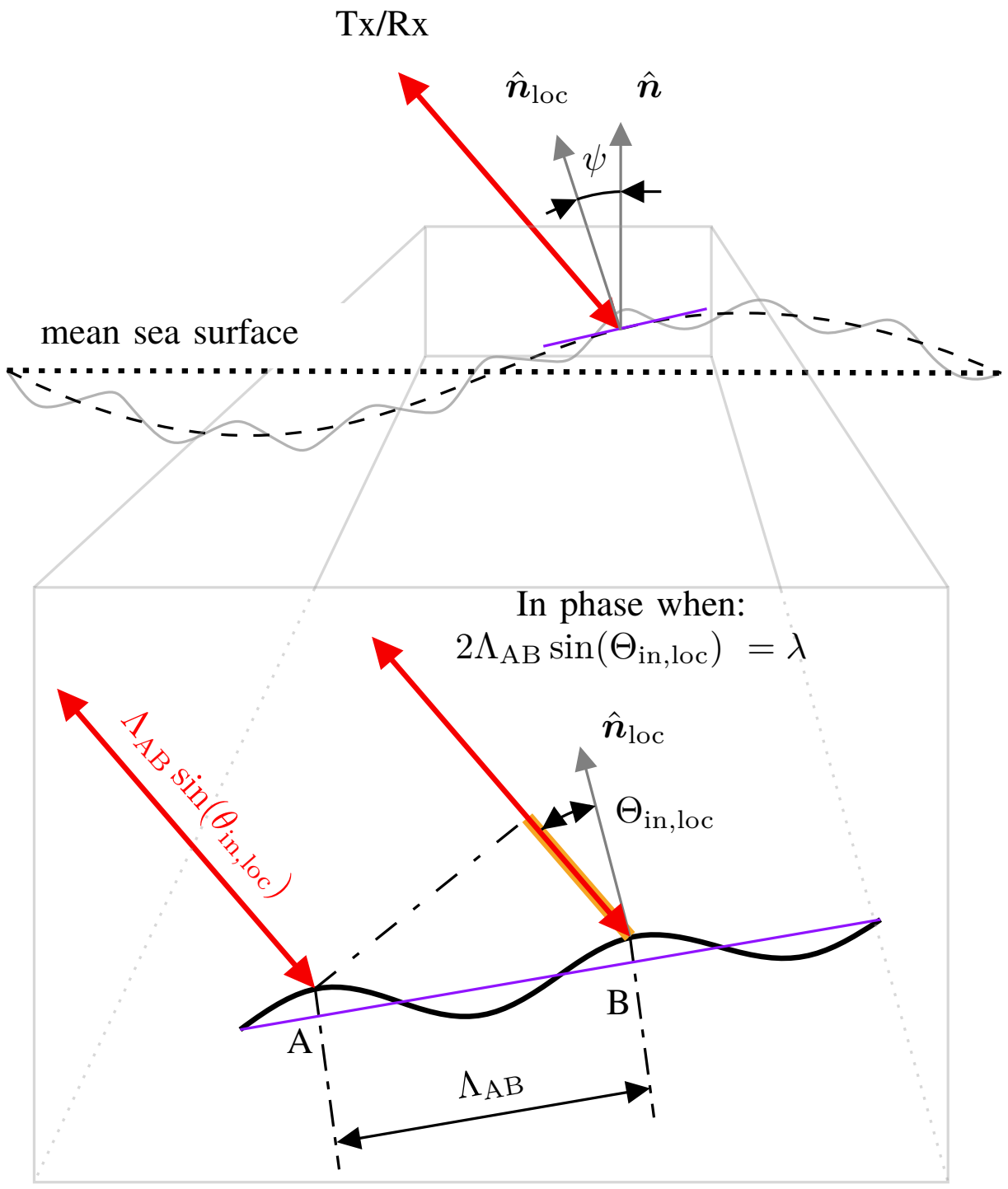
\begin{figure}[htb]
        \centering
        \resizebox{1.0\columnwidth}{!}{
            \input{Figures/Tikz/BraggBackscatter}
        }
        \caption{Bragg scattering on a tilted facet, shown for backscatter. A large-scale wave (dashed) tilts the local facet (purple) by $\psi$. The facet slope, and thus $\Theta_\mathrm{in,loc}$, varies along the large-scale wave. Its normal $\hat{\boldsymbol{n}}_\mathrm{loc}$ therefore differs from the mean-surface normal $\hat{\boldsymbol{n}}$. The local incidence angle $\Theta_\mathrm{in,loc}$ is measured from $\hat{\boldsymbol{n}}_\mathrm{loc}$. The short-wave crests $A$ and $B$ have the spacing $\Lambda_\mathrm{AB}$. The dash-dotted line is the incident wavefront through $A$. The signal to $B$ travels the extra path $\Lambda_\mathrm{AB}\sin{\left(\Theta_\mathrm{in,loc}\right)}$ (orange). The return travels back along the same ray, so the round-trip difference is $2\Lambda_\mathrm{AB}\sin{\left(\Theta_\mathrm{in,loc}\right)}$. The returns from $A$ and $B$ add in phase when this difference equals one carrier wavelength $\lambda$. This gives the Bragg wavenumber $K_\mathrm{B} = 2\pi/\Lambda_\mathrm{AB} = 2k\left(\lambda\right)\sin{\left(\Theta_\mathrm{in,loc}\right)}$.}
        \label{fig:braggScatter}
    \end{figure}
    At the backscatter geometry, the quasi-specular term $\sigma_\mathrm{GO}$ of \cref{sec:incoherentGO} collapses. A facet reflects the signal back to the receiver only if it faces the transmitter. \Cref{eq:requiredSlope} then gives a required facet slope of magnitude $\tan{\left(\Theta_\mathrm{in}\right)}$. At oblique incidence, the slope \ac{PDF} $P\!\left(s_\mathrm{u}, s_\mathrm{c}\right)$ is almost zero at this slope. Bragg scattering needs no such facet. It needs only short gravity waves at the resonant wavelength, so it dominates at this geometry (see~\cref{fig:braggScatter}). The simulator evaluates the Bragg term for every bistatic geometry. \Cref{eq:braggWavenumber} gives the resonant ocean wavenumber $K_\mathrm{B}$. It is the magnitude of the horizontal part of $k\left(\lambda\right)\bm{q}^\mathrm{t}$. \Cref{eq:braggNrcs} gives the first-order small-perturbation \ac{NRCS}.
    \begin{align}
        \begin{split}
            K_\mathrm{B} &= k\left(\lambda\right) \Bigl[ \sin^2{\left(\Theta_\mathrm{in}\right)} + \sin^2{\left(\Theta_\mathrm{out}\right)} \\
            &\qquad - 2\sin{\left(\Theta_\mathrm{in}\right)} \sin{\left(\Theta_\mathrm{out}\right)} \cos{\left(\phi_\mathrm{out}\right)}
        \Bigr]^{1/2}\label{eq:braggWavenumber} 
        \end{split}\\
        \sigma^0_\mathrm{pq} &= 16\pi k\left(\lambda\right)^4 \cos^2{\left(\Theta_\mathrm{in}\right)} \cos^2{\left(\Theta_\mathrm{out}\right)} \left|g_\mathrm{pq}\right|^2 W\!\left(K_\mathrm{B}\right) \label{eq:braggNrcs}
    \end{align}
    In \cref{eq:braggWavenumber}, $\Theta_\mathrm{out}$ is the scattering angle toward the receiver, and $\phi_\mathrm{out}$ is the azimuth of the scattered ray relative to the propagation azimuth of the incident ray ($\phi_\mathrm{out} = 0$ in the forward direction). For backscatter ($\Theta_\mathrm{out} = \Theta_\mathrm{in}$, $\phi_\mathrm{out} = \pi$), \cref{eq:braggWavenumber} reduces to $K_\mathrm{B} = 2k\left(\lambda\right)\sin{\left(\Theta_\mathrm{in}\right)}$. In the forward-specular direction ($\Theta_\mathrm{out} = \Theta_\mathrm{in}$, $\phi_\mathrm{out} = 0$), $K_\mathrm{B} = 0$, and the Bragg return vanishes. In \cref{eq:braggNrcs}, $W\!\left(K_\mathrm{B}\right)$ is the isotropic part of the sea-surface wavenumber spectrum at the Bragg wavenumber. It follows from the Elfouhaily spectrum $S(K)$ of \cref{eq:largeScaleMss} as $W = S\!\left(K\right)/\left(2\pi K\right)$, parameterized by $U_{10}$ and the inverse wave age $\Omega_\mathrm{c}$. The linear bistatic Bragg scattering coefficients $g_\mathrm{pq}$ map the incident polarization $\mathrm{q}$ to the scattered polarization $\mathrm{p}$.
    They depend on $\Theta_\mathrm{in}$, $\Theta_\mathrm{out}$, $\phi_\mathrm{out}$ and $\epsilon_\mathrm{r}$ \cite{Valenzuela1978, UlabyMooreFung1982}. They are the rough-surface counterpart of the Fresnel reflection coefficients of \cref{sec:permittivity}. The linear polarization bases follow the propagation direction of each wave. For the time convention $e^{\mathrm{i}\omega t}$, the circular coefficients, with the incident polarization first, are $g_\mathrm{RL} = \tfrac{1}{2}\left[\left(g_\mathrm{VV} - g_\mathrm{HH}\right) - \mathrm{i}\left(g_\mathrm{VH} + g_\mathrm{HV}\right)\right]$ (\acs{RHCP} to \acs{LHCP}) and $g_\mathrm{RR} = \tfrac{1}{2}\left[\left(g_\mathrm{VV} + g_\mathrm{HH}\right) + \mathrm{i}\left(g_\mathrm{HV} - g_\mathrm{VH}\right)\right]$ (\acs{RHCP} to \acs{RHCP}).
    
    Longer waves tilt the short Bragg waves and so modulate the Bragg return. The simulator captures this tilt modulation with a two-scale average. Each large-scale facet has its own local angles $\Theta_\mathrm{in,loc}$, $\Theta_\mathrm{out,loc}$ and $\phi_\mathrm{out,loc}$ (see~\cref{fig:braggScatter}). \Cref{eq:braggWavenumber,eq:braggNrcs} are evaluated with these local angles. The results are averaged over the slope \ac{PDF} $P\!\left(s_\mathrm{u}, s_\mathrm{c}\right)$ with the variances of \cref{eq:goSlopeVariances}. Each facet is weighted by its area per unit horizontal area, $\sqrt{1 + s_\mathrm{u}^2 + s_\mathrm{c}^2}$. A facet that does not face both the transmitter and the receiver adds no Bragg return. A facet with a local $K_\mathrm{B} < k_\mathrm{d}$ adds no Bragg return, because $\sigma_\mathrm{GO}$ already contains its scattering. The anisotropic slope \ac{PDF} gives the upwind/crosswind asymmetry of the Bragg return. The circular coefficients are evaluated in the frame of each facet. A facet tilt rotates the linear polarization bases of both waves. For circular polarization, this rotation changes only the phase of $g_\mathrm{pq}$. The facet-frame value of $\left|g_\mathrm{pq}\right|^2$ therefore equals the value in the mean-surface frame, and no basis rotation is necessary.

    The two-scale division alone separates the Bragg term from $\sigma_\mathrm{GO}$. Near the forward-specular direction and near nadir, the local $K_\mathrm{B}$ of most facets falls below $k_\mathrm{d}$. These facets add no Bragg return, and $\sigma_\mathrm{GO}$ covers the geometry. The slope-averaged \acs{RHCP}-to-\acs{LHCP} \ac{NRCS} is denoted $\sigma^0_\mathrm{Bragg}$. The resulting cross-section is $\sigma_\mathrm{Bragg} = \sigma^0_\mathrm{Bragg}\,A_\mathrm{fp}$, or $\sigma^0_\mathrm{Bragg}\,A_\mathrm{cell}$ when the \ac{DDC} is enabled (see~\cref{sec:clutterArea}).

%% file: Figures/Tikz/LinkBudget.tex
\tikzset{
pattern size/.store in=\mcSize, 
pattern size = 5pt,
pattern thickness/.store in=\mcThickness, 
pattern thickness = 0.3pt,
pattern radius/.store in=\mcRadius, 
pattern radius = 1pt}
\makeatletter
\pgfutil@ifundefined{pgf@pattern@name@_0q70mkn5m}{
\pgfdeclarepatternformonly[\mcThickness,\mcSize]{_0q70mkn5m}
{\pgfqpoint{0pt}{-\mcThickness}}
{\pgfpoint{\mcSize}{\mcSize}}
{\pgfpoint{\mcSize}{\mcSize}}
{
\pgfsetcolor{\tikz@pattern@color}
\pgfsetlinewidth{\mcThickness}
\pgfpathmoveto{\pgfqpoint{0pt}{\mcSize}}
\pgfpathlineto{\pgfpoint{\mcSize+\mcThickness}{-\mcThickness}}
\pgfusepath{stroke}
}}
\makeatother

\tikzset{
pattern size/.store in=\mcSize, 
pattern size = 5pt,
pattern thickness/.store in=\mcThickness, 
pattern thickness = 0.3pt,
pattern radius/.store in=\mcRadius, 
pattern radius = 1pt}
\makeatletter
\pgfutil@ifundefined{pgf@pattern@name@_nfo26kmr5}{
\pgfdeclarepatternformonly[\mcThickness,\mcSize]{_nfo26kmr5}
{\pgfqpoint{0pt}{0pt}}
{\pgfpoint{\mcSize+\mcThickness}{\mcSize+\mcThickness}}
{\pgfpoint{\mcSize}{\mcSize}}
{
\pgfsetcolor{\tikz@pattern@color}
\pgfsetlinewidth{\mcThickness}
\pgfpathmoveto{\pgfqpoint{0pt}{0pt}}
\pgfpathlineto{\pgfpoint{\mcSize+\mcThickness}{\mcSize+\mcThickness}}
\pgfusepath{stroke}
}}
\makeatother

\tikzset{
pattern size/.store in=\mcSize, 
pattern size = 5pt,
pattern thickness/.store in=\mcThickness, 
pattern thickness = 0.3pt,
pattern radius/.store in=\mcRadius, 
pattern radius = 1pt}
\makeatletter
\pgfutil@ifundefined{pgf@pattern@name@_owanudz6c}{
\pgfdeclarepatternformonly[\mcThickness,\mcSize]{_owanudz6c}
{\pgfqpoint{0pt}{0pt}}
{\pgfpoint{\mcSize+\mcThickness}{\mcSize+\mcThickness}}
{\pgfpoint{\mcSize}{\mcSize}}
{
\pgfsetcolor{\tikz@pattern@color}
\pgfsetlinewidth{\mcThickness}
\pgfpathmoveto{\pgfqpoint{0pt}{0pt}}
\pgfpathlineto{\pgfpoint{\mcSize+\mcThickness}{\mcSize+\mcThickness}}
\pgfusepath{stroke}
}}
\makeatother

\tikzset{
pattern size/.store in=\mcSize, 
pattern size = 5pt,
pattern thickness/.store in=\mcThickness, 
pattern thickness = 0.3pt,
pattern radius/.store in=\mcRadius, 
pattern radius = 1pt}
\makeatletter
\pgfutil@ifundefined{pgf@pattern@name@_74rtsqjko}{
\pgfdeclarepatternformonly[\mcThickness,\mcSize]{_74rtsqjko}
{\pgfqpoint{0pt}{-\mcThickness}}
{\pgfpoint{\mcSize}{\mcSize}}
{\pgfpoint{\mcSize}{\mcSize}}
{
\pgfsetcolor{\tikz@pattern@color}
\pgfsetlinewidth{\mcThickness}
\pgfpathmoveto{\pgfqpoint{0pt}{\mcSize}}
\pgfpathlineto{\pgfpoint{\mcSize+\mcThickness}{-\mcThickness}}
\pgfusepath{stroke}
}}
\makeatother
\tikzset{every picture/.style={line width=0.75pt}} %

\begin{tikzpicture}[x=0.75pt,y=0.75pt,yscale=-1,xscale=1]

\draw  [fill={rgb, 255:red, 255; green, 255; blue, 255 }  ,fill opacity=0 ] (273.86,217.13) .. controls (271.32,207.15) and (289.42,198.75) .. (314.29,198.36) .. controls (339.16,197.97) and (361.37,205.75) .. (363.91,215.74) .. controls (366.45,225.72) and (348.35,234.12) .. (323.49,234.51) .. controls (298.62,234.9) and (276.4,227.12) .. (273.86,217.13) -- cycle ;
\draw  [fill={rgb, 255:red, 144; green, 19; blue, 254 }  ,fill opacity=0 ] (284.15,216.97) .. controls (282.09,208.89) and (295.98,202.09) .. (315.16,201.79) .. controls (334.35,201.49) and (351.57,207.81) .. (353.63,215.89) .. controls (355.69,223.98) and (341.8,230.78) .. (322.61,231.08) .. controls (303.43,231.38) and (286.2,225.06) .. (284.15,216.97) -- cycle ;
\draw  [fill={rgb, 255:red, 126; green, 211; blue, 33 }  ,fill opacity=0 ] (291.07,216.87) .. controls (289.49,210.65) and (300.66,205.42) .. (316.03,205.18) .. controls (331.39,204.94) and (345.13,209.79) .. (346.71,216) .. controls (348.29,222.22) and (337.11,227.45) .. (321.75,227.69) .. controls (306.39,227.93) and (292.65,223.08) .. (291.07,216.87) -- cycle ;
\draw  [fill={rgb, 255:red, 245; green, 166; blue, 35 }  ,fill opacity=0 ] (295.14,216.8) .. controls (293.91,211.96) and (303.54,207.86) .. (316.66,207.66) .. controls (329.77,207.45) and (341.4,211.22) .. (342.63,216.07) .. controls (343.87,220.91) and (334.24,225.01) .. (321.12,225.21) .. controls (308.01,225.42) and (296.38,221.65) .. (295.14,216.8) -- cycle ;
\draw  [fill={rgb, 255:red, 254; green, 0; blue, 0 }  ,fill opacity=0 ] (302.08,216.7) .. controls (301.25,213.44) and (308.11,210.68) .. (317.39,210.54) .. controls (326.67,210.4) and (334.87,212.92) .. (335.69,216.17) .. controls (336.52,219.43) and (329.67,222.18) .. (320.39,222.33) .. controls (311.11,222.47) and (302.91,219.95) .. (302.08,216.7) -- cycle ;
\draw    (302.72,193.88) .. controls (314.9,213.6) and (314.92,216.58) .. (311.85,240.96) ;
\draw    (323.84,191.01) .. controls (323.02,213.46) and (323.29,218.28) .. (334.88,237.89) ;
\draw    (339.11,189.34) .. controls (328.87,212.27) and (329.99,219.04) .. (350.16,236.22) ;
\draw    (355.7,187.35) .. controls (336.02,210.74) and (338.45,217.18) .. (366.75,234.22) ;
\draw    (290.54,195.58) .. controls (307.98,213.99) and (308.71,216.52) .. (299.68,242.66) ;
\draw    (275.27,197.24) .. controls (300.8,212.53) and (300.24,218.37) .. (284.4,244.33) ;
\draw  [pattern=_0q70mkn5m,pattern size=6pt,pattern thickness=0.75pt,pattern radius=0pt, pattern color={rgb, 255:red, 155; green, 155; blue, 155}] (531.93,9.03) -- (542.33,8.14) -- (545,24.48) -- (534.61,25.37) -- cycle ;
\draw  [pattern=_nfo26kmr5,pattern size=6pt,pattern thickness=0.75pt,pattern radius=0pt, pattern color={rgb, 255:red, 155; green, 155; blue, 155}] (522.65,9.83) -- (531.93,9.03) -- (534.61,25.37) -- (525.32,26.17) -- cycle ;
\draw  [pattern=_owanudz6c,pattern size=6pt,pattern thickness=0.75pt,pattern radius=0pt, pattern color={rgb, 255:red, 155; green, 155; blue, 155}] (489.73,13.31) -- (494.27,12.92) -- (496.24,24.93) -- (491.7,25.32) -- cycle ;
\draw  [pattern=_74rtsqjko,pattern size=6pt,pattern thickness=0.75pt,pattern radius=0pt, pattern color={rgb, 255:red, 155; green, 155; blue, 155}] (494.27,12.92) -- (499.88,12.44) -- (501.85,24.45) -- (496.23,24.93) -- cycle ;
\draw   (517.84,15.92) -- (513.17,28.06) -- (509.22,21.37) -- (513.89,9.23) -- cycle ;
\draw    (503.58,21.66) -- (509.22,21.37) ;
\draw    (508.25,9.52) -- (513.89,9.23) ;
\draw    (507.79,28.16) -- (513.17,28.06) ;
\draw    (508.25,9.52) -- (513.89,9.23) ;
\draw    (503.58,21.66) -- (508.25,9.52) ;
\draw [line width=1.5]    (524.1,36.45) -- (517.5,30.9) ;
\draw [line width=1.5]    (510.85,28.06) -- (517.5,30.9) ;
\draw    (515.6,17.29) -- (523.11,12.23) ;
\draw    (515.6,17.29) -- (524.88,23.56) ;
\draw    (500.1,14.53) -- (505.06,17.77) ;
\draw    (501.71,22.82) -- (504.27,19.98) ;
\draw    (523.21,39.19) -- (524.1,36.45) ;
\draw    (506.45,26.19) -- (512.1,25.9) ;
\draw    (503.58,21.66) -- (507.79,28.16) ;
\draw  [draw opacity=0][fill={rgb, 255:red, 255; green, 255; blue, 255 }  ,fill opacity=1 ] (504.43,24.11) .. controls (505.1,23.15) and (507.1,23.22) .. (508.96,24.28) .. controls (510.81,25.33) and (511.85,26.99) .. (511.33,28.03) -- (507.83,26.16) -- cycle ; \draw   (504.43,24.11) .. controls (505.1,23.15) and (507.1,23.22) .. (508.96,24.28) .. controls (510.81,25.33) and (511.85,26.99) .. (511.33,28.03) ;  
\draw  [fill={rgb, 255:red, 255; green, 255; blue, 255 }  ,fill opacity=1 ] (504.34,24.24) .. controls (504.59,23.81) and (506.34,24.33) .. (508.27,25.39) .. controls (510.2,26.45) and (511.56,27.65) .. (511.32,28.08) .. controls (511.07,28.5) and (509.32,27.99) .. (507.39,26.93) .. controls (505.46,25.87) and (504.1,24.66) .. (504.34,24.24) -- cycle ;
\draw    (507.83,26.16) -- (508.27,25.39) ;
\draw [shift={(507.83,26.16)}, rotate = 299.77] [color={rgb, 255:red, 0; green, 0; blue, 0 }  ][fill={rgb, 255:red, 0; green, 0; blue, 0 }  ][line width=0.75]      (0, 0) circle [x radius= 3.35, y radius= 3.35]   ;

\draw  [fill={rgb, 255:red, 74; green, 74; blue, 74 }  ,fill opacity=1 ] (177.07,101.64) -- (195,107.22) -- (190.28,114.45) -- (172.35,108.86) -- cycle ;
\draw    (165.37,113.88) -- (153.45,115) ;
\draw    (165.85,117.71) -- (155.57,120.9) ;
\draw    (171.63,103.87) -- (164.72,98.14) ;
\draw    (170.44,105.7) -- (165.88,103.26) ;
\draw  [fill={rgb, 255:red, 155; green, 155; blue, 155 }  ,fill opacity=1 ] (171.63,103.87) -- (189.63,109.2) -- (183.19,120.57) -- (165.19,115.24) -- cycle ;
\draw  [fill={rgb, 255:red, 155; green, 155; blue, 155 }  ,fill opacity=1 ] (183.03,120.67) -- (165.19,115.24) -- (166.99,118.68) -- (184.83,124.12) -- cycle ;
\draw  [fill={rgb, 255:red, 155; green, 155; blue, 155 }  ,fill opacity=1 ] (183.03,120.67) -- (189.44,109.27) -- (191.56,112.98) -- (185.15,124.38) -- cycle ;
\draw  [fill={rgb, 255:red, 0; green, 0; blue, 0 }  ,fill opacity=1 ] (191.78,113.06) .. controls (191.45,114.58) and (190.52,116.44) .. (189.69,117.2) .. controls (188.86,117.96) and (188.46,117.35) .. (188.79,115.83) .. controls (189.12,114.31) and (190.05,112.46) .. (190.88,111.69) .. controls (191.7,110.93) and (192.11,111.54) .. (191.78,113.06) -- cycle ;
\draw  [draw opacity=0] (186.86,117.13) .. controls (186.36,117.04) and (186.49,115.62) .. (187.14,113.96) .. controls (187.8,112.31) and (188.74,111.04) .. (189.23,111.14) -- (188.05,114.14) -- cycle ; \draw   (186.86,117.13) .. controls (186.36,117.04) and (186.49,115.62) .. (187.14,113.96) .. controls (187.8,112.31) and (188.74,111.04) .. (189.23,111.14) ;  
\draw    (189.23,111.14) -- (191.44,111.3) ;
\draw    (186.86,117.13) -- (189.12,117.6) ;

\draw  [fill={rgb, 255:red, 74; green, 74; blue, 74 }  ,fill opacity=1 ] (166.9,118.54) -- (184.83,124.12) -- (181.69,129.91) -- (163.76,124.33) -- cycle ;

\draw [color={rgb, 255:red, 74; green, 144; blue, 226 }  ,draw opacity=1 ][line width=1.5]    (502.67,37) -- (321.85,215.33) ;
\draw [shift={(319,218.14)}, rotate = 315.4] [fill={rgb, 255:red, 74; green, 144; blue, 226 }  ,fill opacity=1 ][line width=0.08]  [draw opacity=0] (11.61,-5.58) -- (0,0) -- (11.61,5.58) -- cycle    ;
\draw  [dash pattern={on 4.5pt off 4.5pt}]  (491.7,25.32) -- (195,107.22) ;
\draw    (319,218.14) -- (319,103) ;
\draw [shift={(319,100)}, rotate = 90] [fill={rgb, 255:red, 0; green, 0; blue, 0 }  ][line width=0.08]  [draw opacity=0] (8.93,-4.29) -- (0,0) -- (8.93,4.29) -- cycle    ;
\draw [color={rgb, 255:red, 255; green, 0; blue, 0 }  ,draw opacity=1 ][line width=1.5]    (319,218.14) -- (193.22,125.51) ;
\draw [shift={(190,123.14)}, rotate = 36.37] [fill={rgb, 255:red, 255; green, 0; blue, 0 }  ,fill opacity=1 ][line width=0.08]  [draw opacity=0] (11.61,-5.58) -- (0,0) -- (11.61,5.58) -- cycle    ;
\draw  [fill={rgb, 255:red, 74; green, 74; blue, 74 }  ,fill opacity=1 ] (526.07,115.64) -- (544,121.22) -- (539.28,128.45) -- (521.35,122.86) -- cycle ;
\draw    (514.37,127.88) -- (502.45,129) ;
\draw    (514.85,131.71) -- (504.57,134.9) ;
\draw    (520.63,117.87) -- (513.72,112.14) ;
\draw    (519.44,119.7) -- (514.88,117.26) ;
\draw  [fill={rgb, 255:red, 155; green, 155; blue, 155 }  ,fill opacity=1 ] (520.63,117.87) -- (538.63,123.2) -- (532.19,134.57) -- (514.19,129.24) -- cycle ;
\draw  [fill={rgb, 255:red, 155; green, 155; blue, 155 }  ,fill opacity=1 ] (532.03,134.67) -- (514.19,129.24) -- (515.99,132.68) -- (533.83,138.12) -- cycle ;
\draw  [fill={rgb, 255:red, 155; green, 155; blue, 155 }  ,fill opacity=1 ] (532.03,134.67) -- (538.44,123.27) -- (540.56,126.98) -- (534.15,138.38) -- cycle ;
\draw  [fill={rgb, 255:red, 0; green, 0; blue, 0 }  ,fill opacity=1 ] (540.78,127.06) .. controls (540.45,128.58) and (539.52,130.44) .. (538.69,131.2) .. controls (537.86,131.96) and (537.46,131.35) .. (537.79,129.83) .. controls (538.12,128.31) and (539.05,126.46) .. (539.88,125.69) .. controls (540.7,124.93) and (541.11,125.54) .. (540.78,127.06) -- cycle ;
\draw  [draw opacity=0] (535.86,131.13) .. controls (535.36,131.04) and (535.49,129.62) .. (536.14,127.96) .. controls (536.8,126.31) and (537.74,125.04) .. (538.23,125.14) -- (537.05,128.14) -- cycle ; \draw   (535.86,131.13) .. controls (535.36,131.04) and (535.49,129.62) .. (536.14,127.96) .. controls (536.8,126.31) and (537.74,125.04) .. (538.23,125.14) ;  
\draw    (538.23,125.14) -- (540.44,125.3) ;
\draw    (535.86,131.13) -- (538.12,131.6) ;

\draw  [fill={rgb, 255:red, 74; green, 74; blue, 74 }  ,fill opacity=1 ] (515.9,132.54) -- (533.83,138.12) -- (530.69,143.91) -- (512.76,138.33) -- cycle ;

\draw    (319,218.14) -- (502.98,142.47) ;
\draw [shift={(505.76,141.33)}, rotate = 157.64] [fill={rgb, 255:red, 0; green, 0; blue, 0 }  ][line width=0.08]  [draw opacity=0] (8.93,-4.29) -- (0,0) -- (8.93,4.29) -- cycle    ;
\draw   (260.39,187.07) -- (564.86,187.07) -- (434.37,256) -- (129.9,256) -- cycle ;
\draw  [draw opacity=0] (266.55,178.55) .. controls (278.5,163.29) and (297.5,153.43) .. (318.89,153.43) .. controls (337.19,153.43) and (353.74,160.65) .. (365.63,172.3) -- (318.89,216.43) -- cycle ; \draw   (266.55,178.55) .. controls (278.5,163.29) and (297.5,153.43) .. (318.89,153.43) .. controls (337.19,153.43) and (353.74,160.65) .. (365.63,172.3) ;  
\draw    (256.86,193.43) -- (264.91,181.06) ;
\draw [shift={(266.55,178.55)}, rotate = 123.08] [fill={rgb, 255:red, 0; green, 0; blue, 0 }  ][line width=0.08]  [draw opacity=0] (8.93,-4.29) -- (0,0) -- (8.93,4.29) -- cycle    ;
\draw    (373.86,182.43) -- (366.86,174.21) ;
\draw [shift={(364.91,171.93)}, rotate = 49.58] [fill={rgb, 255:red, 0; green, 0; blue, 0 }  ][line width=0.08]  [draw opacity=0] (8.93,-4.29) -- (0,0) -- (8.93,4.29) -- cycle    ;
\draw    (323.86,153.43) -- (321.86,153.43) ;
\draw [shift={(318.86,153.43)}, rotate = 360] [fill={rgb, 255:red, 0; green, 0; blue, 0 }  ][line width=0.08]  [draw opacity=0] (8.93,-4.29) -- (0,0) -- (8.93,4.29) -- cycle    ;
\draw    (309.86,154.43) -- (315.88,153.76) ;
\draw [shift={(318.86,153.43)}, rotate = 173.66] [fill={rgb, 255:red, 0; green, 0; blue, 0 }  ][line width=0.08]  [draw opacity=0] (8.93,-4.29) -- (0,0) -- (8.93,4.29) -- cycle    ;
\draw  [fill={rgb, 255:red, 126; green, 211; blue, 33 }  ,fill opacity=0.1 ] (239.03,108.04) .. controls (242.04,109.25) and (233.63,125.63) .. (220.24,144.64) .. controls (206.86,163.64) and (193.57,178.08) .. (190.56,176.88) .. controls (187.55,175.67) and (195.96,159.29) .. (209.35,140.28) .. controls (222.73,121.28) and (236.02,106.84) .. (239.03,108.04) -- cycle ;
\draw  [fill={rgb, 255:red, 126; green, 211; blue, 33 }  ,fill opacity=0.2 ] (200.86,170.43) -- (219.95,145.18) -- (236.86,118.43) -- (239.03,108.04) -- (319,218.14) -- (190.56,176.88) -- cycle ;
\draw  [fill={rgb, 255:red, 74; green, 144; blue, 226 }  ,fill opacity=0.2 ] (464.86,148.43) -- (471.97,163.14) -- (479.22,169.43) -- (319,218.14) -- (464.97,140.14) -- cycle ;
\draw  [fill={rgb, 255:red, 74; green, 144; blue, 226 }  ,fill opacity=0.1 ] (479.22,169.43) .. controls (477.7,170.67) and (473.29,165.12) .. (469.35,157.03) .. controls (465.41,148.94) and (463.45,141.38) .. (464.97,140.14) .. controls (466.48,138.9) and (470.9,144.45) .. (474.84,152.54) .. controls (478.77,160.63) and (480.74,168.19) .. (479.22,169.43) -- cycle ;
\draw  [draw opacity=0] (246.97,164.37) .. controls (263.28,142.93) and (289.42,129.03) .. (318.89,129.03) .. controls (343.83,129.03) and (366.38,138.99) .. (382.61,155.05) -- (318.89,216.43) -- cycle ; \draw   (246.97,164.37) .. controls (263.28,142.93) and (289.42,129.03) .. (318.89,129.03) .. controls (343.83,129.03) and (366.38,138.99) .. (382.61,155.05) ;  
\draw    (375.86,148.43) -- (380,152.92) ;
\draw [shift={(382.04,155.12)}, rotate = 227.28] [fill={rgb, 255:red, 0; green, 0; blue, 0 }  ][line width=0.08]  [draw opacity=0] (8.93,-4.29) -- (0,0) -- (8.93,4.29) -- cycle    ;
\draw    (251.86,158.43) -- (248.87,162.06) ;
\draw [shift={(246.97,164.37)}, rotate = 309.44] [fill={rgb, 255:red, 0; green, 0; blue, 0 }  ][line width=0.08]  [draw opacity=0] (8.93,-4.29) -- (0,0) -- (8.93,4.29) -- cycle    ;
\draw  [draw opacity=0] (401.22,135.82) .. controls (412.1,146.4) and (420.52,159.4) .. (425.56,173.92) -- (330.11,205.48) -- cycle ; \draw   (401.22,135.82) .. controls (412.1,146.4) and (420.52,159.4) .. (425.56,173.92) ;  
\draw    (431.86,195.14) -- (426.41,176.79) ;
\draw [shift={(425.56,173.92)}, rotate = 73.47] [fill={rgb, 255:red, 0; green, 0; blue, 0 }  ][line width=0.08]  [draw opacity=0] (8.93,-4.29) -- (0,0) -- (8.93,4.29) -- cycle    ;
\draw    (388.86,125.14) -- (398.95,133.86) ;
\draw [shift={(401.22,135.82)}, rotate = 220.79] [fill={rgb, 255:red, 0; green, 0; blue, 0 }  ][line width=0.08]  [draw opacity=0] (8.93,-4.29) -- (0,0) -- (8.93,4.29) -- cycle    ;

\draw (133,92.14) node [anchor=north west][inner sep=0.75pt]   [align=left] {$\displaystyle \boldsymbol{r}_{\mathrm{SRx}}$};
\draw (454,7.14) node [anchor=north west][inner sep=0.75pt]   [align=left] {$\displaystyle \boldsymbol{r}_{\mathrm{TxS}}$};
\draw (302,92.14) node [anchor=north west][inner sep=0.75pt]   [align=left] {$\displaystyle \hat{\boldsymbol{n}}$};
\draw (371.91,211.74) node [anchor=north west][inner sep=0.75pt]   [align=left] {\begin{minipage}[lt]{48.08pt}\setlength\topsep{0pt}
Glistening
\begin{center}
zone
\end{center}

\end{minipage}};
\draw (277,137.14) node [anchor=north west][inner sep=0.75pt]   [align=left] {$\displaystyle \Theta _{\mathrm{out}}$};
\draw  [color={rgb, 255:red, 0; green, 0; blue, 0 }  ,draw opacity=0 ][fill={rgb, 255:red, 255; green, 255; blue, 255 }  ,fill opacity=1 ]  (166,192.14) -- (227,192.14) -- (227,239.14) -- (166,239.14) -- cycle  ;
\draw (169,196.14) node [anchor=north west][inner sep=0.75pt]   [align=left] {\begin{minipage}[lt]{39.39pt}\setlength\topsep{0pt}
\begin{center}
$\displaystyle \textcolor[rgb]{0.49,0.83,0.13}{\sigma }\textcolor[rgb]{0.49,0.83,0.13}{_{\mathrm{GO}}}$\\(diffuse)
\end{center}

\end{minipage}};
\draw  [color={rgb, 255:red, 0; green, 0; blue, 0 }  ,draw opacity=0 ][fill={rgb, 255:red, 255; green, 255; blue, 255 }  ,fill opacity=1 ]  (453,188.14) -- (522,188.14) -- (522,242.14) -- (453,242.14) -- cycle  ;
\draw (456,192.14) node [anchor=north west][inner sep=0.75pt]   [align=left] {\begin{minipage}[lt]{44.49pt}\setlength\topsep{0pt}
\begin{center}
$\displaystyle \textcolor[rgb]{0.29,0.56,0.89}{\sigma }\textcolor[rgb]{0.29,0.56,0.89}{_{\mathrm{Bragg}}}$
\end{center}
$\displaystyle \left( \beta \ \rightarrow 0\right)$
\end{minipage}};
\draw (337,111.14) node [anchor=north west][inner sep=0.75pt]   [align=left] {$\displaystyle \beta $};
\draw  [color={rgb, 255:red, 255; green, 1; blue, 1 }  ,draw opacity=0 ][fill={rgb, 255:red, 255; green, 255; blue, 255 }  ,fill opacity=1 ]  (142,43.14) -- (255,43.14) -- (255,90.14) -- (142,90.14) -- cycle  ;
\draw (145,47.14) node [anchor=north west][inner sep=0.75pt]   [align=left] {\begin{minipage}[lt]{74.72pt}\setlength\topsep{0pt}
\begin{center}
\textcolor[rgb]{1,0,0}{$\displaystyle \sigma _{\mathrm{coh}}$}\\(specular spike)
\end{center}

\end{minipage}};
\draw (118,6.29) node [anchor=north west][inner sep=0.75pt]   [align=left] {specular reflection};
\draw (477,74.29) node [anchor=north west][inner sep=0.75pt]   [align=left] {\begin{minipage}[lt]{54.88pt}\setlength\topsep{0pt}
backscatter
\begin{center}
reflection
\end{center}

\end{minipage}};
\draw (344,142.14) node [anchor=north west][inner sep=0.75pt]   [align=left] {$\displaystyle \Theta _{\mathrm{in}}$};

\end{tikzpicture}

%% file: Figures/Tikz/permitivity.tex
\begin{tikzpicture}
\begin{axis}[
    width=8.6cm,
    height=6.9cm,
    xlabel={Incidence angle $\Theta_\mathrm{in}$ [$^\circ$]},
    ylabel={Reflectivity $|R|^2$ [-]},
    xmin=0, xmax=90,
    ymin=0, ymax=1,
    xtick={0,15,30,45,60,75,90},
    grid=major,
    grid style={dotted, gray!50},
    legend pos=north west,
    legend cell align=left,
    legend style={font=\footnotesize, fill opacity=0.8, text opacity=1},
    tick label style={font=\footnotesize},
    label style={font=\footnotesize},
]
\addplot[thick, solid] coordinates {
(0,0.6736) (2,0.6736) (4,0.6736) (6,0.6736) (8,0.6736) (10,0.6735)
(12,0.6735) (14,0.6735) (16,0.6734) (18,0.6733) (20,0.6731) (22,0.6729)
(24,0.6727) (26,0.6723) (28,0.6719) (30,0.6713) (32,0.6706) (34,0.6697)
(36,0.6686) (38,0.6673) (40,0.6657) (42,0.6638) (44,0.6616) (46,0.6589)
(48,0.6558) (50,0.6521) (52,0.6477) (54,0.6426) (56,0.6365) (58,0.6295)
(60,0.6212) (62,0.6115) (64,0.6000) (66,0.5865) (68,0.5706) (70,0.5517)
(72,0.5292) (74,0.5022) (76,0.4696) (78,0.4301) (80,0.3818) (82,0.3224)
(84,0.2493) (85,0.2069) (86,0.1609) (87,0.1121) (88,0.0632) (89,0.0206)
(89.5,0.0060)
};
\addlegendentry{$|R_\mathrm{RL}|^2$ (RHCP$\rightarrow$LHCP)}
\addplot[thick, dashed] coordinates {
(0,0.0000) (10,0.0000) (20,0.0001) (24,0.0002) (28,0.0005) (30,0.0006)
(32,0.0008) (34,0.0010) (36,0.0013) (38,0.0017) (40,0.0021) (42,0.0026)
(44,0.0032) (46,0.0040) (48,0.0049) (50,0.0059) (52,0.0072) (54,0.0087)
(56,0.0105) (58,0.0126) (60,0.0152) (62,0.0184) (64,0.0222) (66,0.0269)
(68,0.0328) (70,0.0401) (72,0.0495) (74,0.0616) (76,0.0777) (78,0.0995)
(80,0.1301) (82,0.1748) (84,0.2438) (85,0.2931) (86,0.3578) (87,0.4448)
(88,0.5654) (89,0.7389) (89.5,0.8554)
};
\addlegendentry{$|R_\mathrm{RR}|^2$ (RHCP$\rightarrow$RHCP)}
\draw[dotted, thick] (axis cs:84,0) -- (axis cs:84,0.2438);
\node[font=\footnotesize, anchor=south east] at (axis cs:88.5,0.02) {$\approx 84^\circ$};
\end{axis}
\end{tikzpicture}

%% file: Figures/Tikz/BraggBackscatter.tex
\tikzset{every picture/.style={line width=0.75pt}} %

\begin{tikzpicture}[x=0.75pt,y=0.75pt,yscale=-1,xscale=1]

\draw [line width=1.5]    (256.87,435.06) .. controls (280.93,417.1) and (290.71,415.42) .. (316.61,424.79) .. controls (342.5,434.16) and (352.88,431.57) .. (376.34,414.53) .. controls (399.8,397.49) and (409.68,396.6) .. (436.07,404.26) .. controls (462.45,411.92) and (472.83,409.32) .. (495.8,393.99) ;
\draw [color={rgb, 255:red, 245; green, 166; blue, 35 }  ,draw opacity=1 ][line width=3.75]    (364,356) -- (402.32,400.3) ;
\draw [color={rgb, 255:red, 245; green, 0; blue, 0 }  ,draw opacity=1 ][line width=1.5]    (191.14,310.81) -- (282.23,416.65) ;
\draw [shift={(284.84,419.68)}, rotate = 229.28] [fill={rgb, 255:red, 245; green, 0; blue, 0 }  ,fill opacity=1 ][line width=0.08]  [draw opacity=0] (11.61,-5.58) -- (0,0) -- (11.61,5.58) -- cycle    ;
\draw [shift={(188.53,307.78)}, rotate = 49.28] [fill={rgb, 255:red, 245; green, 0; blue, 0 }  ,fill opacity=1 ][line width=0.08]  [draw opacity=0] (11.61,-5.58) -- (0,0) -- (11.61,5.58) -- cycle    ;
\draw  [dash pattern={on 7.5pt off 6pt on 2.25pt off 6pt}]  (284.84,419.68) -- (364,356) ;
\draw  [dash pattern={on 7.5pt off 3pt on 2.25pt off 3pt}]  (402.32,400.3) -- (411.29,467.87) ;
\draw  [dash pattern={on 7.5pt off 3pt on 2.25pt off 3pt}]  (284.84,419.68) -- (293.81,487.25) ;
\draw    (295.83,476.56) -- (406.88,457.48) ;
\draw [shift={(409.84,456.97)}, rotate = 170.25] [fill={rgb, 255:red, 0; green, 0; blue, 0 }  ][line width=0.08]  [draw opacity=0] (8.93,-4.29) -- (0,0) -- (8.93,4.29) -- cycle    ;
\draw [shift={(292.87,477.07)}, rotate = 350.25] [fill={rgb, 255:red, 0; green, 0; blue, 0 }  ][line width=0.08]  [draw opacity=0] (8.93,-4.29) -- (0,0) -- (8.93,4.29) -- cycle    ;
\draw [color={rgb, 255:red, 128; green, 128; blue, 128 }  ,draw opacity=1 ][line width=0.75]    (402.32,400.3) -- (384.43,332.23) ;
\draw [shift={(383.67,329.33)}, rotate = 75.28] [fill={rgb, 255:red, 128; green, 128; blue, 128 }  ,fill opacity=1 ][line width=0.08]  [draw opacity=0] (8.93,-4.29) -- (0,0) -- (8.93,4.29) -- cycle    ;
\draw [color={rgb, 255:red, 245; green, 0; blue, 0 }  ,draw opacity=1 ][line width=1.5]    (308.61,291.43) -- (399.71,397.27) ;
\draw [shift={(402.32,400.3)}, rotate = 229.28] [fill={rgb, 255:red, 245; green, 0; blue, 0 }  ,fill opacity=1 ][line width=0.08]  [draw opacity=0] (11.61,-5.58) -- (0,0) -- (11.61,5.58) -- cycle    ;
\draw [shift={(306,288.4)}, rotate = 49.28] [fill={rgb, 255:red, 245; green, 0; blue, 0 }  ,fill opacity=1 ][line width=0.08]  [draw opacity=0] (11.61,-5.58) -- (0,0) -- (11.61,5.58) -- cycle    ;
\draw [line width=1.5]  [dash pattern={on 1.69pt off 2.76pt}]  (169.86,189) -- (540.86,190) ;
\draw [color={rgb, 255:red, 0; green, 0; blue, 0 }  ,draw opacity=0.3 ]   (169.86,189) .. controls (179.86,204) and (180.86,205) .. (196.86,200) .. controls (212.86,195) and (209.86,196) .. (219.86,207) .. controls (229.86,218) and (232.86,218) .. (244.86,212) .. controls (256.86,206) and (256.86,207) .. (268.86,214) .. controls (280.86,221) and (280.86,221) .. (293.86,210) .. controls (306.86,199) and (306.86,202) .. (319.86,204) .. controls (332.86,206) and (333.86,205) .. (341.86,193) .. controls (349.86,181) and (349.86,184) .. (364.86,185) .. controls (379.86,186) and (378.86,188) .. (389.86,175) .. controls (400.86,162) and (401.86,166) .. (412.86,171) .. controls (423.86,176) and (428.71,173) .. (438.86,167) .. controls (449,161) and (455,161) .. (463.86,169) .. controls (472.71,177) and (476.86,175.57) .. (486.86,173) .. controls (496.86,170.43) and (500.86,166) .. (510.86,179) .. controls (520.86,192) and (529.86,195) .. (540.86,190) ;
\draw [color={rgb, 255:red, 245; green, 0; blue, 0 }  ,draw opacity=1 ][line width=1.5]    (396.24,170.97) -- (363.78,133.33) -- (318.43,80.75) ;
\draw [shift={(315.81,77.72)}, rotate = 49.22] [fill={rgb, 255:red, 245; green, 0; blue, 0 }  ,fill opacity=1 ][line width=0.08]  [draw opacity=0] (11.61,-5.58) -- (0,0) -- (11.61,5.58) -- cycle    ;
\draw [shift={(398.86,174)}, rotate = 229.22] [fill={rgb, 255:red, 245; green, 0; blue, 0 }  ,fill opacity=1 ][line width=0.08]  [draw opacity=0] (11.61,-5.58) -- (0,0) -- (11.61,5.58) -- cycle    ;
\draw  [dash pattern={on 4.5pt off 4.5pt}]  (169.86,189) .. controls (334.8,271.4) and (358.8,111.4) .. (540.86,190) ;
\draw [color={rgb, 255:red, 144; green, 19; blue, 254 }  ,draw opacity=1 ]   (256.87,435.06) -- (495.8,393.99) ;
\draw  [draw opacity=0] (369.33,360.41) .. controls (374.64,356.43) and (380.76,353.39) .. (387.42,351.55) -- (402.32,400.3) -- cycle ; \draw   (369.33,360.41) .. controls (374.64,356.43) and (380.76,353.39) .. (387.42,351.55) ;  
\draw [color={rgb, 255:red, 128; green, 128; blue, 128 }  ,draw opacity=1 ][line width=0.75]    (398.86,174) -- (398.86,99.26) ;
\draw [shift={(398.86,96.26)}, rotate = 90] [fill={rgb, 255:red, 128; green, 128; blue, 128 }  ,fill opacity=1 ][line width=0.08]  [draw opacity=0] (8.93,-4.29) -- (0,0) -- (8.93,4.29) -- cycle    ;
\draw    (371.75,358.64) -- (374.8,356.4) ;
\draw [shift={(369.33,360.41)}, rotate = 323.75] [fill={rgb, 255:red, 0; green, 0; blue, 0 }  ][line width=0.08]  [draw opacity=0] (8.93,-4.29) -- (0,0) -- (8.93,4.29) -- cycle    ;
\draw    (386.62,352.33) -- (386,352.5) ;
\draw [shift={(389.52,351.55)}, rotate = 164.84] [fill={rgb, 255:red, 0; green, 0; blue, 0 }  ][line width=0.08]  [draw opacity=0] (8.93,-4.29) -- (0,0) -- (8.93,4.29) -- cycle    ;
\draw [color={rgb, 255:red, 144; green, 19; blue, 254 }  ,draw opacity=1 ]   (370,180) -- (431,166) ;
\draw [color={rgb, 255:red, 128; green, 128; blue, 128 }  ,draw opacity=1 ][line width=0.75]    (398.86,174) -- (375.93,103.85) ;
\draw [shift={(375,101)}, rotate = 71.9] [fill={rgb, 255:red, 128; green, 128; blue, 128 }  ,fill opacity=1 ][line width=0.08]  [draw opacity=0] (8.93,-4.29) -- (0,0) -- (8.93,4.29) -- cycle    ;
\draw [color={rgb, 255:red, 155; green, 155; blue, 155 }  ,draw opacity=0.4 ]   (432.67,135.33) -- (521,270) ;
\draw  [color={rgb, 255:red, 155; green, 155; blue, 155 }  ,draw opacity=0.4 ] (180,270) -- (521,270) -- (521,492) -- (180,492) -- cycle ;
\draw [color={rgb, 255:red, 155; green, 155; blue, 155 }  ,draw opacity=0.4 ]   (326,135.33) -- (180,270) ;
\draw  [color={rgb, 255:red, 155; green, 155; blue, 155 }  ,draw opacity=0.4 ] (326,135.33) -- (432.67,135.33) -- (432.67,183.67) -- (326,183.67) -- cycle ;
\draw [color={rgb, 255:red, 155; green, 155; blue, 155 }  ,draw opacity=0.4 ] [dash pattern={on 0.84pt off 2.51pt}]  (458.67,271) -- (521,492) ;
\draw [color={rgb, 255:red, 155; green, 155; blue, 155 }  ,draw opacity=0.4 ]   (326,183.67) -- (284.67,270.33) ;
\draw [color={rgb, 255:red, 155; green, 155; blue, 155 }  ,draw opacity=0.4 ]   (432.67,183.67) -- (458.67,271) ;
\draw [color={rgb, 255:red, 155; green, 155; blue, 155 }  ,draw opacity=0.4 ] [dash pattern={on 0.84pt off 2.51pt}]  (284.67,270.33) -- (180,492) ;
\draw  [draw opacity=0] (382.62,125.16) .. controls (387.67,123.45) and (393.07,122.45) .. (398.68,122.27) -- (400.5,173) -- cycle ; \draw   (382.62,125.16) .. controls (387.67,123.45) and (393.07,122.45) .. (398.68,122.27) ;  
\draw    (379.9,126.41) -- (371,130.5) ;
\draw [shift={(382.62,125.16)}, rotate = 155.33] [fill={rgb, 255:red, 0; green, 0; blue, 0 }  ][line width=0.08]  [draw opacity=0] (8.93,-4.29) -- (0,0) -- (8.93,4.29) -- cycle    ;
\draw    (401.68,122.27) -- (414,122.27) ;
\draw [shift={(398.68,122.27)}, rotate = 0] [fill={rgb, 255:red, 0; green, 0; blue, 0 }  ][line width=0.08]  [draw opacity=0] (8.93,-4.29) -- (0,0) -- (8.93,4.29) -- cycle    ;

\draw (390.23,314.86) node [anchor=north west][inner sep=0.75pt]   [align=left] {$\displaystyle \hat{\boldsymbol{n}}_{\mathrm{loc}}$};
\draw (272.68,433.05) node [anchor=north west][inner sep=0.75pt]   [align=left] {A};
\draw (392.04,418.72) node [anchor=north west][inner sep=0.75pt]   [align=left] {B};
\draw  [color={rgb, 255:red, 0; green, 0; blue, 0 }  ,draw opacity=0 ][fill={rgb, 255:red, 255; green, 255; blue, 255 }  ,fill opacity=1 ]  (178,164) -- (304,164) -- (304,188) -- (178,188) -- cycle  ;
\draw (181,168) node [anchor=north west][inner sep=0.75pt]   [align=left] {mean sea surface};
\draw (395.23,346.86) node [anchor=north west][inner sep=0.75pt]   [align=left] {$\displaystyle \Theta \mathrm{_{in,loc}}$};
\draw (403.23,75.86) node [anchor=north west][inner sep=0.75pt]   [align=left] {$\displaystyle \hat{\boldsymbol{n}}$};
\draw (354.23,75.86) node [anchor=north west][inner sep=0.75pt]   [align=left] {$\displaystyle \hat{\boldsymbol{n}}_{\mathrm{loc}}$};
\draw (334.68,450.01) node [anchor=north west][inner sep=0.75pt]  [rotate=-349.97] [align=left] {$\displaystyle \Lambda _{\mathrm{AB}}$};
\draw (219.77,310.63) node [anchor=north west][inner sep=0.75pt]  [color={rgb, 255:red, 255; green, 0; blue, 0 }  ,opacity=1 ,rotate=-48.64] [align=left] {$\displaystyle \Lambda _{\mathrm{AB}}\sin( \theta \mathrm{_{in,loc}})$};
\draw (383,103) node [anchor=north west][inner sep=0.75pt]   [align=left] {$\displaystyle \psi $};
\draw (329,269.5) node [anchor=north west][inner sep=0.75pt]   [align=left] {\begin{minipage}[lt]{108.53pt}\setlength\topsep{0pt}
\begin{center}
In phase when: \\$\displaystyle 2\Lambda _{\mathrm{AB}}\sin( \Theta \mathrm{_{in,loc}}) \ =\lambda $
\end{center}

\end{minipage}};
\draw  [color={rgb, 255:red, 0; green, 0; blue, 0 }  ,draw opacity=0 ][fill={rgb, 255:red, 255; green, 255; blue, 255 }  ,fill opacity=1 ]  (288,49) -- (334,49) -- (334,73) -- (288,73) -- cycle  ;
\draw (291,53) node [anchor=north west][inner sep=0.75pt]   [align=left] {Tx/Rx};

\end{tikzpicture}

%% file: Chapters/10_Ship.tex
\label{sec:ship}
\subsection{Ship Trajectory}\label{sec:shipTrajectory}
    The simulated ship follows a time-stamped, land-avoiding maritime route between a user-defined start and end position (\cref{tab:userInputs}). The route is planned over a navigation mesh constructed from polygons distributed over the \ac{ROI}. Grid nodes at a configurable spacing are placed inside a bounding box spanned by the two endpoints plus a margin, nodes on land or within a configurable safety distance from shore (default \SI{12}{nmi}) are discarded, and the remaining nodes are connected by edges if the connecting segment does not intersect the coastline. Each edge is weighted by its haversine distance, and the route is obtained as the shortest path on this graph. The resulting waypoint sequence is simplified and time-sampled at the constant, configurable cruise speed of the ship, yielding geodetic positions aligned with the simulation epochs. The ship heading, required by the \ac{RCS} model described below, follows from the bearing between consecutive trajectory samples. Ship routes are cached on disk and reused as long as the inputs affecting the route are unchanged.

\subsection{Ship \ac{RCS}} \label{sec:shipRcs}
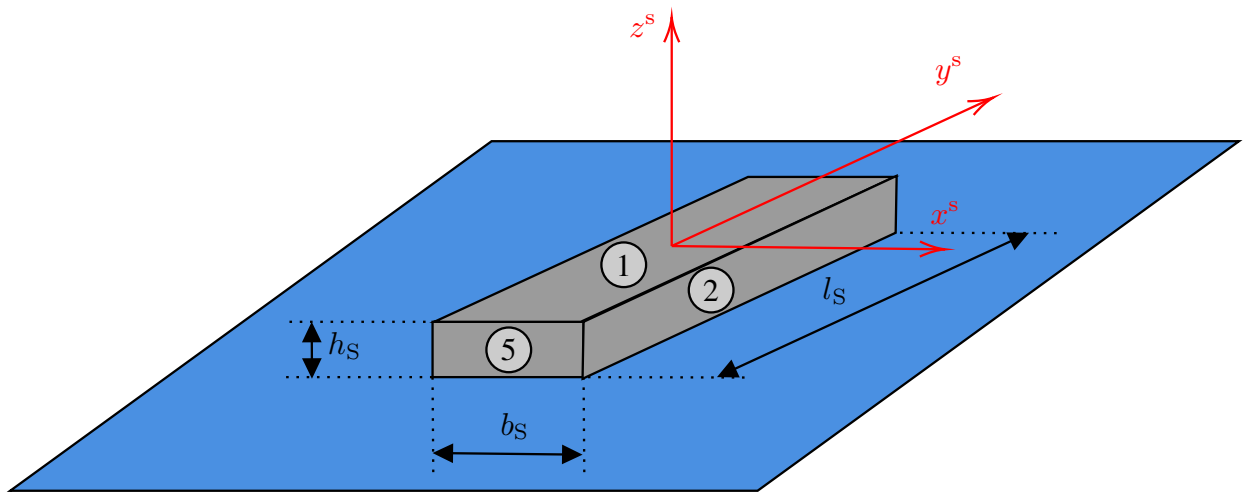
\begin{figure}[htb]
        \centering
        \resizebox{1.0\columnwidth}{!}{
          \input{Figures/Tikz/ship}
        }
        \caption{Ship model. A box with length $l_\mathrm{S}$, beam $b_\mathrm{S}$ and freeboard $h_\mathrm{S}$ above the water. The five plates are the deck (1), the starboard (2) and port (3) hull sides, the bow (4) and the stern (5). Plates 3 and 4 face away from the viewer and cannot be seen. The red arrows show the ship frame $\{s\}$.} \label{fig:shipRepresentation}
    \end{figure}

    In contrast to the area-extensive ocean return of \cref{sec:OceanModel}, the ship is modeled as a point target with an absolute bistatic \ac{RCS}. The hull is idealized as a rectangular box with length $l_\mathrm{S}$, beam $b_\mathrm{S}$, and freeboard $h_\mathrm{S}$ (\cref{fig:shipRepresentation}), made of five perfectly conducting flat plates and four hull-sea corners. \Cref{eq:shipRcs} adds the cross-sections as powers and ignores their relative phase. The corner at each face $\mathrm{F} \in \{\mathrm{stbd}, \mathrm{port}, \mathrm{bow}, \mathrm{stern}\}$ adds a coherent part $\sigma_{\mathrm{dh},\mathrm{F}}$ and a diffuse part $\sigma_{\mathrm{dif},\mathrm{F}}$.
    \begin{equation}
        \sigma_\mathrm{ship} = \sum_{i=1}^{5} \sigma_{\mathrm{plate}\,i} + \sum_{\mathrm{F}} \left(\sigma_{\mathrm{dh},\mathrm{F}} + \sigma_{\mathrm{dif},\mathrm{F}}\right) \label{eq:shipRcs}
    \end{equation}

    \Cref{fig:shipRepresentation} shows the ship frame $(x^\mathrm{s}, y^\mathrm{s}, z^\mathrm{s})$, and the abstraction of a ship used in this simulator. The simulator builds it for each time sample. The $z^\mathrm{s}$ axis is the local surface normal and points to the zenith (mast). The $y^\mathrm{s}$ axis points to the trajectory heading (the bow), projected onto the local tangent plane. The $x^\mathrm{s}$ axis points to starboard and is the cross product of the $y^\mathrm{s}$ and $z^\mathrm{s}$ axes. The plate normals and edges are aligned with the ship axes $x^\mathrm{s}$, $y^\mathrm{s}$ and $z^\mathrm{s}$ (\cref{fig:shipRepresentation}).

    Each plate $i$ contributes $\sigma_{\mathrm{plate}\,i}$, the physical-optics bistatic cross-section of a rectangular perfectly conducting plate \cite{Knott2004}, evaluated with its own normal, edge directions and edge lengths. The plate area $A$, the obliquity $\eta = (\cos\theta_\mathrm{Tx} + \cos\theta_\mathrm{Rx})/2$ with the angles $\theta_\mathrm{Tx}$ and $\theta_\mathrm{Rx}$ between the plate normal and the directions to the transmitter and to the receiver, and the normalized sinc $\mathrm{sinc}(x) = \sin(\pi x)/(\pi x)$ are shown in \cref{eq:plateRcs}.
    \begin{align}
        \sigma_\mathrm{plate} &= \frac{4\pi A^2}{\lambda^2} \eta^2 \mathrm{sinc}^2(u_1) \mathrm{sinc}^2(u_2)\,V \label{eq:plateRcs}
    \end{align}
    where
    \begin{align}
                u_j &= \frac{a_j}{\lambda} \left(\bm{\hat{n}}_\mathrm{TxS} - \bm{\hat{n}}_\mathrm{SRx}\right) \cdot \bm{\hat{e}}_j, \qquad j \in \{1,2\} \label{eq:plateFormFactor}
    \end{align}
    
    \Cref{eq:plateFormFactor} gives the form-factor arguments $u_j$. In \cref{eq:plateFormFactor}, $\bm{\hat{n}}_\mathrm{TxS}$ and $\bm{\hat{n}}_\mathrm{SRx}$ are the unit direction vectors from the transmitter to the ship and from the ship to the receiver, and $a_j$ and $\bm{\hat{e}}_j$ are the side length and in-plane direction of plate edge $j$.

    The vector $\bm{\hat{n}}_\mathrm{TxS} - \bm{\hat{n}}_\mathrm{SRx}$ is the negative of the scattering vector $\bm{q}^\mathrm{t}$ of \cref{sec:incoherentGO}. Both $\mathrm{sinc}$ factors peak when this vector is parallel to the plate normal. The plate then mirrors the transmitter into the receiver, and $\theta_\mathrm{Tx} = \theta_\mathrm{Rx}$. The visibility factor $V \in \{0, 1\}$ is one only when the outward plate normal faces both the transmitter and the receiver. Otherwise, the box blocks the incident or the scattered wave.

    Each face $\mathrm{F}$ meets the sea in a \SI{90}{\degree} corner with edge direction $\bm{\hat{e}}_\mathrm{F}$ and edge length $l_\mathrm{F}$ ($l_\mathrm{S}$ for the sides, $b_\mathrm{S}$ for bow and stern). Leg 1 is the face, with outward normal $\bm{\hat{n}}_1 = \bm{\hat{n}}_\mathrm{F}$. Leg 2 is the sea, with normal $\bm{\hat{n}}_2 = \bm{\hat{z}}^\mathrm{s}$. Both legs are $h_\mathrm{S}$ wide. With $c_{\mathrm{Tx},j} = -\bm{\hat{n}}_\mathrm{TxS} \cdot \bm{\hat{n}}_j$ and $c_{\mathrm{Rx},j} = \bm{\hat{n}}_\mathrm{SRx} \cdot \bm{\hat{n}}_j$, the coherent corner return is
    \begin{align}
        \sigma_{\mathrm{dh},\mathrm{F}} &= \left|R_\mathrm{RR}\!\left(\Theta_\mathrm{in}\right)\right|^2 e^{-\kappa}\, \frac{4\pi l_\mathrm{F}^2}{\lambda^2}\, \mathrm{sinc}^2\!\left(u_\mathrm{F}\right) \left|S_1 + S_2\right|^2 V_\mathrm{w} \label{eq:dihedralRcs}
        \\
        S_1 &= \tfrac{1}{2}\left(c_{\mathrm{Tx},1} + c_{\mathrm{Rx},1}\right) w_1\, e^{\mathrm{i}\pi v_1} \mathrm{sinc}\!\left(v_1\right) \label{eq:dihedralPath}
        \\
        w_1 &= h_\mathrm{S} \min\!\left(1, \tfrac{c_{\mathrm{Tx},2}}{c_{\mathrm{Tx},1}}\right), \quad v_1 = \tfrac{w_1}{\lambda} \left(c_{\mathrm{Tx},2} - c_{\mathrm{Rx},2}\right) \notag
    \end{align}

    $u_\mathrm{F}$ follows from \cref{eq:plateFormFactor} with $a_j = l_\mathrm{F}$ and $\bm{\hat{e}}_j = \bm{\hat{e}}_\mathrm{F}$. $S_2$ follows from $S_1$ with the indices 1 and 2 swapped. Path $S_1$ meets the sea first, path $S_2$ the hull first, and $w_j$ is the lit width of leg $j$. $V_\mathrm{w} = 1$ only if all four cosines are positive. Otherwise, the corner shadows itself.

    A metal bounce reverses the circular sense, so the plates reach the \ac{LHCP} receiver in full. After the two corner bounces, only the part that the sea reflects in the same sense is \ac{LHCP}. The corner therefore uses $\left|R_\mathrm{RR}\right|^2$ \cref{eq:circularFresnel} at $\cos{\left(\Theta_\mathrm{in}\right)} = c_{\mathrm{Tx},2}$, which is the same on both paths. Sea roughness removes the coherent corner through $\kappa$ \cref{eq:rayleighRoughness}.

    A rough sea also scatters in all directions, and the hull mirrors part of this scatter to the receiver. On one path, the sea scatters toward the receiver image. On the other, the transmitter image lights the sea. The image of a direction $\bm{\hat{n}}$ is $\bm{\hat{n}}' = \bm{\hat{n}} - 2\left(\bm{\hat{n}} \cdot \bm{\hat{n}}_\mathrm{F}\right) \bm{\hat{n}}_\mathrm{F}$. Each path sees the sea strip that the face mirrors, which gives
    \begin{equation}
        \begin{split}
            \sigma_{\mathrm{dif},\mathrm{F}} = l_\mathrm{F} h_\mathrm{S} \Bigl[ &\tfrac{c_{\mathrm{Rx},1}}{c_{\mathrm{Rx},2}}\, \sigma^0_\mathrm{RR}\!\left(\bm{\hat{n}}_\mathrm{TxS}, \bm{\hat{n}}'_\mathrm{SRx}\right) \\
            + &\tfrac{c_{\mathrm{Tx},1}}{c_{\mathrm{Tx},2}}\, \sigma^0_\mathrm{RR}\!\left(\bm{\hat{n}}'_\mathrm{TxS}, \bm{\hat{n}}_\mathrm{SRx}\right) \Bigr] V_\mathrm{w}
        \end{split} \label{eq:diffuseCorner}
    \end{equation}

    Here, $\sigma^0_\mathrm{RR}$ is the same-sense ocean \ac{NRCS}: $\sigma^0_\mathrm{GO}$ \cref{eq:goNrcs} with $\left|R_\mathrm{RR}\right|^2$, plus the two-scale Bragg term with $g_\mathrm{RR}$ (\cref{sec:braggBackscatter}). The two paths add in power.

    The model omits the polarimetric plate response, higher-order bounces, and edge diffraction. Waves and roll change the corner angle by $\delta$ and deflect the coherent return by $2\delta$. Straight, perfectly conducting edges give narrower lobes than a real hull. The box bow is a flat vertical face of width $b_\mathrm{S}$. A real bow is raked and pointed, so the bow corner overestimates the return of a real ship seen from ahead. The sea next to the hull has the open-sea roughness of \cref{sec:OceanModel}. Bow waves and waves reflected from the hull change this roughness, and thus the diffuse corner. A real antenna also receives the opposite-sense corner return, reduced by its cross-polar isolation. For an isolation of \SI{20}{\decibel}, this part exceeds the modeled diffuse corner near broadside. The model is therefore representative, not calibrated. A measured or full-wave \ac{RCS} table can replace it without changes to the link budget.

%% file: Figures/Tikz/ship.tex
\tikzset{every picture/.style={line width=0.75pt}} %

\begin{tikzpicture}[x=0.75pt,y=0.75pt,yscale=-1,xscale=1]

\draw  [fill={rgb, 255:red, 74; green, 144; blue, 226 }  ,fill opacity=1 ] (268.67,75.41) -- (593.67,75.41) -- (384.35,227.41) -- (59.35,227.41) -- cycle ;
\draw  [fill={rgb, 255:red, 155; green, 155; blue, 155 }  ,fill opacity=1 ] (243,153.94) -- (308.67,153.94) -- (308.67,178) -- (243,178) -- cycle ;
\draw  [fill={rgb, 255:red, 155; green, 155; blue, 155 }  ,fill opacity=1 ] (380.19,90.94) -- (443.86,90.94) -- (307.45,153.94) -- (243.78,153.94) -- cycle ;
\draw  [fill={rgb, 255:red, 155; green, 155; blue, 155 }  ,fill opacity=1 ] (308.67,153.94) -- (444.81,90.46) -- (444.38,115.22) -- (308.23,178.71) -- cycle ;
\draw  [dash pattern={on 0.84pt off 2.51pt}]  (180.78,153.94) -- (244.45,153.94) ;
\draw  [dash pattern={on 0.84pt off 2.51pt}]  (179.33,178) -- (243,178) ;
\draw  [dash pattern={on 0.84pt off 2.51pt}]  (378.67,178.17) -- (308.67,178) ;
\draw  [dash pattern={on 0.84pt off 2.51pt}]  (308.67,178) -- (309,222) ;
\draw  [dash pattern={on 0.84pt off 2.51pt}]  (243,178) -- (243.33,222) ;
\draw  [dash pattern={on 0.84pt off 2.51pt}]  (514.38,115.39) -- (444.38,115.22) ;
\draw    (499.65,116.48) -- (369.39,176.74) ;
\draw [shift={(366.67,178)}, rotate = 335.18] [fill={rgb, 255:red, 0; green, 0; blue, 0 }  ][line width=0.08]  [draw opacity=0] (8.93,-4.29) -- (0,0) -- (8.93,4.29) -- cycle    ;
\draw [shift={(502.38,115.22)}, rotate = 155.18] [fill={rgb, 255:red, 0; green, 0; blue, 0 }  ][line width=0.08]  [draw opacity=0] (8.93,-4.29) -- (0,0) -- (8.93,4.29) -- cycle    ;
\draw    (305.23,211.68) -- (246,211.03) ;
\draw [shift={(243,211)}, rotate = 0.62] [fill={rgb, 255:red, 0; green, 0; blue, 0 }  ][line width=0.08]  [draw opacity=0] (8.93,-4.29) -- (0,0) -- (8.93,4.29) -- cycle    ;
\draw [shift={(308.23,211.71)}, rotate = 180.62] [fill={rgb, 255:red, 0; green, 0; blue, 0 }  ][line width=0.08]  [draw opacity=0] (8.93,-4.29) -- (0,0) -- (8.93,4.29) -- cycle    ;
\draw    (190.55,175.71) -- (190.47,156.94) ;
\draw [shift={(190.45,153.94)}, rotate = 89.75] [fill={rgb, 255:red, 0; green, 0; blue, 0 }  ][line width=0.08]  [draw opacity=0] (8.93,-4.29) -- (0,0) -- (8.93,4.29) -- cycle    ;
\draw [shift={(190.56,178.71)}, rotate = 269.75] [fill={rgb, 255:red, 0; green, 0; blue, 0 }  ][line width=0.08]  [draw opacity=0] (8.93,-4.29) -- (0,0) -- (8.93,4.29) -- cycle    ;
\draw [color={rgb, 255:red, 255; green, 0; blue, 0 }  ,draw opacity=1 ]   (347,121) -- (347,23.42) ;
\draw [shift={(347,21.42)}, rotate = 90] [color={rgb, 255:red, 255; green, 0; blue, 0 }  ,draw opacity=1 ][line width=0.75]    (10.93,-3.29) .. controls (6.95,-1.4) and (3.31,-0.3) .. (0,0) .. controls (3.31,0.3) and (6.95,1.4) .. (10.93,3.29)   ;
\draw [color={rgb, 255:red, 255; green, 0; blue, 0 }  ,draw opacity=1 ]   (347,121) -- (485.04,57.26) ;
\draw [shift={(486.86,56.42)}, rotate = 155.21] [color={rgb, 255:red, 255; green, 0; blue, 0 }  ,draw opacity=1 ][line width=0.75]    (10.93,-3.29) .. controls (6.95,-1.4) and (3.31,-0.3) .. (0,0) .. controls (3.31,0.3) and (6.95,1.4) .. (10.93,3.29)   ;
\draw [color={rgb, 255:red, 255; green, 0; blue, 0 }  ,draw opacity=1 ]   (347,121) -- (463.86,122.4) ;
\draw [shift={(465.86,122.42)}, rotate = 180.68] [color={rgb, 255:red, 255; green, 0; blue, 0 }  ,draw opacity=1 ][line width=0.75]    (10.93,-3.29) .. controls (6.95,-1.4) and (3.31,-0.3) .. (0,0) .. controls (3.31,0.3) and (6.95,1.4) .. (10.93,3.29)   ;
\draw  [fill={rgb, 255:red, 255; green, 255; blue, 255 }  ,fill opacity=0.5 ] (354.42,140.14) .. controls (354.42,134.77) and (358.77,130.42) .. (364.14,130.42) .. controls (369.51,130.42) and (373.86,134.77) .. (373.86,140.14) .. controls (373.86,145.51) and (369.51,149.86) .. (364.14,149.86) .. controls (358.77,149.86) and (354.42,145.51) .. (354.42,140.14) -- cycle ;
\draw  [fill={rgb, 255:red, 255; green, 255; blue, 255 }  ,fill opacity=0.5 ] (316.42,129.14) .. controls (316.42,123.77) and (320.77,119.42) .. (326.14,119.42) .. controls (331.51,119.42) and (335.86,123.77) .. (335.86,129.14) .. controls (335.86,134.51) and (331.51,138.86) .. (326.14,138.86) .. controls (320.77,138.86) and (316.42,134.51) .. (316.42,129.14) -- cycle ;

\draw  [fill={rgb, 255:red, 255; green, 255; blue, 255 }  ,fill opacity=0.5 ] (266.42,166.14) .. controls (266.42,160.77) and (270.77,156.42) .. (276.14,156.42) .. controls (281.51,156.42) and (285.86,160.77) .. (285.86,166.14) .. controls (285.86,171.51) and (281.51,175.86) .. (276.14,175.86) .. controls (270.77,175.86) and (266.42,171.51) .. (266.42,166.14) -- cycle ;

\draw (196,157) node [anchor=north west][inner sep=0.75pt]   [align=left] {$\displaystyle h\mathrm{_{S}}$};
\draw (271,192) node [anchor=north west][inner sep=0.75pt]   [align=left] {$\displaystyle b\mathrm{_{S}}$};
\draw (411,133) node [anchor=north west][inner sep=0.75pt]   [align=left] {$\displaystyle l\mathrm{_{S}}$};
\draw (458,100) node [anchor=north west][inner sep=0.75pt]  [color={rgb, 255:red, 255; green, 0; blue, 0 }  ,opacity=1 ] [align=left] {$\displaystyle x\mathrm{^{s}}$};
\draw (460,37) node [anchor=north west][inner sep=0.75pt]  [color={rgb, 255:red, 255; green, 0; blue, 0 }  ,opacity=1 ] [align=left] {$\displaystyle y\mathrm{^{s}}$};
\draw (327,19) node [anchor=north west][inner sep=0.75pt]  [color={rgb, 255:red, 255; green, 0; blue, 0 }  ,opacity=1 ] [align=left] {$\displaystyle z\mathrm{^{s}}$};
\draw (326.14,129.14) node   [align=left] {1};
\draw (364.14,140.14) node   [align=left] {2};
\draw (276.14,166.14) node   [align=left] {5};

\end{tikzpicture}

%% file: Chapters/11_IllustrationCase.tex
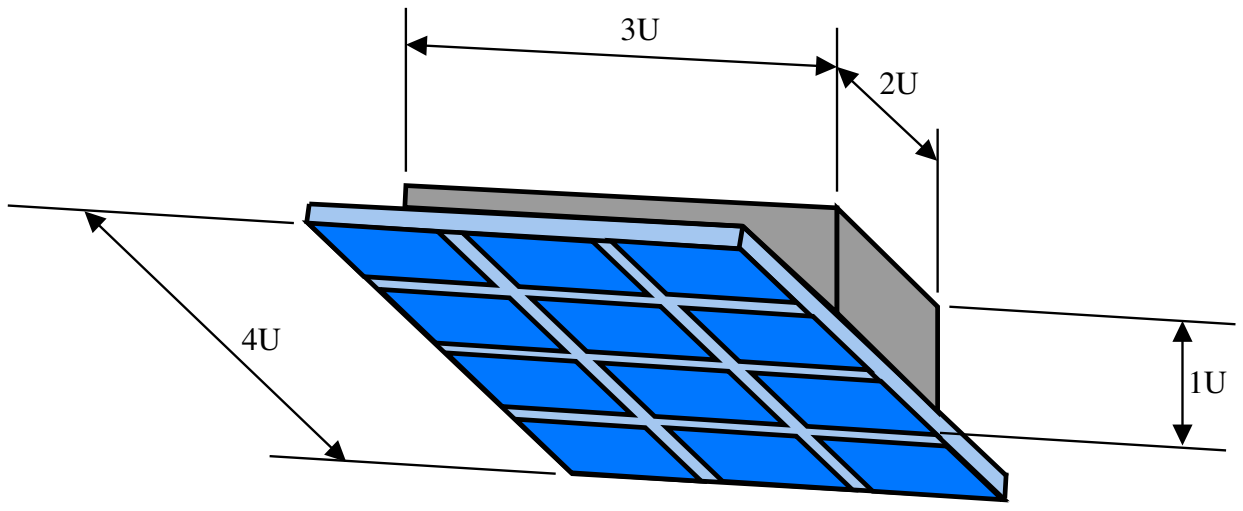
\begin{figure}
        \centering
        \resizebox{1.0\columnwidth}{!}{
            \input{Figures/Tikz/6U_sat}
        }
        \caption{Illustration of the \ac{6U} cubesat used in this case study. \ac{PA} visible on the bottom side of the satellite.}
        \label{fig:6U}
    \end{figure}

\label{sec:caseStudy}
    In this section, the capabilities of the simulator are demonstrated on a representative scenario by estimating area coverage, ship signal versus background signal strength, total received power and \ac{SNR} measurements.
    For this purpose, a \ac{6U} cubesat with two foldable solar panels was modeled. Each solar panel has a width of 1U and a length of 3U as shown in \cref{fig:6U}. To maximize the antenna area it was assumed that the flat underside of the satellite is covered with a total of 12 \ac{GNSS-R} antenna elements in a $4 \times 3$ configuration. The solar cells are assumed to be located on the opposite side.

    The \ac{GNSS-R} antenna elements are spaced out $d_\mathrm{x} = d_\mathrm{y} = \SI{9.51}{\centi\meter}$ in either direction, which is $\lambda/2$ at \ac{GPS} L1 and Galileo E1 frequencies and thus optimal for these bands. Only \ac{GPS} and Galileo constellations and the L1, L5 as well as E1 and E5a/b frequencies were considered for this case study. Beamsteering of the \ac{PA} antenna is allowed $\pm\SI{40}{\degree}$ in each plane.

    The \ac{GNSS-R} constellation consists of two satellites in circular \acfp{SSO} at an altitude of about \SI{600}{\kilo\meter}, with $a=\SI{6978.137}{\kilo\meter}$ and $i=\SI{97.79}{\degree}$. The \ac{RAAN} for the satellites is $\Omega = \SI{0}{\degree}$ and $\Omega = \SI{90}{\degree}$. Since both satellites are sun-synchronous, the two orbital planes keep a \SI{6}{\hour} difference in the local time of the ascending node. Both satellites are propagated over the same simulation window.

    To reflect realistic conditions, the \ac{GNSS} constellations include only the satellites operational on a user-defined input date. The corresponding \acp{TLE} and \ac{PRN} code assignments are retrieved for the same date, so any date can be simulated. In this work, the input date was set to \DTMdate{2025-04-02}.

    All the parameters of the case study are listed in \cref{tab:scenarioParameters} in \cref{app:appD}.    
    
\subsection{Area Coverage Analysis}
    Coverage counts how often a reflection track crosses a grid cell of the \ac{ROI}. In specular mode, the track is that of the specular reflection point $\bm{r}_\mathrm{S}$. In backscatter mode, the track is that of the \ac{BRP} $\bm{r}_\mathrm{B}$. This analysis is a purely geometric count of possible detection opportunities. It does not consider the signal strength.

    The \ac{ROI} which was chosen for this analysis consists of the Norwegian \ac{EEZ}. The whole \ac{ROI} has been divided into $\SI{30}{\kilo\meter} \times \SI{30}{\kilo\meter}$ grid cells. A duration of \SI{24}{\hour} was chosen for this simulation, so the result covers all passes of both satellites within one day.

    Furthermore, the geocentric angle $\theta_\mathrm{c}$ between the transmitter and the receiver must not exceed $\theta_\mathrm{max} = \SI{80}{\degree}$ (see \cref{subsec:geometricScreening}, \cref{eq:theta_max}), and the \ac{PA} beam must be able to steer to the reflection ($\pm\SI{40}{\degree}$) while the \ac{PA} boresight points to nadir. In backscatter mode, the incidence angle at the \ac{BRP} must not exceed $\SI{45}{\degree}$.
    \begin{figure*}[tb]
        \centering
        \resizebox{1.5\columnwidth}{!}{
            \includegraphics[width=1.0\linewidth]{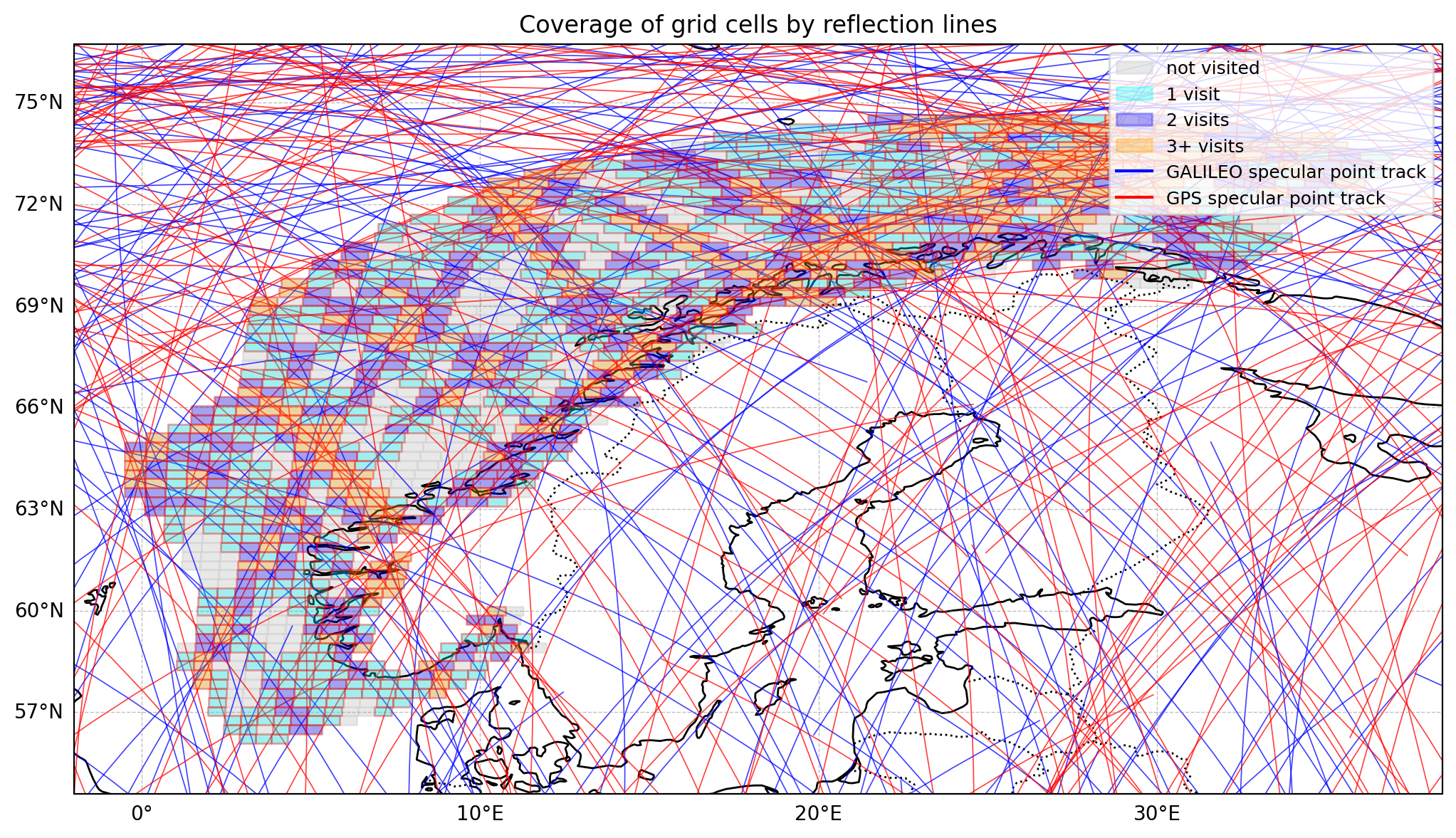}
        }
        \vspace{-2mm}
        \caption{Specular area coverage over the Norwegian \ac{EEZ} within \SI{24}{\hour}} \label{fig:areaCoverageSpecular}
    \end{figure*}
    \Cref{fig:areaCoverageSpecular} shows the results for the specular reflection mode. A grid cell counts as covered when a specular-point track $\bm{r}_\mathrm{S}$ crosses it. The glistening zone around the specular point depends on the sea state and can be larger than one grid cell.

\begin{figure*}[tbh]
        \centering
        \resizebox{1.5\columnwidth}{!}{
            \includegraphics[width=1.0\linewidth]{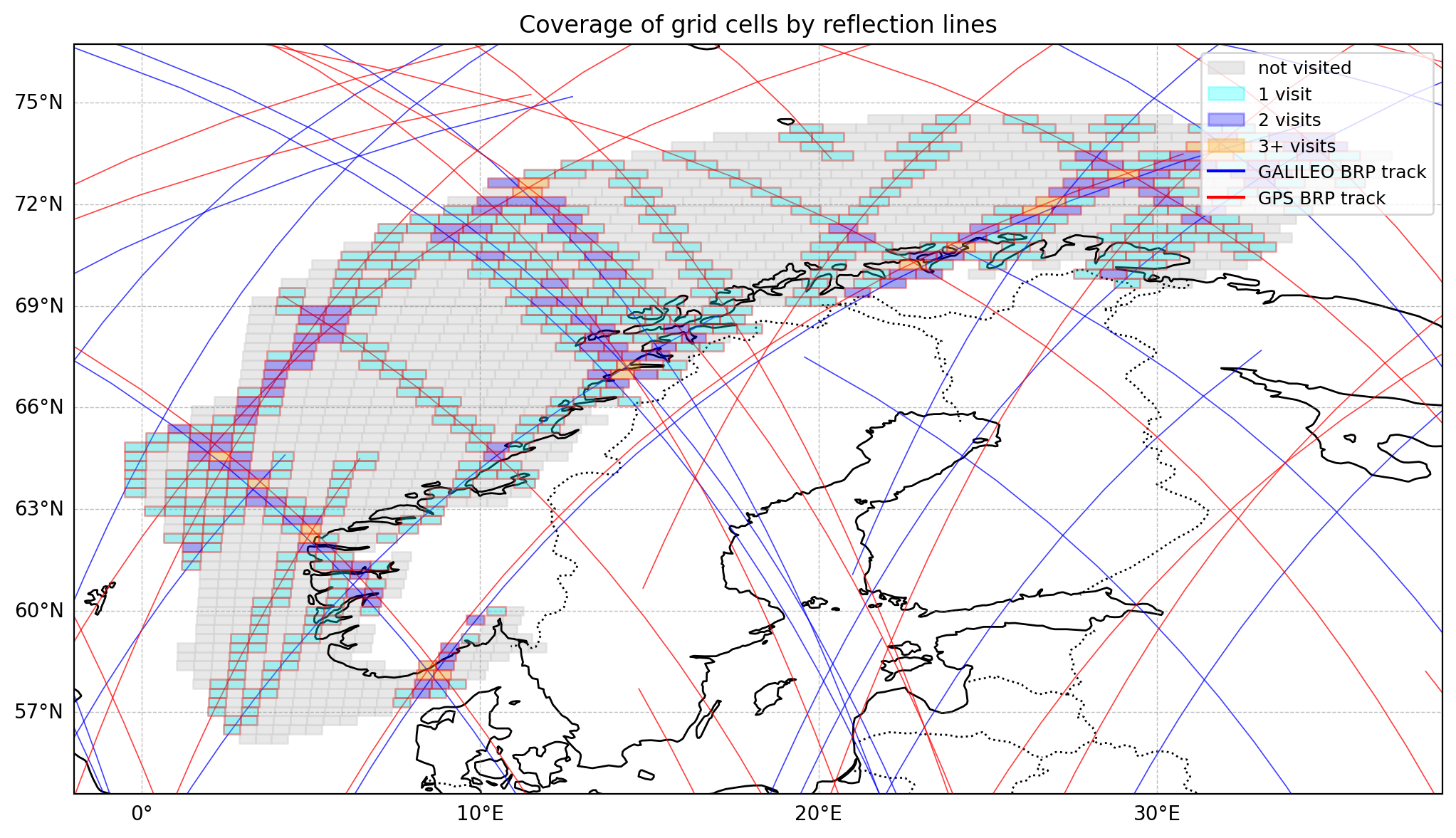}
        }
        \vspace{-2mm}
        \caption{Backscatter area coverage over the Norwegian \ac{EEZ} within \SI{24}{\hour}} \label{fig:areaCoverageBack}
    \end{figure*}

\Cref{fig:areaCoverageBack} shows the results for the backscatter mode. A grid cell counts as covered when the \ac{BRP} track crosses it.
    Over the \SI{24}{\hour} window, 1039 grid cells were covered in specular mode and 568 grid cells in backscatter mode (see~\cref{tab:coverageCellCounts} in \cref{app:appD}). Specular mode also revisits more cells. 592 cells receive at least two visits, compared to 140 in backscatter mode. A \ac{BRP} exists only when the transmitter lies behind the receiver on the line of sight and this line meets the surface at an incidence angle of at most \SI{45}{\degree}. This geometric occurrence is rarer than the one needed to form a specular reflection point.

    With two satellites, specular mode visits about \SI{80}{\percent} of the region within \SI{24}{\hour}, and backscatter mode about \SI{44}{\percent}. These are, however, merely geometric opportunities. The antenna footprint is much larger than one grid cell, so a ship can lie inside the footprint far away from the tracks. In the Monte Carlo simulation of \crefrange{subsec:shipSignVsBackgr}{subsec:SNR_SNIR}, \SI{90}{\percent} of the footprint-overlap events in both modes lie between about \SI{70}{\kilo\meter} and \SI{1000}{\kilo\meter} from the reflection point (median \SI{275}{\kilo\meter} in specular and \SI{246}{\kilo\meter} in backscatter mode).

\subsection{Ship Versus Background Signal Strength}\label{subsec:shipSignVsBackgr}
    This section investigates how much a potential ship-signal would stand out compared to the ocean reflection.
    In order to maximize a potential ship signal in this illustrative example, a \acf{VLCC} was chosen as a representative ship. The \ac{VLCC} chosen here has the dimensions: $l_\mathrm{S} = \SI{330}{\meter}$, $b_\mathrm{S} = \SI{60}{\meter}$ and $h_\mathrm{S} = \SI{20}{\meter}$.

    In forward-scatter mode, the ship hides the sea below its hull and the strips its freeboard hides from the transmitter and the receiver. It thus removes the diffuse power of this sea. This ``forward shadow'' $\Delta P_\mathrm{r}$ is compared with the glint power $P_\mathrm{glint}$ of the \ac{DDC} at $\bm{r}_\mathrm{S}$ (\cref{sec:clutterArea}) by the \ac{SGR}, $\mathrm{SGR} = 10\log_{10}(|\Delta P_\mathrm{r}|/P_\mathrm{glint})$.

    In backscatter mode, the equivalent ratio is the \ac{SCR}, $\mathrm{SCR} = 10\log_{10}(P_\mathrm{ship}/P_\mathrm{ocean})$ in \si{\decibel}, with the ocean power $P_\mathrm{ocean}$ of the \ac{DDC} at $\bm{r}_\mathrm{B}$.
  
    All four powers follow from the link budget of \cref{sec:LinkBudget}, with the ocean \ac{RCS} of \cref{sec:OceanModel} and the ship \ac{RCS} of \cref{sec:ship}.

    The following results come from a Monte Carlo simulation with 500 trials per mode. Both modes use the same 500 draws of the parameters in \cref{tab:mcParameters}. The \ac{GNSS-R} constellation, the ship type, and the receiver settings ($T_\mathrm{coh} = \SI{1}{\milli\second}$, $M = 1$, $T_\mathrm{sys} = \SI{290}{\kelvin}$) were kept constant.
    \begin{figure}[htb]
        \centering
        \resizebox{1.0\columnwidth}{!}{
            \includegraphics[width=1.0\linewidth]{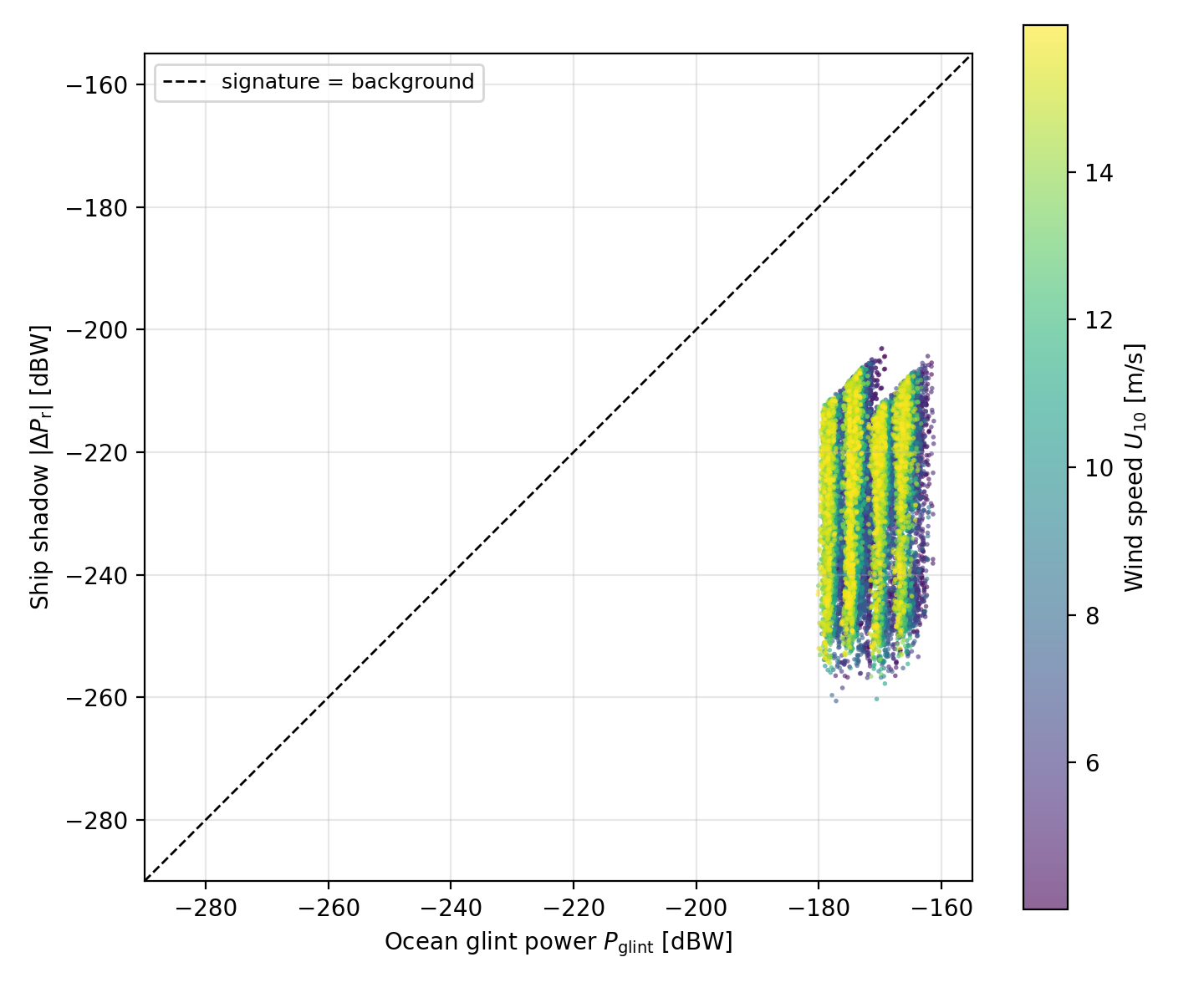}
        }
        \caption{Ship shadow $|\Delta P_\mathrm{r}|$ versus the glint power $P_\mathrm{glint}$ of the \ac{DDC} at $\bm{r}_\mathrm{S}$ for different sea states $U_\mathrm{10}$. From left to right, the stripes are L5, E5a/E5b, L1 and E1. A higher chip rate gives a smaller cell, and Galileo transmits with a higher \ac{EIRP} (\cref{tab:GNSSTransmitters}).}\label{fig:fwdScatVsfwdGlint}
    \end{figure}
    \Cref{fig:fwdScatVsfwdGlint} compares the shadow $|\Delta P_\mathrm{r}|$ of the \ac{VLCC} with the glint power $P_\mathrm{glint}$. The median \ac{SGR} is \SI{-53}{\decibel}, \SI{90}{\percent} of the events lie between \SI{-77}{\decibel} and \SI{-37}{\decibel}, and no event exceeds \SI{-33}{\decibel}. These results show that the modeled ship-induced shadow is small relative to the ocean return.

    \begin{figure}[htb]
        \centering
        \includegraphics[width=\columnwidth]
            {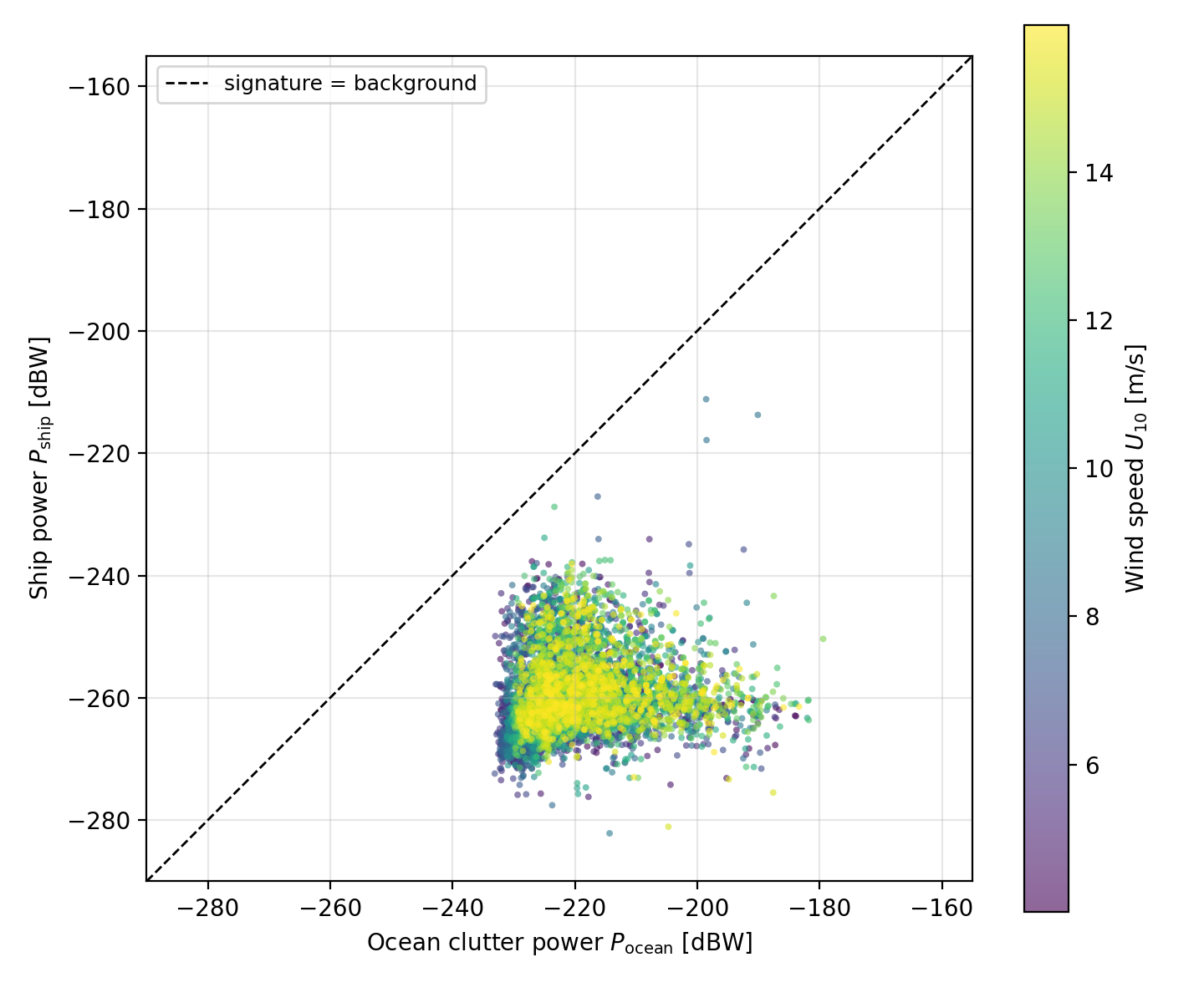}
        \caption{Comparison of the backscattered signal strengths $P_\mathrm{ship}$ versus the ocean backscatter $P_\mathrm{ocean}$ for different sea-states $U_\mathrm{10}$}\label{fig:backScatVsClutter}
    \end{figure}
    \begin{figure}[htb]
        \centering
        \includegraphics[width=\columnwidth]
            {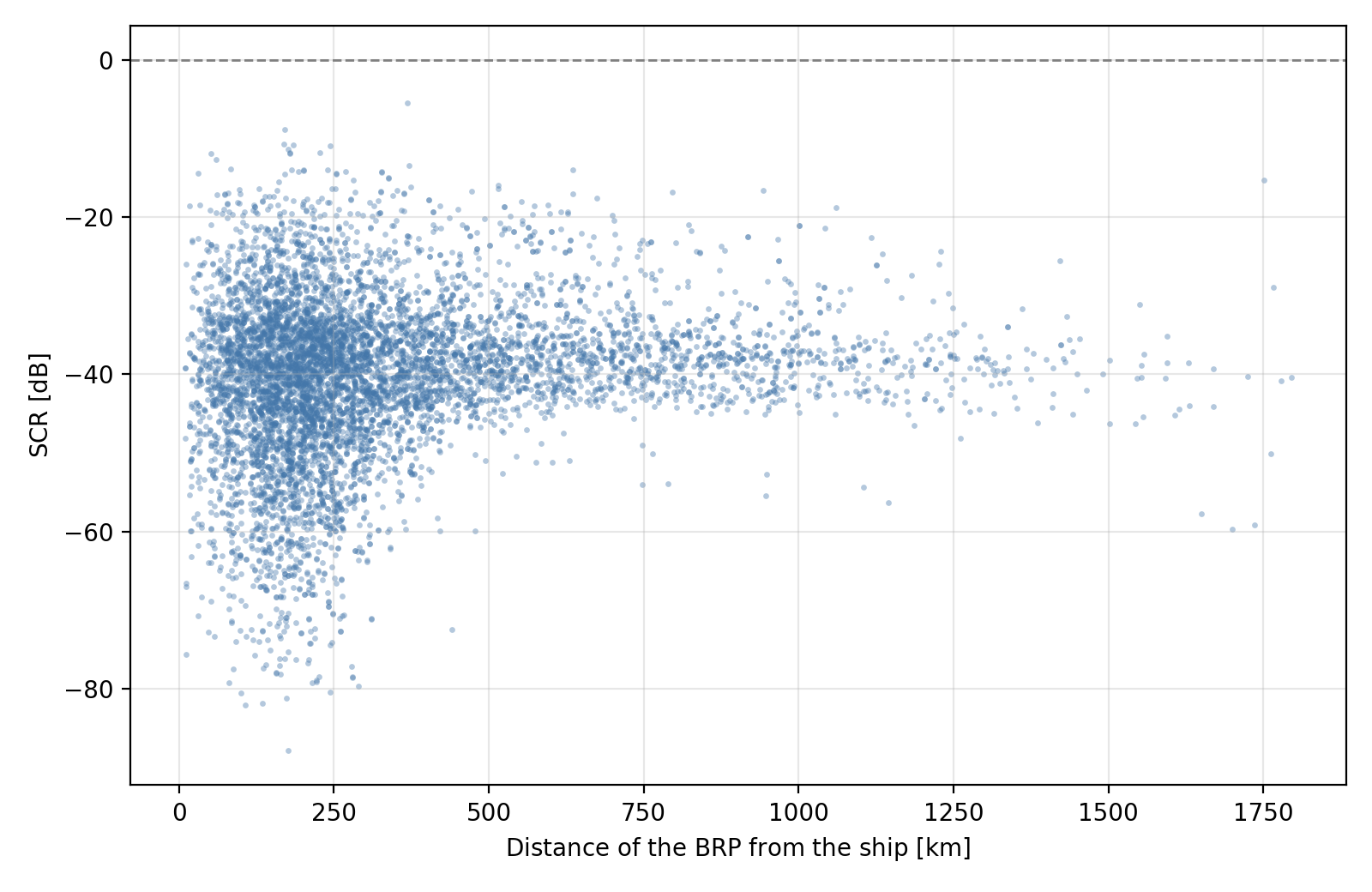}
            \caption{Ship \ac{SCR} versus the distance between the \ac{BRP} and the ship for all backscatter footprint-overlap events of the ensemble (each point is one event). The dashed line marks equal ship and ocean-clutter power ($\mathrm{SCR} = \SI{0}{\decibel}$).} \label{fig:backscatterSignalReturns}
    \end{figure}
    \Cref{fig:backScatVsClutter} compares the backscattered ship power $P_\mathrm{ship}$ with the ocean backscatter $P_\mathrm{ocean}$ for all backscatter events of the Monte Carlo simulation. All events lie below the dashed line of equal power, which means that the ocean clutter is always stronger than the ship return. Furthermore, as the event colors show, both powers increase with the wind speed $U_\mathrm{10}$. From the lowest wind class ($U_\mathrm{10}$ from \SIrange{4}{7}{\meter\per\second}) to the highest ($U_\mathrm{10}$ from \SIrange{13}{16}{\meter\per\second}), the median $P_\mathrm{ocean}$ increases by \SI{3.5}{\decibel} and the median $P_\mathrm{ship}$ by \SI{1.7}{\decibel}. However, this is only a small part of the spread of $P_\mathrm{ocean}$, which covers about \SI{28}{\decibel} for \SI{90}{\percent} of the events. The ship power follows the sea state, since the diffuse corner return in \cref{eq:diffuseCorner} contains the same-sense ocean \ac{NRCS} $\sigma^0_\mathrm{RR}$. The median \ac{SCR} therefore changes only by \SI{1.3}{\decibel}, from \SI{-38.2}{\decibel} in the lowest to \SI{-39.5}{\decibel} in the highest wind class.

    \Cref{fig:backscatterSignalReturns} shows the \ac{SCR} versus the distance between the \ac{BRP} and the ship. Of the 7473 events, 746 (\SI{10}{\percent}) have the \ac{BRP} within \SI{100}{\kilo\meter} of the ship, and none lie within \SI{10}{\kilo\meter}, since the footprints extend over several hundred kilometers. The median \ac{SCR} is \SI{-39}{\decibel}, and no event has $\mathrm{SCR} > \SI{0}{\decibel}$. The \ac{SCR} hardly depends on the distance: the median is \SI{-40}{\decibel} within \SI{100}{\kilo\meter} and \SI{-39}{\decibel} beyond. The strongest event (\SI{-5}{\decibel}) occurs at about \SI{370}{\kilo\meter}, where the hull plates give \SI{90}{\percent} of the ship \ac{RCS}. The ship power varies little (\SI{90}{\percent} within \SI{20}{\decibel}), because the diffuse corner return \cref{eq:diffuseCorner} has no narrow lobe. It gives more than \SI{90}{\percent} of the ship \ac{RCS} in \SI{96}{\percent} of the events. As the \ac{SCR} is a power ratio, these statements do not depend on the receiver noise.

\subsection{Total Received Power}\label{subsec:receivedPower}
\begin{figure}[htb]
        \centering
        \includegraphics[width=\columnwidth]{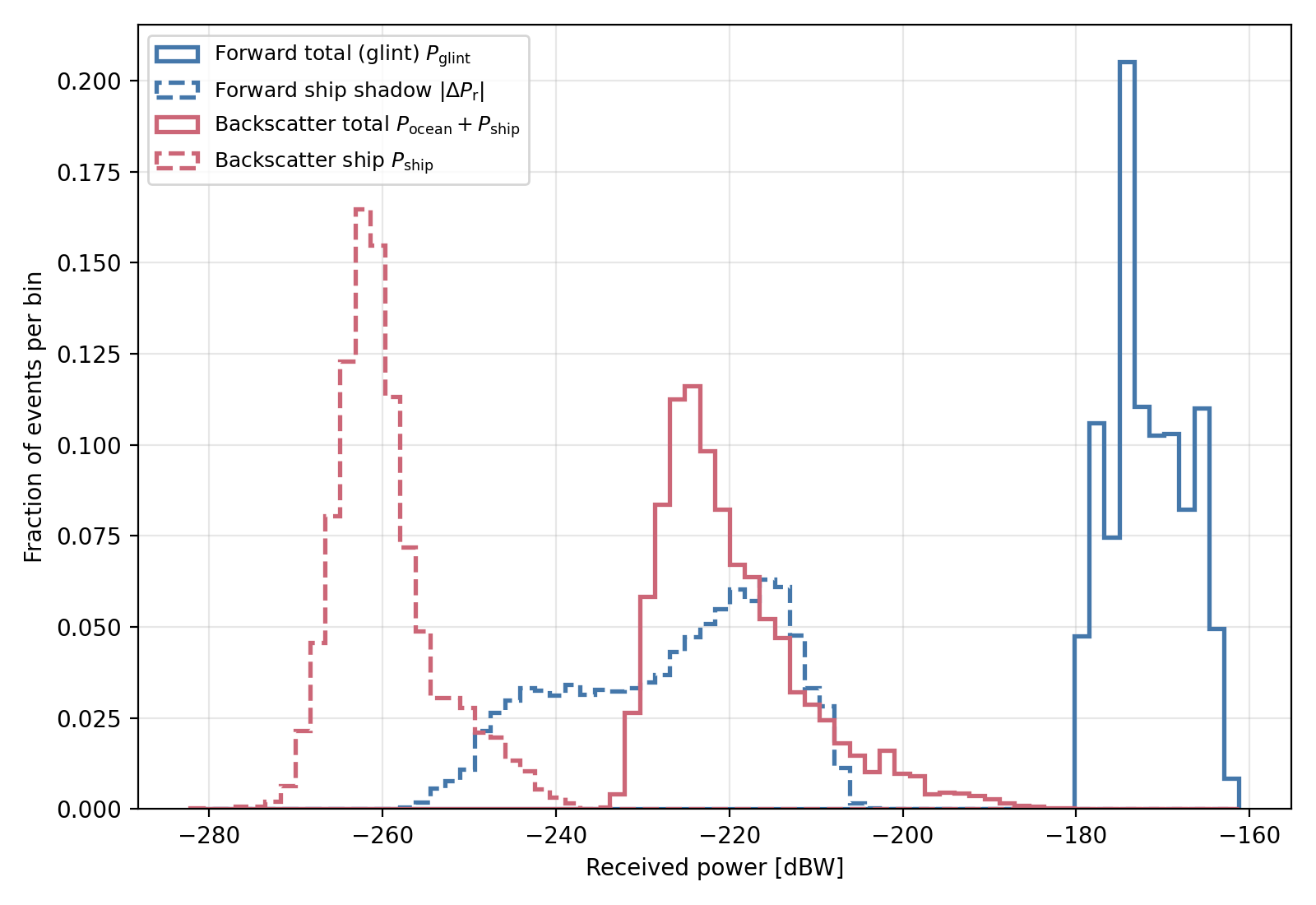}
        \caption{Distribution of the received powers over all events: forward glint $P_\mathrm{glint}$ and ship shadow $|\Delta P_\mathrm{r}|$ (blue), backscatter total $P_\mathrm{ocean} + P_\mathrm{ship}$ and ship power $P_\mathrm{ship}$ (red).} \label{fig:totalPower}
    \end{figure}

    \Cref{fig:totalPower} shows the absolute received powers of all events of the Monte Carlo simulation. The forward glint power $P_\mathrm{glint}$ lies between \SI{-179}{\dBW} and \SI{-165}{\dBW} (\SI{90}{\percent} of the events, median \SI{-172.4}{\dBW}), with one peak per signal.

    The total backscatter power $P_\mathrm{ocean} + P_\mathrm{ship}$ is about \SI{49}{\decibel} weaker (median \SI{-221.7}{\dBW}, \SI{90}{\percent} between \SI{-230}{\dBW} and \SI{-202}{\dBW}) and is dominated by the ocean clutter, as the ship power has a median of only \SI{-260.9}{\dBW}.

\subsection{Signal-to-Noise Ratio}\label{subsec:SNR_SNIR}
    The received powers of \cref{subsec:receivedPower} are compared with the thermal noise of one delay-Doppler bin after correlation. For $T_\mathrm{sys} = \SI{290}{\kelvin}$, $T_\mathrm{coh} = \SI{1}{\milli\second}$ and $M = 1$, the noise level referred to the received power is $N/G_\mathrm{proc} = k_\mathrm{B} T_\mathrm{sys}/(T_\mathrm{coh}\sqrt{M}) = \SI{-174.0}{\dBW}$. The forward glint lies about \SI{2}{\decibel} above this level, whereas the ship shadow lies \SI{50}{\decibel} below it (medians). In backscatter mode, the total power lies about \SI{48}{\decibel} and the ship power about \SI{87}{\decibel} below the noise level. Raising the median backscatter power to the noise level would require $T_\mathrm{coh}\sqrt{M} \approx \SI{59}{\second}$. At $T_\mathrm{coh} = \SI{1}{\milli\second}$, this corresponds to about $3.5\cdot10^{9}$ incoherent looks or \SI{40}{\day} of integration. With $M = 1000$, the glint lies \SI{17}{\decibel} above the noise level, but the backscatter power still lies \SI{33}{\decibel} below it, even before the ship has to stand out from the ocean clutter. A detection analysis with realistic receiver processing is left to future work (see~\cref{sec:future}).

%% file: Figures/Tikz/6U_sat.tex
\tikzset{every picture/.style={line width=0.75pt}} %

\begin{tikzpicture}[x=0.75pt,y=0.75pt,yscale=-1,xscale=1]

\draw  [draw opacity=0][fill={rgb, 255:red, 74; green, 144; blue, 226 }  ,fill opacity=0.5 ] (361.81,170.44) -- (474.16,276.81) -- (290.65,265.86) -- (290.9,266.24) -- (179,160.09) -- cycle ;
\draw  [draw opacity=0][fill={rgb, 255:red, 74; green, 144; blue, 226 }  ,fill opacity=0.5 ] (363.39,161.08) -- (475.35,265.79) -- (474.74,276.69) -- (361.81,170.44) -- (178,160.09) -- (179.19,151.61) -- cycle ;
\draw  [fill={rgb, 255:red, 155; green, 155; blue, 155 }  ,fill opacity=1 ][line width=1.5]  (220.24,143.81) -- (403.44,153.28) -- (403.44,197.89) -- (363.39,161.08) -- (219.79,153.06) -- cycle ;
\draw  [line width=1.5]  (179,160.09) -- (362.26,170.65) -- (474.16,276.81) -- (290.9,266.24) -- cycle ;
\draw [line width=1.5]    (475.35,265.79) -- (474.74,276.69) ;
\draw [line width=1.5]    (179.19,151.61) -- (178,160.09) ;
\draw [line width=1.5]    (179.19,151.61) -- (363.39,161.08) ;
\draw [line width=1.5]    (363.39,161.08) -- (361.81,170.44) ;
\draw [line width=1.5]    (363.39,161.08) -- (475.74,267.45) ;
\draw  [fill={rgb, 255:red, 0; green, 119; blue, 255 }  ,fill opacity=1 ][line width=1.5]  (202.47,182.52) -- (178.64,159.74) -- (233.78,163.33) -- (257.61,186.11) -- cycle ;
\draw  [fill={rgb, 255:red, 0; green, 119; blue, 255 }  ,fill opacity=1 ][line width=1.5]  (232.95,210.7) -- (209.12,187.92) -- (264.26,191.51) -- (288.08,214.28) -- cycle ;
\draw  [fill={rgb, 255:red, 0; green, 119; blue, 255 }  ,fill opacity=1 ][line width=1.5]  (268.26,186.74) -- (244.44,163.96) -- (299.57,167.55) -- (323.4,190.32) -- cycle ;
\draw  [fill={rgb, 255:red, 0; green, 119; blue, 255 }  ,fill opacity=1 ][line width=1.5]  (297.11,214.32) -- (273.29,191.54) -- (328.42,195.13) -- (352.25,217.9) -- cycle ;
\draw  [fill={rgb, 255:red, 0; green, 119; blue, 255 }  ,fill opacity=1 ][line width=1.5]  (261.17,237.68) -- (237.34,214.9) -- (292.48,218.49) -- (316.31,241.26) -- cycle ;
\draw  [fill={rgb, 255:red, 0; green, 119; blue, 255 }  ,fill opacity=1 ][line width=1.5]  (290.65,265.86) -- (266.82,243.08) -- (321.96,246.67) -- (345.78,269.44) -- cycle ;
\draw  [fill={rgb, 255:red, 0; green, 119; blue, 255 }  ,fill opacity=1 ][line width=1.5]  (325.96,241.9) -- (302.14,219.12) -- (357.27,222.71) -- (381.1,245.48) -- cycle ;
\draw  [fill={rgb, 255:red, 0; green, 119; blue, 255 }  ,fill opacity=1 ][line width=1.5]  (354.81,269.48) -- (330.99,246.7) -- (386.12,250.29) -- (409.95,273.06) -- cycle ;
\draw  [fill={rgb, 255:red, 0; green, 119; blue, 255 }  ,fill opacity=1 ][line width=1.5]  (331.05,189.96) -- (307.23,167.18) -- (362.36,170.77) -- (386.19,193.54) -- cycle ;
\draw  [fill={rgb, 255:red, 0; green, 119; blue, 255 }  ,fill opacity=1 ][line width=1.5]  (361.9,218.54) -- (338.08,195.76) -- (393.21,199.35) -- (417.04,222.12) -- cycle ;
\draw  [fill={rgb, 255:red, 0; green, 119; blue, 255 }  ,fill opacity=1 ][line width=1.5]  (390.75,246.12) -- (366.93,223.34) -- (422.06,226.93) -- (445.89,249.7) -- cycle ;
\draw  [fill={rgb, 255:red, 0; green, 119; blue, 255 }  ,fill opacity=1 ][line width=1.5]  (418.6,273.7) -- (394.78,250.92) -- (449.91,254.51) -- (473.74,277.28) -- cycle ;
\draw  [fill={rgb, 255:red, 155; green, 155; blue, 155 }  ,fill opacity=1 ][line width=1.5]  (446.19,195.28) -- (446.19,239.89) -- (403.44,197.89) -- (403.44,153.28) -- cycle ;
\draw    (172.64,159.74) -- (51.07,152.28) ;
\draw    (283.9,266.24) -- (162.33,258.78) ;
\draw    (572.76,202.74) -- (451.19,195.28) ;
\draw    (568.76,256.35) -- (447.19,248.89) ;
\draw    (220.24,137.92) -- (220.24,68.28) ;
\draw    (403.44,146.39) -- (403.44,76.75) ;
\draw    (550.24,251.28) -- (550.24,204.28) ;
\draw [shift={(550.24,201.28)}, rotate = 90] [fill={rgb, 255:red, 0; green, 0; blue, 0 }  ][line width=0.08]  [draw opacity=0] (8.93,-4.29) -- (0,0) -- (8.93,4.29) -- cycle    ;
\draw [shift={(550.24,254.28)}, rotate = 270] [fill={rgb, 255:red, 0; green, 0; blue, 0 }  ][line width=0.08]  [draw opacity=0] (8.93,-4.29) -- (0,0) -- (8.93,4.29) -- cycle    ;
\draw    (400.44,93.23) -- (223.24,84.07) ;
\draw [shift={(220.24,83.92)}, rotate = 2.96] [fill={rgb, 255:red, 0; green, 0; blue, 0 }  ][line width=0.08]  [draw opacity=0] (8.93,-4.29) -- (0,0) -- (8.93,4.29) -- cycle    ;
\draw [shift={(403.44,93.39)}, rotate = 182.96] [fill={rgb, 255:red, 0; green, 0; blue, 0 }  ][line width=0.08]  [draw opacity=0] (8.93,-4.29) -- (0,0) -- (8.93,4.29) -- cycle    ;
\draw    (192.74,259.17) -- (85.81,156.82) ;
\draw [shift={(83.64,154.74)}, rotate = 43.75] [fill={rgb, 255:red, 0; green, 0; blue, 0 }  ][line width=0.08]  [draw opacity=0] (8.93,-4.29) -- (0,0) -- (8.93,4.29) -- cycle    ;
\draw [shift={(194.9,261.24)}, rotate = 223.75] [fill={rgb, 255:red, 0; green, 0; blue, 0 }  ][line width=0.08]  [draw opacity=0] (8.93,-4.29) -- (0,0) -- (8.93,4.29) -- cycle    ;
\draw    (446.19,189.28) -- (446.19,119.64) ;
\draw    (443.81,131.23) -- (405.63,95.44) ;
\draw [shift={(403.44,93.39)}, rotate = 43.15] [fill={rgb, 255:red, 0; green, 0; blue, 0 }  ][line width=0.08]  [draw opacity=0] (8.93,-4.29) -- (0,0) -- (8.93,4.29) -- cycle    ;
\draw [shift={(446,133.28)}, rotate = 223.15] [fill={rgb, 255:red, 0; green, 0; blue, 0 }  ][line width=0.08]  [draw opacity=0] (8.93,-4.29) -- (0,0) -- (8.93,4.29) -- cycle    ;

\draw (310,71) node [anchor=north west][inner sep=0.75pt]   [align=left] {3U};
\draw (551,221) node [anchor=north west][inner sep=0.75pt]   [align=left] {1U};
\draw (149,203) node [anchor=north west][inner sep=0.75pt]   [align=left] {4U};
\draw (420,94) node [anchor=north west][inner sep=0.75pt]   [align=left] {2U};

\end{tikzpicture}

%% file: Chapters/12_Conclusion.tex
\label{sec:conclusion}
This paper presented an open-source software tool for preliminary \ac{GNSS-R} mission design. It simulates user-defined \ac{LEO} receiver constellations and operational \ac{GNSS} constellations, and estimates the area coverage and ship signal power for both specular and backscatter modes.

The case study in \cref{sec:caseStudy} has shown that, for the investigated \ac{VLCC}, backscatter mode (\cref{subsec:backscatter}) gives the higher ship-to-background ratio. The median \ac{SCR} is \SI{-39}{\decibel}, whereas the median \ac{SGR} in forward mode is \SI{-53}{\decibel}.

However, \cref{sec:caseStudy} also showed that the backscatter power is about \SI{49}{\decibel} lower than the forward glint, when both are compared for one \ac{DDC}.

The forward glint is already weak (median \SI{-172}{\dBW}, about \SI{2}{\decibel} above the noise level of one bin). The backscatter power (median \SI{-222}{\dBW}) therefore places very high demands on the \ac{GNSS-R} antenna and the signal processing.

As the received power depends on the instrument and is reported per \ac{DDM} bin, the specular case is compared with spaceborne missions via the \ac{NRCS} at the specular point, which \ac{CYGNSS} and Spire provide as calibrated Level-1 products. \Cref{tab:nrcsComparison} compares $\sigma^0_\mathrm{GO}$ of the simulator (GPS L1, $\Theta_\mathrm{in} = \SI{30}{\degree}$, fully developed sea) with the \ac{CYGNSS} geophysical model function at $\Theta_\mathrm{in} = \SI{30}{\degree}$~\cite{RufBalasubramaniam2019} and the mean Spire \ac{NRCS} over all incidence angles~\cite{AlKhaldi2023}, both read from the published figures (approx.\ $\pm\SI{0.5}{\decibel}$). The simulated \ac{NRCS} lies between both missions, within \SI{1}{\decibel} of \ac{CYGNSS} and \SI{2}{\decibel} of Spire, and decreases with wind speed at a similar rate. Since the two missions themselves differ by up to \SI{3}{\decibel}, the simulated specular returns are consistent with spaceborne observations.

\input{Tables/Validation}

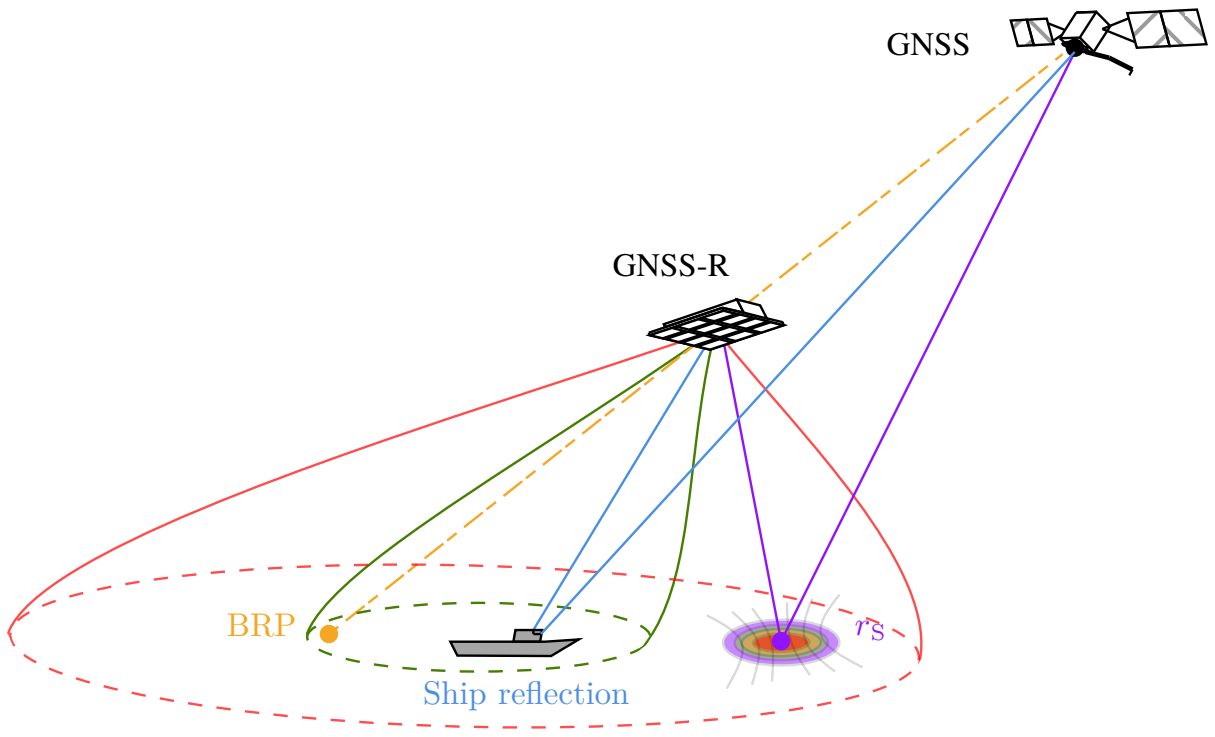
\begin{figure}[htb]
    \centering
    \resizebox{1.0\columnwidth}{!}{%
        \input{Figures/Tikz/backscatterAntennaBeamReq}%
    }
    \vspace{-5mm}
    \caption{Required geometric restrictions for backscatter mode. The specular reflection point must be outside the \ac{GNSS-R} \ac{PA} footprint.} \label{fig:narrowBeamReq}

\end{figure}

\ac{GNSS-R} backscatter mode requires a \ac{PA} antenna, with high directivity, to ensure that the specular reflection point is not within the radiation pattern and ``blinds'' the receiver. If the specular reflection point $\bm{r}_\mathrm{S}$ lies within the antenna radiation pattern (red beam and footprint in \cref{fig:narrowBeamReq}), the backscattered energy from the ship would be much lower than that of the specular reflection and could not be detected. The \ac{PA} antenna beam must therefore be narrow enough to exclude specular reflections when operating in backscatter mode.

%% file: Tables/Validation.tex
\begin{table}[htb]
  \centering
  \caption{Specular \ac{NRCS} $\sigma^0$ in \si{\decibel} of the simulator, \ac{CYGNSS} and Spire}
  \label{tab:nrcsComparison}
  \begin{tabular}{l|cccc}
    $U_\mathrm{10}$ [\si{\meter\per\second}] & 5 & 7 & 10 & 14 \\
    \hline\hline
    Simulator                                      & 16.0 & 15.3 & 14.5 & 14.0 \\
    \acs{CYGNSS}~\cite{RufBalasubramaniam2019}     & 15   & 14.5 & 14   & 13   \\
    Spire~\cite{AlKhaldi2023}                      & 18   & 17   & 16   & 15.5 \\
  \end{tabular}
\end{table}

%% file: Figures/Tikz/backscatterAntennaBeamReq.tex
\tikzset{
pattern size/.store in=\mcSize, 
pattern size = 5pt,
pattern thickness/.store in=\mcThickness, 
pattern thickness = 0.3pt,
pattern radius/.store in=\mcRadius, 
pattern radius = 1pt}
\makeatletter
\pgfutil@ifundefined{pgf@pattern@name@_ft5h0oapn}{
\pgfdeclarepatternformonly[\mcThickness,\mcSize]{_ft5h0oapn}
{\pgfqpoint{0pt}{-\mcThickness}}
{\pgfpoint{\mcSize}{\mcSize}}
{\pgfpoint{\mcSize}{\mcSize}}
{
\pgfsetcolor{\tikz@pattern@color}
\pgfsetlinewidth{\mcThickness}
\pgfpathmoveto{\pgfqpoint{0pt}{\mcSize}}
\pgfpathlineto{\pgfpoint{\mcSize+\mcThickness}{-\mcThickness}}
\pgfusepath{stroke}
}}
\makeatother

\tikzset{
pattern size/.store in=\mcSize, 
pattern size = 5pt,
pattern thickness/.store in=\mcThickness, 
pattern thickness = 0.3pt,
pattern radius/.store in=\mcRadius, 
pattern radius = 1pt}
\makeatletter
\pgfutil@ifundefined{pgf@pattern@name@_j5vb5x7o4}{
\pgfdeclarepatternformonly[\mcThickness,\mcSize]{_j5vb5x7o4}
{\pgfqpoint{0pt}{0pt}}
{\pgfpoint{\mcSize+\mcThickness}{\mcSize+\mcThickness}}
{\pgfpoint{\mcSize}{\mcSize}}
{
\pgfsetcolor{\tikz@pattern@color}
\pgfsetlinewidth{\mcThickness}
\pgfpathmoveto{\pgfqpoint{0pt}{0pt}}
\pgfpathlineto{\pgfpoint{\mcSize+\mcThickness}{\mcSize+\mcThickness}}
\pgfusepath{stroke}
}}
\makeatother

\tikzset{
pattern size/.store in=\mcSize, 
pattern size = 5pt,
pattern thickness/.store in=\mcThickness, 
pattern thickness = 0.3pt,
pattern radius/.store in=\mcRadius, 
pattern radius = 1pt}
\makeatletter
\pgfutil@ifundefined{pgf@pattern@name@_h76m96xoq}{
\pgfdeclarepatternformonly[\mcThickness,\mcSize]{_h76m96xoq}
{\pgfqpoint{0pt}{0pt}}
{\pgfpoint{\mcSize+\mcThickness}{\mcSize+\mcThickness}}
{\pgfpoint{\mcSize}{\mcSize}}
{
\pgfsetcolor{\tikz@pattern@color}
\pgfsetlinewidth{\mcThickness}
\pgfpathmoveto{\pgfqpoint{0pt}{0pt}}
\pgfpathlineto{\pgfpoint{\mcSize+\mcThickness}{\mcSize+\mcThickness}}
\pgfusepath{stroke}
}}
\makeatother

\tikzset{
pattern size/.store in=\mcSize, 
pattern size = 5pt,
pattern thickness/.store in=\mcThickness, 
pattern thickness = 0.3pt,
pattern radius/.store in=\mcRadius, 
pattern radius = 1pt}
\makeatletter
\pgfutil@ifundefined{pgf@pattern@name@_4u1ns8u73}{
\pgfdeclarepatternformonly[\mcThickness,\mcSize]{_4u1ns8u73}
{\pgfqpoint{0pt}{-\mcThickness}}
{\pgfpoint{\mcSize}{\mcSize}}
{\pgfpoint{\mcSize}{\mcSize}}
{
\pgfsetcolor{\tikz@pattern@color}
\pgfsetlinewidth{\mcThickness}
\pgfpathmoveto{\pgfqpoint{0pt}{\mcSize}}
\pgfpathlineto{\pgfpoint{\mcSize+\mcThickness}{-\mcThickness}}
\pgfusepath{stroke}
}}
\makeatother
\tikzset{every picture/.style={line width=0.75pt}} %

\begin{tikzpicture}[x=0.75pt,y=0.75pt,yscale=-1,xscale=1]

\draw  [color={rgb, 255:red, 0; green, 0; blue, 0 }  ,draw opacity=0.15 ][fill={rgb, 255:red, 144; green, 19; blue, 254 }  ,fill opacity=0.5 ][line width=0.75]  (372.94,275.86) .. controls (371.17,270.62) and (380.54,265.78) .. (393.86,265.06) .. controls (407.17,264.34) and (419.4,268.01) .. (421.17,273.26) .. controls (422.93,278.51) and (413.57,283.34) .. (400.25,284.06) .. controls (386.93,284.78) and (374.7,281.11) .. (372.94,275.86) -- cycle ;
\draw  [color={rgb, 255:red, 0; green, 0; blue, 0 }  ,draw opacity=0.15 ][fill={rgb, 255:red, 126; green, 211; blue, 33 }  ,fill opacity=0.5 ][line width=0.75]  (377.74,275.6) .. controls (376.39,271.57) and (383.93,267.84) .. (394.6,267.26) .. controls (405.26,266.69) and (415,269.49) .. (416.36,273.52) .. controls (417.72,277.55) and (410.17,281.29) .. (399.51,281.86) .. controls (388.84,282.44) and (379.1,279.64) .. (377.74,275.6) -- cycle ;
\draw  [color={rgb, 255:red, 0; green, 0; blue, 0 }  ,draw opacity=0.15 ][fill={rgb, 255:red, 245; green, 166; blue, 35 }  ,fill opacity=0.5 ][line width=0.75]  (380.57,275.45) .. controls (379.51,272.31) and (386.03,269.36) .. (395.14,268.87) .. controls (404.24,268.38) and (412.48,270.53) .. (413.53,273.67) .. controls (414.59,276.82) and (408.07,279.76) .. (398.97,280.25) .. controls (389.86,280.75) and (381.63,278.6) .. (380.57,275.45) -- cycle ;
\draw  [color={rgb, 255:red, 0; green, 0; blue, 0 }  ,draw opacity=0.15 ][fill={rgb, 255:red, 254; green, 0; blue, 0 }  ,fill opacity=0.5 ][line width=0.75]  (385.39,275.19) .. controls (384.68,273.08) and (389.32,271.09) .. (395.77,270.74) .. controls (402.21,270.39) and (408.01,271.82) .. (408.72,273.93) .. controls (409.43,276.04) and (404.78,278.04) .. (398.34,278.38) .. controls (391.9,278.73) and (386.1,277.3) .. (385.39,275.19) -- cycle ;
\draw [color={rgb, 255:red, 0; green, 0; blue, 0 }  ,draw opacity=0.15 ][line width=0.75]    (384.88,260.22) .. controls (394.17,272.82) and (394.3,274.77) .. (393.18,290.83) ;
\draw [color={rgb, 255:red, 0; green, 0; blue, 0 }  ,draw opacity=0.15 ][line width=0.75]    (399.43,257.76) .. controls (399.8,272.5) and (400.19,275.65) .. (409.06,288.19) ;
\draw [color={rgb, 255:red, 0; green, 0; blue, 0 }  ,draw opacity=0.15 ][line width=0.75]    (409.98,256.25) .. controls (403.81,271.56) and (404.87,275.97) .. (419.6,286.68) ;
\draw [color={rgb, 255:red, 0; green, 0; blue, 0 }  ,draw opacity=0.15 ][line width=0.75]    (421.42,254.49) .. controls (408.72,270.36) and (410.68,274.52) .. (431.04,284.92) ;
\draw [color={rgb, 255:red, 0; green, 0; blue, 0 }  ,draw opacity=0.15 ][line width=0.75]    (376.49,261.66) .. controls (389.37,273.26) and (389.98,274.89) .. (384.8,292.28) ;
\draw [color={rgb, 255:red, 0; green, 0; blue, 0 }  ,draw opacity=0.15 ][line width=0.75]    (365.95,263.17) .. controls (384.32,272.5) and (384.18,276.34) .. (374.25,293.79) ;

\draw [color={rgb, 255:red, 74; green, 144; blue, 226 }  ,draw opacity=1 ]   (293.47,269.27) -- (369.6,143.78) ;
\draw [color={rgb, 255:red, 255; green, 0; blue, 0 }  ,draw opacity=0.7 ]   (369.6,143.78) .. controls (237.24,190.78) and (-135.6,289.36) .. (227.39,322.18) .. controls (590.37,355) and (425.33,214.78) .. (369.6,143.78) -- cycle ;
\draw [color={rgb, 255:red, 144; green, 19; blue, 254 }  ,draw opacity=1 ]   (519.72,27.73) -- (397,274) ;
\draw [color={rgb, 255:red, 144; green, 19; blue, 254 }  ,draw opacity=1 ]   (397,274) -- (371.61,141.68) ;
\draw [color={rgb, 255:red, 69; green, 126; blue, 0 }  ,draw opacity=1 ]   (369.6,143.78) .. controls (259.08,221.78) and (121.13,286.78) .. (248.85,299.78) .. controls (376.57,312.78) and (348.06,229.68) .. (369.6,143.78) -- cycle ;
\draw  [color={rgb, 255:red, 255; green, 255; blue, 255 }  ,draw opacity=1 ][line width=3] [line join = round][line cap = round] (309.85,277.83) .. controls (327.42,271.08) and (296.21,279.63) .. (303.36,282.62) .. controls (306.55,283.96) and (320.53,276) .. (321.57,274.47) .. controls (323.23,272.05) and (316.67,269.46) .. (320.46,268) .. controls (324.21,266.56) and (322.45,271.84) .. (323.45,273.76) .. controls (323.51,273.89) and (321.8,268.64) .. (319.09,269.68) .. controls (317.33,270.36) and (317.94,272.16) .. (316.34,273.04) .. controls (315.08,273.73) and (310.76,274.13) .. (312.1,273.51) .. controls (318.72,270.51) and (326,268.53) .. (332.68,265.61) .. controls (338.77,262.95) and (329.35,262.29) .. (325.08,263.93) ;
\draw  [pattern=_ft5h0oapn,pattern size=6pt,pattern thickness=0.75pt,pattern radius=0pt, pattern color={rgb, 255:red, 155; green, 155; blue, 155}] (555.44,10.79) -- (570.81,10) -- (574.77,24.47) -- (559.39,25.26) -- cycle ;
\draw  [pattern=_j5vb5x7o4,pattern size=6pt,pattern thickness=0.75pt,pattern radius=0pt, pattern color={rgb, 255:red, 155; green, 155; blue, 155}] (541.7,11.49) -- (555.44,10.79) -- (559.39,25.26) -- (545.66,25.96) -- cycle ;
\draw  [pattern=_h76m96xoq,pattern size=6pt,pattern thickness=0.75pt,pattern radius=0pt, pattern color={rgb, 255:red, 155; green, 155; blue, 155}] (493,14.57) -- (499.72,14.23) -- (502.62,24.87) -- (495.91,25.22) -- cycle ;
\draw  [pattern=_4u1ns8u73,pattern size=6pt,pattern thickness=0.75pt,pattern radius=0pt, pattern color={rgb, 255:red, 155; green, 155; blue, 155}] (499.72,14.23) -- (508.02,13.8) -- (510.92,24.45) -- (502.62,24.87) -- cycle ;
\draw   (534.59,16.89) -- (527.68,27.64) -- (521.84,21.71) -- (528.74,10.96) -- cycle ;
\draw    (513.49,21.97) -- (521.84,21.72) ;
\draw    (520.39,11.22) -- (528.74,10.96) ;
\draw    (519.72,27.73) -- (527.68,27.64) ;
\draw    (520.39,11.22) -- (528.74,10.96) ;
\draw    (513.49,21.97) -- (520.39,11.22) ;
\draw [line width=1.5]    (543.85,35.07) -- (534.09,30.16) ;
\draw [line width=1.5]    (524.24,27.64) -- (534.09,30.16) ;
\draw    (531.27,18.1) -- (542.38,13.62) ;
\draw    (531.27,18.1) -- (545.01,23.65) ;
\draw    (508.35,15.65) -- (515.68,18.53) ;
\draw    (510.72,23) -- (514.51,20.49) ;
\draw    (542.53,37.5) -- (543.85,35.07) ;
\draw    (517.74,25.98) -- (526.09,25.72) ;
\draw    (513.49,21.97) -- (519.72,27.73) ;
\draw  [draw opacity=0][fill={rgb, 255:red, 255; green, 255; blue, 255 }  ,fill opacity=1 ] (514.75,24.14) .. controls (515.76,23.29) and (518.71,23.35) .. (521.45,24.29) .. controls (524.18,25.22) and (525.71,26.68) .. (524.97,27.6) -- (519.78,25.95) -- cycle ; \draw   (514.75,24.14) .. controls (515.76,23.29) and (518.71,23.35) .. (521.45,24.29) .. controls (524.18,25.22) and (525.71,26.68) .. (524.97,27.6) ;  
\draw  [fill={rgb, 255:red, 255; green, 255; blue, 255 }  ,fill opacity=1 ] (514.62,24.25) .. controls (514.98,23.88) and (517.58,24.34) .. (520.43,25.27) .. controls (523.28,26.21) and (525.3,27.28) .. (524.94,27.65) .. controls (524.58,28.03) and (521.98,27.57) .. (519.13,26.63) .. controls (516.28,25.69) and (514.26,24.63) .. (514.62,24.25) -- cycle ;
\draw    (519.78,25.95) -- (520.43,25.27) ;
\draw [shift={(519.78,25.95)}, rotate = 313.7] [color={rgb, 255:red, 0; green, 0; blue, 0 }  ][fill={rgb, 255:red, 0; green, 0; blue, 0 }  ][line width=0.75]      (0, 0) circle [x radius= 3.35, y radius= 3.35]   ;

\draw  [color={rgb, 255:red, 255; green, 255; blue, 255 }  ,draw opacity=1 ][line width=3] [line join = round][line cap = round] (301.85,283.7) .. controls (302.66,283.96) and (305.24,283.49) .. (304.45,283.8) .. controls (302.33,284.61) and (300.07,285.21) .. (298.09,286.24) .. controls (296.09,287.28) and (296.03,290.74) .. (298.92,290.3) .. controls (305.2,289.35) and (301.1,287.15) .. (298.79,282.69) ;
\draw  [color={rgb, 255:red, 255; green, 255; blue, 255 }  ,draw opacity=1 ][line width=3] [line join = round][line cap = round] (321.39,267.43) .. controls (328.44,269.75) and (323.53,262.88) .. (324.69,263.97) .. controls (326.28,265.47) and (327.29,267.35) .. (328.59,269.04) ;
\draw  [color={rgb, 255:red, 255; green, 255; blue, 255 }  ,draw opacity=1 ][line width=3] [line join = round][line cap = round] (206.98,299.36) .. controls (198.75,283.48) and (209.26,302.69) .. (208.51,299.86) .. controls (207.99,297.89) and (204.72,292.77) .. (204.61,294.79) .. controls (204.35,299.88) and (212.16,298.46) .. (214.87,297.42) ;
\draw  [color={rgb, 255:red, 255; green, 255; blue, 255 }  ,draw opacity=1 ][line width=3] [line join = round][line cap = round] (192.97,309.12) .. controls (187.43,298.44) and (198.4,313.86) .. (189.67,312.58) .. controls (186.22,312.07) and (185.78,307.52) .. (184.35,304.77) .. controls (183.79,303.67) and (186.51,306.81) .. (187.89,306.69) .. controls (189.82,306.53) and (191.43,305.33) .. (193.2,304.66) ;
\draw [color={rgb, 255:red, 245; green, 166; blue, 35 }  ,draw opacity=1 ][line width=0.75]  [dash pattern={on 3.75pt off 3pt on 7.5pt off 1.5pt}]  (208,271) -- (514.68,28.64) ;
\draw  [draw opacity=0][fill={rgb, 255:red, 255; green, 255; blue, 255 }  ,fill opacity=1 ][line width=0.75]  (372.83,135.89) -- (398.02,141.91) -- (367.26,152.12) -- (367.32,152.15) -- (342.22,146.12) -- cycle ;
\draw  [draw opacity=0][fill={rgb, 255:red, 255; green, 255; blue, 255 }  ,fill opacity=1 ][line width=0.75]  (372.49,134.64) -- (397.51,140.48) -- (398.1,141.86) -- (372.83,135.89) -- (342.05,146.19) -- (341.71,145.07) -- cycle ;
\draw  [fill={rgb, 255:red, 255; green, 255; blue, 255 }  ,fill opacity=1 ][line width=0.75]  (347.93,141.52) -- (378.55,131.15) -- (381.4,136.65) -- (372.49,134.64) -- (348.45,142.69) -- cycle ;
\draw  [fill={rgb, 255:red, 255; green, 255; blue, 255 }  ,fill opacity=1 ][line width=0.75]  (342.22,146.12) -- (372.91,135.89) -- (398.02,141.91) -- (367.33,152.15) -- cycle ;
\draw [fill={rgb, 255:red, 255; green, 255; blue, 255 }  ,fill opacity=1 ][line width=0.75]    (397.51,140.48) -- (398.1,141.86) ;
\draw [fill={rgb, 255:red, 255; green, 255; blue, 255 }  ,fill opacity=1 ][line width=0.75]    (341.71,145.07) -- (342.05,146.19) ;
\draw [fill={rgb, 255:red, 255; green, 255; blue, 255 }  ,fill opacity=1 ][line width=0.75]    (341.71,145.07) -- (372.49,134.64) ;
\draw [fill={rgb, 255:red, 255; green, 255; blue, 255 }  ,fill opacity=1 ][line width=0.75]    (372.49,134.64) -- (372.83,135.89) ;
\draw [fill={rgb, 255:red, 255; green, 255; blue, 255 }  ,fill opacity=1 ][line width=0.75]    (372.49,134.64) -- (397.68,140.66) ;
\draw  [fill={rgb, 255:red, 255; green, 255; blue, 255 }  ,fill opacity=1 ][line width=0.75]  (347.49,147.41) -- (342.14,146.1) -- (351.4,143.07) -- (356.75,144.38) -- cycle ;
\draw  [fill={rgb, 255:red, 255; green, 255; blue, 255 }  ,fill opacity=1 ][line width=0.75]  (354.28,148.96) -- (348.93,147.66) -- (358.19,144.62) -- (363.54,145.93) -- cycle ;
\draw  [fill={rgb, 255:red, 255; green, 255; blue, 255 }  ,fill opacity=1 ][line width=0.75]  (358.54,143.78) -- (353.19,142.48) -- (362.44,139.45) -- (367.8,140.75) -- cycle ;
\draw  [fill={rgb, 255:red, 255; green, 255; blue, 255 }  ,fill opacity=1 ][line width=0.75]  (365.03,145.36) -- (359.67,144.06) -- (368.93,141.03) -- (374.28,142.33) -- cycle ;
\draw  [fill={rgb, 255:red, 255; green, 255; blue, 255 }  ,fill opacity=1 ][line width=0.75]  (360.63,150.5) -- (355.28,149.2) -- (364.53,146.17) -- (369.89,147.47) -- cycle ;
\draw  [fill={rgb, 255:red, 255; green, 255; blue, 255 }  ,fill opacity=1 ][line width=0.75]  (367.26,152.12) -- (361.9,150.82) -- (371.16,147.78) -- (376.51,149.09) -- cycle ;
\draw  [fill={rgb, 255:red, 255; green, 255; blue, 255 }  ,fill opacity=1 ][line width=0.75]  (371.51,146.94) -- (366.16,145.64) -- (375.42,142.61) -- (380.77,143.91) -- cycle ;
\draw  [fill={rgb, 255:red, 255; green, 255; blue, 255 }  ,fill opacity=1 ][line width=0.75]  (378,148.52) -- (372.65,147.22) -- (381.9,144.19) -- (387.25,145.49) -- cycle ;
\draw  [fill={rgb, 255:red, 255; green, 255; blue, 255 }  ,fill opacity=1 ][line width=0.75]  (369.03,140.23) -- (363.68,138.92) -- (372.94,135.89) -- (378.29,137.2) -- cycle ;
\draw  [fill={rgb, 255:red, 255; green, 255; blue, 255 }  ,fill opacity=1 ][line width=0.75]  (375.91,141.81) -- (370.56,140.5) -- (379.81,137.47) -- (385.17,138.77) -- cycle ;
\draw  [fill={rgb, 255:red, 255; green, 255; blue, 255 }  ,fill opacity=1 ][line width=0.75]  (382.39,143.38) -- (377.04,142.08) -- (386.3,139.05) -- (391.65,140.35) -- cycle ;
\draw  [fill={rgb, 255:red, 255; green, 255; blue, 255 }  ,fill opacity=1 ][line width=0.75]  (388.72,145.03) -- (383.36,143.72) -- (392.62,140.69) -- (397.97,142) -- cycle ;
\draw  [fill={rgb, 255:red, 255; green, 255; blue, 255 }  ,fill opacity=1 ][line width=0.75]  (388.23,133.63) -- (391.08,139.13) -- (381.4,136.65) -- (378.55,131.15) -- cycle ;

\draw [color={rgb, 255:red, 144; green, 19; blue, 254 }  ,draw opacity=1 ][fill={rgb, 255:red, 255; green, 0; blue, 0 }  ,fill opacity=1 ]   (397,274) ;
\draw [shift={(397,274)}, rotate = 0] [color={rgb, 255:red, 144; green, 19; blue, 254 }  ,draw opacity=1 ][fill={rgb, 255:red, 144; green, 19; blue, 254 }  ,fill opacity=1 ][line width=0.75]      (0, 0) circle [x radius= 3.35, y radius= 3.35]   ;
\draw [color={rgb, 255:red, 245; green, 166; blue, 35 }  ,draw opacity=1 ][fill={rgb, 255:red, 255; green, 0; blue, 0 }  ,fill opacity=1 ]   (208,271) ;
\draw [shift={(208,271)}, rotate = 0] [color={rgb, 255:red, 245; green, 166; blue, 35 }  ,draw opacity=1 ][fill={rgb, 255:red, 245; green, 166; blue, 35 }  ,fill opacity=1 ][line width=0.75]      (0, 0) circle [x radius= 3.35, y radius= 3.35]   ;
\draw  [color={rgb, 255:red, 69; green, 126; blue, 0 }  ,draw opacity=1 ][dash pattern={on 4.5pt off 4.5pt}] (198.95,272.32) .. controls (198.95,264.4) and (231.05,257.97) .. (270.65,257.97) .. controls (310.26,257.97) and (342.36,264.4) .. (342.36,272.32) .. controls (342.36,280.25) and (310.26,286.68) .. (270.65,286.68) .. controls (231.05,286.68) and (198.95,280.25) .. (198.95,272.32) -- cycle ;
\draw  [fill={rgb, 255:red, 128; green, 128; blue, 128 }  ,fill opacity=0.7 ] (312.43,273.26) -- (300.85,280.19) -- (261.7,280) -- (258.75,274.2) -- (298.39,274.2) -- cycle ;
\draw  [fill={rgb, 255:red, 128; green, 128; blue, 128 }  ,fill opacity=0.7 ] (285.97,269.33) -- (297.16,269.33) -- (296.29,274.14) -- (285.1,274.14) -- cycle ;
\draw [fill={rgb, 255:red, 128; green, 128; blue, 128 }  ,fill opacity=0.7 ]   (293.47,269.27) -- (293.47,271.01) ;
\draw [fill={rgb, 255:red, 128; green, 128; blue, 128 }  ,fill opacity=0.7 ]   (296.67,271.01) -- (293.47,271.01) ;

\draw  [color={rgb, 255:red, 255; green, 0; blue, 0 }  ,draw opacity=0.7 ][fill={rgb, 255:red, 255; green, 255; blue, 255 }  ,fill opacity=0 ][dash pattern={on 4.5pt off 4.5pt}] (76.6,276) .. controls (62.33,257.2) and (134.99,241.97) .. (238.88,241.97) .. controls (342.77,241.97) and (438.55,257.2) .. (452.81,276) .. controls (467.08,294.8) and (394.42,310.04) .. (290.53,310.04) .. controls (186.64,310.04) and (90.86,294.8) .. (76.6,276) -- cycle ;
\draw [color={rgb, 255:red, 74; green, 144; blue, 226 }  ,draw opacity=1 ]   (296.67,271.01) -- (519.72,27.73) ;
\draw  [color={rgb, 255:red, 255; green, 255; blue, 255 }  ,draw opacity=1 ][fill={rgb, 255:red, 255; green, 255; blue, 255 }  ,fill opacity=1 ] (72,268.28) -- (79,284.28) -- (161,310.28) -- (345,317.28) -- (445,298.28) -- (457,280.28) -- (501,343.28) -- (66,351.28) -- cycle ;
\draw  [color={rgb, 255:red, 255; green, 255; blue, 255 }  ,draw opacity=1 ][fill={rgb, 255:red, 255; green, 255; blue, 255 }  ,fill opacity=1 ] (365,291.28) -- (343.36,272.32) -- (341.46,275.53) -- (334.2,281.29) -- (324,287.28) -- (265,297.28) -- (207.61,282.83) -- (198,276.28) -- (197.95,271.32) -- (183,292.28) -- (274,306.28) -- cycle ;

\draw (439.66,18.22) node [anchor=north west][inner sep=0.75pt]   [align=left] {GNSS};
\draw (325.21,110.38) node [anchor=north west][inner sep=0.75pt]   [align=left] {GNSS-R};
\draw (426.39,264.19) node [anchor=north west][inner sep=0.75pt]  [color={rgb, 255:red, 144; green, 19; blue, 254 }  ,opacity=1 ] [align=left] {$\displaystyle r\mathrm{_{S}}$};
\draw (196,273.28) node [anchor=south east] [inner sep=0.75pt]  [font=\normalsize,color={rgb, 255:red, 245; green, 166; blue, 35 }  ,opacity=1 ] [align=left] {$\displaystyle \mathrm{BRP}$};
\draw (335.32,304.27) node [anchor=south east] [inner sep=0.75pt]  [font=\normalsize,color={rgb, 255:red, 74; green, 144; blue, 226 }  ,opacity=1 ] [align=left] {$\displaystyle \mathrm{\textcolor[rgb]{0.29,0.56,0.89}{Ship\ reflection}}$};

\pgfresetboundingbox
\path[use as bounding box] (120,0) rectangle (605,325);

\end{tikzpicture}

%% file: Chapters/13_Future.tex
\label{sec:future}

The antenna model of \cref{sec:AntennaModel} uses idealized isotropic elements. A more realistic model would include measured or simulated element patterns, a polarimetric response, with an axial ratio that varies over the beam and with the steering angle, and the antenna noise instead of a fixed $T_\mathrm{sys}$. A tilted array would reduce the steering angles in backscatter mode. A polarization-sensitive antenna would make it possible to distinguish \ac{LHCP} and \ac{RHCP} returns.

Currently, one sea state is applied to the whole simulation. Allowing different sea states at different locations, e.g.\ from numerical weather prediction data, would make coverage and detection studies over large \acp{ROI} more realistic.

The simulator evaluates the received power over the antenna footprint or a single delay--Doppler cell. Computing the power per \ac{DDM} bin would allow an end-to-end comparison of the received power with existing missions such as \ac{CYGNSS}, as well as ship detection through changes in the \acp{DDM} or \acp{WF} similar to \cite{7934406}. Together with realistic processing gains and a specified false-alarm probability, this would enable a detection analysis. Furthermore, the simulator could be adapted to interferometric \ac{GNSS-R}, which correlates the reflected signal with the direct signal instead of a local code replica and thereby exploits the full signal bandwidth.

Currently, the receiver tracks an unlimited number of reflections at the same time, each with its own steered beam. A real receiver has a limited number of beams and correlation channels. Limiting the number of tracked reflections, together with a selection strategy, for example by incidence angle, expected received power or the geometry of the strongest ship return, would make the coverage and detection results more realistic. This is especially relevant for \ac{LEOPNTR} concepts, where large \ac{LEO} \ac{PNT} constellations provide many simultaneous reflections.

Finally, further case studies are planned, including \ac{LEOPNTR} concepts that use signals from \ac{LEO} \ac{PNT} constellations, and trade studies with variable antenna sizes, orbits and numbers of satellites.

%% file: Chapters/Appendix_A.tex
\twocolumn[{\section{}\label{app:appA}
\subsection{User Inputs}
\input{Tables/UserInputs}\vspace{1.5em}}]
\input{Tables/YamlInputs}

%% file: Tables/UserInputs.tex
{
\centering
\captionof{table}{User inputs specified in the \texttt{INI} file}
\label{tab:userInputs}
\renewcommand{\arraystretch}{0.8}
\begin{tabular}{l|l|l|l|l}
Category            & Parameter                          & Form                        & Symbol        & Unit   \\ 
\hline\hline
Simulation Settings & starttime                          & DD.MM.YYYY hh:mm:ss         & $t_\mathrm{0}$          & -      \\
                    & simulationDuration                 & int                         & $T$                     & \si{\hour} \\
Moving Target       & speed                              & float                       & $v_\mathrm{S}$          & \si{\knot}   \\
                    & start\_pos                         & {[}lat, lon]                & $\mu_0, \ell_0$         & \si{\degree} \\
                    & end\_pos                           & {[}lat, lon]                & $\mu_E, \ell_E$         & \si{\degree} \\
Antenna Pattern     & elements\_along\_x                 & int                         & $n_\mathrm{x}$          & -      \\
                    & elements\_along\_y                 & int                         & $n_\mathrm{y}$          & -      \\
                    & d\_x                               & float                       & $d_\mathrm{x}$          & \si{\meter}  \\
                    & d\_y                               & float                       & $d_\mathrm{y}$          & \si{\meter}  \\
                    & along\_track\_steering             & {[}min, max]                & $\alpha_\mathrm{x\,max}$& \si{\degree} \\
                    & across\_track\_steering           & {[}min, max]                & $\alpha_\mathrm{y\,max}$ & \si{\degree} \\
Antenna             & bands                              & {[}"\textless{}band\textgreater{}"]& -                & -      \\
                    & footprint\_db                      & float                       &  $D_\mathrm{fp}$        & \si{\decibel} \\
Orbits              & orbit1, orbit2, \ldots             & list                        &  {[}$i$, $e$, $\Omega$, $\omega$, $f$, $a$] & - \\
GNSS Constellations & gnss\_tle\_files                   & path                        &  -                      & -      \\
Coverage            & shapefile\_path                    & path                        &  -                      & -      \\
                    & grid\_size\_meters                 & int                         & -                       & \si{\meter} \\
Reflection          & earth\_model                       & spherical / elliptical      & -                       & - \\
                    & reflection\_type                   & specular / backscatter      &  -                      & -      \\
                    & max\_central\_angle\_deg           & float                       & $\theta_\mathrm{max}$   & \si{\degree} \\
                    & max\_incidence\_angle\_deg         & float                       & -                       & \si{\degree} \\
Plot                & detection\_bbox\_buffer\_deg       & float                       & -                       & \si{\degree} \\
                    & create\_animation                  & boolean                     & -                       & -      \\
                    & animation\_filename                & string                      & -                       & -      \\
                    & animation\_fps                     & int                         & -                       & fps    \\
Link Budget         & system\_losses\_db                 & float                       & $L_\mathrm{sys}$        & \si{\decibel} \\
                    & polarization\_losses\_db           & float                       & $L_\mathrm{pol}$        & \si{\decibel} \\
                    & noise\_bandwidth\_hz               & float                       & $B$                     & \si{\hertz} \\
                    & system\_noise\_temperature\_k      & float                       & $T_\mathrm{sys}$        & \si{\kelvin} \\
                    & detection\_sinr\_threshold\_db     & float                       & $\mathrm{\acs{SINR}}_\mathrm{min}$ & \si{\decibel} \\
                    & ocean\_patch\_integration\_enabled & boolean                     & \acs{OPI}                     & -      \\
                    & ocean\_patch\_grid\_size           & int                         & -                       & -      \\
                    & delay\_doppler\_cell\_enabled      & boolean                     & \acs{DDC}               & -      \\
                    & coherent\_integration\_time\_s     & float                       & $T_\mathrm{coh}$        & \si{\second} \\
                    & num\_incoherent\_looks             & int                         & $M$                     & -      \\
Ocean               & ocean\_wave\_height\_m             & float                       & $H_\mathrm{s}$          & \si{\meter} \\
                    & ocean\_wind\_speed\_m\_s           & float                       & $U_{10}$                & \si{\meter\per\second} \\
                    & ocean\_wind\_direction\_deg        & float                       & $\theta_\mathrm{w}$     & \si{\degree} \\
                    & ocean\_sea\_temperature\_c         & float                       & $T_\mathrm{sea}$        & \si{\celsius} \\
                    & ocean\_salinity\_psu               & float                       & $S$                     & PSU    \\
                    & ocean\_inverse\_wave\_age          & float                       & $\Omega_\mathrm{c}$     & -      \\
Ship                & length\_m                          & float                       & $l_\mathrm{S}$          & \si{\meter} \\
                    & beam\_m                            & float                       & $b_\mathrm{S}$          & \si{\meter} \\
                    & freeboard\_m                       & float                       & $h_\mathrm{S}$          & \si{\meter} 
\end{tabular}
\par}

%% file: Tables/YamlInputs.tex
\begin{table}[htbp]
\centering
\caption{Settings specified in the \texttt{simulator\_settings.yaml} file}
\label{tab:yamlSettings}
\small
\setlength{\tabcolsep}{3pt}
\renewcommand{\arraystretch}{0.9}
\begin{tabular}{@{}l|l|l|l|l@{}}
Category            & Parameter                       & Form  & Sym.       & Unit \\
\hline\hline
simulation       & step\_size\_s                 & int   & $\Delta t$ & \si{\second} \\
antenna\_pattern & theta\_resolution             & int   & --         & -- \\
                 & phi\_resolution               & int   & --         & -- \\
                 & along\_track\_steering\_steps  & int   & --         & -- \\
                 & across\_track\_steering\_steps & int   & --         & -- \\
tle\_fit         & position\_weight\_m            & float & --         & \si{\meter} \\
                 & velocity\_weight\_m\_s         & float & --         & \si{\meter\per\second}
\end{tabular}
\end{table}

%% file: Chapters/Appendix_B.tex
\label{app:appB}
\subsection{Constants}
  \input{Tables/Constants}

\subsection{GNSS \texorpdfstring{$P_\mathrm{\acs{EIRP}}$}{P-EIRP} Values}
  \input{Tables/GNSS_Tx}

%% file: Tables/Constants.tex
\begin{table}[H]
\centering
\setlength{\tabcolsep}{3pt}
\caption{Constants}
\label{tab:constants}
\begin{tabular}{l|l|l}
Description & Symb. & Value \\
\hline\hline
\multicolumn{3}{l}{\textbf{Physical constants}} \\
Boltzmann const.           & $k_\mathrm{B}$           & $\SI{1.380649e-23}{\joule\per\kelvin}$ \\
Light speed                & $c$                      & $\SI{299792458}{\meter\per\second}$ \\
\multicolumn{3}{l}{\textbf{Earth-related constants}} \\
Mean Earth radius          & $R_\mathrm{\oplus}$      & $\SI{6.371e6}{\meter}$ \\
Earth equatorial radius    & $R_\mathrm{\oplus,eq}$   & $\SI{6378137.0}{\meter}$ \\
Earth grav. const.         & $\mu_\mathrm{\oplus}$    & $\SI{3.986004415e14}{\meter\cubed\per\second\squared}$ \\
Nominal Earth ang. vel.    & $\omega_\mathrm{\oplus}$ & $\SI{7.2921150e-5}{\radian\per\second}$ \\
Seconds per day            & $T_\mathrm{d}$           & $\SI{86400}{\second}$ \\
Earth flattening           & $f_\mathrm{\oplus}$      & $\dfrac{1}{298.257223563}$ \\
\multicolumn{3}{l}{\textbf{Ocean wave spectrum (Elfouhaily)}} \\
Gravitational accel. ocean & $g$                      & $\SI{9.81}{\meter\per\second\squared}$ \\
Wave no. min. phase vel.   & $k_\mathrm{m}$           & $\SI{370.0}{\radian\per\meter}$ \\
Minimum phase vel.         & $c_\mathrm{m}$           & $\SI{0.23}{\meter\per\second}$ \\
\end{tabular}
\end{table}

%% file: Tables/GNSS_Tx.tex
\begin{table}[H]
\centering
\setlength{\tabcolsep}{3pt}
\caption{\ac{GNSS} transmitters}
\label{tab:GNSSTransmitters}
\begin{threeparttable}
\renewcommand{\arraystretch}{0.9}
\begin{tabular}{l|c|c|c|c}
Constellation & Band &  \multicolumn{1}{c|}{\begin{tabular}[c]{@{}c@{}}Center freq.\\{[}\si{\mega\hertz}]\end{tabular}} & \multicolumn{1}{c|}{\begin{tabular}[c]{@{}c@{}}Chip rate\tnote{b}\\{[}Mcps]\end{tabular}} & \multicolumn{1}{c}{\begin{tabular}[c]{@{}c@{}}Tx \ac{EIRP}\\{[}\si{\dBW}]\end{tabular}} \\ 
\hline\hline
\acs{GPS} \cite{ISGPS200,ISGPS705}         & L1   & 1575.42          & 1.023  & 27.0\tnote{c}  \\
                   & L2   & 1227.60          & 1.023  & 23.0\tnote{c}  \\
                   & L5   & 1176.45          & 10.23  & 27.0\tnote{c}  \\
Galileo \cite{GalileoOSICD2023,Steigenberger2018}     & E1   & 1575.42          & 1.023  & 32.0\tnote{d}  \\
                   & E5a  & 1176.45          & 10.23  & 32.0\tnote{d}  \\
                   & E5b  & 1207.14          & 10.23  & 32.0\tnote{d}  \\
                   & E6   & 1278.75          & 5.115  & 33.5\tnote{d} \\
\acs{GLONASS}\tnote{a} \cite{GlonassICD2008,Steigenberger2018}      & G1   & 1602.00          & 0.511  & 28.0\tnote{d}  \\
                   & G2   & 1246.00          & 0.511  & 27.0\tnote{d}  \\
                   & G3   & 1202.025         & 10.23  & 26.0\tnote{d}  \\
BEIDOU \cite{BeidouICDB1I2019,BeidouICDB1C2017,Thoelert2019}            & B1I  & 1561.098         & 2.046  & 28.0\tnote{e}  \\
                   & B1C  & 1575.42          & 1.023  & 28.0\tnote{e}  \\
                   & B2a  & 1176.45          & 10.23  & 28.0\tnote{e}  \\
                   & B2b  & 1207.14          & 10.23  & 26.0\tnote{e}  \\
                   & B2I  & 1207.14          & 2.046  & 28.0\tnote{e}  \\
                   & B3I  & 1268.52          & 10.23  & 35.0\tnote{e}  \\
\end{tabular}
\begin{tablenotes}\footnotesize
\item[a] \acs{GLONASS} G1/G2 use \ac{FDMA}; the listed values are the channel $k=0$ carriers, with satellite channels at $1602 + 0.5625\,k$ and $1246 + 0.4375\,k$ \si{\mega\hertz}, $k \in [-7, 6]$. G3 is a fixed-carrier \ac{CDMA} signal.
\item[b] Base ranging-code chip rate of the listed signal. For the time-multiplexed \acs{GPS} L2C signal the composite CM+CL rate is given; for \acs{BOC}-type signals (E1, B1C) the subcarrier is excluded, which is the conservative choice for the delay-cell size in \cref{sec:clutterArea}.
\item[c] Derived from the minimum received power levels specified in \cite{ISGPS200,ISGPS705}: single C/A-code signal for L1, composite L2C for L2, composite I5+Q5 for L5. Measured band-total \acs{EIRP}s including the encrypted signals are several \si{\decibel} higher \cite{Steigenberger2018}.
\item[d] Typical measured values \cite{Steigenberger2018}; for Galileo these exceed the minima derived from the received-power specification of \cite{GalileoOSICD2023} (approximately \SIrange{28}{30}{\dBW}).
\item[e] Typical measured values \cite{Steigenberger2018,Thoelert2019}; the \acs{ICD} minimum received power of \SI{-163}{\dBW} \cite{BeidouICDB1I2019} corresponds to \acs{EIRP} minima of only \SIrange{21}{22}{\dBW}.
\end{tablenotes}
\end{threeparttable}
\end{table}

%% file: Chapters/Appendix_C.tex
\label{app:appC}
\subsection{Conversion of Osculating Orbit Elements to \ac{TLE}} \label{subsec:oscOEToTle}
  To generate a \ac{TLE} from osculating orbit elements, the mean orbit elements $\bm{x}_\mathrm{m} = \left(a_\mathrm{m}, e_\mathrm{m}, i_\mathrm{m}, \Omega_\mathrm{m}, \omega_\mathrm{m}, M \right)$ must be derived first. These can then be used to generate a \ac{TLE}.

  The first step, calculating the target cartesian state $\bm{x}_\mathrm{tgt} = \left[\bm{r}_\mathrm{tgt}^\mathrm{i}, \bm{v}_\mathrm{tgt}^\mathrm{i} \right]$, consisting of satellite position, and velocity is achieved with the COE2RV algorithm described in \cite[2.6]{vallado2001fundamentals}, followed by a rotation into the $\{i\}$ coordinate frame.

  \crefrange{eq:coe2rv1}{eq:coe2rv3} show the first part of the step described above, where satellite position $\bm{r}^\mathrm{p}$ and velocity $\bm{v}^\mathrm{p}$ are calculated in the \ac{PQW} $\{p\}$. The semiparameter for this step, $p$ is derived as: $p = a_\mathrm{o} \left( 1 - e_\mathrm{o}^{2} \right)$.
  \begin{align}
      r &=\frac{p}{1 + e_\mathrm{o} \cdot \cos{(f)}} \notag \\
      \bm{r}^\mathrm{p} &= r \begin{pmatrix}
          \cos{(f)}\\
          \sin{(f)}\\
          0
      \end{pmatrix} \label{eq:coe2rv1} \\
      \bm{v}^\mathrm{p} &= \sqrt{\frac{\mu_\mathrm{\oplus}}{p}}
      \begin{pmatrix}
          -\sin{(f)}\\
          e_\mathrm{o} + \cos{(f)}\\
          0
      \end{pmatrix} \label{eq:coe2rv3}
  \end{align}
  $r^\mathrm{p}$ and $v^\mathrm{p}$ can then be converted into $\bm{r}^\mathrm{i}_\mathrm{tgt}$ and $\bm{v}^\mathrm{i}_\mathrm{tgt}$ by a $3-1-3$ rotation, as follows:
  \begin{align}
      \bm{r}^\mathrm{i}_\mathrm{tgt} &= \bm{R}_\mathrm{p}^\mathrm{i} \cdot \bm{r}^\mathrm{p} \label{eq:rotToEci1}\\
      \bm{v}^\mathrm{i}_\mathrm{tgt} &= \bm{R}_\mathrm{p}^\mathrm{i}\cdot \bm{v}^\mathrm{p} \label{eq:rotToEci2}
  \end{align}
  The mean anomaly $M$ is calculated from the true anomaly $f$ as follows:
  \begin{align}
      E &= 2 \cdot \tan^{-1}{\left(\sqrt{\frac{1- e_\mathrm{o}}{1+ e_\mathrm{o}}}\,\tan{\left(\frac{f}{2}\right)}\right)} \notag \\
      M &= E - e_\mathrm{o} \cdot \sin{(E)} \label{eq:f2M}
  \end{align}
  The \ac{SGP4} mean elements $\left(a_\mathrm{m}, e_\mathrm{m}, i_\mathrm{m}, \Omega_\mathrm{m}, \omega_\mathrm{m}, M\right)$ are found with a least-squares solver \cite{2020SciPy-NMeth} that minimizes the scaled position and velocity residuals $\bm{R}\left(x\right)$ \cref{eq:Residual}, so that propagating them with \ac{SGP4} back to the epoch returns the target state $\bm{x}_\mathrm{tgt}$.
  \begin{align}
      \bm{R}\left(x\right) &= \left[  \frac{r_\mathrm{\ac{SGP4}}^\mathrm{i} - r_\mathrm{tgt}^\mathrm{i}}{r_\mathrm{weight}}, \frac{v_\mathrm{\ac{SGP4}}^\mathrm{i} - v_\mathrm{tgt}^\mathrm{i}}{v_\mathrm{weight}} \right] \label{eq:Residual} \\
      \bm{R}_\mathrm{res} &= [r_\mathrm{tol}^\mathrm{i}, v_\mathrm{tol}^\mathrm{i}]
  \end{align}
  The residual weights are $r_\mathrm{weight} = \SI{100}{\meter}$ and $v_\mathrm{weight} = \SI{0.1}{\meter\per\second}$ (\cref{tab:yamlSettings}); they normalize the position and velocity residuals so both contribute comparably to the least-squares fit.

  With this, the mean orbital elements can be found through the iterative \cref{alg:osc2mean}:
  \begin{algorithm}[!tbp]
      \SetAlgoLined
      \KwResult{Mean elements: $a_\mathrm{m}, e_\mathrm{m}, i_\mathrm{m}, \Omega_\mathrm{m}, \omega_\mathrm{m}, M$}
      initialization: $a_\mathrm{o}, e_\mathrm{o}, i_\mathrm{o}, \Omega_\mathrm{o}, \omega_\mathrm{o}, f$; \\

      \underline{Step 1:} \\
      Calculate $r_\mathrm{tgt}^\mathrm{i}$ and $v_\mathrm{tgt}^\mathrm{i}$ with \crefrange{eq:coe2rv1}{eq:coe2rv3} and \crefrange{eq:rotToEci1}{eq:rotToEci2}\\

      \underline{Step 2:} \\
      Calculate the mean anomaly $M$ from the true anomaly $f$ with \cref{eq:f2M}\\

      \underline{Step 3:} \\
      Calculate initial guess by converting the osculating orbit elements to the equinoctial coordinate frame \cite[Ch. 2.4.3]{vallado2001fundamentals} $\bm{x}_\mathrm{\ac{SGP4}\;0} = \bm{x}_\mathrm{eq}$:
      \begin{equation*}
          \bm{x}_\mathrm{eq} = \left[a_\mathrm{o}, e_\mathrm{o}\cos\omega_\mathrm{o}, i_\mathrm{o}, \Omega_\mathrm{o}, e_\mathrm{o}\sin\omega_\mathrm{o}, \omega_\mathrm{o} + M\right]
      \end{equation*} \\

      \underline{Step 4:} \\
      Calculate: $\bm{R}\left(x\right)$\\
      \Repeat{$\bm{R} \left(x\right) < \bm{R}_\mathrm{res}$}
      {
          Calculate jacobian $\bm{J}$ of the residual $\bm{R}\left(x\right)$\\
          $\bm{x}_\mathrm{i+1} \leftarrow \bm{x}_\mathrm{i} - \left(\bm{J}^\top \bm{J}\right)^{-1}\bm{J}^\top \bm{R}\left(x\right)$ \\
          Calculate: $\bm{R}\left(x\right)$\\
      }
      \underline{Step 5}: \\
      $\bm{x}_\mathrm{m} = \bm{x}_\mathrm{n}$, where $n$ is the number of iterations.
      \caption{Osculating orbit elements to mean orbit elements} \label{alg:osc2mean}
  \end{algorithm}
  With the mean orbit elements $\bm{x}_\mathrm{m}$ and the mean motion $n$ \cref{eq:meanRevDay}, the generation of a \ac{TLE} becomes trivial. \Cref{lst:TLE} shows an example \ac{TLE} generated from osculating orbit elements.
  \begin{equation}
      n = \frac{T_\mathrm{d}}{2\pi\sqrt{\frac{a^\mathrm{3}}{\mu_\mathrm{\oplus}}}} \label{eq:meanRevDay}
  \end{equation}

  \begin{lstlisting}[
      linewidth=\columnwidth,
      breaklines=true,
      breakatwhitespace=false,
      columns=fullflexible,
      keepspaces=true,
      basicstyle=\ttfamily\scriptsize,
      caption={Example \ac{TLE} for a \ac{GNSS-R} satellite, generated from osculating classic orbit elements},
      label={lst:TLE}
    ]
      Sat_0
      1 00000U 26001A   25092.50000000  .00000000  00000+0  00000+0 0  0014
      2 00000  97.7975   0.3428 0011616 246.6609 113.4808 14.91366659000006
  \end{lstlisting}
  The drag term $B^\ast$ is assumed to be $0$ for generated \acp{TLE}, and used as supplied for read \acp{TLE}.

  More information about this part can be found in the simulator documentation \cite{simDoc}.

\subsection{Geometric Screening Criteria for Specular Reflection} \label{subsec:geometricScreening}
  Before computing the specular reflection point, two geometric checks are performed. The geocentric angle $\theta_\mathrm{c}$ between the \ac{GNSS} transmitter and the \ac{GNSS-R} receiver is evaluated utilizing the dot-product as shown in: \cref{eq:theta_max}. $\theta_\mathrm{max}$ is defined by the user (see~\cref{tab:userInputs}). The second precheck, cf. \cref{eq:lineofSight}, ensures the \ac{GNSS} and \ac{GNSS-R} satellites have an unobstructed line of sight: the straight segment joining them, parameterized by $\bm{P}(n)$ for $n \in [0,1]$, must nowhere pass below the Earth's surface.

  The geocentric angle $\theta_\mathrm{c}$ and the connecting segment are:
  \begin{align}
      \theta_\mathrm{c} &= \cos^{-1}{\left(\frac{\bm{r}_\mathrm{Tx}^\mathrm{i} \cdot \bm{r}_\mathrm{Rx}^\mathrm{i}}{\left\lVert\bm{r}_\mathrm{Tx}^\mathrm{i}\right\rVert_2 \left\lVert\bm{r}_\mathrm{Rx}^\mathrm{i}\right\rVert_2}\right)} \leq \theta_\mathrm{max} \label{eq:theta_max}\\
      \bm{P}\left(n\right) &= \bm{r}_\mathrm{Tx} +  n\left(\bm{r}_\mathrm{Rx} - \bm{r}_\mathrm{Tx}\right), \qquad n \in [0,1] \label{eq:lineofSight}
  \end{align}
  With $\bm{d} = \bm{r}_\mathrm{Rx} - \bm{r}_\mathrm{Tx}$, the point on the segment closest to the Earth's center is at $n^\ast = \mathrm{clamp}\!\left(-\dfrac{\bm{r}_\mathrm{Tx}\cdot\bm{d}}{\left\lVert\bm{d}\right\rVert_2^2},\,0,\,1\right)$. The satellites are in line of sight when this closest point clears the sphere, $\left\lVert\bm{P}(n^\ast)\right\rVert_2 \ge R_\oplus$.

\subsection{Calculation of Specular Reflection Point} \label{subsec:calculationSpecular} 
The following section explains how the specular reflection point $\bm{r}_\mathrm{S}^\mathrm{i}$ is calculated.
    
  Rotation to 2D:
  \begin{align}
      \bm{p}^\mathrm{i} &= \bm{r}_\mathrm{Rx}^\mathrm{i} \times \bm{r}_\mathrm{Tx}^\mathrm{i} \notag \\
      \bm{\hat{p}}^\mathrm{i} &= \frac{\bm{p}^\mathrm{i}}{\|\bm{p}^\mathrm{i}\|_2} \notag \\
      \bm{s}^\mathrm{i} &= \bm{\hat{p}}^\mathrm{i} \times \bm{\hat{z}} \qquad \text{where: } \bm{\hat{z}} = [0,0,1]^\top  \notag \\
      \bm{\hat{s}}^\mathrm{i} &= \frac{\bm{s}^\mathrm{i}}{\|\bm{s}^\mathrm{i}\|_2} \notag \\
      \psi &= \cos^{-1}{\left(\bm{\hat{p}}^\mathrm{i} \cdot \bm{\hat{z}}\right)} \notag \\
      \bm{R}_\mathrm{i}^\mathrm{f} &= \bm{I}_3 + \sin{(\psi)}\,\bm{S}\!\left(\bm{\hat{s}}^\mathrm{i}\right) + \bm{S}\!\left(\bm{\hat{s}}^\mathrm{i}\right)^2\left(1-\cos{(\psi)}\right) \notag \\
      \bm{r}_\mathrm{Tx}^\mathrm{f} &= \bm{R}_\mathrm{i}^\mathrm{f} \bm{r}_\mathrm{Tx}^\mathrm{i}\\
      \bm{r}_\mathrm{Rx}^\mathrm{f} &= \bm{R}_\mathrm{i}^\mathrm{f} \bm{r}_\mathrm{Rx}^\mathrm{i}
  \end{align}
  Finding the specular reflection point on a spherical Earth now becomes a 2D problem.
  \begin{align}
      a_0 &= \left(\frac{\|\bm{r}_\mathrm{Tx}^\mathrm{f}\|_2}{R_\mathrm{\oplus}}\right)^2 - 1 \notag \\
      a_1 &= \frac{2}{R_\mathrm{\oplus}^2} \left( {\|\bm{r}_\mathrm{Tx}^\mathrm{f}}\|_2^2 - {\bm{r}_\mathrm{Rx}^\mathrm{f}}{\bm{r}_\mathrm{Tx}^\mathrm{f}}\right) \notag \\
      a_2 &= 
      \begin{aligned}[t]
          &\frac{1}{R_\mathrm{\oplus}^2}
          \left( \|\bm{r}_\mathrm{Rx}^\mathrm{f}\|_2^2+ 2\bm{r}_\mathrm{Rx}^\mathrm{f} \cdot \bm{r}_\mathrm{Tx}^\mathrm{f} + \|\bm{r}_\mathrm{Tx}^\mathrm{f}\|_2^2 \right) \\
          &\quad - \frac{4}{R_\mathrm{\oplus}^4} \left( \|\bm{r}_\mathrm{Rx}^\mathrm{f}\|_2 \|\bm{r}_\mathrm{Tx}^\mathrm{f}\|_2 \right)^2
      \end{aligned} \notag\\
      a_3 &= \frac{4}{R_\mathrm{\oplus}^4}\left(\left({\bm{r}_\mathrm{Rx}^\mathrm{f}}{\bm{r}_\mathrm{Tx}^\mathrm{f}}\right)^2 - \|\bm{r}_\mathrm{Tx}^\mathrm{f}\|_2^2{\|\bm{r}_\mathrm{Rx}^\mathrm{f}}\|_2^2\right) \notag \\
      a_4 &= \frac{4}{R_\mathrm{\oplus}^6} \|\bm{r}_\mathrm{Rx}^\mathrm{f}\|_2^2\left( \|\bm{r}_\mathrm{Rx}^\mathrm{f}\|_2^2 \|\bm{r}_\mathrm{Tx}^\mathrm{f}\|_2^2 - \left( {\bm{r}_\mathrm{Rx}^\mathrm{f}} {\bm{r}_\mathrm{Tx}^\mathrm{f}} \right)^2\right) \notag \\
      &\text{The specular point follows from the root $x > 0$:} \notag\\
      0 &= a_0 + a_1 \cdot x + a_2 \cdot x^2 + a_3 \cdot x^3 + a_4 \cdot x^4, \quad x > 0 \notag \\
      y &= \frac{R_\mathrm{\oplus}^2 \left(1 + x\right) - 2\cdot x^2 \cdot\|\bm{r}_\mathrm{Rx}^\mathrm{f}\|_2^2}{R_\mathrm{\oplus}^2 + 2\cdot x \cdot \bm{r}_\mathrm{Rx}^\mathrm{f} \cdot \bm{r}_\mathrm{Tx}^\mathrm{f}}, \quad y > 0 \\
      \bm{r}_\mathrm{S}^\mathrm{f} &= x\cdot\bm{r}_\mathrm{Rx}^\mathrm{f} + y\cdot\bm{r}_\mathrm{Tx}^\mathrm{f}\\
      \bm{r}_\mathrm{S}^\mathrm{i} &= {\bm{R}_\mathrm{i}^\mathrm{f}}^\top \bm{r}_\mathrm{S}^\mathrm{f}
  \end{align}
  Finding the specular reflection point on an elliptical Earth model (\cref{fig:specularReflectionEllips}) is done as follows:
  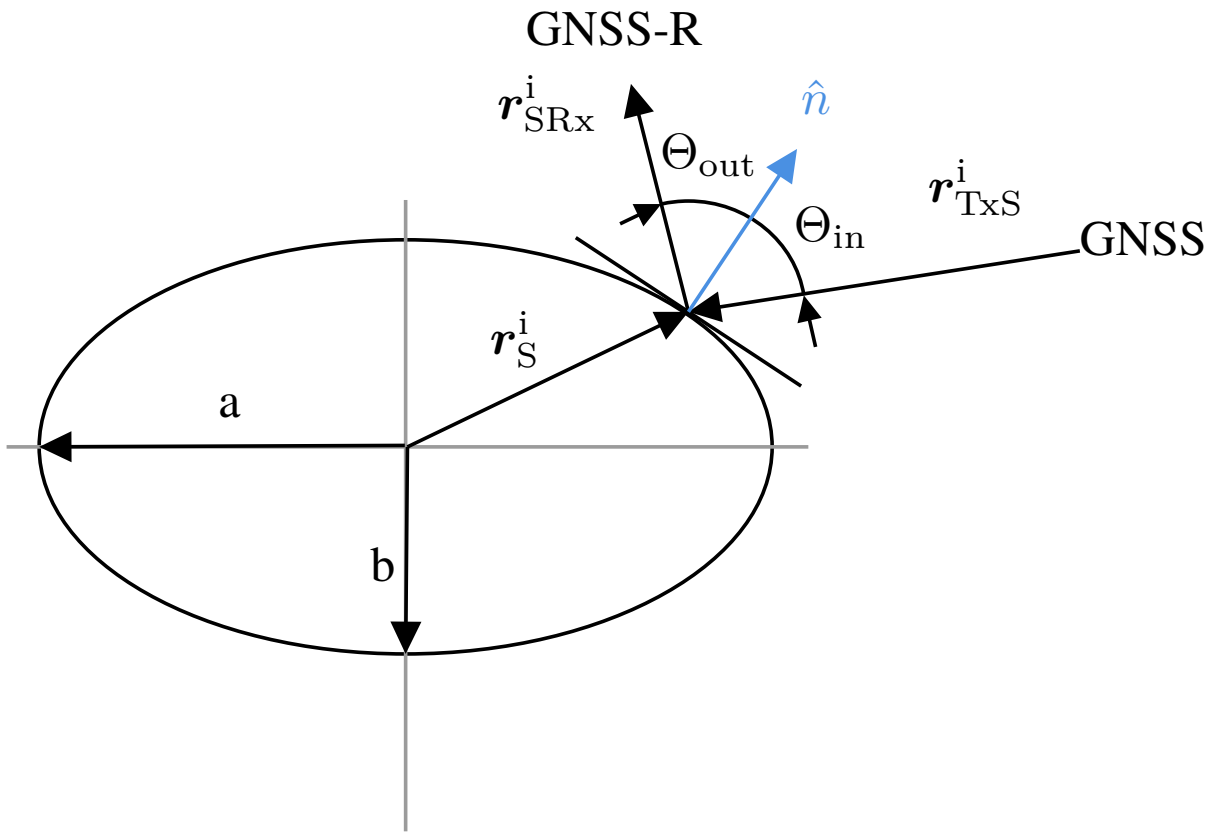
\begin{figure}[htb]
      \centering
      \resizebox{1.0\columnwidth}{!}{
          \input{Figures/Tikz/ReflectionCalc}
      }
      \caption{Specular reflection on the ellipsoid} \label{fig:specularReflectionEllips}
  \end{figure}
  \begin{align}
      a &= R_\mathrm{\oplus,eq} , \qquad b = R_\mathrm{\oplus,eq} \cdot \left(1-f_\mathrm{\oplus}\right) \notag \\[4pt]
      &\text{Seed from the spherical solution:} \notag \\
      \bm{r}_\mathrm{S,sph}^\mathrm{e}(t) &\leftarrow \bm{r}_\mathrm{S}^\mathrm{i}(t) \notag \\
      \bm{r}_{\mathrm{S\;0}}^\mathrm{e} &= \bm{r}_\mathrm{S,sph}^\mathrm{e} \notag \\
      \bm{\hat{s}}_\mathrm{0} &= \frac{\left[ r_{\mathrm{S},0,x}^\mathrm{e}/a,\; r_{\mathrm{S},0,y}^\mathrm{e}/a,\;
      r_{\mathrm{S},0,z}^\mathrm{e}/b \right]^\top}{\left\lVert \left[
      r_{\mathrm{S},0,x}^\mathrm{e}/a,\; r_{\mathrm{S},0,y}^\mathrm{e}/a,\;
      r_{\mathrm{S},0,z}^\mathrm{e}/b \right]^\top \right\rVert_2}  \notag \\
      \mu_\mathrm{0} &= \sin^{-1}{\left(\hat{s}_\mathrm{0,z}\right)}, \qquad \ell_\mathrm{0} = \mathrm{Arg}{\left(\hat{s}_\mathrm{0,x} + \mathrm{i} \hat{s}_\mathrm{0,y}\right)}  \notag \\
      \bm{r}_\mathrm{S}^\mathrm{e} &= \begin{pmatrix}
          a \cdot \cos{\left( \mu \right)} \cdot \cos{\left( \ell \right)} \\
          a \cdot \cos{\left( \mu \right)} \cdot \sin{\left( \ell \right)} \\
          b \cdot \sin{\left( \mu \right)}
      \end{pmatrix} \notag \\
      \bm{\hat{n}}^\mathrm{e}_\mathrm{TxS} &= \frac{\bm{r}^\mathrm{e}_\mathrm{S} - \bm{r}^\mathrm{e}_\mathrm{Tx}}{\Vert \bm{r}^\mathrm{e}_\mathrm{S} - \bm{r}^\mathrm{e}_\mathrm{Tx} \Vert_2} \notag \\
      \bm{\hat{n}}^\mathrm{e}_\mathrm{SRx} &= \frac{\bm{r}^\mathrm{e}_\mathrm{Rx} - \bm{r}^\mathrm{e}_\mathrm{S}}{\Vert \bm{r}^\mathrm{e}_\mathrm{Rx} - \bm{r}^\mathrm{e}_\mathrm{S} \Vert_2} \notag \\
      \bm{g} &= \bm{\hat{n}}^\mathrm{e}_\mathrm{TxS} - \bm{\hat{n}}^\mathrm{e}_\mathrm{SRx} \notag \\[4pt]
      &\text{Ellipsoid tangent vectors} \notag \\
      \bm{t}_\mathrm{\mu} &= \begin{pmatrix}
          - a \cdot \sin{\left( \mu \right)} \cdot \cos{\left( \ell \right)} \\
          - a \cdot \sin{\left( \mu \right)} \cdot \sin{\left( \ell \right)} \\
          b \cdot \cos{\left( \mu \right)}
      \end{pmatrix} \notag \\
      \bm{t}_\mathrm{\ell} &= \begin{pmatrix}
          - a \cdot \cos{\left( \mu \right)} \cdot \sin{\left( \ell \right)} \\
          a \cdot \cos{\left( \mu \right)} \cdot \cos{\left( \ell \right)} \\
          0
      \end{pmatrix} \notag \\
      \bm{\hat{t}}_\mathrm{\mu} &= \frac{\bm{t}_\mathrm{\mu}}{\Vert \bm{t}_\mathrm{\mu} \Vert_2},   \qquad \bm{\hat{t}}_\mathrm{\ell} = \frac{\bm{t}_\mathrm{\ell}}{\Vert \bm{t}_\mathrm{\ell} \Vert_2} \notag \\[4pt]
      &\text{The residual vector $\bm{\rho}$ is calculated as follows:}\notag \\
      \bm{\rho} &= \begin{pmatrix}
          \bm{g} \bm{\hat{t}}_\mathrm{\mu} \\
          \bm{g} \bm{\hat{t}}_\mathrm{\ell}
      \end{pmatrix} \notag
  \end{align}
  \begin{align}
      &\text{At the exact specular point $\bm{r}_\mathrm{S}^\mathrm{e}$:} \quad
      \bm{\rho} = \bm{0} \notag \\
      &\text{Cost function:} \notag \\
      J &= \frac{1}{2}\left[\left( \bm{g} \bm{\hat{t}}_\mathrm{\mu}\right)^2 + \left(\bm{g} \bm{\hat{t}}_\mathrm{\ell} \right)^2\right] \\
      (\mu^\ast,\ell^\ast) &= \operatorname*{arg\,min}_{\mu,\ell} J(\mu,\ell),
      \\
      (\mu,\ell)_\mathrm{init} &= (\mu_0,\ell_0)
      \\
      \mathrm{s.t.} \quad &-\frac{\pi}{2} + \delta \leq \mu \leq \frac{\pi}{2} - \delta \notag \\
      &\ell_0 - \pi \leq \ell \leq \ell_0 + \pi \notag \\
      &\text{Evaluate $\bm{r}_\mathrm{S}^\mathrm{e}$ at the optimum and convert to \ac{ECI}} \notag \\
      \bm{r}_\mathrm{S}^\mathrm{e} &= \bm{r}_\mathrm{S}^\mathrm{e}(\mu^\ast,\ell^\ast), \qquad \bm{r}_\mathrm{S}^\mathrm{i} = \bm{R}_\mathrm{e}^\mathrm{i}\,\bm{r}_\mathrm{S}^\mathrm{e} \notag
  \end{align}
\subsection{Calculation of \acs{BRP}} \label{subsec:calculationBRP}
  The \ac{BRP} is the point where the transmitter--receiver line, extended beyond the receiver, meets the Earth's surface (\cref{fig:backscatterReflection}). After the same geocentric-angle screening as the specular case, the transmitter--receiver direction $\bm{\hat{d}}$ is intersected with the ellipsoid: substituting the ray $\bm{r}^\mathrm{e}(j)$ into the ellipsoid equation gives the quadratic \cref{eq:BRPquadratic} in the ray parameter $j$, whose first root beyond the receiver, $j^\ast$, locates the \ac{BRP} $\bm{r}_\mathrm{BRP}^\mathrm{e}$. The incidence angle $\Theta_\mathrm{in}$ is then measured between the receiver direction and the local ellipsoid normal $\bm{\hat{n}}$, and the point is accepted only if $\Theta_\mathrm{in} \le \Theta_\mathrm{in\,max}$.
  \begin{align}
      a &= R_\mathrm{\oplus,eq}, \qquad b = R_\mathrm{\oplus,eq} \left(1-f_\mathrm{\oplus}\right) \notag \\
      &\text{Spherical model:} \quad a = b = R_\mathrm{\oplus} \notag \\
      \theta_\mathrm{c} &= \cos^{-1}{\left(\frac{\bm{r}_\mathrm{Tx}^\mathrm{e} \cdot \bm{r}_\mathrm{Rx}^\mathrm{e}}{\left\lVert \bm{r}_\mathrm{Tx}^\mathrm{e} \right\rVert_2 \left\lVert \bm{r}_\mathrm{Rx}^\mathrm{e} \right\rVert_2}\right)} \\
      \theta_\mathrm{c} &\leq \theta_\mathrm{max} \notag \\
      \bm{d} &= \bm{r}_\mathrm{Rx}^\mathrm{e} - \bm{r}_\mathrm{Tx}^\mathrm{e}, \quad \bm{\hat{d}} = \frac{\bm{d}}{\left\lVert \bm{d} \right\rVert_2} \notag \\
      \bm{r}^\mathrm{e}\left(j\right) &= \bm{r}_\mathrm{Tx}^\mathrm{e} + j \bm{\hat{d}} \label{eq:Tx2Rx2Elips} \\
      &\text{Substituting \cref{eq:Tx2Rx2Elips} into the ellipsoid equation:}\notag \\
      &b^2\left(x^2 + y^2\right) + a^2z^2 = a^2b^2 \notag 
      \\
      &Aj^2 + 2Bj + C = 0 \label{eq:BRPquadratic} \\
      &\text{with:} \notag \\
      A &= b^2\left(\hat{d}_\mathrm{x}^2+\hat{d}_\mathrm{y}^2\right) + a^2\hat{d}_\mathrm{z}^2 \notag \\
      B &= b^2\left(r_\mathrm{Tx,x}^\mathrm{e}\hat{d}_\mathrm{x} + r_\mathrm{Tx,y}^\mathrm{e}\hat{d}_\mathrm{y}\right) + a^2 r_\mathrm{Tx,z}^\mathrm{e}\hat{d}_\mathrm{z} \notag \\
      C &= b^2\left(\left(r_\mathrm{Tx,x}^\mathrm{e}\right)^2+\left(r_\mathrm{Tx,y}^\mathrm{e}\right)^2 - a^2\right) + a^2\left(r_\mathrm{Tx,z}^\mathrm{e}\right)^2 \notag \\
      j_\mathrm{1,2} &= \frac{-B \pm \sqrt{B^2 - AC}}{A} \\
      &\text{Select the first root beyond the receiver:} \notag 
      \\
      j^\ast &= \min{\left\{ j_\mathrm{1,2} \;\middle|\; j_\mathrm{1,2} > \left\lVert \bm{d} \right\rVert_2 \right\}} \\
      \bm{r}_\mathrm{BRP}^\mathrm{e} &= \bm{r}_\mathrm{Tx}^\mathrm{e} + j^\ast \bm{\hat{d}}
  \end{align} %
  \begin{align}
      &\text{Incidence angle wrt the local ellipsoid normal:} \notag \\
      \bm{\hat{n}} &= \frac{\left[ r_{\mathrm{BRP},x}^\mathrm{e}/a^2,\;
      r_{\mathrm{BRP},y}^\mathrm{e}/a^2,\; r_{\mathrm{BRP},z}^\mathrm{e}/b^2 \right]^\top}{\left\lVert \left[ r_{\mathrm{BRP},x}^\mathrm{e}/a^2,\; r_{\mathrm{BRP},y}^\mathrm{e}/a^2,\; r_{\mathrm{BRP},z}^\mathrm{e}/b^2 \right]^\top \right\rVert_2} \notag \\
      \Theta_\mathrm{in} &= \cos^{-1}{\left(\frac{\left(\bm{r}_\mathrm{Rx}^\mathrm{e} - \bm{r}_\mathrm{BRP}^\mathrm{e}\right) \cdot \bm{\hat{n}}}{\left\lVert \bm{r}_\mathrm{Rx}^\mathrm{e} - \bm{r}_\mathrm{BRP}^\mathrm{e} \right\rVert_2}\right)} \\
      \Theta_\mathrm{in} &\leq \Theta_\mathrm{in\,max} \notag \\
      &\text{ECEF}\to\text{ECI:} \quad \bm{r}_\mathrm{BRP}^\mathrm{i} = \bm{R}_\mathrm{e}^\mathrm{i}\,\bm{r}_\mathrm{BRP}^\mathrm{e} \notag
  \end{align}

%% file: Figures/Tikz/ReflectionCalc.tex
\tikzset{every picture/.style={line width=0.75pt}} %

\begin{tikzpicture}[x=0.75pt,y=0.75pt,yscale=-1,xscale=1]

\draw   (81,164.93) .. controls (81,133.33) and (126.32,107.73) .. (182.23,107.73) .. controls (238.14,107.73) and (283.47,133.33) .. (283.47,164.93) .. controls (283.47,196.52) and (238.14,222.13) .. (182.23,222.13) .. controls (126.32,222.13) and (81,196.52) .. (81,164.93) -- cycle ;
\draw [color={rgb, 255:red, 155; green, 155; blue, 155 }  ,draw opacity=1 ]   (182.23,96.73) -- (182.23,271.13) ;
\draw [color={rgb, 255:red, 155; green, 155; blue, 155 }  ,draw opacity=1 ]   (72,164.93) -- (293.47,164.93) ;
\draw    (84,164.91) -- (182,164.53) ;
\draw [shift={(81,164.93)}, rotate = 359.77] [fill={rgb, 255:red, 0; green, 0; blue, 0 }  ][line width=0.08]  [draw opacity=0] (8.93,-4.29) -- (0,0) -- (8.93,4.29) -- cycle    ;
\draw    (182.26,219.13) -- (182.73,164.93) ;
\draw [shift={(182.23,222.13)}, rotate = 270.5] [fill={rgb, 255:red, 0; green, 0; blue, 0 }  ][line width=0.08]  [draw opacity=0] (8.93,-4.29) -- (0,0) -- (8.93,4.29) -- cycle    ;
\draw    (229.23,107.13) -- (291.47,148.13) ;
\draw    (257.65,128.92) -- (182.73,164.93) ;
\draw [shift={(260.35,127.63)}, rotate = 154.33] [fill={rgb, 255:red, 0; green, 0; blue, 0 }  ][line width=0.08]  [draw opacity=0] (8.93,-4.29) -- (0,0) -- (8.93,4.29) -- cycle    ;
\draw    (260.35,127.63) -- (245.2,67.57) ;
\draw [shift={(244.47,64.66)}, rotate = 75.84] [fill={rgb, 255:red, 0; green, 0; blue, 0 }  ][line width=0.08]  [draw opacity=0] (8.93,-4.29) -- (0,0) -- (8.93,4.29) -- cycle    ;
\draw    (368.47,110.79) -- (263.32,127.17) ;
\draw [shift={(260.35,127.63)}, rotate = 351.15] [fill={rgb, 255:red, 0; green, 0; blue, 0 }  ][line width=0.08]  [draw opacity=0] (8.93,-4.29) -- (0,0) -- (8.93,4.29) -- cycle    ;
\draw  [draw opacity=0] (252.85,97.85) .. controls (255.26,97.31) and (257.77,97.02) .. (260.35,97.02) .. controls (276.52,97.02) and (289.92,108.33) .. (292.23,123.07) -- (260.35,127.63) -- cycle ; \draw   (252.85,97.85) .. controls (255.26,97.31) and (257.77,97.02) .. (260.35,97.02) .. controls (276.52,97.02) and (289.92,108.33) .. (292.23,123.07) ;  
\draw    (292.9,126) -- (295.47,137.32) ;
\draw [shift={(292.23,123.07)}, rotate = 77.22] [fill={rgb, 255:red, 0; green, 0; blue, 0 }  ][line width=0.08]  [draw opacity=0] (7.14,-3.43) -- (0,0) -- (7.14,3.43) -- cycle    ;
\draw    (250.15,99.15) -- (241.47,103.32) ;
\draw [shift={(252.85,97.85)}, rotate = 154.31] [fill={rgb, 255:red, 0; green, 0; blue, 0 }  ][line width=0.08]  [draw opacity=0] (7.14,-3.43) -- (0,0) -- (7.14,3.43) -- cycle    ;
\draw [color={rgb, 255:red, 74; green, 144; blue, 226 }  ,draw opacity=1 ]   (288.69,85.12) -- (260.35,127.63) ;
\draw [shift={(290.35,82.63)}, rotate = 123.69] [fill={rgb, 255:red, 74; green, 144; blue, 226 }  ,fill opacity=1 ][line width=0.08]  [draw opacity=0] (8.93,-4.29) -- (0,0) -- (8.93,4.29) -- cycle    ;

\draw (367,101) node [anchor=north west][inner sep=0.75pt]   [align=left] {GNSS};
\draw (214,43) node [anchor=north west][inner sep=0.75pt]   [align=left] {GNSS-R};
\draw (129,149) node [anchor=north west][inner sep=0.75pt]   [align=left] {a};
\draw (171,191) node [anchor=north west][inner sep=0.75pt]   [align=left] {b};
\draw (288,97) node [anchor=north west][inner sep=0.75pt]  [color={rgb, 255:red, 0; green, 0; blue, 0 }  ,opacity=1 ] [align=left] {$\displaystyle \Theta _{\mathrm{in}}$};
\draw (251,77) node [anchor=north west][inner sep=0.75pt]  [color={rgb, 255:red, 0; green, 0; blue, 0 }  ,opacity=1 ] [align=left] {$\displaystyle \Theta _{\mathrm{out}}$};
\draw (325,84) node [anchor=north west][inner sep=0.75pt]   [align=left] {$\displaystyle \boldsymbol{r}_{\mathrm{TxS}}^{\mathrm{i}}$};
\draw (206,61) node [anchor=north west][inner sep=0.75pt]   [align=left] {$\displaystyle \boldsymbol{r}_{\mathrm{SRx}}^{\mathrm{i}}$};
\draw (204,126) node [anchor=north west][inner sep=0.75pt]   [align=left] {$\displaystyle \boldsymbol{r}_{\mathrm{S}}^{\mathrm{i}}$};
\draw (290,62) node [anchor=north west][inner sep=0.75pt]  [color={rgb, 255:red, 74; green, 144; blue, 226 }  ,opacity=1 ] [align=left] {$\displaystyle \hat{n}$};

\end{tikzpicture}

%% file: Chapters/Appendix_D.tex
\label{app:appD}
\Cref{tab:scenarioParameters} lists the baseline parameters of the illustration case of \cref{sec:caseStudy}.
\input{Tables/ScenarioParameters}

\Cref{tab:coverageCellCounts} gives the grid-cell hit-count distribution of the combined (GPS + Galileo) area-coverage maps of \cref{fig:areaCoverageSpecular,fig:areaCoverageBack} over the \SI{24}{\hour} window (\SI{30}{\kilo\meter}$\times$\SI{30}{\kilo\meter} grid cells, Norwegian \acs{EEZ}, 1297 cells in total).

\input{Tables/CoverageResults}

\Cref{tab:mcParameters} lists the parameters varied in the Monte Carlo simulation of \cref{sec:caseStudy}. All other quantities (platform, constellation, ship, receiver, and the remaining ocean values) are held fixed at their baseline values. Each trial draws one value per parameter over a \SI{6}{\hour} window. Two of the 500 trials exceeded the run-time limit in both modes and are not included.
\input{Tables/MC_sim}

%% file: Tables/ScenarioParameters.tex
\begin{table}[htbp]
  \centering
  \small
  \setlength{\tabcolsep}{3pt}
  \caption{Baseline parameters of the illustration case in \cref{sec:caseStudy}}
  \label{tab:scenarioParameters}
  \renewcommand{\arraystretch}{0.9}
  \begin{tabularx}{\linewidth}{
    >{\raggedright\arraybackslash}p{0.40\linewidth}|
    l|
    >{\raggedright\arraybackslash}X
  }
  Description & Symb. & Value \\
  \hline\hline

  \multicolumn{3}{l}{\textbf{Platform}} \\
  Number of satellites         & --                                    & $2$ (\acs{6U})
  \\
Array elements along $x$     & $n_\mathrm{x}$                        & $3$ \\
Array elements along $y$     & $n_\mathrm{y}$                        & $4$ \\
Element spacing              & $d_\mathrm{x},\, d_\mathrm{y}$        &
$\SI{9.51}{\centi\meter}$ \\
Max.\ beam steering          & $\alpha_\mathrm{x\,max},\, \alpha_\mathrm{y\,max}$ &
$\SI{40}{\degree}$ \\

\multicolumn{3}{l}{\textbf{\acl{SSO}}} \\
Inclination                  & $i$                                   &
$\SI{97.79}{\degree}$ \\
Semi-major axis              & $a$                                   &$\SI{6978.137}{\kilo\meter}$ \\
Altitude                     & --                                    & $\approx\SI{600}{\kilo\meter}$ \\ Eccentricity                 & $e$                                   & $10^{-5}$ \\
Argument of periapsis        & $\omega$                              & $\SI{0}{\degree}$ \\
\acs{RAAN}                   & $\Omega$                              &
$\SI{0}{\degree}$ and $\SI{90}{\degree}$ \\                            True anomaly                 & $f$                                   &$\SI{0}{\degree}$ \\
                                                                       \multicolumn{3}{l}{\textbf{\acs{GNSS}}} \\Constellations               & --                                    & \acs{GPS},
Galileo \\                                                             Signals                      & --                                    & L1, L5(\acs{GPS}); E1, E5a, E5b (Galileo) \\

\multicolumn{3}{l}{\textbf{Scenario}} \\ \acl{ROI}           & --                                    & Norwegian
\acs{EEZ} \\
Grid cell size               & --                                    &
$\SI{30}{\kilo\meter}\times\SI{30}{\kilo\meter}$ \\                              Start epoch                  & $t_\mathrm{0}$                        & 2 April 2025,
12:00 UTC \\                                                           Duration                     & --                                    &
$\SI{24}{\hour}$ (coverage), $\SI{6}{\hour}$ (per Monte Carlo trial) \\Time step                    & --                                    &
$\SI{20}{\second}$ \\
Earth model                  & --                                    & elliptical \\
Sea temperature, salinity    & $T_\mathrm{sea}$, $S$                 & $\SI{9}{\celsius}$, $35$~PSU \\
                                                                                 \multicolumn{3}{l}{\textbf{Reflection gates}} \\
Max.\ Tx--Rx central angle (both modes)   & $\theta_\mathrm{max}$      &             $\SI{80}{\degree}$ \\
Max.\ incidence angle (backscatter)       & $\Theta_\mathrm{in,max}$   &             $\SI{45}{\degree}$ \\

\multicolumn{3}{l}{\textbf{Ship and receiver}} \\
Ship length (\acs{VLCC})     & $l_\mathrm{S}$                        & $\SI{330}{\meter}$ \\
Ship beam                    & $b_\mathrm{S}$                        & $\SI{60}{\meter}$ \\
Ship freeboard               & $h_\mathrm{S}$                        & $\SI{20}{\meter}$ \\
System losses                & $L_\mathrm{sys}$                      & $\SI{2.0}{\decibel}$ \\
Polarization losses          & $L_\mathrm{pol}$                      & $\SI{0.5}{\decibel}$ \\
Coherent integration time    & $T_\mathrm{coh}$                      & $\SI{1}{\milli\second}$ \\
Incoherent looks             & $M$                                   & $1$ \\
System noise temperature     & $T_\mathrm{sys}$                      & $\SI{290}{\kelvin}$ \\
Footprint threshold          & $D_\mathrm{fp}$                       & $\SI{3}{\decibel}$ \\

\end{tabularx}
\end{table}

%% file: Tables/CoverageResults.tex
\begin{table}[htbp]
  \centering
  \caption{Visits per grid cell over the \SI{24}{\hour} window for the specular-point track and the
  \ac{BRP} track over the Norwegian \ac{EEZ} (1297 cells of \SI{30}{\kilo\meter} $\times$
  \SI{30}{\kilo\meter}). A visit is one continuous track segment of one Tx--Rx pair crossing a cell.}
  \label{tab:coverageCellCounts}
  \renewcommand{\arraystretch}{0.9}
  \begin{tabular}{lrrrr}
    \toprule
     & \multicolumn{2}{c}{Specular} & \multicolumn{2}{c}{Backscatter} \\
    \cmidrule(lr){2-3} \cmidrule(lr){4-5}
    Visits per cell            & Cells & Share & Cells & Share \\
    \midrule
    0                          &  258 & \SI{19.9}{\percent} &  729 & \SI{56.2}{\percent} \\
    1                          &  447 & \SI{34.5}{\percent} &  428 & \SI{33.0}{\percent} \\
    2                          &  325 & \SI{25.1}{\percent} &  121 &  \SI{9.3}{\percent} \\
    $>2$                       &  267 & \SI{20.6}{\percent} &   19 &  \SI{1.5}{\percent} \\
    \midrule
    Covered ($\geq 1$)         & 1039 & \SI{80.1}{\percent} &  568 & \SI{43.8}{\percent} \\
    Revisited ($\geq 2$)       &  592 & \SI{45.6}{\percent} &  140 & \SI{10.8}{\percent} \\
    \bottomrule
  \end{tabular}
\end{table}

%% file: Tables/MC_sim.tex
\begin{table}[!htb]
\centering
\small
\setlength{\tabcolsep}{3pt}
\caption{Monte Carlo sampling parameters}
\label{tab:mcParameters}
\renewcommand{\arraystretch}{0.9}
\begin{tabularx}{\linewidth}{
  >{\raggedright\arraybackslash}p{0.27\linewidth}|
  l|
  >{\raggedright\arraybackslash}p{0.17\linewidth}|
  >{\raggedright\arraybackslash}X
}
Parameter & Symb. & Sampling & Range / values \\
\hline\hline

Ship heading
  & $\psi_\mathrm{S}$
  & uniform
  & $[0,\,360)$\,\si{\degree} \\

Ship location
  & --
  & uniform
  & lat.\ $[62,\,71]$\,\si{\degree}N, \\
  & & &  lon.\ $[0,\,18]$\,\si{\degree}E \\

Epoch offset
  & $\Delta t_0$
  & uniform
  & $\pm\SI{168}{\hour}$ \\

Wind speed
  & $U_{10}$
  & uniform
  & $[4,\,16]$\,\si{\meter\per\second} \\

Sign. wave height
  & $H_\mathrm{s}$
  & uniform
  & $[0.5,\,4.5]$\,\si{\meter} \\

Wind direction
  & $\theta_\mathrm{w}$
  & uniform
  & $[0,\,360)$\,\si{\degree} \\

Inverse wave age
  & $\Omega_\mathrm{c}$
  & uniform
  & $[0.84,\,2.0]$ \\

\end{tabularx}
\end{table}